\documentclass[aps,prd,showpacs,floatfix,
onecolumn,
superscriptaddress,nofootinbib,preprintnumbers, 10pt, notitlepage]{revtex4-1} 

\makeatletter
\def\p@subsection{}
\makeatother

\usepackage{graphicx,amsmath,amssymb,lipsum,bm}
\usepackage{adjustbox,rotating}

\usepackage[dvipsnames]{xcolor}
\definecolor{xlinkcolor}{rgb}{0.7752941176470588, 0.22078431372549023, 0.2262745098039215}

\usepackage{booktabs} % Include this package in the preamble
\usepackage{longtable}
\usepackage{array}
\makeatletter % REVTeX 4.1 with array v2.6 (TeX Live 2025): protect the p-column internals in tabular preambles
\appdef\@mkpream@relax{\let\@endpbox\relax\let\do@row@strut\relax\let\ar@align@mcell\relax}
\makeatother
\usepackage[normalem]{ulem}
\usepackage[utf8]{inputenc} 
\usepackage{mathtools}
\usepackage{aas_macros}
\usepackage{xspace}

\usepackage{ulem}
\usepackage{diagbox}

\usepackage[dvipsnames]{xcolor}
\usepackage{mathrsfs}

\usepackage[colorlinks=true,citecolor=xlinkcolor,linkcolor=xlinkcolor,urlcolor=xlinkcolor, backref=false,pdfborder={0 0 0}]{hyperref}

\allowdisplaybreaks

\renewcommand\thesection{\arabic{section}}
\renewcommand\thesubsection{\arabic{section}.\arabic{subsection}}

\makeatletter\def\p@subsubsection{}\makeatother

\newcommand{\be}{\begin{equation}}
\newcommand{\ee}{\end{equation}}
\newcommand{\beqa}{\begin{eqnarray}}
\newcommand{\eeqa}{\end{eqnarray}}

\renewcommand\k{{\bm k}}
\newcommand\q{\bm{q}}

\usepackage{xspace}

\def\d{\partial}
\newcommand{\bseq}{\begin{subequations}}
\newcommand{\eseq}{\end{subequations}}

\renewcommand{\ln}{\mathop{\rm ln}\nolimits}

\newcommand{\Tr}{{\rm Tr}}

\def\ltsima{$\; \buildrel < \over \sim \;$\xspace}
\def\gtsima{$\; \buildrel > \over \sim \;$\xspace}
\def\simlt{\lower.5ex\hbox{\ltsima}}
\def\simgt{\lower.5ex\hbox{\gtsima}}

\newcommand{\Mpch}{\, h^{-1}\mathrm{Mpc}\, }
\newcommand{\hMpc}{\, h\mathrm{Mpc}^{-1}\, }

\newcommand{\kmax}{k_{\rm max}}
\newcommand{\knl}{k_{\rm NL}}

\newcommand{\hz}{\hat{\bm z}}

\newcommand{\vk}{\bm k}
\newcommand{\hk}{\hat{\bm k}}
\newcommand{\hq}{\hat{\bm q}}
\newcommand{\vK}{\bm K}
\newcommand{\hK}{\hat{\bm K}}

\newcommand{\vp}{\bm p}

\newcommand{\vq}{\bm q}
\newcommand{\vx}{\bm x}

\newcommand{\vy}{\bm y}

\newcommand{\Ids}{\mathcal{I}_{\delta^2}}
\newcommand{\IG}{\mathcal{I}_{\Gal_2}}
\newcommand{\FG}{\mathcal{F}_{\Gal_2}}
\newcommand{\Idsds}{\mathcal{I}_{\delta^2\delta^2}}
\newcommand{\IdsG}{\mathcal{I}_{\delta^2\Gal_2}}
\newcommand{\IGG}{\mathcal{I}_{\Gal_2\Gal_2}}

\def\gsim{\raise0.3ex\hbox{$\;>$\kern-0.75em\raise-1.1ex\hbox{$\sim\;$}}}
\def\lsim{\raise0.3ex\hbox{$\;<$\kern-0.75em\raise-1.1ex\hbox{$\sim\;$}}}

\def\beqn#1{\begin{equation}\label{#1}}
\def\eeqn{\end{equation}}

\def\beqa#1{\begin{eqnarray}\label{#1}}
\def\eeqa{\end{eqnarray}}

\def\kmax{{k_\text{max}}}
\def\hMpc{h{\text{Mpc}}^{-1}}
\def\Mpch{h^{-1}{\text{Mpc}}}

\def\Z2{$\mathcal{Z_2}$}

\def\beq{\begin{eqnarray}}
\def\eeq{\end{eqnarray}}
\let\vec\mathbf

\newcommand{\PL}{P_{\rm lin}}

\newcommand{\Gal}{\mathcal{G}}

\newcommand{\dL}{\delta_L}
\newcommand{\dg}{\delta_g}
\newcommand{\abs}[1]{\textbf{absorbed}}

\newcommand{\vPsi}{\boldsymbol{\Psi}}
\hypersetup{colorlinks=true,linkcolor=blue}

\newcommand{\Pim}[1]{\Pi^{[#1]}}
\newcommand{\dK}{\delta}

\newcommand {\ignore}[1]{}

\renewcommand{\arraystretch}{1.3} 
\usepackage{amsmath}              % (revtex usually loads this already)
\usepackage{tikz}
\usetikzlibrary{decorations.markings,arrows.meta,positioning}
\tikzset{
  prop/.style ={line width=0.9pt},                       % propagator line
  vsq/.style  ={draw,line width=0.9pt,fill=white,         % F_n vertex (square)
                minimum size=9pt,inner sep=0pt},
  marr/.style ={prop,postaction={decorate},
                decoration={markings,
                  mark=at position 0.5 with
                    {\arrow{Stealth[length=2.6mm,width=2.8mm]}}}},
}
\tikzset{
  ctx/.style ={draw,circle,line width=0.9pt,fill=white,
               minimum size=11pt,inner sep=0pt,
               path picture={\draw[line width=0.7pt]
                 (path picture bounding box.south west)--
                 (path picture bounding box.north east)
                 (path picture bounding box.north west)--
                 (path picture bounding box.south east);}},
  shd/.style ={draw,circle,line width=0.9pt,fill=black!35,
               minimum size=14pt,inner sep=0pt},
}

\tikzset{
  vsqm/.style ={draw,line width=0.9pt,fill=black!35,
                minimum size=9pt,inner sep=0pt},
  nprop/.style={prop,dash pattern=on 3pt off 2.2pt},
}

\providecommand{\vw}{\bm w}
\newcommand{\ancfile}[1]{\texttt{#1}}

\begin{document}

\preprint{MIT-CTP/6188}

\title{Two-Loop Power Spectrum,
One-Loop Bispectrum, and One-Loop Trispectrum
of Galaxies in Redshift Space 
}

\author{Mikhail M. Ivanov}
\email{ivanov99@mit.edu}
\affiliation{Center for Theoretical Physics -- a Leinweber Institute, Massachusetts Institute of Technology, 
Cambridge, MA 02139, USA}
\affiliation{The NSF AI Institute for Artificial Intelligence and Fundamental Interactions, Cambridge, MA 02139, USA}

\author{Oliver~H.\,E.~Philcox}
\affiliation{Leinweber Institute for Theoretical Physics at Stanford, 382 Via Pueblo, Stanford, CA 94305, USA}
\affiliation{Kavli Institute for Particle Astrophysics and Cosmology, 382 Via Pueblo, Stanford, CA 94305, USA}

\begin{abstract}
\noindent We present a joint computation of the two-loop power spectrum, one-loop bispectrum and one-loop
trispectrum of galaxies in redshift space, within effective field theory. We pay particular
attention to the consistent treatment of the dark matter sector and the breaking of degeneracies
present in lower-order calculations. We derive all deterministic counterterms and stochastic
contributions required by renormalization and power counting. 
We show that all spatially non-local ultraviolet (UV) divergences are renormalized
automatically by the dark matter stress-tensor counterterms, and do not introduce any new
renormalization conditions for galaxies. The remaining UV divergences of the galaxy statistics are
renormalized by local operators only. We also renormalize the same statistics of dark matter,
including their stochastic sectors. We show that the mixed stochastic-deterministic bias operators arise
from the response of the noise correlators to long-wavelength deterministic fields, which admits its
own bias expansion. This reproduces all lower-order perturbative results and generalizes them to
higher orders. 
Unlike the mixed bias operators, the stochastic stress of dark matter produces non-trivial mixed loop corrections
to the two-loop galaxy power spectrum.
Finally, we present fit-ready models for the two-loop power spectrum alone, with the
bispectrum, and with the trispectrum. For a fixed time dependence of the dark matter stress tensor,
they have the minimal numbers of free parameters consistent with physical constraints:  51, 66 and
148. Our two-loop power spectrum model accurately describes the galaxy power spectrum of the PT
Challenge simulation at $z=0.61$ up to $k_{\rm max}=0.39$ $h{\rm Mpc}^{-1}$, although this does not
significantly improve the constraint on $\sigma_8$. Our models can be readily applied to data from
galaxy redshift surveys.
\end{abstract}

\maketitle

\section{Introduction}
\label{sec:intro}

\noindent Ongoing and upcoming spectroscopic surveys such as
DESI~\cite{Aghamousa:2016zmz} and Euclid~\cite{Laureijs:2011gra} map the
three-dimensional distribution of galaxies in redshift space. 
This distribution is non-Gaussian even on quasi-linear scales, and hence an optimal analysis of these data 
should go beyond the power spectrum and include 
the bispectrum, the trispectrum and the higher correlation
functions. The effective field theory (EFT) of
large-scale structure~\cite{Baumann:2010tm,Carrasco:2012cv} (see~\cite{Ivanov:2022mrd} for
a review) is a consistent formulation of cosmological perturbation
theory that allows one to systematically describe
all these statistics on large scales. 
Its extensions to biased
tracers~\cite{Assassi:2014fva, Mirbabayi:2014zca,Senatore:2014eva,Desjacques:2016bnm} and to redshift
space~\cite{Senatore:2014vja,Perko:2016puo,Ivanov:2018gjr,Chen:2020zjt} account for the
dependence of the observed galaxy density on the long-wavelength matter fields that the symmetries allow. 
For galaxies in redshift space the
well-established 
computations are the one-loop power
spectrum~\cite{Perko:2016puo,Ivanov:2019pdj,Chudaykin:2020aoj,Chen:2020zjt}
and the one-loop bispectrum~\cite{Philcox:2022frc,DAmico:2022ukl,Bakx:2025pop} (these are based on earlier works~\cite{Scoccimarro:2000sn,Sefusatti:2006pa,Sefusatti:2009qh,2010MNRAS.406.1014S,Baldauf:2014qfa,Eggemeier:2018qae,Eggemeier:2021cam,Oddo:2019run,Oddo:2021iwq,Rizzo:2022lmh,Ivanov:2021kcd}).
These computations
are routinely applied to data, for example
in~\cite{Ivanov:2019pdj,DAmico:2019fhj,Philcox:2021kcw,Chudaykin:2022nru,DESI:2024jis,Chudaykin:2025aux,Chudaykin:2025lww,Chudaykin:2025vdh,Ivanov:2026dvl,Chudaykin:2026nls,Smith:2026bmb}.

The calculation of the galaxy power spectrum has recently been extended
to two loops in real
space~\cite{Ivanov:2026zos,Bakx:2025cvu,Bakx:2026rmd}
and in redshift space~\cite{Philcox:2026myi,Schwartz:BootLoops}.\footnote{The two-loop power spectrum of dark matter in
real space was studied in~\cite{Carrasco:2013mua,Blas:2013bpa,Foreman:2015lca,Anastasiou:2025jsy,Chen:2026usz,Saraivanov:2026sxc,Ivanov:2026zos}.}
These works also explored the
deterministic counterterms up to the order of the trispectrum.
The tree-level trispectrum of galaxies in redshift space
has been studied in~\cite{Tucci:2026wzg}.
Other related EFT calculations include the one-loop matter--momentum bispectrum,
relevant for the kinetic Sunyaev--Zel'dovich
effect~\cite{Raikman:2026gcx}, and the EFT for the
Lyman-$\alpha$ forest, where the state of the art
is the one-loop power spectrum~\cite{Ivanov:2023yla,Chen:2021rnb} and the tree-level bispectrum~\cite{deBelsunce:2026lnd}.

Higher-order loop calculations, and higher-order $n$-point functions in
particular, remain largely unexplored. 
For instance, the one-loop trispectrum has not 
been fully computed yet (though partial results have been presented in~\cite{Ivanov:2026zos,Bakx:2025cvu,Bakx:2026rmd,Philcox:2026myi}).
The EFT operators necessary to build the one-loop trispectrum
also appear in 
the one-loop bispectrum and two-loop power spectrum,
and hence all three statistics
should be computed together. 
They share operators
in all relevant sectors: galaxy bias, redshift-space
mapping, deterministic 
and stochastic counterterms, and therefore 
the renormalization conditions for these operators
must be consistent across all three observables.
Even though some lower-order results are already available, for example the one-loop bispectrum, 
they are subject to many operator degeneracies that 
appear only at low orders in perturbation theory.
Therefore, a careful computation of the one-loop
trispectrum requires a new derivation of the two-loop power spectrum and
the one-loop bispectrum, with particular attention
to the degeneracies in these lower-order
statistics. 
Apart from mathematical consistency, 
it is important to obtain the minimal physically 
consistent set of EFT operators and constants 
(nuisance parameters) across all three statistics, which should be used to fit
the data.

In this paper we present a consistent joint computation 
of the galaxy power
spectrum in redshift space at two-loop order 
along with the bispectrum and
trispectrum at one-loop order. 
We derive the complete set of their
deterministic and stochastic counterterms and renormalization
conditions. 
We identify degeneracies among the
counterterm kernels and produce a minimal
set of operators that is 
sufficient for the UV renormalization
of loop diagrams and is consistent
with the EFT power counting. 
We show that the effective 
stress tensor of the dark matter
generates all apparently non-local 
operators \citep[cf.,][]{Bakx:2026rmd} necessary to match 
the UV divergences of the galaxy trispectrum. 
Once all EFT operators are built from
renormalized objects, such as the 
full dark matter density, velocity,
and displacement fields,\footnote{In Lagrangian perturbation theory (LPT) the displacement is the only degree of freedom~\cite{Bernardeau:2001qr,Vlah:2015sea,Chen:2020zjt}. In this work we use a mixed representation~\cite{Ivanov:2026zos} which involves all three fields: the density, velocity and the displacement. As we discuss in what follows, our approach is identical to LPT in perturbation theory.} the non-local UV divergences are automatically renormalized
without introducing new renormalization conditions.
Thus, the renormalization conditions for the dark 
matter trispectrum in real space are sufficient to cancel all the non-local UV divergences 
in the galaxy statistics in redshift space.
This is an important consistency
test of the EFT, where effects that are non-local in space
can only be generated
by the dark matter sector. The genuine 
properties of galaxies encoded by the 
bias expansion
and the renormalized redshift-space contact
operators should be local in space in EFT.
Our calculation demonstrates 
that this is indeed the case (see also \citep{Ivanov:2026zos,Philcox:2026myi}).

We show that the resulting minimal set of counterterm kernels is closed
under the renormalization of all three statistics. 
The two-loop power
spectrum also requires four-derivative counterterms,
which we show to absorb the relevant 
UV divergences in the two-loop galaxy power spectrum.
We also provide a detailed study of the stochastic 
operators, including their mixed versions 
that become relevant beyond the two-point
function. 
The stochastic sector of the galaxy bias expansion
is rich in redshift space. 
We show that it must properly account for the 
stochasticity in the dark matter sector, 
which produces unique non-local stochastic 
operators. 
Their dark-matter origin 
imposes particular constraints 
on the relevant noise EFT amplitudes.
Ignoring these constraints leads to a proliferation of unphysical nuisance parameters.
The stochastic stress also produces mixed loop corrections to the two-loop galaxy power spectrum. 
This contrasts with the
pure galaxy stochasticity, whose mixed bias 
operators produce only redundant, \textit{i.e.}\ unobservable, corrections to the galaxy power spectrum. 
Finally, we assemble fit-ready models for the power spectrum alone, with
the bispectrum, and with the trispectrum. 
Our models reflect all physical constraints
and thus contain the minimal number
of free parameters consistent with EFT symmetries.
For dark matter stress Wilson coefficients that grow as the UV
limits of the corresponding loop integrals, these models have 51, 66 and 148
free parameters per galaxy sample.

We test the two-loop power spectrum model against the redshift-space
multipoles of the PT Challenge simulation~\cite{Nishimichi:2020tvu}. At fixed cosmology, the two-loop model
recovers the amplitude of the matter fluctuations without bias up to
$\kmax=0.39~\hMpc$, compared with $\kmax=0.15~\hMpc$ at one loop. The error on
$\sigma_8$, however, remains comparable to the one-loop error, because the additional
nuisance parameters of the two-loop model absorb much of the information of
the new modes.

The paper is organized as follows. In Section~\ref{sec:power} we
introduce the bias expansion, the redshift-space kernels and the loop
diagrams. In Section~\ref{sec:det} we construct the deterministic
counterterm operators and kernels. 
In Section~\ref{sec:k4} we treat the
four-derivative counterterms. In Section~\ref{sec:unified} we write the
deterministic counterterms of the two-loop power spectrum in fit-ready
form and project them onto known templates. 
Sections~\ref{sec:stoch} and~\ref{sec:mixed} are devoted to the
stochastic counterterms, first of the power spectrum and bispectrum and
then of the trispectrum, together with the mixed loops of the two-loop power spectrum. In Section~\ref{sec:model} we assemble the
complete model and count its parameters. In Section~\ref{sec:ptc} we
test the two-loop model against the PT Challenge galaxy power spectrum. Section~\ref{sec:conclusions}
summarizes our results. An explicit map between the operators and coefficients of our work and those of \citep{Mirbabayi:2014zca,Bakx:2026rmd,Philcox:2026myi} is given in Appendix~\ref{app:basis}.
Appendix~\ref{app:s} gives the templates of the
stress sector, and Appendix~\ref{app:Z3kern} the cubic counterterm
kernels. Appendix~\ref{app:rc} gives the renormalization conditions, and
Appendix~\ref{app:I26} discusses the real-space limit. 
Appendix~\ref{app:ptcfit}
gives the details of the fits to the PT Challenge simulation.
The Supplemental
Material gives the UV limits of the loop diagrams, the 
template decomposition of the two-loop power spectrum counterterm, the double-hard limit
of the two-loop galaxy power spectrum, 
the detailed
derivations of the stochastic sector with all kernel identities, the renormalization conditions of
the stochastic trispectrum and the details of its one-loop mixed
sector. 
It also provides the
closed forms of the three-leg templates
of Section~\ref{sec:minimal}. 
It consists of machine-readable files and a typeset \ancfile{supplement.pdf}, which are available in
the folder \texttt{anc/} at \url{https://github.com/Michalychforever/rsd_trispec_notes}. Their conventions and
formats are described in \ancfile{README.txt}. 
Because of its length, the stochastic sector of dark matter, including its noise operators, kernels
and renormalization conditions through the one-loop trispectrum, is given separately in \ancfile{dm\_stochastic.pdf}.

\section{Bias Expansion, Redshift-Space Kernels and Loop Corrections}
\label{sec:power}

\noindent In this section we set up the perturbative calculation. 
First, we write the bias expansion of the galaxy density in
real space through fifth order.
Our treatment here follows~\cite{Ivanov:2026zos}~(see also~\cite{Assassi:2014fva,Mirbabayi:2014zca,Desjacques:2016bnm,Bakx:2025cvu,Eggemeier:2018qae,Philcox:2022frc}). 
Second, we map the galaxy density to redshift space and write down
the redshift-space kernels $Z_n$. Third, we list the SPT loop
contributions (diagrams) of the
two-loop power spectrum, the one-loop bispectrum and the one-loop
trispectrum. 
Fourth, we briefly discuss the counterterms that renormalize the UV limits of these diagrams in each statistic.
Finally, we estimate the accuracy at which each statistic should be computed. This sets up the power counting rules that we use to identify
the terms that we need to keep in our
calculation.

\subsection{Fifth-Order Bias Expansion}
\label{sec:bias5}

\noindent In this subsection we discuss the bias expansion of the galaxy density in
real space through fifth order and the kernels of its operators, following the treatment of \citep{Ivanov:2026zos}.
The operators of the expansion are built from two non-linear matter
fields, the density contrast $\delta$ and the velocity $\vec u$, the
peculiar velocity divided by $f\mathcal{H}$ ($\mathcal{H}=aH$, with $f$ the
logarithmic growth rate), as in~\cite{Blas:2015qsi,Blas:2016sfa}. Its
divergence $\theta\equiv-\nabla\!\cdot\!\vec u$ then equals $\delta$ at linear
order. The non-linear evolution of these fields can be implemented in two
equivalent ways. 
In the first, the building blocks are the full non-linear fields at the
Eulerian position $\vx$, expanded in standard
Eulerian perturbation theory
(SPT)~\cite{Ivanov:2022mrd}. Specifically, we expand $\delta$ and $\theta$ in powers of the linear field. This expansion
defines the SPT kernels $F_n$ and $G_n$,
\begin{equation}\label{eq:FnGndef}
\begin{pmatrix}\delta(\vk)\\[2pt]\theta(\vk)\end{pmatrix}
=\sum_{n\ge1}\int_{\vq_1\cdots\vq_n}(2\pi)^3
\delta_D(\vk{-}\vq_{1\cdots n})
\begin{pmatrix}F_n(\vq_1,\ldots,\vq_n)\\[2pt]G_n(\vq_1,\ldots,\vq_n)\end{pmatrix}
\dL(\vq_1)\cdots\dL(\vq_n)\,,
\end{equation}
with $F_1=G_1=1$, where here and throughout
$\int_{\vq}\equiv\int d^3q/(2\pi)^3$. At second order they read
\begin{equation}\label{eq:F2G2}
F_2(\vq_1,\vq_2)=\frac57+\frac{\vq_1\!\cdot\!\vq_2}{2}
\Big(\frac1{q_1^2}+\frac1{q_2^2}\Big)
+\frac27\frac{(\vq_1\!\cdot\!\vq_2)^2}{q_1^2q_2^2}\,,
\qquad
G_2(\vq_1,\vq_2)=\frac37+\frac{\vq_1\!\cdot\!\vq_2}{2}
\Big(\frac1{q_1^2}+\frac1{q_2^2}\Big)
+\frac47\frac{(\vq_1\!\cdot\!\vq_2)^2}{q_1^2q_2^2}\,.
\end{equation}
The higher $F_n$, $G_n$ follow from the usual SPT recursion relations.

In the second approach to galaxy bias, galaxy fields are defined on the fluid element at the Lagrangian
position $\vq$ and advected to $\vx=\vq+\vPsi(\vq)$. The displacement is
expanded in Lagrangian perturbation theory (LPT),
\begin{equation}\label{eq:Lndef}
    \vPsi^{(n)}_i(\vk)=i\!\int_{\vq_1\cdots\vq_n}\!(2\pi)^3
    \delta_D(\vk{-}\vq_{1\cdots n})\,L^{(n)}_i(\vq_1,\ldots,\vq_n)\,
    \dL(\vq_1)\cdots\dL(\vq_n)\,,
    \qquad L^{(1)}_i(\vq)=\frac{q_i}{q^2}\,,
\end{equation}
and we write its first-order term as
\begin{equation*}
\vPsi^{(1)}_i=-\nabla_i\varphi_1\,,\qquad
\delta_L = -\nabla_i\vPsi^{(1)}_i = \nabla^2\varphi_1\,.
\end{equation*}
With this
sign $\varphi_1$ is the velocity potential $\Phi_v$ of
\eqref{eq:galileons}, with $\nabla^2\Phi_v=\delta$ at linear order.

The Eulerian and Lagrangian pictures are equivalent perturbatively (once the Eulerian basis is appropriately generalized to include evolution terms~\cite{Mirbabayi:2014zca,Desjacques:2016bnm}):
at a fixed order an advected operator is a
combination of SPT-evolved ones, as we show for the tidal operators at
the end of this subsection. 
We choose to use the Eulerian formulation for the operators built from the density and the velocity, so that
their coefficients compare directly with the Eulerian bias expansions in
the literature and public codes such as 
\texttt{CLASS-PT}~\cite{Chudaykin:2020aoj}. 
For the higher-order tidal operators we use the Lagrangian formulation: we define the operators in Lagrangian coordinates $\vq$ and advect them. 
These are the Lagrangian tidal operators of this
subsection, the counterterm displacement of Section~\ref{sec:detops},
and the noise fields and the stochastic stress of
Section~\ref{sec:stoch}. An alternative approach is to use the $\Pi^{[n]}_{ij}$ basis of \citep{Mirbabayi:2014zca} (adopted by \citep{Bakx:2025cvu,Bakx:2026rmd,Philcox:2026myi}) which is closed under convective time derivatives; an explicit map between the bases can be found in Appendix~\ref{app:basis}.

We thus organize the basis into two families. The
local-evolution (LE) operators are built from the Galileons of the
velocity gradient,
\be\label{eq:galileonsu}
\Gal_2 \equiv (\nabla_iu_j)(\nabla_ju_i) - (\nabla_iu_i)^2\,,
\qquad
\Gal_3 \equiv -6\det(\nabla_iu_j)\,,
\ee
together with powers of $\delta$ and their products. The sign of $\Gal_3$
makes it the determinant of $-\nabla_iu_j$, the tensor whose trace is $\theta$.
In SPT the velocity evolution is potential to all orders~\cite{Bernardeau:2001qr}. The velocity is then
$\vec u=-\nabla\Phi_v$, where $\Phi_v$ is the non-linear velocity potential, and the
Galileons take their usual form
\be\label{eq:galileons}
\Gal_2 = (\nabla_i\partial_j\Phi_v)^2 - (\nabla^2\Phi_v)^2\,,
\qquad
\Gal_3 = 6\det(\nabla_i\partial_j\Phi_v)\,.
\ee
The vector definition \eqref{eq:galileonsu} becomes relevant once the
counterterms are included. 
The velocity counterterm of the matter has a transverse
part (Section~\ref{sec:detops})~\cite{Baldauf:2014qfa,Mercolli:2013bsa,Raikman:2026gcx}, so that the renormalized velocity is not fully captured by the
potential, and its Galileons must then be built from its gradient.
The non-local-evolution (NLE) operators are built from the
higher-order Lagrangian displacement, through the normalized displacement
tensors
\begin{equation}\label{eq:Dtensor}
\mathcal{D}^{(m)}_{ij}\equiv-\zeta_m\,\d_i\Psi^{(m)}_j\,,\qquad
(\zeta_1,\zeta_2,\zeta_3,\zeta_4)=\big(1,-\tfrac{14}{3},1,-24\big)\,,
\end{equation}
where $m$ is the order of the LPT displacement.
The weights $\zeta_2$ and $\zeta_4$
follow the normalization of~\cite{Ivanov:2026zos}.
The tensors include the
transverse part of the displacement, so that the definition holds at every
order. The NLE forms are
\begin{equation}\label{eq:G2D}
\Gal_2\big(\mathcal{D}^{(m)},\mathcal{D}^{(n)}\big)\equiv
\mathcal{D}^{(m)}_{ij}\mathcal{D}^{(n)}_{ji}
-\mathcal{D}^{(m)}_{ii}\mathcal{D}^{(n)}_{jj}\,,
\end{equation}
and the trilinear form $\Gal_3\big(\mathcal{D}^{(m)},\mathcal{D}^{(n)},
\mathcal{D}^{(l)}\big)$ of $\Gal_3$ in \eqref{eq:galileonsu}, with
$\mathcal{D}^{(m)}_{ij}$ in place of $-\nabla_iu_j$. Up to second order
the displacement is longitudinal, so that
$\mathcal{D}^{(1)}_{ij}=\d_i\d_j\varphi_1$ and
$\mathcal{D}^{(2)}_{ij}=\d_i\d_j\varphi_2$ exactly, with
$\vPsi^{(2)}=\tfrac3{14}\nabla\varphi_2$. We therefore write $\varphi_1$, $\varphi_2$, $\vPsi^{(3)}$ and
$\vPsi^{(4)}$ in the arguments of $\Gal_2$ and $\Gal_3$ in place of
$\mathcal{D}^{(1)},\ldots,\mathcal{D}^{(4)}$.  
A derivative in an argument 
slot acts on
the corresponding tensor. For two vector fields
the bilinear is
\begin{equation}\label{eq:G2L}
\Gal^L_2(\bm A,\bm B)=(\d_iA_j)(\d_jB_i)-(\d_iA_i)(\d_jB_j)\,.
\end{equation}
With the sign choice $-\d_i\Psi_j$ the Lagrangian cubic Galileon agrees with 
$\Gal_3$ of
\eqref{eq:galileonsu}. The corresponding cubic
form $\Gal^L_3$ is then normalized so that
$\Gal^L_3(\vPsi,\vPsi,\vPsi)=\Gal^L_3(\vPsi)$.
We work
throughout with the full displacements
including their transverse parts.
In this basis the
fifth-order operators with coefficients $\gamma_{23}$, $\gamma_{311}$ and
$\gamma_{41}$ of \eqref{eq:O5NLEnew} below 
contain transverse vector 
displacement
components.

At cubic
order our expansion reads
\begin{equation}\label{eq:cubic}
    \delta_g \big|_{O(\delta^3)}= b_1\delta + \frac{b_2}{2}\delta^2
    + \gamma_2\,\Gal_2 + \frac{b_3}{6}\delta^3
    + \gamma_2^\times\delta\,\Gal_2 + \gamma_3\,\Gal_3
    + \gamma_{21}\,\Gal_2(\varphi_2,\varphi_1)\,,
\end{equation}
where the second-order potential is normalized as
\begin{equation*}
\nabla^2\varphi_2=\tfrac{14}{3}\nabla_i\vPsi^{(2)}_i=\Gal_2(\varphi_1)\,,
\end{equation*}
which rescales $\varphi_2$ by $-\tfrac{14}{3}$ relative to the usual scalar
potential of the 2LPT displacement $\vPsi^{(2)}$. 
At fourth order one finds four new LE operators and four new NLE
operators:
\begin{align}
    \mathcal{O}_4^{\mathrm{LE}} &= \Big\{\;\frac{\delta^4}{24}\,,\quad
    \frac{\delta^2\Gal_2}{2}\,,\quad \delta\,\Gal_3\,,\quad
    \frac{\Gal_2^2}{2}\;\Big\}\,,\label{eq:O4LE}\\
    \mathcal{O}_4^{\mathrm{NLE}} &= \Big\{\;\delta_L\,\Gal_2(\varphi_2,\varphi_1)\,,\quad
    \Gal_3(\varphi_2,\varphi_1,\varphi_1)\,,\quad
    \Gal_2(\varphi_2,\varphi_2)\,,\quad
    \Gal_2(\vPsi^{(3)},\vPsi^{(1)})\;\Big\}\,,\label{eq:O4NLE}
\end{align}
where $\delta_L$ is the Lagrangian linear density. Their coefficients are $b_4,\gamma_2^{\times\times},\gamma_3^\times,
\gamma_2^{sq}$ for the LE operators and $\gamma_{21}^\times,\gamma_{211},
\gamma_{22},\gamma_{31}$ for the NLE operators.

At fifth order the new operators come in three groups. First, there are
five new LE operators,
\begin{equation}\label{eq:O5LE}
    \mathcal{O}_5^{\mathrm{LE}} = \Big\{\;\frac{\delta^5}{5!}\,,\quad
    \frac{\delta^3\Gal_2}{6}\,,\quad \frac{\delta^2\Gal_3}{2}\,,\quad
    \frac{\delta\Gal_2^2}{2}\,,\quad \Gal_2\Gal_3\;\Big\}\,.
\end{equation}
Second, there are five NLE operators of product type. They are obtained
by dressing a lower-order NLE operator with one more power of the
Lagrangian linear density:
\begin{equation}\label{eq:O5NLEprod}
    \mathcal{O}_5^{\mathrm{NLE,prod}} = \Big\{\;\frac{\delta_L^2}{2}\Gal_2(\varphi_2,\varphi_1)\,,\;
    \Gal_2(\Phi_v)\Gal_2(\varphi_2,\varphi_1)\,,\;
    \delta_L\Gal_3(\varphi_2,\varphi_1,\varphi_1)\,,\;
    \delta_L\Gal_2(\varphi_2,\varphi_2)\,,\;
    \delta_L\Gal_2(\vPsi^{(3)},\vPsi^{(1)})\;\Big\}\,,
\end{equation}
with coefficients $\gamma_{21}^{\times\times},\gamma_{212},\gamma_{211}^\times,\gamma_{22}^\times,\gamma_{31}^\times$.

Third, there are four new NLE operators,
\begin{equation}\label{eq:O5NLEnew}
    \mathcal{O}_5^{\mathrm{NLE,new}} = \Big\{\;\Gal_2(\vPsi^{(3)},\vPsi^{(2)})\,,\quad
    \Gal_3(\varphi_2,\varphi_2,\varphi_1)\,,\quad
    \Gal_3(\vPsi^{(3)},\vPsi^{(1)},\vPsi^{(1)})\,,\quad
    \Gal_2(\vPsi^{(4)},\vPsi^{(1)})\;\Big\}\,,
\end{equation}
with coefficients $\gamma_{23},\gamma_{221},\gamma_{311},\gamma_{41}$.
Their normalization follows from the weights $\zeta_m$ of
\eqref{eq:Dtensor}. For example, at leading order
$\Gal_2(\vPsi^{(3)},\vPsi^{(2)})=-\tfrac{14}3\,\Gal^L_2(\vPsi^{(3)},\vPsi^{(2)})$
and $\Gal_2(\vPsi^{(4)},\vPsi^{(1)})=-24\,\Gal^L_2(\vPsi^{(4)},\vPsi^{(1)})$.
Altogether, the real-space expansion through fifth order contains
$1+2+4+8+14=29$ independent operators.
The renormalization of bias operators 
through $O(k^2)$
is carried out in~\cite{Ivanov:2026zos}
and in Appendix~\ref{app:rc}.
This procedure is equivalent to building renormalized operators \citep[e.g.,][]{Assassi:2014fva}.

We now write the kernels of these operators. The fields of the 
Eulerian operators are
SPT-evolved, so that each operator generates vertices at all orders
$n\geq n_a$, where $n_a$ is the number of linear fields it contains at the
lowest order. Fourier transforming the operators defines their kernels,
\begin{equation}\label{eq:opkernels}
    \mathcal{O}_a(\vk) = \int d^3x\,e^{i\vk\cdot\vx}\,\mathcal{O}_a(\vx)
    = \sum_{n=n_a}^{\infty}
    \int_{\vq_1\cdots\vq_n}(2\pi)^3\delta_D(\vk{-}\vq_{1\cdots n})\,
    K_a^{(n)}(\vq_1,\ldots,\vq_n)\,\dL(\vq_1)\cdots\dL(\vq_n)\,.
\end{equation}
The kernel of each entry of \eqref{eq:cubic}--\eqref{eq:O5NLEnew} is
built from the kernels $X_{a,1},\ldots,X_{a,r}$ of its $r$ fields, one per
field, and from its operator momentum structure $S_a(\vp_1,\ldots,\vp_r)$, which
depends on the total momentum $\vp_i$ of each field. Its $n$-th order kernel is
\begin{equation}\label{eq:opkernelrule}
K_a^{(n)}(\vq_1,\ldots,\vq_n)=\big[\,S_a\,X_{a,1}\cdots X_{a,r}\big]^{(n)}\,,
\end{equation}
where the bracket $[\,\cdot\,]^{(n)}$ keeps the terms of $n$-th order in the
linear fields and symmetrizes over their momenta. When every field starts at
linear order, $S_a$ is the lowest-order kernel $K_a^{(n_a)}$ before
symmetrization. For an SPT-evolved operator the fields are
$\delta$ and $\theta$, with the kernels $F_n$ and $G_n$ of
\eqref{eq:FnGndef}. For instance, the kernel of $\Gal_2$ is
$\big[S_{\Gal_2}\,\theta\,\theta\big]^{(n)}$ with
$S_{\Gal_2}(\vp_1,\vp_2)=(\vp_1\!\cdot\!\vp_2)^2/(p_1^2p_2^2)-1$, which gives
\begin{equation*}
K^{(2)}_{\Gal_2}=\frac{(\vq_1\!\cdot\!\vq_2)^2}{q_1^2q_2^2}-1\,,\qquad
K^{(3)}_{\Gal_2}=\frac23\bigg[\bigg(\frac{(\vq_1\!\cdot\!\vq_{23})^2}{q_1^2q_{23}^2}-1\bigg)
G_2(\vq_2,\vq_3)+2\ \text{perms}\bigg]\,,
\end{equation*}
with $\vq_{23}=\vq_2+\vq_3$. For an advected operator the fields
contribute transport kernels built from the displacement
\eqref{eq:Lndef}, i.e.
\begin{equation}\label{eq:advection}
    \mathcal{O} \;\to\;
   \mathcal{O}+ \nabla_i\!\left(\mathcal{O}\;\frac{\nabla_i\delta_L}{\nabla^2}\right)
    + \frac{1}{2}\,\nabla_i\nabla_j\!\left(\mathcal{O}\;
    \frac{\nabla_i\delta_L}{\nabla^2}\;\frac{\nabla_j\delta_L}{\nabla^2}\right)
    - \frac{3}{14}\nabla_i\!\left(\mathcal{O}\;\frac{\nabla_i \Gal_2(\Phi_v)}{\nabla^2}\right)
    + \cdots\,,
\end{equation}
where we kept only the terms relevant at the order we work in.
The real-space galaxy kernel of order $n$ is
\begin{equation*}
K_n=\sum_a b_a K^{(n)}_a\,,
\end{equation*}
where $b_a$ are the bias coefficients of
\eqref{eq:cubic}--\eqref{eq:O5NLEnew}.

Let us discuss the tidal operators
in more detail. Our goal here is to develop an alternative formulation of all tidal bias
operators in Lagrangian terms in 
place of the Eulerian Galileons~\eqref{eq:galileonsu}. The two descriptions are perturbatively equivalent, but we will see that the Lagrangian one
is particularly suitable for the 
discussion of renormalization.
Through fourth order, the tidal part of the Lagrangian bias expansion
reads
\begin{equation}\label{eq:Ltidal}
\begin{aligned}
\delta^L_g\supset{}&\gamma^L_2\,\Gal^L_2(\vPsi,\vPsi)
+\gamma^L_3\,\Gal^L_3(\vPsi)
+\gamma^{L\times}_2\,\delta^L\,\Gal^L_2(\vPsi,\vPsi)
+\gamma^L_{21}\,\Gal_2(\varphi_2,\varphi_1)
+\gamma^{L\times}_{21}\,\delta^L\,\Gal_2(\varphi_2,\varphi_1)\\
&+\gamma^L_{211}\,\Gal_3(\varphi_2,\varphi_1,\varphi_1)
+\gamma^L_{22}\,\Gal_2(\varphi_2,\varphi_2)
+\gamma^L_{31}\,\Gal_2(\vPsi^{(3)},\vPsi^{(1)})\,,
\end{aligned}
\end{equation}
where $\vPsi=\vPsi^{(1)}+\vPsi^{(2)}+\ldots$ is the full LPT displacement and
$\delta^L=-\nabla_{\vq}\!\cdot\!\vPsi$. The NLE operators are defined in
\eqref{eq:cubic}--\eqref{eq:O4NLE}. At their leading order they are
Galileons of the displacement,
\begin{equation}\label{eq:NLEdisp}
\begin{aligned}
\Gal_2(\varphi_2,\varphi_1)&=-\tfrac{14}3\,\Gal^L_2(\vPsi^{(1)},\vPsi^{(2)})\,, &
\Gal_3(\varphi_2,\varphi_1,\varphi_1)&=-\tfrac{14}3\,
\Gal^L_3(\vPsi^{(2)},\vPsi^{(1)},\vPsi^{(1)})\,,\\
\Gal_2(\varphi_2,\varphi_2)&=\tfrac{196}9\,\Gal^L_2(\vPsi^{(2)},\vPsi^{(2)})\,, &
\Gal_2(\vPsi^{(3)},\vPsi^{(1)})&=\Gal^L_2(\vPsi^{(1)},\vPsi^{(3)})\,,
\end{aligned}
\end{equation}
where the factors are products of the weights $\zeta_m$ of \eqref{eq:Dtensor}.
These advected operators can be mapped onto our original SPT-evolved Eulerian basis for the Galileons. 
Since the flow conserves the number of galaxies, a Lagrangian operator enters the
Eulerian density at the position of its fluid element, weighted by the
Jacobian $1+\delta$,
\begin{equation*}
O_E(\vx)=\big[1+\delta(\vx)\big]\,O_L\big(\vq(\vx)\big)
=O_L-\Psi_i\d_iO_L+\delta\,O_L+\ldots\,.
\end{equation*} The
transport and the derivatives with respect to $\vq$ mix orders, but once all operators are expanded to a fixed power in $\delta_L$, they can be 
matched order by order. At third
order, for instance,
\begin{equation*}
\Gal^L_2(\vPsi,\vPsi)\big|^{(3)}_E
=2\,\Gal^L_2(\vPsi^{(1)},\vPsi^{(2)})
-\Psi^{(1)}_i\d_i\,\Gal^L_2(\vPsi^{(1)},\vPsi^{(1)})
+\delta\,\Gal^L_2(\vPsi^{(1)},\vPsi^{(1)})
=\Big[\Gal_2-\Gal_3+\tfrac37\,\Gal_2(\varphi_2,\varphi_1)\Big]^{(3)}\,,
\end{equation*}
where the right-hand side contains the Eulerian Galileons
\eqref{eq:galileons} of the non-linear velocity potential. Through fourth order we find
\begin{equation}\label{eq:lagmap}
\Gal^L_2(\vPsi,\vPsi)\big|_E=\Gal_2-\Gal_3+\tfrac37\,\Gal_2(\varphi_2,\varphi_1)
-\tfrac3{14}\,\Gal_3(\varphi_2,\varphi_1,\varphi_1)
-\tfrac{27}{196}\,\Gal_2(\varphi_2,\varphi_2)
-4\,\Gal_2(\vPsi^{(3)},\vPsi^{(1)})\,.
\end{equation}
Every term on the right is a bias operator of
\eqref{eq:cubic}--\eqref{eq:O4NLE}. A Lagrangian $\gamma^L_2$ therefore
contributes to six Eulerian coefficients. The other operators of
\eqref{eq:Ltidal} map onto themselves at their leading order, with two
additions at fourth order, the $\gamma^L_3$ term of $\gamma_{211}$ and
the $\gamma^{L\times}_2$ term of $\gamma^\times_{21}$. The Eulerian coefficients are thus
\begin{equation}\label{eq:LtoE}
\begin{aligned}
\gamma_2&=\gamma^L_2-\tfrac27\,b^L_1\,, &
\gamma_3&=\gamma^L_3-\gamma^L_2+\tfrac{11}{63}\,b^L_1\,,\\
\gamma_{21}&=\gamma^L_{21}+\tfrac37\,\gamma^L_2-\tfrac{22}{147}\,b^L_1\,, &
\gamma_{22}&=\gamma^L_{22}-\tfrac{27}{196}\,\gamma^L_2+\tfrac{156}{3773}\,b^L_1\,,\\
\gamma_{211}&=\gamma^L_{211}-\tfrac3{14}\,\gamma^L_2+\tfrac9{14}\,\gamma^L_3-\tfrac9{539}\,b^L_1\,, &
\gamma_{31}&=\gamma^L_{31}-4\,\gamma^L_2+\tfrac{104}{77}\,b^L_1\,,\\
\gamma^\times_2&=\gamma^{L\times}_2\,, &
\gamma^\times_{21}&=\gamma^{L\times}_{21}+\tfrac37\,\gamma^{L\times}_2\,,
\end{aligned}
\end{equation}
where the terms in $b^L_1$ come from the transport of the Lagrangian
density $b^L_1\delta_L$ by the Lagrangian displacement.

The above map will be useful when we 
include the counterterms and stochastic fields in the picture.
In this case it is convenient
to re-map the two Eulerian tidal operators of our basis, with the coefficients $\gamma_2$ and $\gamma_{21}$, onto the Lagrangian ones by inverting \eqref{eq:LtoE}. As noted above, our basis is equivalent 
to the Eulerian basis of Refs.~\cite{Mirbabayi:2014zca,Desjacques:2016bnm,Bakx:2025cvu}, with the explicit map given in Appendix~\ref{app:basis}.

\subsection{Redshift-Space Mapping}
\label{sec:rsdmap}

\noindent In this subsection we map the galaxy density to redshift space and
give the redshift-space kernels $Z_n$ through fifth order.
Redshift-space positions are displaced along the line of sight $\hz$ by
the normalized peculiar velocity $\vec u$. The exact map is
\begin{equation}\label{eq:rsdmap}
\delta_s(\vk)=\int d^3x\;e^{i\vk\cdot\vx}\,\big[1+\delta_g(\vx)\big]\,
e^{-ifk_zu_z(\vx)}\;-\;(2\pi)^3\delta_D(\vk)\,.
\end{equation}
Its linear kernel is the Kaiser factor $b_1+f\mu^2$. We expand the
exponential,
\begin{equation}\label{eq:rsdexp}
\delta_s=\sum_{m\ge0}\frac{(-ifk_z)^m}{m!}\;\big[u_z^m(1+\delta_g)\big]\,,
\end{equation}
and define the redshift-space kernels by
\begin{equation}\label{eq:Zndef}
\delta_s(\vk)=\sum_{n\ge1}\int_{\vq_1\cdots\vq_n}(2\pi)^3
\delta_D(\vk{-}\vq_{1\cdots n})\,Z_n(\vq_1,\ldots,\vq_n)\,
\dL(\vq_1)\cdots\dL(\vq_n)\,.
\end{equation}
We order the kernels by the power of $f$:
\begin{align}
Z_1={}&\big[K_1\big]_1+fK_z\big[G_1\big]_1\,,\label{eq:Z1b}\\[2pt]
Z_2={}&\big[K_2\big]_2+fK_z\Big\{\big[K_1G_1\big]_2+\big[G_2\big]_2\Big\}
+(fK_z)^2\big[G_1G_1\big]_2\,,\label{eq:Z2b}\\[2pt]
Z_3={}&\big[K_3\big]_3
+fK_z\Big\{\big[K_2G_1\big]_3+\big[K_1G_2\big]_3+\big[G_3\big]_3\Big\}
\notag\\
&+(fK_z)^2\Big\{\big[K_1G_1G_1\big]_3+\big[G_2G_1\big]_3\Big\}
+(fK_z)^3\big[G_1G_1G_1\big]_3\,,\label{eq:Z3b}\\[2pt]
Z_4={}&\big[K_4\big]_4
\;+\;fK_z\Big\{\big[K_3G_1\big]_4+\big[K_2G_2\big]_4+\big[K_1G_3\big]_4
+\big[G_4\big]_4\Big\}\notag\\
&+(fK_z)^2\Big\{\big[K_2G_1G_1\big]_4+\big[K_1G_2G_1\big]_4
+\big[G_3G_1\big]_4+\big[G_2G_2\big]_4\Big\}\notag\\
&+(fK_z)^3\Big\{\big[K_1G_1G_1G_1\big]_4+\big[G_2G_1G_1\big]_4\Big\}
\;+\;(fK_z)^4\big[G_1G_1G_1G_1\big]_4\,,\label{eq:Z4}\\[2pt]
Z_5={}&\big[K_5\big]_5
\;+\;fK_z\Big\{\big[K_4G_1\big]_5+\big[K_3G_2\big]_5+\big[K_2G_3\big]_5
+\big[K_1G_4\big]_5+\big[G_5\big]_5\Big\}\notag\\
&+(fK_z)^2\Big\{\big[K_3G_1G_1\big]_5+\big[K_2G_2G_1\big]_5
+\big[K_1G_3G_1\big]_5+\big[K_1G_2G_2\big]_5
+\big[G_4G_1\big]_5+\big[G_3G_2\big]_5\Big\}\notag\\
&+(fK_z)^3\Big\{\big[K_2G_1G_1G_1\big]_5+\big[K_1G_2G_1G_1\big]_5
+\big[G_3G_1G_1\big]_5+\big[G_2G_2G_1\big]_5\Big\}\notag\\
&+(fK_z)^4\Big\{\big[K_1G_1G_1G_1G_1\big]_5+\big[G_2G_1G_1G_1\big]_5\Big\}
\;+\;(fK_z)^5\big[G_1G_1G_1G_1G_1\big]_5\,,\label{eq:Z5}
\end{align}
where $[K_dG_{\lambda_1}\cdots G_{\lambda_m}]_n$ collects the terms of
$\tfrac1{m!}\big[\delta_g\,u_z^m\big]^{(n)}$, with the bracket of
\eqref{eq:opkernelrule}, in which $\delta_g$ carries $d$ momenta and the
velocities carry $\lambda_1,\ldots,\lambda_m$ momenta, with $K_0\equiv1$ for the
brackets without a density. These are the standard
redshift-space kernels of SPT~\cite{Scoccimarro:1999ed,Bernardeau:2001qr},
with the galaxy kernels $K_d$ of \eqref{eq:opkernels} in the density
factor. In particular, $Z_1=b_1+f\mu^2$ with $\mu=k_z/k$.
We write $K_z=(\sum_a\vq_a)\!\cdot\!\hz$ for the line-of-sight component of
the total momentum.
Since the flow is potential in SPT,
$u_i(\vk)=i(k_i/k^2)\theta(\vk)$, 
and a velocity factor that carries the block $B$ of momenta
contributes the line-of-sight projection in the RSD map:
\begin{equation}\label{eq:uleg}
u_z^{(j)}(B)\;\longrightarrow\;i\,\frac{\vK_B\!\cdot\!\hz}{K_B^2}\,
G_j(\vq_{b_1},\ldots,\vq_{b_j})\,,
\qquad \vK_B=\sum_{a\in B}\vq_a\,,
\end{equation}
where $K_{B,z}=\vK_B\!\cdot\!\hz$ for the line-of-sight component
of the block momentum. 

\subsection{SPT Loop Corrections}
\label{sec:diagrams}

\noindent In this subsection we write down the SPT diagrams of the three
statistics.
The redshift-space galaxy power
spectrum is defined through the 
SPT corrections $P_{mn}$
\be 
\begin{split}
P_s(\vk)=\sum_{m,n}P_{mn}(\vk)\,,
\quad \label{eq:Pmn}
P_{mn}(\vk)\,(2\pi)^3\delta_D(\vk+\vk')=
\big\langle \delta_s^{(m)}(\vk)\,\delta_s^{(n)}(\vk')\big\rangle\,,
\end{split}
\ee
where $\delta_s^{(n)}$ is the $n$-th order piece of \eqref{eq:Zndef}. The
sum runs over ordered pairs, so $P_{mn}$ and $P_{nm}$, which are equal,
are both counted. The tree-level and one-loop corrections have the standard form,
\begin{subequations}\label{eq:P1loop}
\begin{align}
P_{11}(\vk)&=Z_1(\vk)^2\,\PL(k)\,,\label{eq:P11}\\
P_{22}(\vk)&=2\!\int_{\vq}\!Z_2(\vq,\vk{-}\vq)^2\,
\PL(q)\PL(|\vk{-}\vq|)\,,\label{eq:P22}\\
P_{13}(\vk)&=3\,Z_1(\vk)\,\PL(k)\!\int_{\vq}\!Z_3(\vk,\vq,-\vq)\,\PL(q)
\,.\label{eq:P13}
\end{align}
\end{subequations}
At two loops, the four topologies are
\begin{subequations}\label{eq:P2loop}
\begin{align}
P_{15}(\vk)&=15\,Z_1(\vk)\,\PL(k)\!\int_{\vq}\!\int_{\vp}\!
Z_5(\vk,\vq,-\vq,\vp,-\vp)\,\PL(q)\PL(p)\,,\label{eq:P15}\\
P_{24}(\vk)&=12\!\int_{\vq}\!\int_{\vp}\!Z_2(\vq,\vk{-}\vq)\,
Z_4(\vq,\vk{-}\vq,\vp,-\vp)\,\PL(q)\PL(|\vk{-}\vq|)\PL(p)\,,
\label{eq:P24}\\
P_{33,\mathrm{I}}(\vk)&=6\!\int_{\vq}\!\int_{\vp}\!
Z_3(\vq,\vp,\vk{-}\vq{-}\vp)^2\,
\PL(q)\PL(p)\PL(|\vk{-}\vq{-}\vp|)\,,\label{eq:P33I}\\
P_{33,\mathrm{II}}(\vk)&=9\,\PL(k)\Big[\int_{\vq}\!
Z_3(\vk,\vq,-\vq)\,\PL(q)\Big]^{2}\,.\label{eq:P33II}
\end{align}
\end{subequations}
Next, we turn to the bispectrum. It starts at $B_{211}$ at the tree level and receives four
contributions at the
one-loop order:
\begin{subequations}\label{eq:B1loop}
\begin{align}
B_{211}&=2Z_2(\vk_1,\vk_2)Z_1(\vk_1)Z_1(\vk_2)\PL(k_1)\PL(k_2)+\text{2 perms}\,,
\label{eq:B211}\\
B_{222}&=8\!\int_{\vq}\!Z_2(\vq,\vk_1{-}\vq)Z_2(\vq,-\vk_2{-}\vq)
Z_2(\vk_1{-}\vq,\vq{+}\vk_2)\PL(q)\PL(|\vk_1{-}\vq|)\PL(|\vk_2{+}\vq|)\,,
\label{eq:B222}\\
B^{\rm I}_{321}&=6Z_1(\vk_1)\PL(k_1)\!\int_{\vq}\!
Z_2(\vq,\vk_2{-}\vq)Z_3(\vq,\vk_2{-}\vq,\vk_1)\PL(q)\PL(|\vk_2{-}\vq|)
+\text{5 perms}\,,\label{eq:B321I}\\
B^{\rm II}_{321}&=6Z_1(\vk_1)Z_2(\vk_1,\vk_2)\PL(k_1)\PL(k_2)\!\int_{\vq}\!
Z_3(\vk_2,\vq,-\vq)\PL(q)+\text{5 perms}\,,\label{eq:B321II}\\
B_{411}&=12Z_1(\vk_2)Z_1(\vk_3)\PL(k_2)\PL(k_3)\!\int_{\vq}\!
Z_4(\vq,-\vq,\vk_2,\vk_3)\PL(q)+\text{2 perms}\,.\label{eq:B411}
\end{align}
\end{subequations}
We now turn to the trispectrum, which is defined as the connected four-point function,
\begin{equation}\label{eq:Tdef}
\big\langle\delta_s(\vk_1)\delta_s(\vk_2)\delta_s(\vk_3)\delta_s(\vk_4)
\big\rangle_c=(2\pi)^3\delta_D(\vk_1{+}\vk_2{+}\vk_3{+}\vk_4)\;
T(\vk_1,\vk_2,\vk_3,\vk_4)\,.
\end{equation}
The trispectrum is a sum $T=\sum T_{n_1n_2n_3n_4}$, where $n_i$ is the
order of the kernel at the $i$-th vertex. There are two tree-level
topologies ($T_{3111}$ and $T_{2211}$)
and five one-loop ones,
$T_{5111}$, $T_{4211}$, $T_{3311}$, $T_{3221}$ and $T_{2222}$.
We write $\vk_{ij}\equiv\vk_i+\vk_j$ and use $\sum_i\vk_i=0$ throughout.
The tree-level contributions are
\begin{subequations}\label{eq:Ttree}
\begin{align}
T_{3111}&=6\,Z_3(\vk_2,\vk_3,\vk_4)\,Z_1(\vk_2)Z_1(\vk_3)Z_1(\vk_4)\,
\PL(k_2)\PL(k_3)\PL(k_4)+\text{3 perms}\,,\label{eq:T3111}\\
T_{2211}&=4\,Z_2(-\vk_3,\vk_{13})\,Z_2(-\vk_4,\vk_{24})\,
Z_1(\vk_3)Z_1(\vk_4)\,\PL(k_3)\PL(k_4)\PL(k_{13})+\text{11 perms}\,,
\label{eq:T2211}
\end{align}
\end{subequations}
with $\vk_{24}=-\vk_{13}$.
At one loop we have
\begin{subequations}\label{eq:T1loop}
\begin{align}
T_{5111}={}&60\,Z_1(\vk_2)Z_1(\vk_3)Z_1(\vk_4)\,\PL(k_2)\PL(k_3)\PL(k_4)
\int_{\vq}Z_5(\vq,-\vq,\vk_2,\vk_3,\vk_4)\,\PL(q)
+\text{3 perms}\,,\label{eq:T5111}\\
T^{\rm I}_{4211}={}&24\,Z_1(\vk_3)Z_1(\vk_4)\,\PL(k_3)\PL(k_4)\!
\int_{\vq}\! Z_2(\vq,\vk_2{-}\vq)\,Z_4(\vq,\vk_2{-}\vq,\vk_3,\vk_4)\,
\PL(q)\PL(|\vk_2{-}\vq|)\notag\\
&+\text{11 perms}\,,\label{eq:T4211I}\\
T^{\rm II}_{4211}={}&24\,Z_1(\vk_3)Z_1(\vk_4)\,Z_2(-\vk_3,\vk_{23})\,
\PL(k_3)\PL(k_4)\PL(k_{23})\int_{\vq}Z_4(\vq,-\vq,\vk_{23},\vk_4)\,\PL(q)
\notag\\
&+\text{23 perms}\,,\label{eq:T4211II}\\
T^{\rm I}_{3311}={}&18\,Z_1(\vk_3)Z_1(\vk_4)\,\PL(k_3)\PL(k_4)\!
\int_{\vq}\!Z_3(-\vk_3,\vq,\vk_{13}{-}\vq)\,
Z_3(\vk_4,\vq,\vk_{13}{-}\vq)\,\PL(q)\PL(|\vk_{13}{-}\vq|)\notag\\
&+\text{11 perms}\,,\label{eq:T3311I}\\
T^{\rm II}_{3311}={}&18\,Z_1(\vk_3)Z_1(\vk_4)\,Z_3(\vk_1,\vk_3,\vk_4)\,
\PL(k_1)\PL(k_3)\PL(k_4)\int_{\vq}Z_3(\vq,-\vq,\vk_1)\,\PL(q)
+\text{11 perms}\,,\label{eq:T3311II}\\
T^{\rm I}_{3221}={}&24\,Z_1(\vk_4)\,\PL(k_4)\!\int_{\vq}\!
Z_2(\vq,\vk_2{-}\vq)\,Z_2(-\vq,\vk_3{+}\vq)\,
Z_3(\vk_2{-}\vq,\vk_3{+}\vq,\vk_4)\notag\\
&\qquad\qquad\qquad\times\PL(q)\PL(|\vk_2{-}\vq|)\PL(|\vk_3{+}\vq|)
+\text{11 perms}\,,\label{eq:T3221I}\\
T^{\rm II}_{3221}={}&12\,Z_1(\vk_4)\,Z_2(\vk_{12},\vk_4)\,\PL(k_4)\PL(k_{12})
\!\int_{\vq}\!Z_2(\vq,\vk_2{-}\vq)\,Z_3(\vq,\vk_2{-}\vq,-\vk_{12})\,
\PL(q)\PL(|\vk_2{-}\vq|)\notag\\
&+\text{23 perms}\,,\label{eq:T3221II}\\
T^{\rm III}_{3221}={}&12\,Z_1(\vk_4)\,Z_2(-\vk_1,\vk_{12})\,Z_2(\vk_{12},\vk_4)\,
\PL(k_1)\PL(k_{12})\PL(k_4)\int_{\vq}Z_3(\vq,-\vq,\vk_1)\,\PL(q)\notag\\
&+\text{23 perms}\,,\label{eq:T3221III}\\
T_{2222}={}&16\!\int_{\vq}\!Z_2(-\vq,\vq{+}\vk_1)\,
Z_2(-\vq{-}\vk_1,\vq{+}\vk_{12})\,
Z_2(-\vq{-}\vk_{12},\vq{-}\vk_4)\,Z_2(\vk_4{-}\vq,\vq)\notag\\
&\times\PL(q)\PL(|\vq{+}\vk_1|)\PL(|\vq{+}\vk_{12}|)\PL(|\vq{-}\vk_4|)
+\text{2 perms}\,.\label{eq:T2222}
\end{align}
\end{subequations}
The prefactors are fixed by the Wick contractions. 
The quoted permutations run over the
distinct combinations of momenta. The
topologies $T^{\rm II}_{4211}$, $T^{\rm II}_{3311}$, $T^{\rm II}_{3221}$
and $T^{\rm III}_{3221}$ are one-particle reducible. All four are
renormalized by counterterms already fixed by the power spectrum and the
bispectrum.
In our discussion of renormalization,
in what follows we will use the following
linear power spectrum
integrals,
\begin{equation}\label{eq:sigmas}
\sigma^2\equiv\int_{\vq}\PL(q)\,,\qquad
\sigma^2_{-2}\equiv\int_{\vq}\frac{\PL(q)}{q^2}\,,\qquad
\sigma^2_{-4}\equiv\int_{\vq}\frac{\PL(q)}{q^4}\,.
\end{equation}
The last of these is needed only at two loops. The UV limits of the relevant
diagrams are discussed in Section~1 of the Supplemental Material.

Let us briefly discuss the counterterms that enter each statistic.
\emph{Deterministic} counterterms are built from the long-wavelength
fields $\sim \delta_L$ alone. \emph{Stochastic} counterterms are products of pure noise fields
$\sim \epsilon$
only. \emph{Mixed} counterterms depend 
on both the deterministic and stochastic fields. The non-trivial contributions are linear in the noise. These are of three classes: the linear mixed operators $\sim \delta_L \epsilon$, the non-linear mixed operators $\sim \delta^n_L \epsilon$ that produce ``mixed loops,'' and the higher-derivative mixed operators $\sim k^2\delta_L \epsilon$.

The one-loop
power spectrum needs the linear deterministic vertex $Z^{\rm ctr}_1$ and
the noise two-point function. The one-loop
bispectrum adds the quadratic vertex $Z^{\rm ctr}_2$, the pure-noise
bispectrum and the mixed bispectrum, at
tree level and at one loop. The one-loop trispectrum
adds the cubic vertex $Z^{\rm ctr}_3$ and three stochastic classes whose trispectrum contributions scale as $(\bar n^{-1})^n(P_{\rm lin})^{3-n}$, $n=1,2,3$, where $\bar n$ is the
galaxy  number density. 
The two-loop power spectrum contains the
insertions of $Z^{\rm ctr}_2$ and $Z^{\rm ctr}_3$ into one-loop diagrams.
It adds the next-to-leading correction to $Z^{\rm ctr}_1$, of order
$k^4\delta$ (Section~\ref{sec:k4}), and the $\mathcal{O}(k^4)$ term of the noise
series (Section~\ref{sec:stochP}).

\subsection{Power Counting in a Scaling Universe}
\label{sec:counting}

\noindent In this subsection we quantify the importance of various terms in the calculation. For simplicity, we assume a power-law
universe~\cite{Pajer:2013jj,Carrasco:2013mua,Ivanov:2022mrd}, with
index $n\simeq-1.5$ around $k\sim k_{\rm max}\sim 0.2~\hMpc$. We use the dimensionless
position-space amplitudes of the two-, three- and four-point functions
at the equilateral configuration,
\begin{equation}\label{eq:amplitudes}
\Delta^2(k)=\frac{k^3}{2\pi^2}P(k)\,,\qquad
I_B(k)=\frac{k^6}{(2\pi^2)^2}B(k,k,k)\,,\qquad
I_T(k)=\frac{k^9}{(2\pi^2)^3}T(k,\ldots,k)\,.
\end{equation}
For spectroscopic samples $\bar n^{-1}k^3_{\rm max}/(2\pi^2)\sim k^3_{\rm max}\PL(k_{\rm max})/(2\pi^2)\sim(\kmax/\knl)^{1.5}$ at $\kmax\sim0.2~\hMpc$, so one power of the noise counts as one power of $\PL$, \textit{i.e.}\ as one loop~\cite{Reid:2015gra,DESI:2024aax}, and the stochastic terms are counted like the deterministic ones. 
Setting $n=-1.5$, every
term becomes a power of $\kmax/\knl$:
\begin{equation}\label{eq:countnum}
\begin{split}
\Delta^2(\kmax)\sim{}&
\underbrace{\Big(\frac{\kmax}{\knl}\Big)^{1.5}}_{\rm tree,\ LO\ stoch.}
+\underbrace{\Big(\frac{\kmax}{\knl}\Big)^{3}}_{\text{1-loop}}
+\underbrace{\Big(\frac{\kmax}{\knl}\Big)^{3.5}}_{k^2\PL\text{-ctr},\ \rm NLO\ stoch.}
+\underbrace{\Big(\frac{\kmax}{\knl}\Big)^{4.5}}_{\text{2-loop}}
+\underbrace{\Big(\frac{\kmax}{\knl}\Big)^{5}}_{k^2P_{\text{1-loop}}\text{-ctr, mixed}}
+\underbrace{\Big(\frac{\kmax}{\knl}\Big)^{5.5}}_{k^4\PL\text{-ctr},\ \rm NNLO\ stoch.}\\
&+\underbrace{\Big(\frac{\kmax}{\knl}\Big)^{6}}_{\text{3-loop}}\,,\\[3pt]
I_B(\kmax)\sim{}&
\underbrace{\Big(\frac{\kmax}{\knl}\Big)^{3}}_{\rm tree,\ LO\ stoch.,\ mixed\ tree}
+\underbrace{\Big(\frac{\kmax}{\knl}\Big)^{4.5}}_{\text{1-loop},\ \text{mixed 1-loop}}
+\underbrace{\Big(\frac{\kmax}{\knl}\Big)^{5}}_{\rm ctr,\ NLO\ stoch.,\ mixed\ ctr}
+\underbrace{\Big(\frac{\kmax}{\knl}\Big)^{6}}_{\text{2-loop}}\,,\\[3pt]
I_T(\kmax)\sim{}&
\underbrace{\Big(\frac{\kmax}{\knl}\Big)^{4.5}}_{\rm tree,\ S_1,\ S_2,\ S_3}
+\underbrace{\Big(\frac{\kmax}{\knl}\Big)^{6}}_{\text{1-loop},\ \text{mixed 1-loop}}
+\underbrace{\Big(\frac{\kmax}{\knl}\Big)^{6.5}}_{\rm ctr,\ NLO\ stoch.,\ mixed\ ctr}
+\underbrace{\Big(\frac{\kmax}{\knl}\Big)^{7.5}}_{\text{2-loop}}\,.
\end{split}
\end{equation}
Each statistic is shown up to its first omitted loop order, \textit{i.e.}\ three loops for the power spectrum, and two for the bispectrum and the
trispectrum. Compared to its own tree level, the
two-loop power spectrum is of relative order $(\kmax/\knl)^{3}$, and the
one-loop bispectrum and trispectrum are of relative order
$(\kmax/\knl)^{1.5}$. The power spectrum is pushed one loop order further
because the two-loop corrections are sourced by the bias parameters and counterterms
that appear in the one-loop bispectrum
and trispectrum computations.
The counting above includes the mixed stochastic-deterministic corrections. We show for the first time that, in the power spectrum, only the
stochastic stress of dark matter generates non-redundant corrections of this type. The two derivatives 
of the stress suppress
them by $(\kmax/\knl)^2$ relative to the one-loop order.

The power counting above determines the 
order of different counterterms that we will consider in this paper.

\section{Deterministic Counterterms at \texorpdfstring{$\mathcal{O}(k^2)$}{O(k2)}}
\label{sec:det}

\noindent In this section we construct the deterministic counterterms and the kernels
$Z^{\rm ctr}_n$, $n=1,2,3$, that they generate in redshift space. These counterterms 
are necessary in order to
renormalize the 
one-loop deterministic divergences (\textit{i.e.}\ divergences proportional to the linear power spectrum $\PL$) of the power spectrum,
bispectrum and trispectrum of galaxies in redshift space at one-loop order. 
The $Z^{\rm ctr}_{n=1,2}$
are already known
in the literature~\cite{Senatore:2014vja,Philcox:2022frc,DAmico:2022ukl,Bakx:2025pop} (also see~\cite{Philcox:2026myi} for a recent computation of $Z^{\rm ctr}_{n}$ in a different basis). In this section we derive the whole 
tower of kernels
$Z^{\rm ctr}_{n=1,2,3}$
from scratch, focusing on
degeneracies 
in $Z^{\rm ctr}_{1,2}$ that get lifted by $Z^{\rm ctr}_{3}$.
An additional important aspect of our derivation
is the careful treatment 
of the dark matter sector. Starting from 
$Z^{\rm ctr}_{2}$,
dark matter produces unique non-local velocity counterterms 
that cannot be generated by the usual local operators in the renormalized RSD map~\cite{DAmico:2022ukl}~(see also~\cite{Bakx:2025pop,Raikman:2026gcx}). 
In addition, there are 
unique non-local dark-matter induced real-space counterterms that appear in real space 
at the cubic order~\cite{Bakx:2026rmd,Ivanov:2026zos}. All these counterterms are ``locked'' by dark matter, \textit{i.e.}\ they appear in the galaxy statistics with coefficients,
both divergent and finite, 
which are completely fixed
by renormalization of the dark matter density and velocity fields~\cite{Ivanov:2026zos,Philcox:2026myi}.

We
proceed in five steps. 
First, we discuss the renormalization
of the RSD map that gives rise to these counterterms.
Second, we
construct the operator basis for these counterterms, paying particular attention to the operators inherited from dark matter. As emphasized above, the dark matter sector 
sources several operators
with a non-local structure 
imposed by the fluid equations, which cannot be reproduced by the usual local-in-space (but non-local-in-time) EFT operator expansion.  
Third, we identify degeneracies 
in the full deterministic counterterm set 
and choose non-redundant operators. 
We call this process gauge
fixing, by analogy with gauge theories, where one selects a single
representative from each class of field configurations with identical
observables.
Fourth, we
isolate the kernels of the stress tensor of the matter and assemble the minimal non-degenerate basis sufficient for the renormalization of both galaxies and dark matter. Finally, we summarize the kernels $Z^{\rm ctr}_n$ of this basis and their amplitudes.

\subsection{Renormalized Composites and the Counterterm Map}
\label{sec:renmap}

\noindent Each composite operator in the RSD map 
$[u_z^{\,m}(1+\dg)]$ of \eqref{eq:rsdexp} requires a renormalization~\cite{Senatore:2014vja,Philcox:2022frc,Bakx:2025pop}. The product of
renormalized fields with $p$ velocities 
adds a contact operator $O_{u^p}$:
\begin{equation}\label{eq:renops}
\begin{aligned}
\big[1+\dg\big]_R&=1+\dg+O_0\,,\\
\big[u^i(1+\dg)\big]_R&=u^i\,\big[1+\dg\big]_R+O^i_u\,,\\
\big[u^iu^j(1+\dg)\big]_R&=u^iu^j\,\big[1+\dg\big]_R
+u^iO^j_u+u^jO^i_u+O^{ij}_{u^2}\,,\\
\big[u_z^{\,m}(1+\dg)\big]_R&=\sum_{p=0}^{m}\binom{m}{p}\,u_z^{\,m-p}\,
\hz_{i_1}\!\cdots\hz_{i_p}\,O^{i_1\cdots i_p}_{u^p}\,,
\qquad O_{u^0}\equiv\big[1+\dg\big]_R\,,
\end{aligned}
\end{equation}
where the last expression is for a general rank $m$.
At $\mathcal{O}(k^2)$ the necessary contact operators are $O_0$, $O_u$ and $O_{u^2}$. $O_0$ contains 
dark-matter counterterms
and the higher-derivative biases. 
The rank-zero sector is the real-space counterterm of the galaxy
density from~\cite{Ivanov:2026zos} (they match those from~\cite{Philcox:2026myi}, also see~\cite{Bakx:2026rmd}):
\begin{equation}\label{eq:O0basis}
O_0=
\beta_1\nabla^2\delta
+\sum_{i=1}^4\beta_{2,i}\,\mathcal{O}^{(2,i)}
+\sum_{i=1}^{12}\beta_{3,i}\,\mathcal{O}^{(3,i)}
+b_1\,\delta_{\rm ct}
+2\gamma_2\,\Gal_2\big(\vec u_{\rm ct},\vec u\big)+24\gamma_{41}\,\mathcal{O}^{(3,13)}
\,,
\end{equation}
where $\mathcal{O}^{(2,i)}$ are the four quadratic operators  
\begin{equation*}
\dg\big|_{\nabla^2\delta^2} = 
\beta_{2,1}\nabla^2\delta^2
+\beta_{2,2}(\nabla_i\delta)^2
+\beta_{2,3}\nabla^2\Gal_2(\Phi_v)
+\beta_{2,4}\Gal_2(\nabla_i\Phi_v,\nabla_i\Phi_v)\,,
\end{equation*}
and the cubic operators, $\mathcal{O}^{(3,i)}$ are given by
\begin{equation}\label{eq:betacubic}
\begin{split}
\dg\big|_{\nabla^2\delta^3}=\;&
\beta_{3,1}\,\delta^2\nabla^2\delta
+\beta_{3,2}\,\delta(\nabla_i\delta)^2
+\beta_{3,3}\,(\nabla^2\delta)\,\Gal_2
+\beta_{3,4}\,\delta\,\nabla^2\Gal_2
+\beta_{3,5}\,\delta\,\Gal_2(\nabla_i\Phi_v,\nabla_i\Phi_v)\\
&+\beta_{3,6}\,(\nabla_i\delta)(\nabla_i\Gal_2)
+\beta_{3,7}\,\nabla^2\Gal_3(\Phi_v)
+\beta_{3,8}\,\Gal_3(\nabla_i\Phi_v,\nabla_i\Phi_v,\Phi_v)
+\beta_{3,9}\,\nabla^2\big[\Gal_2(\varphi_2,\varphi_1)\big]\\
&+\beta_{3,10}\,\Gal_2(\nabla_i\varphi_2,\nabla_i\varphi_1)
+\beta_{3,11}\,\Gal_2(\nabla^2\varphi_2,\varphi_1)
+\beta_{3,12}\,t_{ij}\nabla_i\delta\nabla_j\delta\,,
\end{split}
\end{equation}
with $\varphi_1=\Phi_v$ and $\nabla^2\varphi_2=\Gal_2(\varphi_1)$.
Ref.~\cite{Ivanov:2026zos}
showed that these are sufficient for the real-space
renormalization (with only a subset; those with external derivatives, e.g., $\nabla^2\delta^2$, required for dark matter renormalization).
Each coefficient
carries a power of $\knl^{-2}$ on dimensional grounds, and its ``infinite'' part
renormalizes $\sigma^2_{-2}(\Lambda)$.
The three rightmost operators of \eqref{eq:O0basis}
are fixed by dark matter: they are built from the stress tensor counterterms.
Their coefficients
are fully determined by the dark matter
renormalization and low-order biases.
In particular, the renormalization
conditions are completely fixed
by the one-loop power spectrum, bispectrum and trispectrum of dark matter
in real space~\cite{Ivanov:2026zos}.
We call this sector ``locked'' in what follows because its operator structure and Wilson coefficients
are fixed by dark matter, and hence
do not depend on the tracer.
We will discuss this locked sector
in detail shortly, and define $\mathcal{O}^{(3,13)}$ in \eqref{eq:b313op}.

Every contact operator is ``transported''
by the RSD map
with the same factor $e^{-ifk_zu_z}$ as the density. With the velocity
legs of \eqref{eq:uleg}, the counterterm field reads
\begin{equation}\label{eq:Zctrmaster}
\delta^{\rm ctr}_s(\vk)=\sum_{n\ge1}\int_{\vq_1\cdots\vq_n}(2\pi)^3
\delta_D(\vk{-}\vq_{1\cdots n})\,Z^{\rm ctr}_n(\vq_1,\ldots,\vq_n)\,
\dL(\vq_1)\cdots\dL(\vq_n)\,,
\end{equation}
with the kernels
\begin{equation}\label{eq:Znrule}
\begin{aligned}
Z^{\rm ctr}_n&=\sum_{p\ge0}\frac{(-1)^{p+1}f^p}{p!}\,
Z_n\big[\hat R_p\big]
=-Z_n\big[\hat R_0\big]+f\,Z_n\big[\hat R_1\big]
-\tfrac{f^2}{2}\,Z_n\big[\hat R_2\big]\,,\qquad
\hat R_p\equiv K_z^p\,R_p\,,\\[4pt]
Z_1\big[\hat R\big](\vk_1)&=\hat R^{(1)}(\vk_1)\,,\\[2pt]
Z_2\big[\hat R\big](\vk_1,\vk_2)&=\hat R^{(2)}(\vk_1,\vk_2)
+\frac{fK_z}{2}\Big[\hat R^{(1)}(\vk_1)\,\frac{k_{2z}}{k_2^2}
+(1\leftrightarrow2)\Big]\,,\\[2pt]
Z_3\big[\hat R\big](\vk_1,\vk_2,\vk_3)&=\hat R^{(3)}(\vk_1,\vk_2,\vk_3)
+\frac{fK_z}{3}\Big[\hat R^{(2)}(\vk_1,\vk_2)\,\frac{k_{3z}}{k_3^2}
+\hat R^{(1)}(\vk_3)\,\frac{K_{12,z}}{K_{12}^2}\,G_2(\vk_1,\vk_2)
+\text{2 perms}\Big]\\
&\quad+\frac{(fK_z)^2}{6}\Big[\hat R^{(1)}(\vk_1)\,
\frac{k_{2z}k_{3z}}{k_2^2k_3^2}+\text{2 perms}\Big]\,,
\end{aligned} 
\end{equation}
where $R_0\equiv-O_0$, $R_1\equiv\hz_iO^i_u$ and
$R_2\equiv\hz_i\hz_jO^{ij}_{u^2}$ are the line-of-sight projections of
the contact operators. 
The
quantity $\hat R_p$ is the \emph{reduced kernel} of a rank-$p$ operator.
It is the kernel of its projection times the $p$ powers of the
line-of-sight component of the total momentum
$\vK=\vk_1+\ldots+\vk_n$ that the RSD map provides.
The part $\hat R^{(d)}$ of a reduced kernel that is of order $d$ in
$\dL$ depends on $d$ momenta. The kernel $Z_n[\hat R]$ dresses it
with the velocity legs $k_{iz}/k_i^2$ and
$K_{ij,z}G_2(\vk_i,\vk_j)/K_{ij}^2$ of the remaining momenta, where
$\vK_{ij}=\vk_i+\vk_j$. ``Perms'' above denotes the distinct permutations of
the momenta, so that each bracket is symmetric.

\subsection{Operator Basis \& Dark Matter Stress Tensor}
\label{sec:detops}

\noindent In this subsection we construct the contact operators $O_0$, $O_u$ and
$O_{u^2}$ of a general tracer. These contain two kinds of terms. The locked pieces
are the counterterms of the matter, whose amplitudes are the
coefficients $c_{O,\alpha}$ of the effective stress tensor \eqref{eq:tau}. The free operators are all
other operators that the symmetries allow, each with its own coefficient.
The free operators capture the 
properties of a tracer.
As mentioned earlier,  the stress tensor generates non-local operators
that neither the higher-derivative bias expansion nor the renormalization
of the RSD map captures. 

We will proceed in three steps. First, we derive the
counterterms of the density and the velocity of the matter. Second, we
show how they enter the contact operators of a tracer, through the
density, the velocity and the displacement. Third, we list the free
operators. We start with the notation. In addition to the tidal tensor
$t_{ij}=\d_i\d_j\nabla^{-2}\delta$, we use its velocity counterpart and
the difference of the two,
\begin{equation}\label{eq:sijdef}
t^u_{ij}\equiv\d_i\d_j\nabla^{-2}\theta\,,\qquad
s_{ij}\equiv t_{ij}-t^u_{ij}=\d_i\d_j\nabla^{-2}(\delta-\theta)\,,
\end{equation}
where $\theta$ is the velocity divergence. We also use the displacement
$\vPsi$ of \eqref{eq:Lndef}, its divergence
$\psi\equiv-\nabla\!\cdot\!\vPsi$ and its gradient
$\mathcal{T}^{\Psi}_{ij}\equiv-\d_i\vPsi_j$. In the bracket of \eqref{eq:opkernelrule}, a density leg on a block $A$
of momenta carries a kernel $F(A)\equiv F_{|A|}(A)$, a velocity leg carries a kernel
$G(A)\equiv G_{|A|}(A)$, with $\vK_A$ denoting the total momentum of the block. The RSD map
contracts the tensor factors with the line of sight, so that the kernels
transform as
\begin{equation*}
\delta_{ij}\to1\,,\qquad t_{ij}(A)\to\mu_A^2F(A)\,,\qquad
s_{ij}(A)\to\mu_A^2(F-G)(A)\,,
\end{equation*}
where $\mu_A=\hz\!\cdot\!\vK_A/K_A$.

We now derive the counterterms of the matter. These descend from the
effective stress tensor in the EFT fluid equations~\cite{Baumann:2010tm,Carrasco:2012cv,Baldauf:2014qfa,Anastasiou:2025jsy}, which we expand as a sum over all possible local in space operators, $C^{ij}_{O,\alpha}$:
\begin{equation}\label{eq:tau}
\tau^{ij}=\sum_{O,\alpha}c_{O,\alpha}\,C^{ij}_{O,\alpha}\,.
\end{equation}
Due to their Lagrangian origin, these operators are non-local in time; this can be traded for non-locality in space in perturbation theory~\cite{Baldauf:2014qfa,Abolhasani:2015mra}. 
Each stress operator above carries one coefficient $c_{O,\alpha}$,
where $O$ labels its operator 
and $\alpha$ is the power of the growth factor.
The seventeen stress operators through cubic order are listed in
Appendix~\ref{app:s}. 
Unless stated otherwise, we assume that the stress coefficients, including their finite parts, grow as
$c_{O,\alpha}\propto D^2$, the time dependence of the UV limits of the loop integrals
that they renormalize (see Appendix~\ref{app:timedep} for a general time dependence).

The stress tensor sources the momentum
$\pi^i\equiv(1+\delta)u^i$. Solving the fluid equations in the EdS
approximation order by order, we find
\begin{equation}\label{eq:ctresponse}
\delta^{(n)}_{\rm ct}=\frac{\alpha_S^{(n)}}{n+2}\,k_ik_j\,S^{ij}_{(n)}\,,
\qquad
\pi^{i,(n)}_{\rm ct}=\alpha_V^{(n)}\,k_j\,S^{ij}_{(n)}
+\big(\alpha_S^{(n)}-\alpha_V^{(n)}\big)\,\frac{k_ik_jk_l}{k^2}\,S^{jl}_{(n)}\,,
\end{equation}
where
\begin{equation*}
\alpha_S^{(n)}=\frac{2(n+2)}{(n+1)(2n+7)}\,,\qquad
\alpha_V^{(n)}=\frac{2}{2n+5}\,,
\end{equation*}
and $S^{ij}_{(n)}$ is the source at order $n$ (Appendix~\ref{app:s}).
These expressions show that the local operators of the stress tensor
generate non-local contributions to the density and momentum, because the
response of the matter to the stress tensor is non-local.
The renormalized density of the matter is
$[1+\delta]_R=1+\delta+\delta_{\rm ct}$, and its velocity counterterm
$u^i_{\rm ct}$ is defined by
\begin{equation*}
\pi^i+\pi^i_{\rm ct}=\big[1+\delta\big]_R\,\big(u^i+u^i_{\rm ct}\big)\,.
\end{equation*}
Expanding it order by order in $\dL$, we find
\begin{equation}\label{eq:vctdef}
u^{i,(n)}_{\rm ct}=\pi^{i,(n)}_{\rm ct}
-\sum_{m=1}^{n-1}\Big[\delta^{(m)}\,u^{i,(n-m)}_{\rm ct}
+\delta^{(n-m)}_{\rm ct}\,u^{i,(m)}\Big]\,,
\end{equation}
where the products are taken at the same point, with the kernels of
\eqref{eq:opkernelrule}. The counterterm of the displacement follows from
$u_{\rm ct}$ along the trajectory, and we derive it below. It is needed to renormalize the Lagrangian
tidal operators.

We now turn to the contact operators of a tracer. The counterterms of the
matter enter them in three places, through the density, the velocity and
the displacement of the matter. The density enters the bias expansion
through $b_1\delta$. The velocity enters through its gradient in
$\Gal_2$ and through the momentum $u^i(1+\dg)$ of the tracer. The
displacement enters through the Lagrangian tidal operators in the bias expansion, which are  
built from the deformation tensor. These are
the operators \eqref{eq:Ltidal} and the NLE operators of
Section~\ref{sec:bias5}.
In the standard LPT~\cite{Bernardeau:2001qr}, the building blocks for bias operators are LPT displacements 
$\vPsi^{(n)}$ of order $n$ in the growth factor, $\vPsi^{(n)}\propto D^n$.
These displacements, however, are ill
defined because LPT does not correctly
capture  the small-scale dynamics. 
The EFT corrects this with counterterms, so the building blocks must be the
renormalized displacements $\vPsi+\vPsi_{\rm ct}$. If the stress coefficients and their finite parts
grow as $D^2$, the terms of $\vPsi+\vPsi_{\rm ct}$ of a given perturbative order scale homogeneously with $D$. The
Lagrangian bias rules then extend directly to them.
A counterterm with $m$
linear fields then grows as $D^{m+2}$,
so $\vPsi_{\rm ct}$ at order $m=1$
first appears at the cubic order. 
This is natural as this is the order
at which the first counterterm,
the effective sound speed, should be 
introduced to renormalize the $P_{13}$ integral.
We therefore adopt the rule that the
tidal operators of a tracer are built from the total displacement,
ordered by powers of $D$,
\begin{equation}\label{eq:Psitotct}
\vPsi^{(3)}_{\rm tot}=\vPsi^{(3)}+\vPsi^{(1)}_{\rm ct}\,,\qquad
\vPsi^{(4)}_{\rm tot}=\vPsi^{(4)}+\vPsi^{(2)}_{\rm ct}\,.
\end{equation}
The above rule applies to both the divergent and finite parts that scale as $D^2$, in which case it does not
depend on how the counterterm is split between them.
For this part our Lagrangian rule is consistent with the time non-local bias expansion of the
EFT~\cite{Senatore:2014eva,Mirbabayi:2014zca,Desjacques:2016bnm}, in which a tracer responds to the history of the full fields and each operator 
in the bias expansion enters with the weight stemming from its growth factor. 
If there is a contribution to the finite counterterm that does not scale 
as $D^2$, the corresponding kernel
has to be included 
as a separate operator built from that finite part, which introduces more free parameters
(Appendix~\ref{app:timedep}).
The counterterm displacement follows from the velocity counterterm along
the displacement, and at order $n$ can be extracted from the standard LPT relation $n\vPsi^{(n)}=[\bm u(\vq+\vPsi)]^{(n)}$. At first and second order,
\begin{equation}\label{eq:Psict}
\vPsi^{(1)}_{\rm ct}=\tfrac13\,u^{(1)}_{\rm ct}\,,\qquad
\vPsi^{(2)}_{\rm ct}=\tfrac14\Big[u^{(2)}_{\rm ct}
+\big(\vPsi^{(1)}_{\rm ct}\!\cdot\!\nabla\big)u^{(1)}
+\big(\vPsi^{(1)}\!\cdot\!\nabla\big)u^{(1)}_{\rm ct}\Big]\,,
\end{equation}
where $u_{\rm ct}$ is the full velocity counterterm of the matter. The factors $\tfrac13$ and
$\tfrac14$ assume $c_{O,\alpha}\propto D^2$ (see Appendix~\ref{app:timedep} for a general time dependence). Every operator is carried to the Eulerian position with
$\vPsi_{\rm tot}$, the renormalized 
displacement.  
We call the part of the tidal operators that is linear
in $\vPsi_{\rm ct}$ the tidal channel. Our rule fixes these terms without any free
coefficients. Through cubic order, the insertions of
$\vPsi^{(1)}_{\rm ct}$ into the operators of $\gamma_3$, $\gamma_{31}$,
$\gamma_{23}$, $\gamma_{311}$ and $\gamma^\times_2$ lie in the span of the
local operators \eqref{eq:betacubic}, and the free $\beta_{2,i}$ and
$\beta_{3,i}$ absorb them. The first non-trivial contribution appears
in the operator of $\gamma_{41}$, through its
$\vPsi^{(4)}$ slot. With its normalization (Section~\ref{sec:bias5}),
the substitution gives
\begin{equation}\label{eq:b313op}
\gamma_{41}\,\Gal_2\big(\vPsi^{(4)}_{\rm tot},\vPsi^{(1)}\big)\;\supset\;
-24\,\gamma_{41}\,\Gal^L_2\big(\vPsi^{(2)}_{\rm ct},\vPsi^{(1)}\big)
=24\,\gamma_{41}\,\mathcal{O}^{(3,13)}\,,
\end{equation}
where
$\mathcal{O}^{(3,13)}\equiv-\Gal^L_2(\vPsi^{(2)}_{\rm ct},\vPsi^{(1)})$
is the non-local cubic operator of the tidal channel. 
Only the non-local velocity vector
part of $u^{(2)}_{\rm ct}$ (Appendix~\ref{app:s})
with the $e_5$ coefficient of \eqref{eq:c5pi} below gives a piece of $\mathcal{O}^{(3,13)}$ that lies
outside the span of the local operators. 
The velocity counterterm in the Eulerian $\gamma_2$ operator has a
component along the same kernel, fixed again by $e_5$ alone. The tidal
channel therefore adds only one kernel to the stress sector, with an
amplitude fixed by the matter and the bias, which we give in
Section~\ref{sec:minimal}. The stochastic tidal channel of
Section~\ref{sec:stress} follows from the same rule, with the stochastic
displacement in place of $\vPsi_{\rm ct}$.

Together, the three places give the four locked pieces
\begin{equation}\label{eq:locked}
O_0\;\supset\;b_1\,\delta_{\rm ct}
+2\gamma_2\,\Gal_2\big(\vec u_{\rm ct},\vec u\big)+24\gamma_{41}\,\mathcal{O}^{(3,13)}\,,\qquad
O^i_u\;\supset\;u^i_{\rm ct}\,(1+\dg)\,.
\end{equation}
The first is the density counterterm weighted by $b_1$. The second is the
counterterm of the velocity inside the $\Gal_2$ operator of
\eqref{eq:cubic}. 
The operator $2\Gal_2(\vec u_{\rm ct},\vec u)$ is obtained 
upon substituting $\vec u\to\vec u+\vec u_{\rm ct}$ in the Eulerian Galileon $\Gal_2$ of
\eqref{eq:galileonsu}. 
It contains the full gradient $\nabla_iu_{{\rm ct},j}$ of the
velocity counterterm, including its transverse part. 
At cubic order 
the counterterm enters at
second order with the linear velocity and at first order with the second-order
velocity,
\begin{equation*}
2\gamma_2\,\Gal_2(\vec u_{\rm ct},\vec u)\big|^{(3)}
=2\gamma_2\big[\Gal_2(\vec u^{(2)}_{\rm ct},\vec u^{(1)})+\Gal_2(\vec u^{(1)}_{\rm ct},\vec u^{(2)})\big]\,.
\end{equation*}
The third locked
term, $24\gamma_{41}\mathcal{O}^{(3,13)}$, stems from the renormalized tidal channel
\eqref{eq:b313op}. Modulo local operators it is proportional to $\Theta_{3,13}$. 
The locked $O_u^i$ operator is the velocity counterterm
weighted by the galaxy density. All locked pieces carry the stress
coefficients $c_{O,\alpha}$, weighted by bias parameters, and do not
contain any other coefficients.

Most of what the locked pieces produce is degenerate with the free
operators. At linear order this degeneracy is exact. At quadratic order
it holds for everything except the non-local velocity counterterm \citep[cf.,][]{DAmico:2022ukl}, and
through cubic order for everything except the non-local velocity and
seven further non-local kernels \citep[cf.][]{Philcox:2026myi}. The non-local velocity is the
longitudinal projection of the quadratic stress in
$u^{i,(2)}_{\rm ct}\supset\d_i\nabla^{-2}\d_j\d_k\big(t_{jl}t_{lk}\big)$, which appears with the
coefficient
\begin{equation}\label{eq:c5pi}
e_5=2\big(\alpha_S^{(2)}-\alpha_V^{(2)}\big)
\big(c_{\delta,1}+2c_{r,1}-c_{r,2}-c_{r\delta,1}-c_{r^2,1}\big)
=\frac4{99}\,\theta_{\rm DM}\,.
\end{equation}
where $\theta_{\rm DM}$ is the bracket defined in \eqref{eq:thetaDMdef}.
The non-local velocity counterterm originates from the stress force $\tau^i\equiv\d_j\tau^{ij}$ in the r.h.s. of
Euler equation that cannot be reduced to a gradient, $\tau^i\neq\d^iS$.
Its longitudinal and
transverse parts evolve with the different 
Green's functions so the velocity retains the non-local longitudinal projection
of $\tau^i$.
At second order the forces of all stress operators with
transverse components collapse, up to gradients, into $t_{il}\d_l\delta$, so
the non-local velocity counterterm has a single
kernel~\cite{Baldauf:2014qfa,Raikman:2026gcx}.
We derive the non-local velocity directly from the stress tensor in
Appendix~\ref{app:s}. This non-local structure reaches a tracer only through $(1+\dg)\,u^i_{\rm ct}$.

Next, we list the free operators. The rank-two operators are given in
Table~\ref{tab:Ou2}. The rank-one operators form the velocity bias
$(1+\dg)\Delta u^i_g$ in $O_u$ and are given in Table~\ref{tab:Ou}.
Through cubic order they read
\begin{align}
O_{u^2,ij}={}&c_0\,\delta_{ij}+c_1\,\delta_{ij}\delta+c_2\,t_{ij}
+c_3\,\delta_{ij}\delta^2+c_4\,t_{ik}t_{kj}+c_5\,\delta\,t_{ij}
+c_6\,\delta_{ij}\,t{:}t+c_7\,s_{ij}\notag\\
&+\ell_1\,\delta_{ij}\delta^3+\ell_2\,\delta_{ij}\delta\,t{:}t
+\ell_3\,\delta^2t_{ij}+\ell_4\,\delta\,t_{ik}t_{kj}
+\ell_5\,(t{:}t)\,t_{ij}+\ell_6\,t_{ik}t_{kl}t_{lj}\notag\\
&+n_1\,\delta\,s_{ij}+n_2\,(t_{ik}s_{kj}+s_{ik}t_{kj})
+n_3\,\delta_{ij}\,t{:}s+p_3\,\mathcal{T}^{\Psi(3)}_{ij}\,,
\label{eq:Ou2assembled}\\[4pt]
O_{u,i}={}&u_{{\rm ct},i}\,(1+\dg)
+e_1\,\d_i\delta+e_2\,\d_i(t{:}t)+e_3\,\d_i\delta^2
+e_4\,t_{ik}\d_k\delta\notag\\
&+v_1\,\d_i\delta^3+v_2\,\d_i(\delta\,t{:}t)+v_3\,\delta\,t_{ik}\d_k\delta
+v_4\,t_{ik}t_{kl}\d_l\delta+v_5\,(\d_i\delta)\,t{:}t
+v_6\,\d_i\,{\rm tr}(t^3)\notag\\
&+w_1\,t_{ik}\d_k(\delta-\theta)+w_2\,s_{ik}\d_k\delta
+q_1\,\nabla^2\vPsi^{(3)}_i+q_2\,\d_i\psi^{(3)}\,,
\label{eq:Ouassembled}
\end{align}
where $\delta_{ij}$ is the Kronecker delta. At cubic order the operators $\delta_{ij}{\rm tr}\,t^3$,
$\delta_{ij}\delta(\delta-\theta)$, $t_{ij}(\delta-\theta)$ and $t_{ik}\d_k\delta^2$ are degenerate
with the others, and we drop them. Ref.~\cite{Bakx:2025pop} kept the
non-local velocity counterterm in the rank-one basis, where it was called
$Z^{\rm ctr,9}$, with the coefficient $e_5$. Its quadratic kernel is
$Z^{{\rm ctr},9}_2=K_z^2\,T/K^2$, with
$T=(\vK\!\cdot\!\hat{\vk}_1)(\hat{\vk}_1\!\cdot\!\hat{\vk}_2)(\hat{\vk}_2\!\cdot\!\vK)$,
the line-of-sight projection of the non-local vector of \eqref{eq:c5pi}. This kernel and its
coefficient are fixed by the dark matter, so we count them as part of the
dark-matter sector at this stage. Together with $c_0$ and the stress coefficients of
the locked pieces, \eqref{eq:Ou2assembled} and \eqref{eq:Ouassembled}
form the complete deterministic basis at two derivatives. This basis is
not independent, and we remove its degeneracies in
Section~\ref{sec:gauge}.

For the dark matter, the continuity equation fixes the rank-one operator,
\begin{equation}\label{eq:Ouloc}
O^i_u=u^i_{\rm ct}\,(1+\delta)=\pi^i_{\rm ct}-\delta_{\rm ct}\,u^i\,.
\end{equation}
so that the dark matter does not have free rank-one counterterms.

\begin{table}[htb]
\caption{The rank-two counterterm operators $O_{u^2,ij}$ and their
reduced kernels $R_2=\hz_i\hz_jO_{u^2,ij}$, grouped by the statistic in which each first enters. $\sum_w$ is the bracket of
\eqref{eq:opkernelrule} written on the blocks $A$, $B$, $C$ of the
fields, $\mu_A=\hz\!\cdot\!\vK_A/K_A$, and
$L_{3,z}=\hz\!\cdot\!L^{(3)}$ is the line-of-sight component of the
third-order displacement kernel of \eqref{eq:Lndef}, transverse part
included. A dagger marks the coefficients that the gauge choice
\eqref{eq:gauge} sets to zero, which removes the degeneracies among the
kernels.}
\label{tab:Ou2}
\begin{ruledtabular}
\begin{tabular}{llll}
 & operator $\mathcal{O}_{ij}$ & reduced kernel $R_2$ & fixed by \\
\hline
$c_0^\dagger$ & $\delta_{ij}$ & $1$ & $P_{13}$ \\
$c_1^\dagger$ & $\delta_{ij}\,\delta$ & $F_n$ & $P_{13}$ \\
$c_2$ & $t_{ij}$ & $\mu_K^2F_n$ & $P_{13}$ \\
\hline
$c_3^\dagger$ & $\delta_{ij}\,\delta^2$ & $\sum_wF(A)F(B)$ & $B_{411}$ \\
$c_4$ & $t_{ik}t_{kj}$ &
$\sum_w\frac{(\hz\cdot\vK_A)(\vK_A\cdot\vK_B)(\vK_B\cdot\hz)}{K_A^2K_B^2}F(A)F(B)$
& $B_{411}$ \\
$c_5$ & $\delta\,t_{ij}$ & $\sum_wF(A)\,\mu_B^2F(B)$ & $B_{411}$ \\
$c_6^\dagger$ & $\delta_{ij}\,t{:}t$ &
$\sum_w\frac{(\vK_A\cdot\vK_B)^2}{K_A^2K_B^2}F(A)F(B)$ & $B_{411}$ \\
$c_7$ & $s_{ij}$ & $\mu_K^2(F_n-G_n)$ & $B_{411}$ \\
\hline
$\ell_1^\dagger$ & $\delta_{ij}\,\delta^3$ & $\sum_wF(A)F(B)F(C)$ & $T_{5111}$ \\
$\ell_2^\dagger$ & $\delta_{ij}\,\delta\,(t{:}t)$ &
$\sum_wF(A)\frac{(\vK_B\cdot\vK_C)^2}{K_B^2K_C^2}F(B)F(C)$ & $T_{5111}$ \\
$\ell_3$ & $\delta^2\,t_{ij}$ & $\sum_wF(A)F(B)\,\mu_C^2F(C)$ & $T_{5111}$ \\
$\ell_4$ & $\delta\,t_{ik}t_{kj}$ &
$\sum_wF(A)\frac{(\hz\cdot\vK_B)(\vK_B\cdot\vK_C)(\vK_C\cdot\hz)}{K_B^2K_C^2}F(B)F(C)$
& $T_{5111}$ \\
$\ell_5$ & $(t{:}t)\,t_{ij}$ &
$\sum_w\frac{(\vK_A\cdot\vK_B)^2}{K_A^2K_B^2}F(A)F(B)\,\mu_C^2F(C)$ & $T_{5111}$ \\
$\ell_6^\dagger$ & $t_{ik}t_{kl}t_{lj}$ &
$\sum_w\frac{(\hz\cdot\vK_A)(\vK_A\cdot\vK_B)(\vK_B\cdot\vK_C)(\vK_C\cdot\hz)}{K_A^2K_B^2K_C^2}F(A)F(B)F(C)$
& $T_{5111}$ \\
$n_1$ & $\delta\,s_{ij}$ & $\sum_wF(A)\,\mu_B^2(F-G)(B)$ & $T_{5111}$ \\
$n_2$ & $t_{ik}s_{kj}+s_{ik}t_{kj}$ &
$2\sum_w\frac{(\hz\cdot\vK_A)(\vK_A\cdot\vK_B)(\vK_B\cdot\hz)}{K_A^2K_B^2}F(A)(F-G)(B)$
& $T_{5111}$ \\
$n_3$ & $\delta_{ij}\,t{:}s$ &
$\sum_w\frac{(\vK_A\cdot\vK_B)^2}{K_A^2K_B^2}F(A)(F-G)(B)$ & $T_{5111}$ \\
$p_3$ & $\mathcal{T}^{\Psi(3)}_{ij}=-\d_i\vPsi^{(3)}_j$ &
$K_z\,L_{3,z}(\vq_1,\vq_2,\vq_3)$ & $T_{5111}$ \\
\end{tabular}
\end{ruledtabular}
\end{table}

\begin{table}[htb]
\caption{The free rank-one counterterm operators $O_{u,i}$ and their
reduced kernels $R_1=\hz_iO_{u,i}$, with the conventions of
Table~\ref{tab:Ou2}. The dagger marks the coefficient set to zero by the gauge choice \eqref{eq:gauge}.}
\label{tab:Ou}
\begin{ruledtabular}
\begin{tabular}{llll}
 & operator $\mathcal{O}_i$ & reduced kernel $R_1$ & fixed by \\
\hline
$e_1$ & $\d_i\delta$ & $K_zF_n$ & $P_{13}$ \\
\hline
$e_2$ & $\d_i(t{:}t)$ &
$K_z\sum_w\frac{(\vK_A\cdot\vK_B)^2}{K_A^2K_B^2}F(A)F(B)$ & $B_{411}$ \\
$e_3$ & $\d_i\delta^2$ & $K_z\sum_wF(A)F(B)$ & $B_{411}$ \\
$e_4$ & $t_{ik}\d_k\delta$ &
$\sum_w\frac{(\hz\cdot\vK_A)(\vK_A\cdot\vK_B)}{K_A^2}F(A)F(B)$ & $B_{411}$ \\
\hline
$v_1$ & $\d_i\delta^3$ & $K_z\sum_wF(A)F(B)F(C)$ & $T_{5111}$ \\
$v_2$ & $\d_i(\delta\,t{:}t)$ &
$K_z\sum_wF(A)\frac{(\vK_B\cdot\vK_C)^2}{K_B^2K_C^2}F(B)F(C)$ & $T_{5111}$ \\
$v_3$ & $\delta\,t_{ik}\d_k\delta$ &
$\sum_wF(A)\frac{(\hz\cdot\vK_B)(\vK_B\cdot\vK_C)}{K_B^2}F(B)F(C)$ & $T_{5111}$ \\
$v_4$ & $t_{ik}t_{kl}\d_l\delta$ &
$\sum_w\frac{(\hz\cdot\vK_A)(\vK_A\cdot\vK_B)(\vK_B\cdot\vK_C)}{K_A^2K_B^2}F(A)F(B)F(C)$
& $T_{5111}$ \\
$v_5$ & $(\d_i\delta)\,t{:}t$ &
$\sum_w(\hz\!\cdot\!\vK_A)F(A)\frac{(\vK_B\cdot\vK_C)^2}{K_B^2K_C^2}F(B)F(C)$
& $T_{5111}$ \\
$v_6$ & $\d_i\,{\rm tr}(t^3)$ &
$K_z\sum_w\frac{(\vK_A\cdot\vK_B)(\vK_B\cdot\vK_C)(\vK_C\cdot\vK_A)}{K_A^2K_B^2K_C^2}F(A)F(B)F(C)$
& $T_{5111}$ \\
$w_1$ & $t_{ik}\d_k(\delta-\theta)$ &
$\sum_w\frac{(\hz\cdot\vK_A)(\vK_A\cdot\vK_B)}{K_A^2}F(A)(F-G)(B)$ & $T_{5111}$ \\
$w_2$ & $s_{ik}\d_k\delta$ &
$\sum_w\frac{(\hz\cdot\vK_B)(\vK_A\cdot\vK_B)}{K_B^2}F(A)(F-G)(B)$ & $T_{5111}$ \\
$q_1$ & $\nabla^2\vPsi^{(3)}_i$ & $-K^2L_{3,z}(\vq_1,\vq_2,\vq_3)$ & $T_{5111}$ \\
$q_2^\dagger$ & $\d_i\psi^{(3)}$ & $K_z\,(\vK\!\cdot\!L^{(3)})(\vq_1,\vq_2,\vq_3)$
& $T_{5111}$ \\
\end{tabular}
\end{ruledtabular}
\end{table}

\subsection{Kernel Identities \& Gauge Fixing}
\label{sec:gauge}

\noindent Next, we identify 
non-degenerate operators in our set. We call
the process of removal of the redundant operators
``fixing the gauge,'' 
since this procedure eliminates the extra freedom in operator choice which does not have 
observational consequences.
We write $Z^{\rm ctr}_n[X]$ for
the kernel that the Wilson coefficient $X$ multiplies, i.e.
\begin{equation*}
Z^{\rm ctr}_n=\sum_XX\,Z^{\rm ctr}_n[X]\,.
\end{equation*}
These kernels obey exact identities which no
additional statistic can break. Four of them relate the trace
$\delta_{ij}S$, the velocity-tidal partner $S\,t^u_{ij}$ and the
gradient $\d_iS$ of the scalars $S=1,\delta,\delta^2,t{:}t$:
\begin{align}\label{eq:kerid3}
Z^{\rm ctr}_n[c_0]&=f\Big(Z^{\rm ctr}_n[c_2]-Z^{\rm ctr}_n[c_7]\Big)\,,
&
Z^{\rm ctr}_n[c_1]&=f\Big(Z^{\rm ctr}_n[c_5]-Z^{\rm ctr}_n[n_1]
-\tfrac12Z^{\rm ctr}_n[e_1]\Big)\,,\notag\\
Z^{\rm ctr}_n[c_3]&=f\Big(Z^{\rm ctr}_n[\ell_3]
-\tfrac12Z^{\rm ctr}_n[e_3]\Big)\,, &
Z^{\rm ctr}_n[c_6]&=f\Big(Z^{\rm ctr}_n[\ell_5]
-\tfrac12Z^{\rm ctr}_n[e_2]\Big)\,.
\end{align}
These hold for $n=1,2,3$ alike. 
Their weights depend on $f$. The
amplitudes of a galaxy sample are free parameters at its redshift, and
their finite parts have an arbitrary time dependence. Identities with
$f$-dependent weights are therefore exact degeneracies of the fit.
All parameter counts below are given at one redshift and per galaxy sample. Four further identities appear at the cubic order,
\begin{subequations}
\begin{align}
\label{eq:kerid3leg}
& Z^{{\rm ctr},15}_3=Z^{{\rm ctr},25}_3\,,\qquad
Z^{{\rm ctr},16}_3=Z^{{\rm ctr},26}_3\,,\\
\label{eq:kerid3CH}
& Z^{{\rm ctr},20}_3=-\tfrac12Z^{{\rm ctr},25}_3+\tfrac32Z^{{\rm ctr},26}_3
+\tfrac32Z^{{\rm ctr},27}_3-3Z^{{\rm ctr},28}_3
-\tfrac32Z^{{\rm ctr},29}_3+3Z^{{\rm ctr},30}_3\,,\\
\label{eq:kerid3psi}
&Z^{{\rm ctr},24}_3=\tfrac5{42}\Big(Z^{{\rm ctr},15}_3
-Z^{{\rm ctr},16}_3\Big)-\tfrac5{12}Z^{{\rm ctr},33}_3
-\tfrac16Z^{{\rm ctr},27}_3+\tfrac13Z^{{\rm ctr},28}_3
+\tfrac16Z^{{\rm ctr},29}_3-\tfrac13Z^{{\rm ctr},30}_3\,.
\end{align}
\end{subequations}
The above identities introduce null directions
in the Wilson coefficient space.
Each of the eight null directions removes one
coefficient. For galaxies we choose the following ``gauge'':
\begin{equation}\label{eq:gauge}
c_0=c_1=c_3=c_6=0\,,\qquad
\ell_1=\ell_2=\ell_6=0\,,\qquad q_2=0\,.
\end{equation}
The gauge sets $c_0$ to zero together with its divergent part. At
linear order, $c_0$ and $c_2$ enter only in the combination $c_2+f\,c_0$, by the first
identity of \eqref{eq:kerid3}. The hard velocity dispersion that $c_0$
cancels in the redundant basis is therefore absorbed by $c_2$ in the
gauge (Appendix~\ref{app:rclevel1}). At two loops, the same choice
moves the double insertions of Section~\ref{sec:k4} into the
four-derivative coefficients.
The free
coefficients are then
\begin{equation}\label{eq:gaugecount}
\underbrace{3}_{P_{13}}+\underbrace{10}_{B_{411}}
+\underbrace{9+7+12}_{T_{5111}}=41\,,
\end{equation}
counted by level (\textit{i.e.}\ $n$) and, within level $n=3$, by rank. Level three thus has
$9$ rank-one coefficients ($v_{1..6},w_{1,2},q_1$), $7$ rank-two ones
($\ell_{3,4,5},n_{1,2,3},p_3$) and $12$ rank-zero ones
($\beta_{3,1..12}$).

\subsection{Dark-Matter Stress Sector \& Minimal Basis}
\label{sec:minimal}
\label{sec:minbasis}

\noindent In this subsection we isolate the kernels that the stress tensor of the
matter adds to the kernels of the free operators. We then assemble them with
the free kernels into the minimal 
non-degenerate basis that can be used to fit the data
and give the
relations among its amplitudes.

Each stress operator labeled by
$(O,\alpha)$ enters the locked kernel as
$c_{O,\alpha}Z_n[\hat R_{O,\alpha}]$. It does so through its density
$\delta_{\rm ct}[O,\alpha]$ and
velocity $u_{\rm ct}[O,\alpha]$, normalized as in Appendix~\ref{app:s}.
The dressed kernels are
\begin{equation}\label{eq:locksplit}
\hat R_{O,\alpha}=\hat R^{(v)}_{O,\alpha}+b_1\hat R^{(b_1)}_{O,\alpha}
+\gamma_2\hat R^{(\gamma_2)}_{O,\alpha}+\gamma_{41}\hat R^{(\gamma_{41})}_{O,\alpha}+b_2\hat R^{(b_2)}_{O,\alpha}\,,
\qquad
\begin{aligned}
\hat R^{(v)}&=fK_z\,\hz\!\cdot\!u_{\rm ct}\,, &
\hat R^{(b_1)}&=\delta_{\rm ct}+fK_z\,\hz\!\cdot\![u_{\rm ct}\delta]\,,\\
\hat R^{(b_2)}&=\tfrac12fK_z\,\hz\!\cdot\![u_{\rm ct}\delta^2]\,, &
\hat R^{(\gamma_2)}&=2\Gal_2(\vec u_{\rm ct},\vec u)
+fK_z\,\hz\!\cdot\![u_{\rm ct}\Gal_2]\,,
\end{aligned}
\end{equation}
with $\hat R^{(\gamma_{41})}=24\,\mathcal{O}^{(3,13)}$ of the
counterterm displacement of the stress operator, \eqref{eq:b313op}, where kernels of product operators follow the convention~\eqref{eq:opkernelrule}, 
and the RSD map factors
$(-1)^{p+1}f^p/p!$ of \eqref{eq:Znrule} are included.
The extra operators generated by the dark matter stress tensor produce
kernels that the free RSD counterterms do not span, one at $n=2$ and
eight at $n=3$. 
The first is the non-local velocity of \eqref{eq:c5pi}, the operator
$\d_i\nabla^{-2}\d_j\d_k(t_{jl}t_{lk})$, together with its evolved version at $n=3$. Following~\cite{Bakx:2025pop},
we keep it as kernel~$9$ of the
galaxy basis, $Z^{{\rm ctr},9}_n$ with $n=2,3$
(Table~\ref{tab:fitbasis} and Appendix~\ref{app:Z3kern}), with an
amplitude fixed by the matter, \eqref{eq:alpha9DM} below. 
The $Z^{{\rm ctr},9}_3$ kernel 
is obtained by the SPT evolution
and the RSD mapping
of $Z^{{\rm ctr},9}_2$.
Its amplitude
$e_5=\tfrac4{99}\vartheta^{(v)}_{\delta,1}+\tfrac8{99}\vartheta^{(v)}_{r,1}$
combines the structures $(\delta,1)$ and $(r,1)$ below. The remaining seven kernels are cubic. The components that survive
after the subtraction of the free kernels are sourced by
only five linearly independent structures of the stress operators,
\begin{equation}\label{eq:DMkernels}
\begin{aligned}
\bar\Theta_{\delta,1}&=\Theta^{(v)}_{\delta,1}+b_1\,\Theta^{(b_1)}_{\delta,1}
+\gamma_2\,\Theta^{(\gamma_2)}_{\delta,1}+\gamma_{41}\,\Theta^{(\gamma_{41})}_{\delta,1}\,, &
\bar\Theta_{\delta,2}&=\Theta^{(v)}_{\delta,2}\,,\qquad
\bar\Theta_{\delta^2,1}=\Theta^{(v)}_{\delta^2,1}\,,\\
\bar\Theta_{r,1}&=\Theta^{(v)}_{r,1}+2b_1\,\Theta^{(b_1)}_{\delta,1}
+2\gamma_2\,\Theta^{(\gamma_2)}_{\delta,1}+2\gamma_{41}\,\Theta^{(\gamma_{41})}_{\delta,1}\,, &
\bar\Theta_{\delta r^2,1}&=\Theta^{(v)}_{\delta r^2,1}\,,
\end{aligned} 
\end{equation}
where $\Theta_{O,\alpha}$ denote the linearly independent kernels.
$\Theta^{(v)}_{O,\alpha}$ are the cubic parts of the velocity
components of the stress operators, without the non-local velocity, and $\Theta^{(b_1)}_{\delta,1}$ is the
cubic part of the $b_1$ component of $(\delta,1)$.

The components $\Theta^{(\gamma_2)}_{\delta,1}$ and
$\Theta^{(\gamma_{41})}_{\delta,1}$ are the parts of the $\gamma_2$ and
$\gamma_{41}$ components of $(\delta,1)$ along the kernel of the
non-local cubic operator $\mathcal{O}^{(3,13)}$ of \eqref{eq:b313op}.
Modulo the local operators, $\mathcal{O}^{(3,13)}$ is proportional to
$e_5$, and hence to $\theta_{\rm DM}$ of \eqref{eq:thetaDMdef} below. As
for the $b_1$ template, whose amplitude is $b_1\theta_{\rm DM}$, we
normalize its kernel per unit $\theta_{\rm DM}$ and define the template
\begin{equation}\label{eq:Theta313}
\Theta_{3,13}\equiv-\frac{[\mathcal{O}^{(3,13)}]_{c^*}}{\theta^{\rm div}_{\rm DM}}
=-\frac{1715}{1002}\,[\mathcal{O}^{(3,13)}]_{c^*}\,,
\qquad \theta^{\rm div}_{\rm DM}=\frac{1002}{1715}\,,
\end{equation}
where $[\mathcal{O}^{(3,13)}]_{c^*}$ is the 
kernel of the 
$\mathcal{O}^{(3,13)}$ operator
evaluated at the
renormalization point $c^*$, and $\theta^{\rm div}_{\rm DM}$ is the
divergent part of $\theta_{\rm DM}$ in units of $\sigma^2_{-2}(\Lambda)$
of \eqref{eq:sigmas}, i.e.
$\theta_{\rm DM}=\theta^{\rm fin}_{\rm DM}+\theta^{\rm div}_{\rm DM}\,\sigma^2_{-2}(\Lambda)$.
The renormalization point $c^*$ is the set of divergent parts, in
the same units, of the stress coefficients $c_{O,\alpha}$ that
renormalize the one-loop trispectrum of dark matter, derived
in~\cite{Ivanov:2026zos}. Because of exact kernel identities of the
stress sector at the trispectrum level~\cite{Ivanov:2026zos}, these
divergent parts are unique only in a gauge, which we choose as
\begin{equation*}
c_{r,3}=c_{r\delta,2}=c_{r^2,2}=c_{r^3,1}=0\,.
\end{equation*}
The kernel is given in
Appendix~\ref{app:s}. With this normalization
$\mathcal{O}^{(3,13)}\simeq-\theta_{\rm DM}\,\Theta_{3,13}$, where
$\simeq$ drops local operators, and the two components are
\begin{equation}\label{eq:Thetagamma}
\Theta^{(\gamma_2)}_{\delta,1}=8\,\Theta_{3,13}\,,\qquad
\Theta^{(\gamma_{41})}_{\delta,1}=-24\,\Theta_{3,13}\,,
\end{equation}
which can be related to the non-local operators of \citep{Bakx:2026rmd} (see Appendix~\ref{app:basis}).
The first comes from the $\gamma_2$ piece of \eqref{eq:locked}, the
second from the $\gamma_{41}$ piece \eqref{eq:b313op}. The rest of both
components lies in the span of free galaxy kernels. Like the non-local velocity, their coefficients are proportional to $e_5$~\eqref{eq:c5pi}. In~\cite{Ivanov:2026zos} the $\gamma_2$ piece of \eqref{eq:locked} carries the
same factor $2\gamma_2$, with two differences of convention. First, the counterterm enters
through the velocity potential, $\Phi_v\to\Phi_v+\Phi_{v,{\rm ct}}$, where
$\Phi^{(2)}_{v,{\rm ct}}$ is defined from the divergence of $\vec u^{(2)}_{\rm ct}$, while our
\eqref{eq:galileonsu} uses the full velocity gradient. 
Second, the first-order part
$2\gamma_2\,\Gal_2(\Phi^{(1)}_{v,{\rm ct}},\Phi^{(1)}_v)$ is degenerate with the operators of $\beta_{2,3}$ and $\beta_{2,4}$, and~\cite{Ivanov:2026zos} absorbs it into these coefficients. 
In what follows we determine a minimal non-degenerate set of kernels, which likewise
absorbs the lower-order contributions of the $\gamma_2$ piece. At cubic order, however, the
$\gamma_2$ and $\gamma_{41}$ pieces are combined on the single template $\Theta_{3,13}$, with
the amplitude $(8\gamma_2-24\gamma_{41})\theta_{\rm DM}$. In~\cite{Ivanov:2026zos} the $\gamma_2$
operator is kept separately, 
and  $\beta_{3,13}=24\gamma_{41}$
is a renormalization condition imposed by 
$\gamma_{41}$ alone.

Note that in all seven kernels, $\Theta_{O,\alpha}$ and $\Theta_{3,13}$, the
lower-order operators are degenerate with the linear and quadratic galaxy kernels and therefore are subtracted, i.e.
these templates are pure cubic kernels.
The kernel $\Theta_{3,13}$, the non-local velocity kernel,
and the $b_1$ template are sourced only by
$\bar\Theta_{\delta,1}$ and $\bar\Theta_{r,1}$. Therefore, all three are fixed by one combination of their
amplitudes, $\theta_{\rm DM}$.
The coefficients
$\vartheta_{\Theta_{O,\alpha}}$
multiplying $\Theta_{O,\alpha}$ operators in $Z_3^{\rm ctr}$ are thus related as
\begin{align}
\vartheta_{\Theta^{(b_1)}_{\delta,1}}&=b_1\,\theta_{\rm DM}\,,\qquad
\theta_{\rm DM}\equiv\vartheta_{\Theta^{(v)}_{\delta,1}}
+2\,\vartheta_{\Theta^{(v)}_{r,1}}\,,\label{eq:varthetarel}\\
\theta_{\rm DM}&=c_{\delta,1}+2c_{r,1}-c_{r,2}-c_{r\delta,1}-c_{r^2,1}\,,
\label{eq:thetaDMdef}
\end{align}
where the last line is the stress combination of \eqref{eq:c5pi} that
fixes the non-local velocity counterterm. 
In the basis of~\cite{Bakx:2025pop}, the coefficient of the $Z^{\rm ctr,9}$ kernel is fixed to
\be 
\alpha_9=fe_5=\frac4{99}\,f\,\theta_{\rm DM}\,,\label{eq:alpha9DM}
\ee
and the template $\Theta_{3,13}$, with the bias weights of
\eqref{eq:Thetagamma}, has
\begin{equation}\label{eq:vartheta313}
\vartheta_{3,13}=\big(8\gamma_2-24\gamma_{41}\big)\,\theta_{\rm DM}\,.
\end{equation}
The divergent part
of $\vartheta_{3,13}$ is listed in Appendix~\ref{app:rc}. 
The amplitude is completely fixed by $\theta_{\rm DM}$ and the bias: the tracer has no free non-local
cubic counterterm. 

The conditions on the non-local velocity and $\Theta_{3,13}$ rely on the assumed 
time dependence $c_{O,\alpha}\propto D^2$ of the stress coefficients, which matches the time dependence of the
UV limits of the relevant integrals these coefficients renormalize. For the finite parts this is an assumption. Appendix~\ref{app:timedep} discusses a general time dependence,
for which the matter still fixes $\alpha_9$ (but not through $\theta_{\rm DM}$), while the amplitude of
$\Theta_{3,13}$ becomes a free parameter of each tracer. The $b_1$ template keeps its 
$b_1$ amplitude times the
non-local displacement of the matter, since it describes the advection of the tracer by the counterterm
displacement. In what
follows we take $c_{O,\alpha}\propto D^2$.

To sum up,
at fixed bias the stress
sector depends on five independent amplitudes
of kernels in \eqref{eq:DMkernels}. 
The template $\Theta_{3,13}$
does not add an independent amplitude, since its amplitude is $\theta_{\rm DM}$ times the bias. Only $\theta_{\rm DM}$ appears in the one-loop bispectrum and the two-loop galaxy power
spectrum. The other four coefficients appear
first in the trispectrum.

We now assemble the minimal basis that can be used for renormalization and fits to data. We split $\bar\Theta_{\delta,1}$ and $\bar\Theta_{r,1}$ back into
their un-barred parts \eqref{eq:DMkernels}. The minimal
consistent set, which is the basis of the fit, is spanned by the operators labeled by their 
free coefficients
\begin{equation}\label{eq:minimalset}
\begin{aligned}
&\underbrace{\{\beta_1,e_1,c_2\}}_{Z_1}
\cup\underbrace{\{\beta_{2,1..4},e_{2..5},c_4,c_5,c_7\}}_{Z_2}\\
&\cup\underbrace{\{\beta_{3,1..12},v_{1..6},w_1,w_2,q_1,
\ell_{3,4,5},n_{1,2,3},p_3\}
\cup\{\vartheta^{(v)}_{\delta,1},\vartheta^{(v)}_{\delta,2},
\vartheta^{(v)}_{\delta^2,1},\vartheta^{(v)}_{\delta r^2,1},
\vartheta^{(v)}_{r,1},\vartheta^{(b_1)}_{\delta,1},\vartheta_{3,13}\}}_{Z_3}\,,
\end{aligned}
\end{equation}
a total of $3+11+(28+7)=49$ kernels. Three of the kernels, the non-local velocity, the $b_1$ template and
the template $\Theta_{3,13}$, have amplitudes fixed by $\theta_{\rm DM}$
and the bias, \eqref{eq:alpha9DM}, \eqref{eq:varthetarel} and
\eqref{eq:vartheta313}. The parameter space is therefore $46$
dimensional.

\subsection{List of Kernels}
\label{sec:kernels}

\noindent We now collect the kernels of the minimal set \eqref{eq:minimalset}
and their amplitudes. The free kernels carry the amplitudes of the
tracer. The stress sector carries the seven templates, with amplitudes
fixed by five stress amplitudes of the matter and the bias. 
By the counterterm map \eqref{eq:Znrule}, an operator $\mathcal O$ of rank $p$
and Wilson coefficient $c_{\mathcal O}$ contributes $\alpha_{\mathcal
O}Z_n[\hat R_{\mathcal O}]$. Here $\hat R_{\mathcal O}$ is its reduced
kernel per unit coefficient, and
\begin{equation*}
\alpha_{\mathcal O}=\kappa_pc_{\mathcal O}\,,\qquad
\kappa_p=(-1)^{p+1}f^p/p!\,.
\end{equation*}
Collecting the operators at linear and quadratic order, we find
\begin{equation}\label{eq:fitbasis}
Z^{\rm ctr}_1(\vk)=k^2\big(\alpha_1+\alpha_2\mu^2+\alpha_3\mu^4\big)\,,
\qquad
Z^{\rm ctr}_2(\vk_1,\vk_2)=\sum_{i=1}^{14}\alpha_i\,
Z^{{\rm ctr},i}_2(\vk_1,\vk_2)\,,
\end{equation}
where $\mu=k_z/k$. Table~\ref{tab:fitbasis} lists the kernels, which follow
Ref.~\cite{Bakx:2025pop}, together with their amplitudes in the gauge
\eqref{eq:gauge}. The
expression includes the non-local velocity, kernel~$9$, among the fourteen
standard kernels, with $e_5\equiv\alpha_9/f$.

\begin{table}[htb]
\caption{The linear and quadratic counterterm kernels of
\eqref{eq:fitbasis}, with $\vK=\vk_1+\vk_2$, $\Gal=(\hk_1\!\cdot\!\hk_2)^2-1$
and $\mu_a=k_{az}/k_a$; the amplitudes are given in the gauge
\eqref{eq:gauge}.
At one loop the power spectrum depends on kernels $1$--$3$, while the one-loop bispectrum and 
the two-loop power spectrum
depend on all
fourteen.}
\label{tab:fitbasis}
\begin{ruledtabular}
\begin{tabular}{clll}
$i$ & $\alpha_i$ & $Z^{{\rm ctr},i}_1(\vk)$ &
$Z^{{\rm ctr},i}_2(\vk_1,\vk_2)$ \\
\hline
$1$ & $-\beta_1$ & $k^2$ &
$K^2F_2(\vk_1,\vk_2)
+\frac{f}{2}K_z\Big(\frac{k_1^2k_{2z}}{k_2^2}+\frac{k_2^2k_{1z}}{k_1^2}\Big)$\\
$2$ & $f\,e_1$ & $k^2\mu^2$ &
$K_z^2F_2(\vk_1,\vk_2)
+\frac{f}{2}K_z^2\,k_{1z}k_{2z}\Big(\frac1{k_1^2}+\frac1{k_2^2}\Big)$\\
$3$ & $-\frac{f^2}{2}c_2$ & $k^2\mu^4$ &
$\frac{K_z^4}{K^2}F_2(\vk_1,\vk_2)
+\frac{f}{2}\frac{K_z^4\,k_{1z}k_{2z}}{k_1^2k_2^2}$\\
\hline
$4$ & $-\beta_{2,1}$ & $0$ & $K^2$\\
$5$ & $-\beta_{2,3}$ & $0$ & $K^2\,\Gal$\\
$6$ & $-\beta_{2,2}$ & $0$ & $\vk_1\!\cdot\!\vk_2$\\
$7$ & $-\beta_{2,4}$ & $0$ & $(\vk_1\!\cdot\!\vk_2)\,\Gal$\\
\hline
$8$ & $f\,e_4$ & $0$ &
$\frac12K_z(\vk_1\!\cdot\!\vk_2)
\Big(\frac{k_{1z}}{k_1^2}+\frac{k_{2z}}{k_2^2}\Big)$\\
$9$ & $f\,e_5$ & $0$ &
$\frac{K_z^2}{K^2}\,
\frac{(\vk_1\!\cdot\!\vk_2)(\vk_1\!\cdot\!\vK)(\vk_2\!\cdot\!\vK)}
{k_1^2k_2^2}$\\
\hline
$10$ & $-\frac{f^2}{2}c_5$ & $0$ &
$\frac12K_z^2\big(\mu_1^2+\mu_2^2\big)$\\
$11$ & $f\,e_3$ & $0$ & $K_z^2$\\
$12$ & $-\frac{f^2}{2}c_4$ & $0$ &
$K_z^2\,\frac{(\vk_1\!\cdot\!\vk_2)\,k_{1z}k_{2z}}{k_1^2k_2^2}$\\
$13$ & $f\,e_2$ & $0$ &
$K_z^2\,\frac{(\vk_1\!\cdot\!\vk_2)^2}{k_1^2k_2^2}$\\
$14$ & $-\frac{f^2}{2}c_7$ & $0$ &
$-\frac27\frac{K_z^4}{K^2}\,\Gal$\\
\end{tabular}
\end{ruledtabular}
\end{table}
We now turn to the cubic kernels. We use the notation $\vK=\vq_1+\vq_2+\vq_3$,
$\vK_a=\vq_b+\vq_c$ and
\begin{equation}\label{eq:Z3notation}
F^a_2=F_2(\vq_b,\vq_c)\,,\quad
G^a_2=G_2(\vq_b,\vq_c)\,,\quad
\mu_a=\frac{q_{az}}{q_a}\,,\quad
\mu_{K_a}=\frac{K_{a,z}}{K_a}\,,\quad
\Gal_{bc}=(\hq_b\!\cdot\!\hq_c)^2-1\,,\quad
\Gal_a=(\hq_a\!\cdot\!\hK_a)^2-1\,.
\end{equation}
In this notation, the complete deterministic $\mathcal{O}(k^2)$ counterterm of a
biased tracer is
\begin{equation}\label{eq:model}
Z^{\rm ctr}_n(\vq_1,\ldots,\vq_n)=\sum_{i\in\mathcal I}\alpha_i\,
Z^{{\rm ctr},i}_n+\sum_{T=1}^{7}\vartheta_T\,\Theta^{(n)}_T\,,\qquad
n=1,2,3\,,\qquad
\mathcal I=\{1,\ldots,23,\,27,28,29,\,31,\ldots,46\} 
\end{equation}
The templates $\Theta_T$ are the dark matter
kernels of Section~\ref{sec:minimal}. They
do not contain linear or quadratic parts. The non-local
velocity, kernel~$9$, stays in $\mathcal I$, as in~\cite{Bakx:2025pop},
with its amplitude fixed by \eqref{eq:alpha9DM}. 
The kernels $Z^{{\rm ctr},i}_3$ are
listed in Appendix~\ref{app:Z3kern}. Kernels $1$--$14$ carry the
amplitudes of Table~\ref{tab:fitbasis}. Kernels $15$--$46$ are
cubic, with $Z^{{\rm ctr},i}_3=\hat R^{(3)}$. In the gauge
\eqref{eq:gauge}, modulo $\alpha_9$, which the matter fixes, their free amplitudes are:
\begin{equation}\label{eq:alphagauge}
\begin{aligned}
\alpha_{1,2,3}&=\big\{-\beta_1,\ f\,e_1,\ -\tfrac{f^2}2c_2\big\}\,,\qquad
\alpha_{4\ldots7}=-\big\{\beta_{2,1},\beta_{2,3},\beta_{2,2},\beta_{2,4}\big\}\,,\\
\alpha_{8\ldots14}&=\big\{f\,e_4,\ f\,e_5,\ -\tfrac{f^2}2c_5,\ f\,e_3,\
-\tfrac{f^2}2c_4,\ f\,e_2,\ -\tfrac{f^2}2c_7\big\}\,,\\
\alpha_{15\ldots23}&=f\,\big\{v_1,\ldots,v_6,w_1,w_2,q_1\big\}\,,\qquad
\alpha_{27,28,29}=-\tfrac{f^2}{2}\big\{\ell_3,\ell_4,\ell_5\big\}\,,\\
\alpha_{31\ldots34}&=-\tfrac{f^2}{2}\big\{n_1,n_2,n_3,p_3\big\}\,,\qquad
\alpha_{35\ldots46}=-\big\{\beta_{3,1},\ldots,\beta_{3,12}\big\}\,.
\end{aligned}
\end{equation}
They are the $41$ coefficients counted in \eqref{eq:gaugecount}.
These coefficients of the minimal basis absorb the components of the
locked pieces \eqref{eq:locked} along the free kernels, such as
$b_1\delta^{(1)}_{\rm ct}$ in $\beta_1$ and $u^{(1)}_{\rm ct}$ in $e_1$.  They also absorb the coefficients set to zero in
the chosen gauge, such as $c_0$ in
$c_2$ (Appendix~\ref{app:rclevel1}). The
stress sector adds the amplitudes $\vartheta_T$ of the seven templates.
Modulo the constraints \eqref{eq:varthetarel} and
\eqref{eq:vartheta313}, its fit coefficients are the five stress
amplitudes
\begin{equation}\label{eq:stressfit}
\theta_{\rm DM}\,,\quad\vartheta^{(v)}_{r,1}\,,\quad
\vartheta^{(v)}_{\delta,2}\,,\quad\vartheta^{(v)}_{\delta^2,1}\,,\quad
\vartheta^{(v)}_{\delta r^2,1}\,,
\end{equation}
in terms of which the other three template amplitudes are
\begin{equation*}
\vartheta^{(v)}_{\delta,1}=\theta_{\rm DM}-2\,\vartheta^{(v)}_{r,1}\,,\qquad
\vartheta^{(b_1)}_{\delta,1}=b_1\,\theta_{\rm DM}\,,\qquad
\vartheta_{3,13}=\big(8\gamma_2-24\gamma_{41}\big)\,\theta_{\rm DM}\,,
\end{equation*}
and the non-local velocity has $\alpha_9=\tfrac4{99}f\,\theta_{\rm DM}$,
\eqref{eq:alpha9DM}.
Our two-loop power spectrum results agree with~\cite{Philcox:2026myi}~(see Appendix~\ref{app:timedep}).
For $c_{O,\alpha}\propto D^2$ our deterministic trispectrum counterterm results also agree with~\cite{Philcox:2026myi}
(see Appendix~\ref{app:basis} for a detailed comparison).

The counterterm set \eqref{eq:model} is sufficient for the renormalization of the SPT one-loop galaxy power spectrum, bispectrum,
and trispectrum, \textit{i.e.}\ the above amplitudes cancel the single-hard 
deterministic limits of $P_s$, $B_s$ and $T_s$. Each of them is the sum of a divergent part and a finite part,
which should be fit from data. For the stress sector, $\alpha_9$
and the $\vartheta_T$, the finite parts are not
independent. They are fixed by the five amplitudes \eqref{eq:stressfit} and the
low-order bias parameters. The conditions that fix the
divergent parts are given in Appendix~\ref{app:rc}.

We have also shown that the same set is sufficient to renormalize the deterministic sector of the 
one-loop power spectrum, bispectrum,
and trispectrum of dark matter in redshift space (see also~\cite{Philcox:2026myi}).
In this case there are additional 
constraints between the Wilson coefficients 
$\alpha_i$ and $\vartheta_{O,\alpha}$
imposed by the stress-tensor origin 
and the continuity equation. 
For instance, $\beta_{2,2}=0$
due to the mass and momentum conservation of dark matter. 
Because of these constraints, the kernel amplitudes depend on 30 free coefficients only, in the matter gauge
\begin{equation*}
c_0=0\,,\qquad c_{r,3}=c_{r\delta,2}=c_{r^2,2}=c_{r^3,1}=0\,.
\end{equation*}
This gauge adds to the gauge of $c^*$ the condition $c_0=0$, which
the first identity of \eqref{eq:kerid3} allows. It is the only identity of
\eqref{eq:kerid3} that holds for dark matter, which has no free rank-one
operators. 
These constraints also make
19 combinations of counterterms vanish identically, which
can be checked at the level of the matter UV divergences. 
For instance, once $\theta_{\rm DM}$
is fixed by the bispectrum renormalization, the condition \eqref{eq:vartheta313} automatically removes all the divergences from the tidal sector
of the galaxy loops.
The renormalization point of the 30 coefficients, the 19 relations and the divergent parts of the 49 amplitudes of dark matter are given in Section~4 of the Supplemental Material.
The count of 30 coefficients and the relations that relate the velocity counterterms of the matter to its density
counterterms assume that the stress coefficients, including their finite parts, grow as $D^2$. For a general time
dependence these velocity counterterms are no longer fixed by the density counterterms~\cite{Philcox:2026myi}, and the
corresponding relations are lost. Relations that follow from mass and momentum conservation, such as
$\beta_{2,2}=0$, hold for any time dependence.

\section{Deterministic Counterterms at \texorpdfstring{$\mathcal{O}(k^4)$}{O(k4)}}
\label{sec:k4}

\noindent The power counting of Section~\ref{sec:counting} requires the counterterms
of order $k^4\PL(k)$ to renormalize the two-loop power spectrum and contribute finite parts at order
$(k_{\max}/k_{\rm NL})^{5.5}$, see Eq.~\eqref{eq:countnum}. In this section we
construct these counterterms. We proceed in three steps. First, we
build the four-derivative operators and their linear kernel. Second,
we add the double insertions and assemble the counterterm of a tracer.
Third, we derive its contribution to the power spectrum.

The linear counterterms with four derivatives are the contact operators
$O_{u^p}$ of \eqref{eq:renops} with $4-p$ derivatives. We symmetrize the indices enclosed in parentheses with unit weight,
that is, we average over their permutations, for example
$\delta_{i(k}\delta_{l)j}=\tfrac12(\delta_{ik}\delta_{lj}+\delta_{il}\delta_{kj})$. The parts of the operators up to linear order in density are then
\begin{equation}\label{eq:k4basis}
\begin{aligned}
p=0:&\quad O^{(4)}_0\supset g_0\,\nabla^4\delta\,,\\
p=1:&\quad O^{(4)i}_u\supset g_1\,\d^i\nabla^2\delta\,,\\
p=2:&\quad O^{(4)ij}_{u^2}\supset g_2\,\delta^{ij}\nabla^2\delta
+g_2'\,\d^i\d^j\delta\,,\\
p=3:&\quad O^{(4)ijk}_{u^3}\supset g_3\,\delta^{(ij}\d^{k)}\delta
+g_3'\,\d^{(k}t^{ij)}\,,\\
p=4:&\quad O^{(4)ijkl}_{u^4}\supset\bar g_4\,\delta^{(ij}\delta^{kl)}
+g_4\,\delta^{(ij}\delta^{kl)}\,\delta+g_4'\,\delta^{(ij}t^{kl)}\,.
\end{aligned}
\end{equation}
For a tracer, the
coefficients $g_0$ and $g_1$ contain the locked counterterms
$b_1\delta^{(4)}_{\rm ct}$ and $u^{(4)}_{\rm ct}$ of the matter, so for dark matter their coefficients are fixed by the stress tensor. The constant $\bar g_4$ renormalizes the four-point tadpole
$\langle u_iu_ju_ku_l\rangle$. It is the $\mathcal{O}(k^4)$ analogue of $c_0$, the
coefficient of the one-point term $\langle u_zu_z\rangle$.
The tadpole reaches $Z^{\rm ctr}_1$ through the velocity leg of the RSD
transport. At linear order we get
\begin{equation}\label{eq:Z1ctrk4}
Z^{{\rm ctr},(4)}_1=k^4\Big[g_0-g_1f\mu^2
+\frac12\big(g_2+g_2'\mu^2\big)f^2\mu^2
-\frac16\big(g_3+g_3'\mu^2\big)f^3\mu^4
+\frac1{24}\big(g_4+g_4'\mu^2\big)f^4\mu^4
+\frac{\bar g_4}{24}f^5\mu^6\Big]\,.
\end{equation}
A new contribution that appears at two-loop
order are double-insertions, which should be 
differentiated from the squaring of 
the one-loop counterterms.
The double-insertions refer to the process where a two-point contact counterterm is 
transported by the RSD map to a higher order 
and hits the same two-point correlator it renormalized.
At linear order, only the tadpole $c_0$ produces double insertions
of the $\mathcal{O}(k^2)$ counterterms. 
They correspond to a renormalization of the 
$\langle u_z^2\rangle$ in the full 
non-linear RSD map. By the cumulant expansion, the hard part of
$\langle u_z^2\rangle$ enters as $e^{-f^2k_z^2\sigma_v^2/2}$, with
$\sigma_v^2=-c_0\sigma^2_{-2}$. The tadpole counterterm exponentiates to
$e^{+f^2k_z^2\sigma_v^2/2}$ and cancels it. Its Taylor expansion
produces the double insertions.
It dresses
$Z^{\rm ctr}_1$ with two more velocity legs, and itself with half that
weight:
\begin{equation}\label{eq:doubleins}
Z^{{\rm ctr},(4)}_{1,\rm dbl}(\vk)=-\frac{c_0}{2}(fk_z)^2
\Big[Z^{\rm ctr}_1(\vk)-\frac{c_0}{4}(fk_z)^2Z_1(\vk)\Big]\,,
\qquad Z_1=b_1+f\mu^2\,,
\end{equation}
per $(\sigma^2_{-2})^2$. Here $Z^{\rm ctr}_1$ is the one-leg counterterm without its
tadpole contribution $-\tfrac{c_0}{2}(fk_z)^2Z_1$, whose iteration is the second
term in the bracket. The double insertions carry no new coefficient. 
Single and double insertions
together give the following galaxy counterterm
\begin{equation}\label{eq:Z1ctrk4final}
Z^{{\rm ctr},(4)}_1(\vk)=k^4\Big[\tilde g_0+\tilde g_2\mu^2
+\tilde g_4\mu^4+\tilde g_6\mu^6\Big]\,,
\end{equation}
with the coefficients
\begin{equation}\label{eq:atilde}
\begin{aligned}
\tilde g_0&=g_0\,,&
\tilde g_2&=-f\,g_1+\tfrac{f^2}{2}\,g_2+\delta\tilde g_2\,,\\
\tilde g_4&=\tfrac{f^2}{2}\,g_2'-\tfrac{f^3}{6}\,g_3
+\tfrac{f^4}{24}\,g_4+\delta\tilde g_4\,,&
\tilde g_6&=-\tfrac{f^3}{6}\,g_3'+\tfrac{f^4}{24}\,g_4'
+\tfrac{f^5}{24}\,\bar g_4+\delta\tilde g_6\,,
\end{aligned}
\end{equation}
where $\delta\tilde g_2$, $\delta\tilde g_4$ and $\delta\tilde g_6$ are
the double insertions \eqref{eq:doubleins}. 
Equation \eqref{eq:doubleins} holds in the redundant basis, where
$c_0=-\tfrac13$ (Appendix~\ref{app:rclevel1}). In the gauge
\eqref{eq:gauge}, $c_0=0$ and these contributions vanish identically.
Their content is then absorbed by the two-loop divergent parts of $g_2$,
$g_3$, $g_4$, $g_4'$ and $\bar g_4$, \eqref{eq:k4gauge}.
In Appendix~\ref{app:rc} we show that 
the amplitudes $\tilde g_0$, $\tilde g_2$ and $\tilde g_4$ renormalize and run at one and two
loops, while $\tilde g_6$ runs at two loops, through $g_3'$, $g_4'$
and $\bar g_4$. 
The rank-four coefficients run only through a factorized
$(\sigma^2_{-2})^2$, \textit{i.e.}\ the hard $\langle u_z^2\rangle$ times a one-loop
counterterm or times itself. Gaussian linear velocities have no
connected four-point contact term, so the connected fourth-order velocity contact operator
does not receive loop corrections at two loops. The rank-four coefficients therefore have no divergent part in the redundant basis, while in the gauge 
\eqref{eq:gauge} they absorb the $\langle u_z^2\rangle$ iterations. 
All in all, 
the higher-derivative operator set we write down here is sufficient for a renormalization
of the two-loop galaxy and matter power spectra at the $k^4P_{\rm lin}$ level. We present the two-loop double-hard renormalization conditions in Section~7 of the Supplemental Material.

We also find that the
divergent part of $c_2 k^2\mu^4$ 
RSD counterterm is tracer-dependent
at two-loop order.\footnote{For the finite part the tracer-dependence of $c_2$ is 
explicit in the results
of~\cite{DAmico:2022ukl,Bakx:2025pop,Philcox:2026myi} but contradicts the claims of~\cite{Perko:2016puo}.} At one-loop
order the divergent part of $c_2$ is the same for dark matter
and galaxies, contributing to the previous notion that this may be ``protected'' by the equivalence
principle (e.g.~\cite{Perko:2016puo}). This is, however, not the case because this counterterm stems from a two-velocity contact operator 
$[u^2_z]$, which can be weighted with the tracer density 
$[\delta_g u^2_z]$, thereby making it tracer-dependent.
While the density-weighted velocity product is naively a 
higher-order operator, the density-weighting
does not change the power counting
of counterterms in the renormalization
of this contact operator.
In agreement with this argument,
we find that the divergent part of 
$c_2$ is indeed explicitly different for galaxies and dark matter: its two-loop double-hard running depends on $b_1$ and on the combination $\gamma_2-\tfrac7{10}\gamma_{21}$ (Section~7 of the Supplemental Material).

With the linear counterterm
$Z^{\rm ctr}_1$ of \eqref{eq:fitbasis}, the 
galaxy power spectrum at
order $k^4\PL$ is
\begin{equation}\label{eq:Pk4}
P_s\big|_{k^4\PL}=\Big[2Z_1(\vk)\,Z^{{\rm ctr},(4)}_1(\vk)
+\big(Z^{\rm ctr}_1(\vk)\big)^2\Big]\PL(k)
=k^4\PL(k)\sum_{n=0}^{4}C_{2n}\,\mu^{2n}\,,
\end{equation}
with
\begin{equation}\label{eq:Pk4mu8}
\begin{aligned}
C_0&=2b_1\tilde g_0+\alpha_1^2\,,&
C_2&=2\big(b_1\tilde g_2+f\tilde g_0\big)+2\alpha_1\alpha_2\,,\\
C_4&=2\big(b_1\tilde g_4+f\tilde g_2\big)+\alpha_2^2+2\alpha_1\alpha_3\,,&
C_6&=2\big(b_1\tilde g_6+f\tilde g_4\big)+2\alpha_2\alpha_3\,,\\
C_8&=2f\,\tilde g_6+\alpha_3^2\,.
\end{aligned}
\end{equation}
The coefficients $C_{0,2,4,6}$ are linearly independent, while $C_8$ is fixed by lower order coefficients and the one-loop
counterterms.

\section{The Two-Loop Power Spectrum Counterterm Model}
\label{sec:unified}

\noindent In this section we study
the two-loop redshift-space power spectrum counterterms $\sim k^2 P_{\rm lin}^2$ in detail. 
These counterterms stem from the one-loop
bispectrum and one-loop trispectrum counterterm
kernels, which produce unique loop contributions
to the galaxy power spectrum that are themselves renormalized. 
We derive the non-redundant shapes of these counterterms and study whether they can be projected
onto the known one-loop power spectrum templates.
This organization serves two purposes. First, the two-loop power spectrum depends only on a subset of the counterterms, which must be
identified when the power spectrum is fitted without the bispectrum and the trispectrum. 
Second, most counterterms reduce to
the one-loop templates already used in analyses, which simplifies their implementation.\footnote{Here we assume the approximate IR resummation of~\cite{Ivanov:2018gjr}, \eqref{eq:IRrule}, in which the loops
are evaluated on the isotropic linear spectrum and the anisotropic damping is applied afterwards.}

This section extends the analysis
of~\cite{Ivanov:2026zos} to redshift space. We proceed in three steps.
First, we reduce the counterterm diagrams to a fixed set of functions of
$k$. Second, we assemble them into a fit-ready model. Third, we count the independent amplitudes and
check them against the real-space limit.

Our starting point is Section~\ref{sec:det}. It gives the deterministic
$\mathcal{O}(k^2)$ counterterm of a tracer over the minimal consistent set,
\eqref{eq:model}. 
The counterterm depends on free amplitudes of the
tracer and on amplitudes of the stress sector of the matter. We work at one
redshift and in the gauge \eqref{eq:gauge}. 
We first separate the counterterms with non-redundant contributions to $P_s$ from
those that produce only trivial shapes, defined below, which are pure renormalizations of
lower-order parameters.
Not counting the trivial terms, the $\mathcal{O}(k^4)$ block of
Section~\ref{sec:k4} and the stochastic sector, the two-loop counterterm
of $P_s$ carries $13+6$ free tracer amplitudes and one matter amplitude, $20$ in total.

We first compute the shapes that the counterterms produce in the two-loop $P_s$. We start with the counterterm diagrams. At two loops the
counterterms enter $P_s$ through three diagrams with the complexity of
one-loop integrals:
\begin{equation}\label{eq:shapedef}
\begin{aligned}
P^{\rm ctr}_{15}&=6Z_1(\vk)\PL(k)\!\int_{\vq}\!Z^{\rm ctr}_3(\vk,\vq,-\vq)
\PL(q)\,,\qquad
P^{Z^{\rm ctr}_1}_{13}=6Z^{\rm ctr}_1(\vk)\PL(k)\!\int_{\vq}\!
Z_3(\vk,\vq,-\vq)\PL(q)\,,\\
P^{\rm ctr}_{24}&=4\!\int_{\vq}\!Z_2(\vq,\vk{-}\vq)\,
Z^{\rm ctr}_2(\vq,\vk{-}\vq)\PL(q)\PL(|\vk{-}\vq|)\,,
\end{aligned}
\end{equation}
where the middle one is the insertion of the linear
counterterm into $P_{13}$. Here $Z_1=b_1+f\mu^2$, and $Z_{2,3}$ are the
redshift-space kernels of the tracer, as before. 

Next, we define the trivial shapes. A shape is \emph{trivial} if it is
a multiple of
\begin{equation}\label{eq:trivialshapes}
M_0=\PL(k)\!\int_{\vq}\!q^2\PL(q)\,,\qquad
M_2=k^2\,\PL(k)\,\sigma^2\,,\qquad
M_4=k^4\,\PL(k)\,\sigma^2_{-2}\,,
\end{equation}
dressed by $\mu^{2c}f^j$. 
The trivial shapes 
are absorbed by the renormalization of the $b_1$ bias 
and tree-level $k^2$
and $k^4$ 
counterterms~\cite{Ivanov:2026zos}.
The shape $M_0$ arises only from the operator
$(\nabla_i\delta)^2$, through the term
$-\tfrac2{21}\alpha_6\,(82+21f\mu^2)\,Z_1(\vk)M_0$ of $P^{\rm ctr}_{15}$. Its
$\mu$-independent part is absorbed by a shift of the linear bias. Its $f\mu^2$
part is the mean $\langle(\nabla_i\delta)^2\rangle$ transported by the
long-wavelength velocity, and it vanishes for an operator with zero mean. 
Hence the shape $M_0$ does not renormalize the growth rate
$f$~\cite{Desjacques:2018pfv}. Our result extends the non-renormalization
of $f$ (e.g.~\cite{Ivanov:2023yla,Cabass:2022ymb}) to two-loop order.
The shapes $M_2$ and $M_4$ are absorbed by the finite parts
of the tree-level counterterms $2Z^{\rm ctr}_1Z_1\PL$ at $\mathcal{O}(k^2)$ and
$\mathcal{O}(k^4)$. 

Next, we reduce the shapes to a small
set of template functions. Every shape is a finite sum over $\mu^{2c}$ of a fixed
set of functions of $k$. The first of these are the bias-decomposed
coefficient functions of the one-loop redshift-space power spectrum,
\begin{equation}\label{eq:Xdef}
\begin{aligned}
\mathcal{X}^{(13)}_{m}[f^a\mu^{2b}]&=
\Big[6Z_1(\vk)\PL(k)\!\int_{\vq}\!Z_3(\vk,\vq,-\vq)\,\PL(q)
\Big]_{m\,f^a\mu^{2b}}\,,\\
\mathcal{X}^{(22)}_{m}[f^a\mu^{2b}]&=
\Big[2\!\int_{\vq}\!Z_2^2(\vq,\vk{-}\vq)\,\PL(q)\PL(|\vk{-}\vq|)
\Big]_{m\,f^a\mu^{2b}}\,,
\end{aligned}
\end{equation}
where the subscript denotes the coefficient of the bias monomial $m$ and
of $f^a\mu^{2b}$. The bracket of $\mathcal{X}^{(13)}$ is
$P_{13}+P_{31}=2P_{13}$ of \eqref{eq:P13}. 
We also add the four new real-space integrals
of~\cite{Ivanov:2026zos} that cannot be reduced
to the standard one-loop power spectrum integrals.
The full list is
\begin{equation}\label{eq:Xlist}
\begin{aligned}
(\mathcal{X}_1,\ldots,\mathcal{X}_9)=\Big(&
\mathcal{X}^{(13)}_{b_1^2}[1],\;
\mathcal{X}^{(13)}_{b_1\gamma_2}[1],\;
\mathcal{X}^{(22)}_{b_1^2}[1],\;
\mathcal{X}^{(22)}_{b_1b_2}[1],\;
\mathcal{X}^{(22)}_{b_1\gamma_2}[1],\;
\mathcal{X}^{(22)}_{b_2^2}[1],\;
\mathcal{X}^{(22)}_{b_2\gamma_2}[1],\;
\mathcal{X}^{(22)}_{\gamma_2^2}[1],\;
\mathcal{X}^{(22)}_{b_1^2}[f^2\mu^2]\Big)\,,\\
(\mathcal{X}_{10},\ldots,\mathcal{X}_{13})=\Big(&
\mathcal{J}^{E_3}_{F_2},\;\mathcal{J}^{E_4}_{\delta^2},\;
\mathcal{J}^{E_4}_{\Gal_2},\;\mathcal{F}^{E_4}_{\Gal_2}\Big)\,,
\end{aligned}
\end{equation}
where the first eight have the real-space names defined
in~\cite{Ivanov:2026zos}
\begin{equation}\label{eq:Xreal}
\mathcal{X}_1=P^{\rm SPT}_{13}\,,\quad
\mathcal{X}_2=\tfrac65\FG\,,\quad
\mathcal{X}_3=P^{\rm SPT}_{22}\,,\quad
\mathcal{X}_4=\Ids\,,\quad
\mathcal{X}_5=2\IG\,,\quad
\mathcal{X}_6=\tfrac14\Idsds\,,\quad
\mathcal{X}_7=\IdsG\,,\quad
\mathcal{X}_8=\IGG\,.
\end{equation}
The four new real-space integrals are
\begin{equation}\label{eq:newints}
\begin{aligned}
\mathcal{J}^{E_3}_{F_2}&=2\!\int_{\vq}\!E_3\,F_2(\vk{-}\vq,\vq)\,
\PL(|\vk{-}\vq|)\PL(q)\,,&
\mathcal{J}^{E_4}_{\delta^2}&=2\!\int_{\vq}\!
(\vk\!\cdot\!\vq-q^2)\,\PL(|\vk{-}\vq|)\PL(q)\,,\\
\mathcal{J}^{E_4}_{\Gal_2}&=2\!\int_{\vq}\!(\vk\!\cdot\!\vq-q^2)\,
\Gal_2(\vk{-}\vq,\vq)\,\PL(|\vk{-}\vq|)\PL(q)\,,&
\mathcal{F}^{E_4}_{\Gal_2}&=4\PL(k)\!\int_{\vq}\!(q^2-\vk\!\cdot\!\vq)\,
\Gal_2(\vq,\vk{-}\vq)\,\Gal_2(\vk,\vq)\,\PL(q)\,,
\end{aligned}
\end{equation}
where
\begin{equation*}
E_3(\vq_1,\vq_2)=\frac12(\vq_1\!\cdot\!\vq_2)
(\vk\!\cdot\!\vq_2/q_2^2+\vk\!\cdot\!\vq_1/q_1^2)\,.
\end{equation*}
The other three new integrals of~\cite{Ivanov:2026zos} reduce to these
four and to $k^2\mathcal{X}_4,\ldots,k^2\mathcal{X}_8$.
We find that
the two-loop counterterms  
reduce to the above real-space 
two-loop templates plus templates 
reducible to $k^2$ times the one-loop RSD templates, \eqref{eq:newints} and \eqref{eq:trivialshapes}.
This is a basis of $16$ functions of $k$, which includes the templates of
Section~\ref{sec:minimal}. We introduce
\begin{equation*}
\widetilde{\mathcal{X}}_j=k^2\mathcal{X}_j\quad\text{for }j\leq9\,,\qquad
\widetilde{\mathcal{X}}_j=\mathcal{X}_j\quad\text{for }j\geq10\,.
\end{equation*}
We are now ready to assemble the model.
Collecting the three diagrams, we find
\begin{equation}\label{eq:fitmodel}
\begin{aligned}
P^{\rm ctr}_{s,\,2\text{-loop}}(k,\mu)={}&
\frac{Z^{\rm ctr}_1(\vk)}{Z_1(\vk)}\,P^{\rm SPT}_{13,s}(k,\mu)
\;+\;Z_1(\vk)\sum_{c=0}^{3}\mu^{2c}
\Big[\mathcal{G}^{\scriptscriptstyle(1)}_c\widetilde{\mathcal{X}}_1
+\mathcal{G}^{\scriptscriptstyle(2)}_c\widetilde{\mathcal{X}}_2
+\mathcal{G}^{\scriptscriptstyle(13)}_c\widetilde{\mathcal{X}}_{13}\Big]\\
&+\sum_{j=3}^{12}\sum_{m,c}\mathcal{H}^{\scriptscriptstyle(j)}_{m,c}\,
m\,\mu^{2c}\,\widetilde{\mathcal{X}}_j
\;+\;\theta_{\rm DM}\,\Sigma_{\rm DM}(k,\mu)\,,
\end{aligned}
\end{equation}
which holds modulo the trivial operators. The coefficients $\mathcal{G}$ are
given in \eqref{eq:Gamps}--\eqref{eq:ABdef}, and the coefficients
$\mathcal{H}$ are given in \eqref{eq:p24closed} (fully listed in Section~6 of the Supplemental Material). Both are evaluated at the locked value
$\alpha_9=\tfrac4{99}f\theta_{\rm DM}$ of \eqref{eq:alpha9DM}. The shape
$\Sigma_{\rm DM}$ is given below in \eqref{eq:SigmaDM}. Let us describe the different terms above.
The first term contains
\begin{equation*}
P^{\rm SPT}_{13,s}=6Z_1\PL\int_{\vq}Z_3\PL{}=2P_{13}\,,\qquad
Z^{\rm ctr}_1=k^2(\alpha_1+\alpha_2\mu^2+\alpha_3\mu^4)\,.
\end{equation*}
Its only amplitudes are $\alpha_1$, $\alpha_2$ and $\alpha_3$ of
$Z^{\rm ctr}_1$, and the shape 
can be expressed through the usual 
$P^{\rm SPT}_{13,s}$ template. Indeed, up to terms proportional to $k^2\sigma^2_{-2}\PL(k)$,
which become $M_4$ after multiplication by $Z^{\rm ctr}_1$, we have
\begin{equation}\label{eq:R13}
\frac{P^{\rm SPT}_{13,s}(k,\mu)}{Z_1(\vk)}
=\big(b_1+f\mu^2\big)\big(1+2f\mu^2\big)\,\mathcal{X}_1
+\Big[\gamma_2-\tfrac76\gamma_{21}+\tfrac29f\mu^2\big(1-b_1\big)
+\tfrac14f^2\mu^2+\tfrac1{36}f^2\mu^4\Big]\mathcal{X}_2\,.
\end{equation}
The second term is $P^{\rm ctr}_{15}$ of the free operators and of
the non-local velocity kernel, whose amplitude $\alpha_9$ is locked. It carries
$Z_1(\vk)$ outside the loop. It has twelve amplitudes,
\begin{align}\label{eq:Gamps}
\mathcal{G}^{\scriptscriptstyle(1)}_{0}&=\alpha_{1}\,,\qquad
\mathcal{G}^{\scriptscriptstyle(1)}_{1}=\alpha_{2}+2f\alpha_{1}\,,\qquad
\mathcal{G}^{\scriptscriptstyle(1)}_{2}=\alpha_{3}+2f\alpha_{2}
-\tfrac{14}{3}f\alpha_{9}\,,\qquad
\mathcal{G}^{\scriptscriptstyle(1)}_{3}=2f\alpha_{3}\,,\notag\\
\mathcal{G}^{\scriptscriptstyle(2)}_{0}&=\alpha_{5}+A_0\,,\notag\\
\mathcal{G}^{\scriptscriptstyle(2)}_{1}&=\tfrac{5}{6}\alpha_{8}
+\tfrac{5}{3}\alpha_{9}-\tfrac{5}{12}\alpha_{10}+\tfrac{5}{3}\alpha_{13}
-\tfrac{11}{9}f\alpha_{1}+\tfrac{1}{4}f\alpha_{2}
-\tfrac{7}{12}f\alpha_{9}+A_1\,,\notag\\
\mathcal{G}^{\scriptscriptstyle(2)}_{2}&=\tfrac{5}{4}\alpha_{10}
+\tfrac{5}{3}\alpha_{12}-\tfrac{2}{9}\alpha_{14}
-\tfrac{35}{36}f\alpha_{2}+\tfrac{1}{12}f\alpha_{3}
+\tfrac{119}{108}f\alpha_{9}-\tfrac{1}{6}f\alpha_{14}+A_2\,,\qquad
\mathcal{G}^{\scriptscriptstyle(2)}_{3}=\tfrac{19}{36}f\alpha_{3}
+\tfrac{1}{2}f\alpha_{14}\,,\\
\mathcal{G}^{\scriptscriptstyle(13)}_{0}&=\tfrac{6}{7}\alpha_{7}
+B_0\,,\notag\\
\mathcal{G}^{\scriptscriptstyle(13)}_{1}&=-\tfrac{10}{7}\alpha_{8}
-\tfrac{10}{7}\alpha_{9}+\tfrac{5}{7}\alpha_{10}+\tfrac{5}{7}\alpha_{12}
+\tfrac{12}{7}f\alpha_{1}-\tfrac{3}{7}f\alpha_{2}
+\tfrac{1}{2}f\alpha_{9}+B_1\,,\notag\\
\mathcal{G}^{\scriptscriptstyle(13)}_{2}&=-\tfrac{15}{7}\alpha_{10}
-\tfrac{15}{7}\alpha_{12}+\tfrac{9}{7}f\alpha_{2}+\tfrac{3}{7}f\alpha_{3}
-\tfrac{3}{2}f\alpha_{9}+\tfrac{3}{7}f\alpha_{14}+B_2\,,\qquad
\mathcal{G}^{\scriptscriptstyle(13)}_{3}=-\tfrac{5}{7}f\alpha_{3}
-\tfrac{5}{7}f\alpha_{14}\,,\notag
\end{align}
in which the level-three operators enter only through
\begin{equation}\label{eq:ABdef}
\begin{aligned}
A_0&=\tfrac76\beta_{3,9}\,,&
A_1&=f\Big(\tfrac13w_2+\tfrac5{36}q_1\Big)
+f^2\Big(\tfrac1{12}n_1-\tfrac16n_3\Big)\,,&
A_2&=f^2\Big(-\tfrac14n_1-\tfrac13n_2+\tfrac5{72}p_3\Big)\,,\\
B_0&=\beta_{3,10}\,,&
B_1&=-\tfrac47f\,w_2-\tfrac{f^2}{7}\big(n_1+n_2\big)\,,&
B_2&=\tfrac{3f^2}{7}\big(n_1+n_2\big)\,.
\end{aligned}
\end{equation}
Of the $28$ level-three coefficients, only the eight of \eqref{eq:ABdef} enter the two-loop power spectrum, through the six combinations $A_i$ and $B_i$.
The template $\Theta_{3,13}$ shifts $A_0$ and $B_0$ by 
\eqref{eq:ABshift} below. Recall that $w_2$
is the coefficient of the operator $s_{ik}\d_k\delta$, while $q_1$ stems from
$\nabla^2\vPsi^{(3)}_i$.

The third term of \eqref{eq:fitmodel} is $P^{\rm ctr}_{24}$. It has no
level-three content, so its amplitudes depend on $\alpha_{1\ldots14}$
alone. There are $102$ of them, over the ten $P_{22}$-type functions,
the bias monomials $m\in\{1,b_1,b_2,\gamma_2\}$ and $\mu^{2c}$ with
$c\leq5$. They are listed in Section~6 of
the Supplemental Material and are machine-readable in
\ancfile{p24\_block.m}. Equivalently, the third term is a sum of
fourteen $P_{22}$-type integrals with the kernels of
Table~\ref{tab:fitbasis} (with $\alpha_9=\frac4{99}f\theta_{\rm DM}$),
\begin{equation}\label{eq:p24closed}
\sum_{j,m,c}\mathcal{H}^{\scriptscriptstyle(j)}_{m,c}\,m\,\mu^{2c}
\widetilde{\mathcal{X}}_j
=4\sum_{i=1}^{14}\alpha_i\!\int_{\vq}\!Z_2(\vq,\vk{-}\vq)\,
Z^{{\rm ctr},i}_2(\vq,\vk{-}\vq)\,\PL(q)\PL(|\vk{-}\vq|)\,.
\end{equation}

Let us now turn to the last term of
\eqref{eq:fitmodel}, which captures the $P_{13}$-like terms generated by the stress sector of
Section~\ref{sec:minimal}.
As indicated in this equation, the non-trivial contributions are produced only by the non-local
velocity kernels, all of which  have amplitudes fixed by $\theta_{\rm DM}$. 
In general, the cubic trispectrum stress-tensor counterterm contributes to $P^{\rm ctr}_{15}$ as
\begin{equation*}
S_T=6Z_1(\vk)\PL(k)\int_{\vq}\Theta_T(\vk,\vq,-\vq)\PL(q)
\end{equation*}
with the resulting kernels listed in Table~\ref{tab:ST}. Modulo the trivial structures and the
shapes of the free operators, the seven kernels span two new directions:
\begin{equation}\label{eq:STdec}
\begin{aligned}
S\big[\Theta^{(v)}_{\delta,1}\big]&\equiv\Sigma_v\,,&
S\big[\Theta^{(v)}_{\delta,2}\big]&\equiv\tfrac{128}{77}S[q_1]\,,&
S\big[\Theta^{(v)}_{\delta^2,1}\big]&\equiv0\,,\\
S\big[\Theta^{(v)}_{\delta r^2,1}\big]&\equiv0\,,&
S\big[\Theta^{(v)}_{r,1}\big]&\equiv2\Sigma_v+\tfrac{129589}{30030}S[q_1]
-\tfrac{941}{936}S[w_2]\,,&
S\big[\Theta^{(b_1)}_{\delta,1}\big]&\equiv\Sigma_{b_1}\,,\\
S\big[\Theta_{3,13}\big]&\equiv\tfrac1{99}\big(S[\beta_{3,10}]-S[\beta_{3,9}]\big)\,,
\end{aligned}
\end{equation}
where $S[X]$ is the shape of the free operator $X$. Recall from \eqref{eq:varthetarel} that the weights of the
templates obey $\vartheta_{\Theta^{(b_1)}_{\delta,1}}=b_1\,\theta_{\rm DM}$ and 
$\theta_{\rm DM}\equiv\vartheta_{\Theta^{(v)}_{\delta,1}}
+2\,\vartheta_{\Theta^{(v)}_{r,1}}$.
With these weights we find
\begin{equation}\label{eq:SigmaDM}
\sum_T\vartheta_TS_T=\theta_{\rm DM}\,\Sigma_{\rm DM}
+(\text{shifts of }A_0,A_1,B_0,B_1)\,,\qquad
\Sigma_{\rm DM}=\Sigma_v+b_1\,\Sigma_{b_1}\,.
\end{equation}
The relevant shifts of $A_1,B_1$ and $A_0,B_0$ are
\begin{equation}\label{eq:ABshift}
\begin{aligned}
\Delta A_0&=-\tfrac7{594}\,\vartheta_{3,13}\,,&
\Delta B_0&=\tfrac1{99}\,\vartheta_{3,13}\,,\\
\Delta A_1&=f\Big(\tfrac13\Delta w_2+\tfrac5{36}\Delta q_1\Big)\,,&
\Delta q_1&=\tfrac{128}{77}\,\vartheta_{\Theta^{(v)}_{\delta,2}}
+\tfrac{129589}{30030}\,\vartheta_{\Theta^{(v)}_{r,1}}\,,\\
\Delta B_1&=-\tfrac47f\,\Delta w_2\,,&
\Delta w_2&=-\tfrac{941}{936}\,\vartheta_{\Theta^{(v)}_{r,1}}\,.
\end{aligned}
\end{equation}
Without the trispectrum one cannot probe 
the associated DM parameters.
The shapes $\Sigma_v$ and $\Sigma_{b_1}$ come from kernels
$\Theta^{(v)}_{\delta,1}$ and $\Theta^{(b_1)}_{\delta,1}$ of
Table~\ref{tab:ST}:
\begin{equation*}
\Sigma_v=(b_1+f\mu^2)f\mu^2S_v\,,\qquad
\Sigma_{b_1}=(b_1+f\mu^2)[S_{b,0}+f\mu^2S_{b,1}]\,,
\end{equation*}
where $S_v$ stands for the bracket in the entry for $\Theta^{(v)}_{\delta,1}$, and
$S_{b,0}$ and $S_{b,1}$ are the two brackets in the entry for
$\Theta^{(b_1)}_{\delta,1}$. It
follows that
\begin{equation}\label{eq:SigmaDMexp}
\Sigma_{\rm DM}=b_1^2\,S_{b,0}+f\mu^2\,b_1\big[S_v+S_{b,0}+b_1S_{b,1}\big]
+f^2\mu^4\big[S_v+b_1S_{b,1}\big]\,.
\end{equation}
The $\mu^0$ term $b_1^2S_{b,0}$ is the real-space limit,
which is the advected template
of~\cite{Ivanov:2026zos} in this normalization.
$\theta_{\rm DM}$ is the only number
shared by every tracer and by $P_{mm}$. It is the combination
\eqref{eq:thetaDMdef} that fixes the non-local velocity counterterm.

The amplitude $\theta_{\rm DM}$ also fixes $\alpha_9$ in $\mathcal{G}$
and $\mathcal{H}$. Since $Z^{{\rm ctr},9}_2$ is a quadratic kernel,
$\theta_{\rm DM}$ therefore also enters $P^{\rm ctr}_{24}$, through the
$\alpha_9$ column of $\mathcal{H}$ (Section~6 of the Supplemental Material).
Its total contribution lies outside the span of the shapes of the
thirteen free $\alpha_i$ and of the $A_a,B_a$.
These amplitudes assume $c_{O,\alpha}\propto D^2$. For a general time dependence of the stress the
amplitudes of the shapes $\Sigma_v$, $\Sigma_{b_1}$ and $S[Z^{{\rm ctr},9}]$ depend on two parameters of the matter,
$I_\psi$ and $I_u$, \eqref{eq:Pgen}. The two-loop power spectrum then acquires one extra parameter, since $\alpha_9$ is
no longer fixed by $\theta_{\rm DM}$. The amplitude of $\Sigma_{b_1}$ remains $b_1I_\psi$, because the density part of
the $b_1$ template is the advection of the tracer by the counterterm displacement (Appendix~\ref{app:timedep}).

\begin{table}[htb]
\caption{The two-loop $P^{\rm ctr}_{15}$ shapes of the seven templates $\Theta_T$,
$S_T/\vartheta_T$, projected exactly on the functions of \eqref{eq:Xlist}
and on the trivial shapes $M_2$, $M_4$.}
\label{tab:ST}
\begin{ruledtabular}
\begin{tabular}{lp{14cm}}
$T$ & $S_T/\vartheta_T$\\
\hline
$\Theta^{(v)}_{\delta,1}$ & $(b_1+f\mu^2)\,f\mu^2\big[-\tfrac{14}{297}k^2\mathcal{X}_1-\tfrac{64543}{243243}k^2\mathcal{X}_2+\tfrac{40}{1287}\mathcal{X}_{13}-\tfrac{777928}{135135}M_2-\tfrac{14}{891}M_4\big]$\\
$\Theta^{(v)}_{\delta,2}$ & $(b_1+f\mu^2)\,f\mu^2\big[\tfrac{160}{693}k^2\mathcal{X}_2+\tfrac{87968}{15015}M_2\big]$\\
$\Theta^{(v)}_{\delta^2,1}$ & $(b_1+f\mu^2)\,f\mu^2\big[\tfrac{58528}{9009}M_2\big]$\\
$\Theta^{(v)}_{\delta r^2,1}$ & $(b_1+f\mu^2)\,f\mu^2\big[-\tfrac{10}{13}M_2\big]$\\
$\Theta^{(v)}_{r,1}$ & $(b_1+f\mu^2)\,f\mu^2\big[-\tfrac{28}{297}k^2\mathcal{X}_1-\tfrac{129625}{486486}k^2\mathcal{X}_2+\tfrac{11471}{18018}\mathcal{X}_{13}-\tfrac{755836}{135135}M_2-\tfrac{28}{891}M_4\big]$\\
$\Theta^{(b_1)}_{\delta,1}$ & $(b_1+f\mu^2)\Big\{\big[-\tfrac{14}{297}k^2\mathcal{X}_1-\tfrac{9487}{243243}k^2\mathcal{X}_2+\tfrac{8}{1287}\mathcal{X}_{13}-\tfrac{18952}{19305}M_2-\tfrac{14}{891}M_4\big]$\\
& $\qquad+f\mu^2\big[-\tfrac{56}{297}k^2\mathcal{X}_1+\tfrac{182}{2673}k^2\mathcal{X}_2-\tfrac{8}{99}\mathcal{X}_{13}+\tfrac{33136}{10395}M_2-\tfrac{56}{891}M_4\big]\Big\}$\\
$\Theta_{3,13}$ & $(b_1+f\mu^2)\big[-\tfrac{7}{594}k^2\mathcal{X}_2+\tfrac{1}{99}\mathcal{X}_{13}-\tfrac{172519}{743985}M_2\big]$\\
\end{tabular}
\end{ruledtabular}
\end{table}

We can now list the counterterms of the power-spectrum only fit.
The free amplitudes are
\begin{equation}\label{eq:theta}
 \vec\theta_P=\big(\alpha_1,\ldots,\alpha_8,\alpha_{10},\ldots,
\alpha_{14};\,A_0,A_1,A_2,\,B_0,B_1,B_2;\ \theta_{\rm DM}\big)\,.
\end{equation}
Their divergent parts are listed in Section~5 of the Supplemental Material, which assembles them
from the conditions of Appendix~\ref{app:rc}. They cancel the single-hard UV limits of the two-loop
galaxy power spectrum, and the double-hard regions are renormalized as described in
Section~\ref{sec:dhtracer}. In total, the two-loop counterterm of a tracer carries 19 tracer
amplitudes and one dark-matter amplitude.

Finally, we take the limit $f=0$. In
this limit our model reduces to the real-space two-loop counterterm
of~\cite{Ivanov:2026zos}. 
At $f=0$ the tracer has seven amplitudes of its own and one shared
with matter, and dark matter alone has six. For the matter, we compare the $f^0$ slots of
\eqref{eq:fitmodel} with the real-space counterterm \eqref{eq:I26model}
of that analysis. This fixes its six amplitudes in terms of the stress
coefficients, as given in \eqref{eq:I26map} of Appendix~\ref{app:I26}, which multiply the 
seven non-vanishing one-loop 
templates. One parameter
$e_3^{\rm I26}=\frac{4}{33}\theta_{\rm DM}$
appears in front of both $\mathcal{J}_{F_2}^{E_3}$ and $k^2P_{13}$ templates.

\section{Stochastic Counterterms: Power Spectrum and Bispectrum}
\label{sec:stoch}

\noindent In this section
we introduce the stochastic noise
operators needed for the renormalization
of the two-loop power spectrum, one-loop bispectrum, and one-loop trispectrum. 
At this order many low-order degeneracies of the well-known one-loop power spectrum
and one-loop bispectrum are broken, which is why we start by 
re-deriving the stochastic 
counterterms of the power
spectrum and of the bispectrum in full generality, with attention
to all low-order degeneracies between the operators. 

Section~\ref{sec:det} built the
deterministic counterterms by renormalizing the composite operators of
the redshift-space map. 
The stochastic sector 
appears in the same construction,
as noise operators in addition to the deterministic counterterms. 
In addition, at the order we work at
we need to include the stochastic 
operators induced by the dark-matter
stress-energy tensor.

We proceed in five steps. First, we write the noise sector of the tracer map. 
Second, we describe the stochastic stress of, the matter and show how it provides new 
noise operators not present in the  stochastic sector of the tracer. 
Third, we
derive the stochastic power spectrum. 
Then, we derive the pure-noise
and the mixed bispectrum, paying particular attention to 
the dark matter stress, and discussing how it enters each of these
statistics explicitly. 
Finally, we add the mixed loops. 
This section is rather technical, and thus
here we limit ourselves to the executive 
summary of the key conceptual points and main results. 
The detailed derivations, the generators of the mixed
bispectrum and their identities and degeneracies are given in Section~8 of the Supplemental Material. 
Extension to the trispectrum is presented in Section~\ref{sec:mixed}.

\subsection{Noise Sector}
\label{sec:noiseops}

\noindent The collapse of the small-scale structure 
generates a part of $\dg$ that is
uncorrelated with the initial conditions. 
This leads to the introduction of the 
stochastic fields, which have to be 
treated as additional degrees of freedom 
in the EFT. 
Since they are generated on
small scales, their correlators are analytic in the momenta for $k\ll\knl$.  
In redshift space the renormalization of the
contact operators
$[u_z^{\,m}(1+\dg)]$ generates additional noise
structures. In this subsection we build these noise terms and parameterize their
correlators that
enter the power spectrum and the bispectrum.

At the lowest level, the stochastic noise
can be incorporated by introducing stochastic
components of the density and velocity fields,
\begin{equation*}
\dg\to\dg+\epsilon\,,\qquad u_i\to u_i+\epsilon_i\,.
\end{equation*}
In the EFT the noise can be 
considered part of the operator expansion needed for renormalization. 
In general, a contact operator with $p$ velocities, $O_{u^p}^{i_1...i_p}$ of \eqref{eq:renops},
is renormalized by a \emph{noise operator} $Q_p^{i_1\ldots i_p}$. For $Q_0$ and $Q_1$ these are the above stochastic density and
velocity. The Galilean structure of the composite operators in the RSD map then fixes how the
noise operators are dressed,
\begin{equation}\label{eq:stochmap}
\delta^{\rm stoch}_s(\vk)=\sum_{p\geq0}\frac{(-ifk_z)^p}{p!}\,
\hz_{i_1}\!\cdots\hz_{i_p}
\Big[\,Q_p^{i_1\ldots i_p}\,e^{-ifk_zu_z}\,\Big]_{\vk}\,,
\qquad
Q_0=\epsilon+\ldots\,,\ \ Q_1^i=\epsilon_i+\ldots\,,\ \
Q_2^{ij}=\epsilon_{ij}+\ldots\,.
\end{equation}
The noise operator replaces the factor $u_z^p$ while the exponential above
dresses it with velocity legs.
To construct the noise operators beyond the lowest order we begin with
their displacement structure. 
Fundamentally, we expect all relevant fields
to have a Lagrangian origin, \textit{i.e.}\ to be 
present as weights of the galaxy density
fields on the initial time slice. 
The displacement enters only through the position of the fluid element
that carries these noise operators to their Eulerian positions,
\begin{equation*}
Q_p(\vx)=Q_{p,L}\big(\vq(\vx)\big)\,,\qquad \vx=\vq+\vPsi(\vq)\,,
\end{equation*}
where $\vPsi$ is the full displacement. By the equivalence principle a
uniform gravitational field moves the noise operators and the matter
together, so this transport has unit coefficient and a bare displacement
cannot appear in the expansion. In addition to these Lagrangian 
shifts, each $Q_p$ should be the most general rank-$p$ noise tensor built
from the noise fields. 
Symmetries of the EFT allow for coupling between 
stochastic and deterministic fields, which give rise to the mixed contributions.
Locality and rotational symmetry
dictate that these couple to 
the deterministic density field through the tidal tensor $t_{ij}=\d_i\d_j\nabla^{-2}\delta$,
so that at first order in $\delta$ the noise operators are
\begin{align}\label{eq:noiseops}
Q_0&=\epsilon+\d_k\epsilon\,\frac{\d_k\delta}{\nabla^2}
+\mathcal{A}_{ij}t_{ij}
+\mathcal{A}'_{ijk}\,\d_kt_{ij}
+\mathcal{A}''_{ijkl}\,\d_i\d_jt_{kl}\,,\notag\\
Q_1^i&=\epsilon_i+\d_k\epsilon_i\,\frac{\d_k\delta}{\nabla^2}
+\mathcal{C}_{ijk}t_{jk}
+\mathcal{C}'_{ijkl}\,\d_jt_{kl}
+\frac{\d_i\d_j\d_k}{\nabla^2}\big(\mathcal{B}_{jk,lm}\,t_{lm}\big)\,,\\
Q_2^{ij}&=\epsilon_{ij}+\d_k\epsilon_{ij}\,\frac{\d_k\delta}{\nabla^2}
+\mathcal{D}_{ijkl}\,t_{kl}\,,\notag
\end{align}
where $\mathcal{A},\mathcal{B},\mathcal{C},\mathcal{D}$ are
independent noise tensors. In each noise operator above, the second term is the
Lagrangian flow. The remaining terms are the
bilinear operators, of order $\delta\epsilon$, with up to two derivatives. 
We stop at two derivatives here due to the power-counting rules. The operators \eqref{eq:noiseops} agree with the
non-local-in-time bias expansion~\cite{Senatore:2014eva,Mirbabayi:2014zca,Desjacques:2016bnm} in perturbation theory. 
In this expansion a
noise tensor couples to the deterministic tidal fields
and their gradients along the trajectory of the fluid element. 
Each part of these fields that grows as a given power of $D$ then multiplies its own effective noise tensor. At
first order in $\delta$ all these fields grow as $D$, so that the noise tensors of \eqref{eq:noiseops} are the
effective tensors of the linear fields.

In what follows we keep each noise tensor general. The tensor
$\mathcal{A}_{ij}$, for example, can be decomposed into its trace and
its trace-free part,
\begin{equation*}
\mathcal{A}_{ij}=\epsilon'\,\delta_{ij}+\mathcal{A}^{\rm TF}_{ij}\,,
\qquad \epsilon'=\tfrac13\,\mathcal{A}_{ii}\,,
\end{equation*}
where TF denotes the trace-free part. The trace collapses $t_{ij}$ into the
density, since $t_{ii}=\delta$, so that
\begin{equation*}
\mathcal{A}_{ij}t_{ij}=\epsilon'\,\delta+\mathcal{A}^{\rm TF}_{ij}t_{ij}\,.
\end{equation*}
This is the form used in~\cite{Bakx:2025pop}.
In what follows, however, we treat $\mathcal{A}_{ij}$ and the other noise
tensors in full generality. 
Their trace parts are accounted for by
the corresponding noise correlators, so that a separate noise operator $\epsilon'\delta$ is not
needed.

The non-local term containing $\mathcal{B}_{jk,lm}$ in \eqref{eq:noiseops} is the
one structure that is not a plain local product. It has the same origin as the non-local velocity counterterm of
Section~\ref{sec:detops}. This non-local 
term stems
from the mixed operators in the dark matter stress tensor, whose stochastic sector will be discussed 
in Section~\ref{sec:mixedstress}. 
No other noise operator of the tracer can produce this non-local structure,
which first appears in the kernel $Z^{{\rm st},12}_2$ of \eqref{eq:stochker4}. For bookkeeping reasons, we include this term
in the tracer's sector.

Next, we specify the statistics of
the noise. Since the noise fields 
are generated on short
scales, their correlators should be analytic in the momenta in the low-$k$ limit. Rotational
invariance makes each of them an isotropic tensor. The noise correlator can only be built from products of Kronecker deltas and momenta, expanded in
powers of $k$ through the order that the calculation requires. The
velocity noise, for example, has
\be 
\langle\epsilon_i\,\epsilon_j\rangle'=\delta_{ij}\big(A_0+A_2k^2\big)
+k_ik_jA'_0\,,
\ee
and the two-point correlator of the density noise is an even power series
in $k$,  
\be\label{eq:noiseseries}
\langle\epsilon\,\epsilon\rangle'=N(k^2)=N_0+N_2k^2+N_4k^4\,.
\ee  
It is straightforward to generalize these to
other noise fields. 
We list 
the correlators needed 
for the power spectrum and
the bispectrum, the statistics they enter,
and the amplitudes of the corresponding $P_s$ and $B_s$ templates in
Table~\ref{tab:PBcorr}. 
It also includes the correlators of the stochastic stress $\tau_\epsilon$ of
Section~\ref{sec:stress}.

\begingroup
\footnotesize
\renewcommand{\arraystretch}{1.22}
\setlength{\LTpre}{8pt plus 2pt minus 6pt}
\begin{longtable}{@{}l@{\hspace{0.7em}}l@{\hspace{0.7em}}l@{\hspace{0.7em}}>{\raggedright\arraybackslash}p{6.2cm}@{}}
\caption{The noise correlators of the power spectrum and the bispectrum. 
Every term is symmetrized with unit weight over the indices of each
block (a group of indices contracted with the same vector) and over
identical fields. Parentheses denote this average, for example
$\delta_{i(k}\delta_{l)j}=\tfrac12(\delta_{ik}\delta_{lj}+\delta_{il}\delta_{kj})$. 
In a two-point correlator $\vk$ is the momentum of the first
field. In a three-point correlator the fields carry $\vk_1,\vk_2,\vk_3$
in the order written. 
The third column lists the statistics that the correlator
enters through the orders of this paper. The fourth column lists, for each constant, the amplitudes of the
final kernels that it enters: the $P_s$ amplitudes of
\eqref{eq:Pstochfit}, through \eqref{eq:Pstochdict},
\eqref{eq:Pstochdict4} and \eqref{eq:a46}, the
$B_{\epsilon\epsilon\epsilon}$ amplitudes of \eqref{eq:Beeefull},
through \eqref{eq:Beeedict}, and the $B_{\rm mixed}$ amplitudes of
\eqref{eq:stochamps} and \eqref{eq:stochampstau}. For a constant of
the dark matter stress, we list the amplitudes of all its channels. A dash
marks a constant that does not enter $P_s$ or $B_s$ at this order. The tensor $\mathcal{A}^{[3]cd}$ is the
effective noise tensor of the part of the tide that grows as $D^3$, and its constant $c^{(2)}_{\tau A^{[3]}}$ sets the
amplitude $a_{\rm nest}=c^{(2)}_{\tau A^{[3]}}/960$ of \eqref{eq:Pnest} (Section~\ref{sec:mixedP}). For
dark matter, $\epsilon_{ij}$ is the kinetic stress
$\tau^{\rm kin}_\epsilon$. Table~\ref{tab:noisecorr} repeats these
correlators with the amplitudes of the trispectrum.}
\label{tab:PBcorr}\\
\hline
correlator & terms & enters & amplitudes\\
\hline
\endfirsthead
\multicolumn{4}{@{}l}{\emph{Table~\ref{tab:PBcorr}, continued.}}\\
\hline
correlator & terms & enters & amplitudes\\
\hline
\endhead
\endfoot
\hline
\endlastfoot
\multicolumn{4}{@{}l}{\emph{Two-point, linear noise}}\\
$\langle\epsilon\,\epsilon\rangle'$ & $N_0+N_2k^2+N_4k^4$ & $P_s$, $B_{\rm mixed}$ & $\tilde N_0$, $\tilde n_{1,2}$; $\bar a_0$, $\tilde n_{3\ldots6}$; $\bar a_{40}$\\
$\langle\epsilon\,\epsilon_i\rangle'$ & $ik_i\big(M_0+M_2k^2\big)$ & $P_s$, $B_{\rm mixed}$ & $\bar a_2$, $\tilde n_{7,8,9}$; $\bar a_{42}$\\
$\langle\epsilon_i\,\epsilon_j\rangle'$ & $\delta_{ij}\big(A_0+A_2k^2\big)+k_ik_jA'_0$ & $P_s$, $B_{\rm mixed}$ & $\bar a_2$, $\tilde n_{7,8,10,11}$; $\bar a_{42}$; $\bar a_{44}$\\
$\langle\epsilon\,\epsilon_{ij}\rangle'$ & $\delta_{ij}\big(C_0+C_2k^2\big)+k_ik_jC'_0$ & $P_s$, $B_{\rm mixed}$ & $\bar a_2$, $\tilde n_{7,10}$; $\bar a_{42}$; $\bar a_{44}$\\
$\langle\epsilon_i\,\epsilon_{jk}\rangle'$ & $i\big[k_i\delta_{jk}D_0+k_{(j}\delta_{k)i}D'_0+k_ik_jk_kD''_0\big]$ & $P_s$ & $\bar a_{44}$; $\bar a_{44}$; ---\\
$\langle\epsilon_{ij}\,\epsilon_{kl}\rangle'$ & $\delta_{ij}\delta_{kl}E_0+\delta_{i(k}\delta_{l)j}E'_0$ & $P_s$ & $\bar a_{44}$; $\bar a_{44}$\\[2pt]
\multicolumn{4}{@{}l}{\emph{Two-point, stochastic stress}}\\
$\langle\tau^{ab}_\epsilon\,\epsilon\rangle'$ & $\big(c_{\tau\epsilon}+c'_{\tau\epsilon}k^2\big)\delta^{ab}+c''_{\tau\epsilon}k^ak^b$ & $P_s$, $B_{\rm mixed}$ & $\bar a_0$, $\bar a_2$, $P^{\rm mixed}_s$, $\tilde n_{3,5\ldots8,12}$; $\bar a_{40}$, $\bar a_{42}$; $\bar a_{40}$, $\bar a_{42}$\\
$\langle\tau^{ab}_\epsilon\,\epsilon_i\rangle'$ & $i\big[c^{(1)}_{\tau\epsilon_u}k_i\delta^{ab}+c^{(2)}_{\tau\epsilon_u}k^{(a}\delta^{b)}_i\big]$ & $P_s$ & $\bar a_{42}$, $\bar a_{44}$; $\bar a_{42}$, $\bar a_{44}$\\
$\langle\tau^{ab}_\epsilon\,\epsilon_{ij}\rangle'$ & $c^{(1)}_{\tau\epsilon_2}\delta^{ab}\delta_{ij}+c^{(2)}_{\tau\epsilon_2}\delta^{(a}_i\delta^{b)}_j$ & $P_s$ & $\bar a_{42}$, $\bar a_{44}$; $\bar a_{44}$, $\bar a_{46}$\\
$\langle\tau^{ab}_\epsilon\,\tau^{cd}_\epsilon\rangle'$ & $c^{(1)}_{\tau\tau}\delta^{ab}\delta^{cd}+c^{(2)}_{\tau\tau}\delta^{a(c}\delta^{d)b}$ & $P_s$ & $\bar a_{40}$, $\bar a_{42}$, $\bar a_{44}$; $\bar a_{40}$, $\bar a_{42}$, $\bar a_{44}$\\[2pt]
\multicolumn{4}{@{}l}{\emph{Three-point, linear noise and stress}}\\
$\langle\epsilon\,\epsilon\,\epsilon\rangle'$ & $A_{\rm shot}+N^{(3)}_2\sum_ik_i^2$ & $B_{\epsilon\epsilon\epsilon}$ & $A_{\rm shot}$; $a_1$\\
$\langle\epsilon\,\epsilon\,\epsilon_i\rangle'$ & $-ik_{3i}\,m_0$ & $B_{\epsilon\epsilon\epsilon}$ & $a_6$\\
$\langle\epsilon\,\epsilon\,\epsilon_{ij}\rangle'$ & $\delta_{ij}\,c^{(3)}_0$ & $B_{\epsilon\epsilon\epsilon}$ & $a_6$\\
$\langle\epsilon\,\epsilon_i\,\epsilon_j\rangle'$ & $\delta_{ij}\,\alpha_0$ & $B_{\epsilon\epsilon\epsilon}$ & $a_6$\\
$\langle\tau^{ab}_\epsilon\,\epsilon\,\epsilon\rangle'$ & $c_{\tau\epsilon\epsilon}\,\delta^{ab}$ & $B_{\epsilon\epsilon\epsilon}$ & $a_1$, $a_6$\\[2pt]
\multicolumn{4}{@{}l}{\emph{Linear noise and stress against a noise operator}}\\
$\langle\epsilon\,\mathcal{A}_{ij}\rangle'$ & $\delta_{ij}a^\epsilon_0+k_ik_ja^\epsilon_1+k^2\delta_{ij}a^\epsilon_2$ & $B_{\rm mixed}$ & $\tilde n_1$; $\tilde n_5$; $\tilde n_3$\\
$\langle\epsilon_l\,\mathcal{A}_{ij}\rangle'$ & $i\big[k_l\delta_{ij}d^\epsilon_0+(k_i\delta_{lj}+k_j\delta_{li})d^\epsilon_1\big]$ & $B_{\rm mixed}$ & $\tilde n_7$; $\tilde n_{8,9}$\\
$\langle\epsilon_{kl}\,\mathcal{A}_{ij}\rangle'$ & $\delta_{kl}\delta_{ij}e^\epsilon_0+(\delta_{ki}\delta_{lj}+\delta_{kj}\delta_{li})e^\epsilon_1$ & $B_{\rm mixed}$ & $\tilde n_7$; $\tilde n_{10}$\\
$\langle\epsilon\,\mathcal{A}'_{ijk}\rangle'$ & $i(\delta_{ij}k_k+\delta_{jk}k_i+\delta_{ik}k_j)g^\epsilon_0$ & $B_{\rm mixed}$ & $\tilde n_4$\\
$\langle\epsilon_l\,\mathcal{A}'_{ijk}\rangle'$ & $(\delta_{li}\delta_{jk}+\delta_{lj}\delta_{ik}+\delta_{lk}\delta_{ij})h^\epsilon_0$ & $B_{\rm mixed}$ & $\tilde n_8$\\
$\langle\epsilon\,\mathcal{A}''_{ijkl}\rangle'$ & $(\delta_{ij}\delta_{kl}+\delta_{ik}\delta_{jl}+\delta_{il}\delta_{jk})j^\epsilon_0$ & $B_{\rm mixed}$ & $\tilde n_4$\\
$\langle\epsilon\,\mathcal{C}_{ijk}\rangle'$ & $i\big[\delta_{jk}k_i\tilde g^\epsilon_0+(\delta_{ij}k_k+\delta_{ik}k_j)\tilde g^\epsilon_1\big]$ & $B_{\rm mixed}$ & $\tilde n_{7,8}$; $\tilde n_{8,9}$\\
$\langle\epsilon_l\,\mathcal{C}_{ijk}\rangle'$ & $\delta_{li}\delta_{jk}\tilde h^\epsilon_0+(\delta_{lj}\delta_{ik}+\delta_{lk}\delta_{ij})\tilde h^\epsilon_1$ & $B_{\rm mixed}$ & $\tilde n_{7,8}$; $\tilde n_{10,11}$\\
$\langle\epsilon\,\mathcal{C}'_{ijkl}\rangle'$ & $(\delta_{ij}\delta_{kl}+\delta_{ik}\delta_{jl}+\delta_{il}\delta_{jk})\tilde j^\epsilon_0$ & $B_{\rm mixed}$ & $\tilde n_8$\\
$\langle\epsilon\,\mathcal{D}_{ijkl}\rangle'$ & $\delta_{ij}\delta_{kl}\tilde e^\epsilon_0+(\delta_{ik}\delta_{jl}+\delta_{il}\delta_{jk})\tilde e^\epsilon_1$ & $B_{\rm mixed}$ & $\tilde n_7$; $\tilde n_{10}$\\
$\langle\epsilon\,\mathcal{B}_{jk,lm}\rangle'$ & $\delta_{jk}\delta_{lm}c_{\epsilon B}+\delta_{j(l}\delta_{m)k}n^\epsilon_0$ & $B_{\rm mixed}$ & $\tilde n_7$; $\tilde n_{5,8,9,12}$\\
$\langle\tau^{ab}_\epsilon\,\mathcal{A}^{cd}\rangle'$ & $c^{(1)}_{\tau A}\delta^{ab}\delta^{cd}+c^{(2)}_{\tau A}\delta^{a(c}\delta^{d)b}$ & $P_s$, $B_{\rm mixed}$ & $\tilde n_{3,7}$; $P^{\rm mixed}_s$, $\tilde n_{5,8,9,12}$\\
$\langle\tau^{ab}_\epsilon\,\mathcal{A}^{[3]cd}\rangle'$ & $c^{(1)}_{\tau A^{[3]}}\delta^{ab}\delta^{cd}+c^{(2)}_{\tau A^{[3]}}\delta^{a(c}\delta^{d)b}$ & $P_s$ & ---; $a_{\rm nest}$\\
\end{longtable}
\endgroup

Finally, we write down the noise
fields generated by the RSD map. 
The pure stochastic 
terms (linear in the noise) are
\begin{equation}\label{eq:depslin}
\delta_\epsilon(\vk)=\epsilon-ifk_z\,\epsilon_z
-\tfrac12(fk_z)^2\,\epsilon_{zz}\,.
\end{equation}
At one order in $\delta$ we
find the bilinear field
\begin{equation}\label{eq:deps2}
\delta_{\epsilon,(2)}(\vk)=\big[Q_0\big]^{(2)}
-ifk_z\Big(\big[Q_1^z\big]^{(2)}+\big[\epsilon\,u_z\big]\Big)
-\tfrac12(fk_z)^2\Big(\big[Q_2^{zz}\big]^{(2)}
+2\big[\epsilon_z\,u_z\big]\Big)
+\tfrac i2(fk_z)^3\big[\epsilon_{zz}u_z\big]\,,
\end{equation}
where $[\,\cdot\,]^{(2)}$ is the bracket of \eqref{eq:opkernelrule} with
the noise counted as a linear field, that is, the $\mathcal{O}(\epsilon\delta)$ part of
each noise operator,
and the last three products are the dressing of the linear noise by one
velocity field. This field is responsible 
for the mixed stochastic-deterministic 
bispectrum.
The matter adds its stochastic stress as one more noise field. 
It enters the map
through the non-linear matter density and velocity fields. 
These contributions appear as 
additional noise operators 
in the EFT counterterms, whose 
coefficients are fixed by the 
stress noise amplitudes and the 
usual galaxy bias parameters. 
We discuss these contributions next.

\subsection{Stochastic Stress}
\label{sec:stress}

\noindent Next, we discuss the stochastic stress of dark matter and its 
contribution to the tracer's density. 
The stress noise is the stochastic part
$\tau^{ij}_\epsilon$ of the effective stress tensor \eqref{eq:tau}, which is the 
only fundamental noise of 
the dark matter fluid. 
We proceed in three steps. First, we derive
the response of the matter density and velocity to the stochastic stress. Second, we derive the
displacement that the stress causes, which enters the galaxy density through the tidal operators. 
Third, we write the kernels
of the stress and list
its correlators. The derivation details are given in
Section~8.1 of the Supplemental Material.

We start with the matter response to the stress tensor. We use the time $\eta=\ln D$, the 
usual velocity normalization
$\theta^{(1)}=\delta^{(1)}$, and the EdS approximation for the time dependence.
We also assume that the coefficients of the noise operators in $\tau^{ij}_\epsilon$ grow as $D^2$, the time
dependence of the UV limits that they renormalize. This is consistent with a stress sourced by two collapsed short
modes. A term of $\tau_\epsilon$ with $n-1$ deterministic legs then grows as $D^{n+1}$.
The fluid equations for the 
density and the momentum $\pi^i=(1+\delta)u^i$ read
\begin{equation}\label{eq:stresseom}
\d_\eta\delta+\d_i\pi^i=0\,,\qquad
\d_\eta\pi^i+\frac12\pi^i+\frac32\,\d_i\nabla^{-2}\delta=-\d_jS^{ij}\,,
\end{equation}
with the source
\begin{equation}\label{eq:stresssource}
S^{ij}=\frac{\pi^i\pi^j}{1+\delta}
+\frac32\Big(\d_i\phi\,\d_j\phi-\frac12\delta_{ij}\,\d_k\phi\,\d_k\phi\Big)
+\tau^{ij}_\epsilon\,,\qquad \nabla^2\phi=\delta\,.
\end{equation}
The first two terms are the perfect fluid non-linearities due to convective derivatives, and the factor $1/(\bar\rho\mathcal{H}^2)$ is absorbed into
$\tau_\epsilon$. 
We consider the linear order in the noise, where only $\tau_\epsilon$ and
its products with the deterministic fields contribute.

In full generality, let us consider a source that grows as $D^m$. The stochastic fields
it sources grow as $D^m$ as well.
The continuity equation then gives $\d_i\pi^i_\epsilon=-m\,\delta_\epsilon$, and the
divergence and the curl of the momentum equation give the density and
the transverse momentum. In Fourier space we find
\begin{equation}\label{eq:greensunified}
\delta_\epsilon=-\alpha_\delta\,K_iK_jS^{ij}\,,\qquad
\pi_{\epsilon,i}=-i\Big[\alpha_VK_jS^{ij}
+\big(\alpha_S-\alpha_V\big)\frac{K_iK_jK_kS^{jk}}{K^2}\Big]\,,
\end{equation}
with coefficients
\begin{equation*}
\alpha_\delta=\frac{2}{(m-1)(2m+3)}\,,\qquad \alpha_V=\frac2{2m+1}\,,\qquad
\alpha_S=m\,\alpha_\delta\,,
\end{equation*}
for the density, the transverse momentum and the longitudinal momentum.
These are the Green's functions of \eqref{eq:ctresponse}. At $m=n+2$ they reproduce
the deterministic counterterms, while at
$m=n$ they produce the usual SPT kernels.

We label the stochastic fields $\delta^{(n)}_\epsilon$,
$\bm u^{(n)}_\epsilon$ and $\vPsi^{(n)}_\epsilon$ if they have $n-1$ deterministic legs.
Since these coefficients grow as $D^2$, a field of order $n$ grows as
$D^{n+1}$. The stochastic sector
therefore has $m=n+1$, \textit{i.e.}\ $m=2$, 3 and 4 through third order. At
first order the source is the stress itself,
\begin{equation*}
S^{(1)}_{ij}=\tau^{ij}_\epsilon\,.
\end{equation*}
The velocity then equals the momentum, and
\eqref{eq:greensunified} at $m=2$ gives
\begin{equation}\label{eq:dmfirst}
\delta^{(1)}_\epsilon=-\tfrac27K_iK_j\tau^{ij}_\epsilon\,,\qquad
u^{(1)}_{\epsilon,i}=-i\left[\frac25K_j\tau^{ij}_\epsilon
+\frac6{35}\,\frac{K_iK_jK_k\tau^{jk}_\epsilon}{K^2}\right]\,,\qquad
\theta^{(1)}_\epsilon=2\,\delta^{(1)}_\epsilon\,,
\end{equation}
which can be contrasted with $\theta=\delta$ for the deterministic field. The stochastic
velocity has a transverse part, since the stress sources vorticity. 

At higher order the source contains the products of the stress with the
deterministic fields, and the stress transported by Lagrangian displacements
(Section~8.1 of the Supplemental Material). We write the stochastic fields as
\begin{equation*}
\delta^{(n)}_\epsilon(\vk)=\int_{\vq_n\vp_1\cdots\vp_{n-1}}(2\pi)^3
\delta_D(\vk-\vq_n-\vp_{1\cdots n-1})\,
D^{(n)}_{ab}(\vq_n;\vp_1,\ldots,\vp_{n-1})\,
\tau^{ab}_\epsilon(\vq_n)\,\dL(\vp_1)\cdots\dL(\vp_{n-1})\,,
\end{equation*}
and $u^{(n)}_{\epsilon,z}$ in the same way, with $U^{(n)}_{ab}$ kernels instead of
$D^{(n)}_{ab}$. From \eqref{eq:dmfirst}, the first-order kernel tensors are
\begin{equation*}
D^{(1)}_{ab}=-\tfrac27K_aK_b\,,\qquad
U^{(1)}_{ab}=-i\left[\frac25\hz_{(a}K_{b)}+\frac6{35}K_zK_aK_b/K^2\right]\,.
\end{equation*}
These kernels do not introduce free parameters.
These stochastic fields 
enter the density and velocity fields
in the Eulerian bias expansion and the RSD map. Indeed, for these sectors the corresponding operators like $b_1\delta$  are evaluated 
on the fully non-linear matter fields, which 
must include the stochasticity as well. 

Next, we derive the
displacement that the stress causes. In general, the displacement gives
the position $\vx=\vq+\vPsi(\vq)$ of the fluid element that starts at
$\vq$. 
It can be computed 
from the velocity through the equation of the
trajectory and from the density through mass conservation,
\be \label{eq:psi_map}
\d_\eta\vPsi(\vq)=\bm u\big(\vq+\vPsi(\vq)\big)\,,\qquad
1+\delta\big(\vq+\vPsi(\vq)\big)
=\Big[\det\big(\delta_{ij}+\d_j\Psi_i\big)\Big]^{-1}\,.
\ee
Since $\d_\eta$ acts as $m$ on a term that grows as $D^m$, the first
relation in \eqref{eq:psi_map} gives the displacement order by order,
\begin{equation*}
m\,\vPsi\big|_{D^m}=\bm u\big(\vq+\vPsi(\vq)\big)\big|_{D^m}\,,
\end{equation*}
where $|_{D^m}$ keeps the part that grows as $D^m$. The second equation in~\eqref{eq:psi_map} 
is a single scalar equation, which fixes the longitudinal part, e.g. 
$\nabla\!\cdot\!\vPsi=-\delta$ at linear order, while the transverse
part follows from the velocity field. 
For the deterministic fields $m=n$, and at first order
$\vPsi^{(1)}=\bm u^{(1)}=-\nabla\nabla^{-2}\delta$. For the stress
$m=n+1$, and at first order we find
\begin{equation}\label{eq:Psieps}
\Psi^{(1)}_{\epsilon,i}=\tfrac12\,u^{(1)}_{\epsilon,i}
=-\tfrac27\big(\d_j\tau^{ij}_\epsilon\big)^{L}
-\tfrac15\big(\d_j\tau^{ij}_\epsilon\big)^{T}\,,
\qquad \nabla\!\cdot\!\vPsi^{(1)}_\epsilon=-\delta^{(1)}_\epsilon\,,
\end{equation}
where $L$ and $T$ denote the longitudinal and transverse parts. The
transverse part is sourced by the stress tensor. At
second order the velocity is evaluated along the displacement, which
gives
\begin{equation*}
\vPsi^{(2)}_\epsilon=\tfrac13\Big[\bm u^{(2)}_\epsilon
+\big(\vPsi^{(1)}\!\cdot\!\nabla\big)\bm u^{(1)}_\epsilon
+\big(\vPsi^{(1)}_\epsilon\!\cdot\!\nabla\big)\bm u^{(1)}\Big]\,.
\end{equation*}
By the order counting above, $\vPsi^{(1)}_\epsilon$ grows as the
second-order displacement, and $\vPsi^{(2)}_\epsilon$ as the third-order
one. 
We now postulate a rule that the Lagrangian 
tidal operators of a tracer should be built
from the total renormalized 
displacement ordered by powers of $D$:
\begin{equation}\label{eq:Psitot}
\vPsi^{(1)}_{\rm tot}=\vPsi^{(1)}\,,\qquad
\vPsi^{(2)}_{\rm tot}=\vPsi^{(2)}+\vPsi^{(1)}_\epsilon\,,\qquad
\vPsi^{(3)}_{\rm tot}=\vPsi^{(3)}+\vPsi^{(2)}_\epsilon\,.
\end{equation}
This is the same rule as \eqref{eq:Psitotct} of Section~\ref{sec:detops},
but generalized to stochastic fields 
with $\vPsi_\epsilon$ in place of $\vPsi_{\rm ct}$. As in the deterministic sector, the rule assumes that $\vPsi^{(n)}_\epsilon$ grows as $D^{n+1}$, so our rule simply follows 
from the 
usual approach of building bias operators. For a different time dependence, the
 non-local-in-time bias expansion weights $\vPsi_\epsilon$ by its own growth history (Appendix~\ref{app:timedep}).

We now derive the tidal operators of a
tracer in the presence of the stress. 
A displacement appears only in the Lagrangian operators \eqref{eq:Ltidal}, so
the rule \eqref{eq:Psitot} is applied to the tidal operators in their Lagrangian
form, in three steps. First, we express the Lagrangian tidal coefficients through the
Eulerian ones by inverting \eqref{eq:LtoE}. We omit the terms that stem from $b^L_1$, which
result from the transport of the Lagrangian density. In the stochastic sector this
transport is already contained in $b_1\delta_\epsilon$, and keeping these terms would
count it twice. Second, we replace $\vPsi$ by $\vPsi_{\rm tot}$ in the Lagrangian
operators and map them to the Eulerian position $\vq+\vPsi_{\rm tot}$ with the
Jacobian, as in \eqref{eq:lagmap}. The stochastic displacement thus also advects the
deterministic operators. Third, we expand the part linear in the stress,
$\delta_{{\rm tid},\epsilon}$, in Eulerian fields. Through $n=3$ it is built from the
terms
\begin{equation}\label{eq:tidalpieces}
\begin{aligned}
P_1&=2\,\Gal^L_2\big(\vPsi^{(1)}_\epsilon,\vPsi^{(1)}\big)\,, &
P_2&=-\Psi^{(1)}_{\epsilon,j}\,\d_j\Gal_2\,, &
X&=\Gal^L_2\big(\vPsi^{(1)}_\epsilon,\vPsi^{(2)}\big)\,, &
Y&=\Gal^L_2\big(\vPsi^{(1)},\vPsi^{(2)}_\epsilon\big)\,,\\
J_1&=\delta^{(1)}_\epsilon\,\Gal_2\,, &
J_2&=\delta^{(1)}P_1\,, &
J_3&=\Gal^L_3\big(\vPsi^{(1)}_\epsilon,\vPsi^{(1)},\vPsi^{(1)}\big)\,, &&
\end{aligned}
\end{equation}
where $\Gal_2$ is the deterministic Galileon at second order. 
The terms $P_1$, $X$,
$Y$ and $J_3$ arise from the stochastic displacement inside the operators, $P_2$ and
$-\Psi^{(1)}_j\d_jP_1$ from the advection, and $J_1$ and $J_2$ from the Jacobian and
from the products with $\delta^L$. Only $P_1$ is of order $n=2$. Each term is
multiplied by the Lagrangian coefficient of its operator, written in Eulerian
coefficients through the first step, which gives
\begin{equation}\label{eq:tidaln}
\begin{aligned}
\delta_{{\rm tid},\epsilon}={}&\tilde\gamma_2\big(P_1-\Psi^{(1)}_j\d_jP_1\big)
+\gamma_2P_2+\big(8\gamma_2+\tfrac{392}9\gamma_{22}\big)X
+\big(6\gamma_2+\gamma_{31}\big)Y\\
&+\big(\gamma_2+\gamma_2^\times\big)J_1
+\big(\tilde\gamma_2+2\gamma_2^\times-\tfrac73\gamma^\times_{21}\big)J_2
+\big(6\gamma_3+5\gamma_2-\tfrac{14}3\gamma_{211}\big)J_3\,,
\end{aligned}
\end{equation}
with
\begin{equation}\label{eq:gtilde}
\tilde\gamma_2\equiv2\gamma_2-\tfrac73\,\gamma_{21}\,.
\end{equation}
The combinations $\tilde\gamma_2$, $8\gamma_2+\tfrac{392}9\gamma_{22}$ and
$6\gamma_3+5\gamma_2-\tfrac{14}3\gamma_{211}$  follow from the inverse of the Lagrangian-to-Eulerian map
\eqref{eq:LtoE}. Our rule introduces no free coefficients in the mixed stress sector.

We now assemble the stress sector of the map that contains both the stochastic 
response and the
tidal channel. 
A tracer depends on $\tau_\epsilon$ in three
ways. 
First, its bias expansion is a functional of the
total matter field $\delta+\delta_\epsilon$, 
\textit{i.e.}\ the sum of the deterministic field and its
response $\delta_\epsilon$ to the stochastic stress. 
Second, its tidal operators
act on the total displacement. 
Third, the RSD map shifts the galaxies by the
total velocity $\bm u+\bm u_\epsilon$. 
All these operators are transported by the RSD map like every noise operator of \eqref{eq:stochmap}. In the language
of the noise operators, the stress adds locked terms to $Q_0$ and $Q_1$. Through
first order in $\delta$, the noise operators \eqref{eq:noiseops} change by
\begin{equation}\label{eq:noiseopstau}
\delta Q_0=b_1\delta_\epsilon+b_2\,\delta\,\delta_\epsilon
+\tilde\gamma_2P_1\,,\qquad
\delta Q_1^i=(1+b_1\delta)\,u^i_\epsilon\,,\qquad
\delta Q_2^{ij}=0\,.
\end{equation}
Here $\delta_\epsilon$ and $\bm u_\epsilon$ stand for
the responses through $n=2$. They carry the stress
weighted by the bias parameters. The
rank-two noise operator has no locked term because it is an independent higher-order operator which is not constrained by dark matter's density or velocity. The part of
$[u_iu_j(1+\dg)]$ that is linear in $\bm u_\epsilon$ is already supplied
by the exponential of \eqref{eq:stochmap}, as the dressing of $\delta Q_1$. 

The one-loop trispectrum requires the locked terms through $n=3$, which are
\begin{equation}\label{eq:noiseopstaun}
\begin{aligned}
Q_0&\supset b_1\big[\delta^{(1)}_\epsilon+\delta^{(2)}_\epsilon
+\delta^{(3)}_\epsilon\big]
+b_2\Big[\delta^{(1)}\big(\delta^{(1)}_\epsilon+\delta^{(2)}_\epsilon\big)
+\delta^{(2)}\delta^{(1)}_\epsilon\Big]
+\tfrac12b_3\big(\delta^{(1)}\big)^2\delta^{(1)}_\epsilon
+\delta_{{\rm tid},\epsilon}\,,\\
Q^i_1&\supset u^{(1)i}_\epsilon+u^{(2)i}_\epsilon+u^{(3)i}_\epsilon
+b_1\Big[\delta^{(1)}\big(u^{(1)i}_\epsilon+u^{(2)i}_\epsilon\big)
+\delta^{(2)}u^{(1)i}_\epsilon\Big]
+\Big[\tfrac12b_2\big(\delta^{(1)}\big)^2+\gamma_2\Gal_2\Big]
u^{(1)i}_\epsilon\,,
\end{aligned}
\end{equation}
with the tidal channel \eqref{eq:tidaln}. The power spectrum needs only
$n=1$, and the bispectrum $n\leq2$.
Next, we write the kernels 
defined by
\begin{equation}\label{eq:Ztaudef}
\delta^\tau_s(\vk)=\sum_{m\geq0}\int_{\vq_n\vp_1\cdots\vp_m}(2\pi)^3
\delta_D(\vk-\vq_n-\vp_{1\cdots m})\,
\mathcal{Z}^\tau_{m,ab}(\vq_n;\vp_1,\ldots,\vp_m)\,
\tau^{ab}_\epsilon(\vq_n)\,\dL(\vp_1)\cdots\dL(\vp_m)\,,
\end{equation}
where $\delta^\tau_s$ is the part of $\delta_s$ that is linear in the
stress. We use the notation
$\bm K_{n1}=\vq_n+\vp_1$ and $\bm K_{12}=\vp_1+\vp_2$. Below we leave the
indices $ab$ implicit to simplify notation; they are carried by $D^{(n)}$, $U^{(n)}$ and the
tidal pieces.

The kernels follow by inserting \eqref{eq:noiseopstaun} in the RSD map. At zeroth and first order they are
\begin{align}\label{eq:Ztau}
\mathcal{Z}^\tau_0(\bm K)&=b_1D^{(1)}-ifK_z\,U^{(1)}\,,\notag\\
\mathcal{Z}^\tau_1(\vq_n;\vp)&=b_1D^{(2)}+b_2D^{(1)}+\tilde\gamma_2P_1(\vq_n;\vp)
-ifK_z\Big[U^{(2)}+b_1U^{(1)}+b_1u_z(\vp)D^{(1)}\Big]
+(-ifK_z)^2u_z(\vp)\,U^{(1)}\,.
\end{align}
The second order kernel  follows in the same way. In the
position-space variables of \eqref{eq:tidalpieces} and
\eqref{eq:noiseopstaun}, it is
\begin{align}\label{eq:Ztau2schem}
\mathcal{Z}^\tau_2\;\widehat{=}\;{}&\big[Q^\tau_0\big]^{(3)}
-ifK_z\Big(\big[Q^{\tau,z}_1\big]^{(3)}+\big[Q^\tau_0\,u_z\big]^{(3)}\Big)\notag\\
&+\tfrac12(-ifK_z)^2\Big(2\big[Q^{\tau,z}_1u_z\big]^{(3)}
+\big[Q^\tau_0\,u_zu_z\big]\Big)
+\tfrac12(-ifK_z)^3\big[Q^{\tau,z}_1u_zu_z\big]\,,\notag\\[3pt]
\big[Q^\tau_0\big]^{(3)}={}&b_1\delta^{(3)}_\epsilon
+b_2\big(\delta^{(1)}\delta^{(2)}_\epsilon+\delta^{(2)}\delta^{(1)}_\epsilon\big)
+\tfrac12b_3\big(\delta^{(1)}\big)^2\delta^{(1)}_\epsilon
-\tilde\gamma_2\,\Psi^{(1)}_j\d_jP_1+\gamma_2P_2\notag\\
&+\big(8\gamma_2+\tfrac{392}9\gamma_{22}\big)X
+\big(6\gamma_2+\gamma_{31}\big)Y
+\big(\gamma_2+\gamma_2^\times\big)J_1\notag\\
&+\big(\tilde\gamma_2+2\gamma_2^\times-\tfrac73\gamma^\times_{21}\big)J_2
+\big(6\gamma_3+5\gamma_2-\tfrac{14}3\gamma_{211}\big)J_3\,,\notag\\[3pt]
\big[Q^{\tau,z}_1\big]^{(3)}={}&u^{(3)}_{\epsilon,z}
+b_1\big(\delta^{(1)}u^{(2)}_{\epsilon,z}+\delta^{(2)}u^{(1)}_{\epsilon,z}\big)
+\Big(\tfrac12b_2\big(\delta^{(1)}\big)^2+\gamma_2\Gal_2\Big)
u^{(1)}_{\epsilon,z}\,.
\end{align}
Here $Q^\tau_0$ and $Q^{\tau,i}_1$ are the locked terms of
\eqref{eq:noiseopstaun}, and $u_z$ is the deterministic velocity. As in
\eqref{eq:deps2}, $[\,\cdot\,]^{(3)}$ is the bracket of
\eqref{eq:opkernelrule} with the noise counted as a linear field, that
is, the terms with two insertions of $\dL$. 
The symbol $\widehat{=}$ denotes the Fourier 
transform and factoring out 
$\tau^{ab}_\epsilon(\vq_n)\dL(\vp_1)\dL(\vp_2)$. 

The bias parameters in \eqref{eq:Ztau} are determined by the deterministic sector and hence add no new amplitudes. To see
this, it is convenient to split
each kernel by the bias weight it carries,
\begin{equation}\label{eq:Ztauchannels}
\mathcal{Z}^\tau_m=\sum_c\beta_c\,\mathcal{Z}^{\tau(c)}_m\,,\qquad
c\in\big\{u,\,b_1,\,b_2,\,b_3,\,P_1,\,P_2,\,X,\,Y,\,J_1,\,J_2,\,J_3\big\}\,.
\end{equation}
The velocity channel has the weight $\beta_u=1$, the channels of the
local-in-density Eulerian bias have the weights $b_n$, and the
coefficients of \eqref{eq:tidaln} fix the weights of the tidal channels. Each channel kernel $\mathcal{Z}^{\tau(c)}_m$ is then free
of bias parameters. At first order, \eqref{eq:Ztau} gives
\begin{equation*}
\begin{aligned}
\mathcal{Z}^{\tau(u)}_1&=-ifK_zU^{(2)}+(-ifK_z)^2u_z(\vp)\,U^{(1)}\,, &
\mathcal{Z}^{\tau(b_1)}_1&=D^{(2)}-ifK_z\big[U^{(1)}+u_z(\vp)\,D^{(1)}\big]\,,\\
\mathcal{Z}^{\tau(b_2)}_1&=D^{(1)}\,, &
\mathcal{Z}^{\tau(P_1)}_1&=P_1(\vq_n;\vp)\,.
\end{aligned}
\end{equation*}
At second order the channel $P_1$ also holds the transport of $P_1$ and
its dressing by $u_z(\vp_2)$. A stress correlator with the constant
$c_{\rm s}$ therefore enters every statistic with this one constant. Its
channel $c$ carries $\beta_c\,c_{\rm s}$, for instance
$\tilde\gamma_2c_{\rm s}$ for $P_1$ and $(6\gamma_2+\gamma_{31})c_{\rm s}$
for $Y$.

We turn now to the
correlators of the stress. Like the correlators of the
tracer noise fields, they are
isotropic tensors expanded in the momenta.
We list them with the other noise correlators needed for the power spectrum and bispectrum in
Table~\ref{tab:PBcorr}. 
Their constants carry the subscript $\tau$
and are named after the fields they correlate, the stress first. The stress
enters every field through two derivatives, since
$\mathcal{Z}^\tau_0=O(k^2)$.
This constrains the order at which the stress noise contributes, since
a correlator $\langle\tau_\epsilon X\rangle'$ at zeroth order in the
momenta enters at the order of $\langle\epsilon X\rangle'$ times $k^2$.

\subsection{Mixed Stress Operators}
\label{sec:mixedstress}

\noindent The stress sector also contains mixed deterministic-stochastic operators,
i.e. products of noise
tensors with the long-wavelength fields. Through the order needed by the
one-loop trispectrum, these operators read
\begin{equation}\label{eq:mixedstress}
\tau^{ab}_\epsilon\supset\big(\mathcal{V}^{ab}_{cd}-\Psi^{(1)}_m\d_m\mathcal{V}^{ab}_{cd}\big)\,t_{cd}
+\mathcal{V}^{\theta,ab}_{cd}\,s_{cd}+\mathcal{V}'^{ab}_{cdef}\,t_{cd}\,t_{ef}\,,
\end{equation}
where $t_{ij}$ is the full non-linear tidal field, $s_{ij}$ of \eqref{eq:sijdef} starts at second order, and every
noise tensor includes its traces. These operators source the fluid equations \eqref{eq:stresseom} like $\tau_\epsilon$
itself. Their parts linear and quadratic in $\delta$ grow as $D^3$ and $D^4$, so that their responses follow from
\eqref{eq:greensunified} at $m=3$ and $m=4$.

The density and the transverse velocity of these responses are local. 
They have the usual form of 
the local noise operators of
$Q_0$ and $Q_1$, and only shift their constants. However, the longitudinal velocity of a source $S^{ab}$ built from these operators is non-local. At the order we work in this paper, the mixed operators therefore produce the
non-local structure,
\begin{equation}\label{eq:Qnonlocal}
Q^i_1\supset\frac{\d_i\d_j\d_k}{\nabla^2}\Big[\big(\mathcal{B}_{jk,lm}-\Psi^{(1)}_n\d_n\mathcal{B}_{jk,lm}\big)\,t_{lm}
+\mathcal{S}^{\mathcal{B}}_{jk,lm}\,s_{lm}+\mathcal{B}'_{jk,lmno}\,t_{lm}t_{no}\Big]\,,
\end{equation}
with
\begin{equation}\label{eq:mixedties}
\mathcal{B}_{jk,lm}=-\tfrac1{21}\,\mathcal{V}_{jk,lm}\,,\qquad
\mathcal{S}^{\mathcal{B}}_{jk,lm}=-\tfrac2{99}\,\mathcal{V}^{\theta}_{jk,lm}\,,\qquad
\mathcal{B}'_{jk,lmno}=-\tfrac2{99}\,\mathcal{V}'_{jk,lmno}\,,
\end{equation}
symmetrized in $jk$. The numerical coefficients are $\alpha_S-\alpha_V$ at $m=3$ and $m=4$. The above relations are a relabelling that allows us to simplify the notation.

At one density leg only  the operator $\mathcal{B}_{jk,lm}$ contributes, which we have included in~\eqref{eq:noiseops}.
This term is sufficient for the one-loop bispectrum. The one-loop trispectrum and the two-loop power spectrum require
the next order in the deterministic fields.
At two legs the solution at $m=4$ adds locked
contributions to \eqref{eq:Qnonlocal}. Its longitudinal momentum contains
\begin{equation}\label{eq:Qlocked}
\pi^i_\epsilon\supset\frac{\d_i\d_j\d_k}{\nabla^2}\Big[\tfrac{19}{693}\Big(\big(\mathcal{V}_{jk,lm}
-\Psi^{(1)}_n\d_n\mathcal{V}_{jk,lm}\big)t_{lm}\Big)^{(2)}-\tfrac2{99}\,\Pi_{jk}[\mathcal{V}]\Big]\,,
\end{equation}
where $\Pi_{jk}[\mathcal{V}]$ is the 
full 
stress source of \eqref{eq:stresssource} built from the one-leg responses to $\mathcal{V}t$ and the long modes. 
The first term above changes the weight of the second-order part of the shifted $\mathcal{V}t$ from $\tfrac1{21}$, as in
\eqref{eq:mixedties}, to $\tfrac2{99}$, as in the solution at $m=4$. The above 
locked contribution depends only on the noise constants of $\mathcal{B}$.

We now write the complete kernel of the mixed operators. Working in terms of re-labelled operators \eqref{eq:mixedties}, we
write the kernel as an integral over $\mathcal{B}_{ab,cd}$.
As for the stress in \eqref{eq:Ztau}, let $D^{(n)}[\mathcal{B}]$ and $U^{(n)}[\mathcal{B}]$ be the coefficients of
$\mathcal{B}_{ab,cd}$ in $\delta^{(n)}_\epsilon$ and $u^{(n)}_{\epsilon,z}$. At one leg they are
\begin{equation*}
D^{(2)}[\mathcal{B}]=\tfrac73\,K_aK_b\,\hat p_c\hat p_d\,,\qquad
U^{(2)}[\mathcal{B}]=i\Big[6\,\hz_{(a}K_{b)}+\frac{K_zK_aK_b}{K^2}\Big]\hat p_c\hat p_d\,,
\end{equation*}
with $\bm K=\vq_n+\vp$. The last term is the part of \eqref{eq:Qnonlocal} at one 
deterministic field. 
At two deterministic fields the operator $\mathcal{B}_{ab,cd}$ contributes to the redshift-space density field as
\begin{equation}\label{eq:ZB}
\begin{aligned}
\delta_s(\vk)\supset{}&\int_{\vq_n\vp_1\vp_2}(2\pi)^3\delta_D(\vk-\vq_n-\vp_{12})\,
\mathcal{Z}^{\mathcal{B},{\rm full}}_{2,ab,cd}(\vq_n;\vp_1,\vp_2)\,\mathcal{B}_{ab,cd}(\vq_n)\,\dL(\vp_1)\dL(\vp_2)\,,\\
\mathcal{Z}^{\mathcal{B},{\rm full}}_2={}&b_1\,D^{(3)}[\mathcal{B}]+b_2\,D^{(2)}[\mathcal{B}]
+\big(6\gamma_2+\gamma_{31}\big)\,Y[\mathcal{B}]
-ifK_z\Big(U^{(3)}[\mathcal{B}]+b_1\,U^{(2)}[\mathcal{B}]\Big)\\
&-ifK_z\,u_z(\vp_2)\,b_1D^{(2)}[\mathcal{B}]+(-ifK_z)^2\,u_z(\vp_2)\,U^{(2)}[\mathcal{B}]\,,
\end{aligned}
\end{equation}
where $D^{(2)}$ and $U^{(2)}$ are evaluated at $(\vq_n;\vp_1)$, that is with $\bm K_{n1}=\vq_n+\vp_1$ in place of $\bm K$,
and the kernel is symmetrized in $\vp_1$ and $\vp_2$. As in \eqref{eq:Ztaudef}, we leave the indices of the kernel
implicit, since $D^{(n)}[\mathcal{B}]$ and $U^{(n)}[\mathcal{B}]$ carry them. Read in order, the terms of
\eqref{eq:ZB} are the bias expansion on $\delta+\delta_\epsilon$, the tidal piece $Y$, the momentum
$(1+\delta_g)\,u_{\epsilon,z}$ and the dressings of the one-leg fields by $u_z(\vp_2)$, as in $\mathcal{Z}^\tau_1$ of
\eqref{eq:Ztau}. The term $Y[\mathcal{B}]$ is the tidal piece $Y$ of \eqref{eq:tidaln} built with the stochastic
displacement $\vPsi^{(2)}_\epsilon[\mathcal{B}]=\tfrac13\bm u^{(2)}_\epsilon[\mathcal{B}]$. The responses at $m=4$ are,
with $\bm K=\bm K_{n1}+\vp_2$, $\hat{\bm K}_{12}$ the direction of $\vp_1+\vp_2$, $F_2\equiv F_2(\vp_1,\vp_2)$ and
$T_1\equiv\vq_n\!\cdot\!\vp_2/p_2^2$,
\begin{equation*}
\begin{aligned}
D^{(3)}[\mathcal{B}]={}&\tfrac{14}{11}\bigg\{K_aK_b\big(F_2\,\hat K_{12,c}\hat K_{12,d}+T_1\,\hat p_{1,c}\hat p_{1,d}\big)\\
&\qquad+\bigg[\tfrac47\,\frac{\bm K\!\cdot\!\vp_2}{p_2^2}\,K_{(a}K_{n1,b)}
+\frac{\tfrac37(\bm K\!\cdot\!\bm K_{n1})(\bm K\!\cdot\!\vp_2)-\tfrac16K^2\,\bm K_{n1}\!\cdot\!\vp_2}{K_{n1}^2\,p_2^2}\,
K_{n1,a}K_{n1,b}\bigg]\hat p_{1,c}\hat p_{1,d}\bigg\}\,,\\
U^{(3)}[\mathcal{B}]={}&\tfrac{14i}3\bigg\{\hz_{(a}K_{b)}\big(F_2\,\hat K_{12,c}\hat K_{12,d}+T_1\,\hat p_{1,c}\hat p_{1,d}\big)\\
&\qquad+\bigg[\tfrac27\,\frac{(\bm K\!\cdot\!\vp_2)\,\hz_{(a}K_{n1,b)}+p_{2z}\,K_{(a}K_{n1,b)}}{p_2^2}\\
&\qquad\quad+\frac{\tfrac3{14}\big(K_{n1,z}\,\bm K\!\cdot\!\vp_2+p_{2z}\,\bm K\!\cdot\!\bm K_{n1}\big)
-\tfrac16K_z\,\bm K_{n1}\!\cdot\!\vp_2}{K_{n1}^2\,p_2^2}\,K_{n1,a}K_{n1,b}\bigg]\hat p_{1,c}\hat p_{1,d}\bigg\}\\
&+\frac i3\,\frac{K_z}{K^2}\,D^{(3)}[\mathcal{B}]-U^{(2)}[\mathcal{B}]-\frac{ip_{2z}}{p_2^2}\,D^{(2)}[\mathcal{B}]\,.
\end{aligned}
\end{equation*}
In each brace, the first term is $\mathcal{B}$ acting on the second-order tide and displaced by the second leg, and
the square bracket is the stress $\Pi[\mathcal{V}]$ of \eqref{eq:Qlocked}. The term with $D^{(3)}[\mathcal{B}]$ in
$U^{(3)}[\mathcal{B}]$ is its non-local longitudinal part. It carries the terms of \eqref{eq:Qnonlocal} at second order
in the long modes together with the locked contributions \eqref{eq:Qlocked}. The last two terms come from
$\bm u=\bm\pi/(1+\delta)$ (Section~8.2 of the Supplemental Material). The kernel $\mathcal{Z}^{\mathcal{B},{\rm full}}_2$
is thus the complete contribution of $\mathcal{B}$ at second order in the long modes, and it also contains the
evolution of the local responses at one leg. The operators $\mathcal{S}^{\mathcal{B}}$ and $\mathcal{B}'$, which start at two
legs, add terms of the same form with only $D^{(3)}$ and $U^{(3)}$, where
\begin{equation*}
D^{(3)}[\mathcal{S}^{\mathcal{B}}]=3\,(F_2-G_2)\,K_aK_b\,\hat K_{12,c}\hat K_{12,d}\,,\qquad
U^{(3)}[\mathcal{S}^{\mathcal{B}}]=11i\,(F_2-G_2)\,\hz_{(a}K_{b)}\,\hat K_{12,c}\hat K_{12,d}
+\frac i3\,\frac{K_z}{K^2}\,D^{(3)}[\mathcal{S}^{\mathcal{B}}]\,,
\end{equation*}
and the same for $\mathcal{B}'$ with $\hat p_{1,c}\hat p_{1,d}\hat p_{2,e}\hat p_{2,f}$ in place of
$(F_2-G_2)\,\hat K_{12,c}\hat K_{12,d}$.

\subsection{Pure Stochastic Power Spectrum}
\label{sec:stochP}

\noindent Below, we compute the stochastic power spectrum through
$\mathcal{O}(k^4)$.
We start with the noise of the
tracer. Contracting
\eqref{eq:depslin} with itself and using correlators from Table~\ref{tab:PBcorr} gives 
\begin{align}\label{eq:Pstochfull}
P^{\rm stoch}_s(k,\mu)={}&N_0\;+\;k^2\big[N_2-2M_0\,f\mu^2
+(A_0-C_0)\,f^2\mu^2\big]\notag\\
&+k^4\big[N_4-2M_2\,f\mu^2+(A_2-C_2)\,f^2\mu^2
+(A'_0-C'_0)\,f^2\mu^4\notag\\
&\qquad\quad-(D_0+D'_0)\,f^3\mu^4
+\tfrac14(E_0+E'_0)\,f^4\mu^4\big]+O(k^6)\,.
\end{align}
Next, the stress contributions give 
\begin{align}\label{eq:Ptau}
P^\tau_s={}&-\tfrac47\big[c_{\tau\epsilon}
+\big(c'_{\tau\epsilon}+c''_{\tau\epsilon}\big)k^2\big]\,k^2\big(b_1+2f\mu^2\big)
+\tfrac47fk^4\mu^2\Big[c^{(1)}_{\tau\epsilon_u}\big(b_1+2f\mu^2\big)
+c^{(2)}_{\tau\epsilon_u}\big(b_1+\tfrac7{10}f+\tfrac{13}{10}f\mu^2\big)\Big]
\notag\\
&+\tfrac27f^2k^4\mu^2\Big[c^{(1)}_{\tau\epsilon_2}\big(b_1+2f\mu^2\big)
+c^{(2)}_{\tau\epsilon_2}\,\mu^2\big(b_1+\tfrac75f+\tfrac35f\mu^2\big)\Big]
\notag\\
&+\tfrac4{49}k^4\Big[c^{(1)}_{\tau\tau}\big(b_1+2f\mu^2\big)^2
+c^{(2)}_{\tau\tau}\big(b_1^2+4b_1f\mu^2+\tfrac{49}{50}f^2\mu^2
+\tfrac{151}{50}f^2\mu^4\big)\Big]+O(k^6)\,.
\end{align}
Almost all of this contribution is degenerate with the noise of the
tracer. This is guaranteed by locality: the noise correlators are polynomials in
$k_i$ and $\delta_{ij}$, and the map adds the factors $(fk_z)^p$, so every
power of $\mu$ comes with a power of $k$ and at order $k^{2n}$ the noise
of the tracer reaches at most $\mu^{2n}$. Every term of \eqref{eq:Ptau}
but one stays within this bound. 
The one exception is the term $c^{(2)}_{\tau\epsilon_2}$ of
$\langle\tau^{ab}_\epsilon\,\epsilon_{ij}\rangle'$, which adds a new shape
\begin{equation}\label{eq:a46}
P^\tau_s\supset\bar a_{46}\,k^4\mu^6\,,\quad \bar a_{46}=\tfrac6{35}\,f^3c^{(2)}_{\tau\epsilon_2}\,.
\end{equation}
This shape depends on $k_z^6/k^2$.
The mismatch between powers of $\mu$
and $k$ is a hallmark of the dark matter
stress-tensor. It is interesting to note 
that this mismatch happens at the one-loop
order in the case of the Lyman-$\alpha$
forest~\cite{Ivanov:2023yla}.\footnote{See also~\cite{Klocke:2026euo}, and~\cite{Kurita:2026nts} for a similar effect in 
the galaxy shape bias.} 
Due to a larger set
of symmetries in the case of galaxies,
the non-local stochasticity appears 
in the power spectrum at one order higher. 
Note that the renormalization of the one-loop $P_{22}$ requires the counterterm \eqref{eq:a46}. For any
tracer, its ultraviolet limit contains  
\begin{equation}\label{eq:P22mu6}
P_{22}\supset\tfrac4{35}\,f^3\,\Omega_4\,k^4\mu^6\,,\qquad
\Omega_4=\int_{\vq}\frac{\PL^2}{q^4}\,.
\end{equation}
The noise of the tracer cannot absorb it. It is renormalized by \eqref{eq:a46}, whose divergent part reads
\begin{equation}\label{eq:a46div}
c^{(2),{\rm div}}_{\tau\epsilon_2}=-\tfrac23\,\Omega_4\,.
\end{equation}
All together, the distinguishable
structures in the stochastic power spectrum are
\begin{equation}\label{eq:Pstochfit}
P^{\rm stoch}_s=\tilde N_0
+k^2\big(\bar a_0+\bar a_2\mu^2\big)
+k^4\big(\bar a_{40}+\bar a_{42}\mu^2+\bar a_{44}\mu^4
+\bar a_{46}\mu^6\big)+\ldots\,.
\end{equation}
The last term 
is the unique stress contribution. 
The three
structures through $\mathcal{O}(k^2)$ are the standard terms~\cite{Bakx:2025pop},
\begin{equation}\label{eq:Pstoch}
P_{\rm stoch}(k,\mu)=\frac1{\bar n}\Big(1+P_{\rm shot}
+a_0\frac{k^2}{\knl^2}+a_2\,\mu^2\frac{k^2}{\knl^2}\Big)\,.
\end{equation}
In the notation of
\eqref{eq:Pstochfit}, we have
\begin{equation*}
\tilde N_0=(1+P_{\rm shot})/\bar n\,,\qquad
\bar a_{0,2}=a_{0,2}/(\bar n\knl^2)\,.
\end{equation*}

Through
$\mathcal{O}(k^2)$, the above spectra \eqref{eq:Pstochfull} and \eqref{eq:Ptau} give
\begin{equation}\label{eq:Pstochdict}
\frac{1+P_{\rm shot}}{\bar n}=N_0\,,\qquad
\frac{a_0}{\bar n\knl^2}=N_2-\tfrac47b_1c_{\tau\epsilon}\,,\qquad
\frac{a_2}{\bar n\knl^2}=-2fM_0+f^2\big(A_0-C_0\big)
-\tfrac87fc_{\tau\epsilon}\,.
\end{equation}
The stress enters $a_0$ through the density response $b_1\delta_\epsilon$,
and $a_2$ through the velocity response. At $\mathcal{O}(k^4)$ we find
\begin{equation}\label{eq:Pstochdict4}
\begin{aligned}
\bar a_{40}={}&N_4-\tfrac47b_1\big(c'_{\tau\epsilon}+c''_{\tau\epsilon}\big)
+\tfrac4{49}b_1^2\big(c^{(1)}_{\tau\tau}+c^{(2)}_{\tau\tau}\big)\,,\\
\bar a_{42}={}&-2fM_2+f^2\big(A_2-C_2\big)
-\tfrac87f\big(c'_{\tau\epsilon}+c''_{\tau\epsilon}\big)
+\tfrac47b_1f\big(c^{(1)}_{\tau\epsilon_u}+c^{(2)}_{\tau\epsilon_u}\big)
+\tfrac25f^2c^{(2)}_{\tau\epsilon_u}\\
&+\tfrac27b_1f^2c^{(1)}_{\tau\epsilon_2}
+\tfrac{16}{49}b_1f\big(c^{(1)}_{\tau\tau}+c^{(2)}_{\tau\tau}\big)
+\tfrac2{25}f^2c^{(2)}_{\tau\tau}\,,\\
\bar a_{44}={}&f^2\big(A'_0-C'_0\big)-f^3\big(D_0+D'_0\big)
+\tfrac14f^4\big(E_0+E'_0\big)
+\tfrac87f^2c^{(1)}_{\tau\epsilon_u}+\tfrac{26}{35}f^2c^{(2)}_{\tau\epsilon_u}\\
&+\tfrac47f^3c^{(1)}_{\tau\epsilon_2}
+\tfrac27f^2\big(b_1+\tfrac75f\big)c^{(2)}_{\tau\epsilon_2}
+\tfrac{16}{49}f^2c^{(1)}_{\tau\tau}+\tfrac{302}{1225}f^2c^{(2)}_{\tau\tau}\,,
\end{aligned}
\end{equation}
together with $\bar a_{46}$ of \eqref{eq:a46}.

\subsection{Pure-Noise Bispectrum}
\label{sec:stochBnoise}

\noindent In this subsection we give the bispectrum of the linear noise fields
alone,
\begin{equation*}
B_{\epsilon\epsilon\epsilon}=\langle\delta_\epsilon\delta_\epsilon
\delta_\epsilon\rangle'\,,
\end{equation*}
where $\delta_\epsilon$ is the linear noise field \eqref{eq:depslin}.
This bispectrum needs the three-point noise correlators through
$\mathcal{O}(k^2)$. Its constants form the three-point group of Table~\ref{tab:PBcorr}. Contracting 
\eqref{eq:depslin} with the stress term
$\mathcal{Z}^\tau_{0,ab}\tau^{ab}_\epsilon$ of \eqref{eq:Ztau}, we find  
\begin{equation*}
\mathcal{Z}^\tau_{0,ab}(\vk)\,\delta^{ab}=-\tfrac27b_1k^2-\tfrac47fk_z^2\,,
\end{equation*}
summed over the three external momenta. This leads to
\begin{equation}\label{eq:Beeefull}
B_{\epsilon\epsilon\epsilon}(\vk_1,\vk_2,\vk_3)
=A_{\rm shot}+a_1\big(k_1^2+k_2^2+k_3^2\big)
+a_6\big(k_{1z}^2+k_{2z}^2+k_{3z}^2\big)\,,
\end{equation}
with
\begin{equation}\label{eq:Beeedict}
a_1=N^{(3)}_2-\tfrac27b_1c_{\tau\epsilon\epsilon}\,,\qquad
a_6=-f\,m_0-\tfrac12f^2c^{(3)}_0+\tfrac12f^2\alpha_0
-\tfrac47fc_{\tau\epsilon\epsilon}\,.
\end{equation}

The constants of \eqref{eq:Beeefull} absorb a
factor $\bar n^{-2}$ at $\mathcal{O}(k^0)$ and $\bar n^{-2}\knl^{-2}$ at $\mathcal{O}(k^2)$.
Writing these factors out gives the form of~\cite{Bakx:2025pop},
\begin{equation}\label{eq:Bstoch}
B_{\rm stoch}(\vk_1,\vk_2,\vk_3)=\frac1{\bar n^2}\Big(A_{\rm shot}
+\frac1{\knl^2}\Big[a_1\sum_ik_i^2+a_6\sum_ik_{iz}^2\Big]\Big)\,,
\end{equation}
with $A_{\rm shot}=1$ and $a_1=a_6=0$ for Poisson noise. 

\subsection{Mixed Bispectrum}
\label{sec:stochBmix}

\noindent Next, we compute the mixed bispectrum. To that end we contract
one linear noise field with the bilinear composite
$\delta_{\epsilon,(2)}$, and the deterministic leg of the composite against
the linear density at the third external momentum. This gives 
\begin{equation}\label{eq:Bbar0}
\bar B(\vk_3;\vk_1,\vk_2)=\big\langle Z_1\dL(\vk_3)\,
\delta_\epsilon(\vk_1)\,\delta_{\epsilon,(2)}(\vk_2)\big\rangle'
+(1\leftrightarrow2)
=\frac{Z_1(\vk_3)\PL(k_3)}{\bar n}\,G(\vk_3;\vk_1,\vk_2)\,,
\end{equation}
or
\begin{equation}\label{eq:Bmix}
B_{\rm mixed}(\vk_1,\vk_2,\vk_3)=
Z^{\rm st}_2(\vk_1,\vk_2)\,Z_1(\vk_3)\,\PL(k_3)+\text{2 cyc.}\,,
\end{equation}
with the stochastic kernel $Z^{\rm st}_2$.
It is a stochastic analogue of $Z^{\rm ctr}_2$ in the
deterministic sector.

We write $\vk_3=-\vk_1-\vk_2$ for the external momentum that carries the linear
density, and $\mu_3=k_{3z}/k_3$. 
Each constant of Table~\ref{tab:PBcorr} that contributes to the mixed
bispectrum multiplies one noise kernel, which we call a generator. 
There are twenty-four generators for the
noise of the tracer and three for the stress. They obey twelve and three kernel identities, respectively.
The twenty-seven generators therefore span twelve kernels, and the
constants have fifteen null directions in the mixed bispectrum.
Having identified those, we construct the mixed vertex of \eqref{eq:Bmix} as a sum of twelve amplitudes times linearly independent kernels~(consistent with~\cite{Bakx:2025pop,DAmico:2022ukl}),
\begin{equation}\label{eq:Z2stfit}
Z^{\rm st}_2(\vk_1,\vk_2)=\sum_{i=1}^{12}\tilde n_i\,
Z^{{\rm st},i}_2(\vk_1,\vk_2){\,.}
\end{equation}
The factor
$\bar n^{-1}$ is absorbed into the $\tilde n_i$. The kernels are
$f$-independent functions of the two noise momenta alone,
\begin{subequations}\label{eq:stochker}
\begin{align}
Z^{{\rm st},1}_2&=1\,,\qquad Z^{{\rm st},2}_2=\mu_3^2\,,
\label{eq:stochker1}\\
Z^{{\rm st},3}_2&=k_1^2+k_2^2\,,\qquad
Z^{{\rm st},4}_2=k_3^2\,,\qquad
Z^{{\rm st},5}_2=\frac{k_3^4+\big(k_1^2-k_2^2\big)^2}{2k_3^2}\,,\qquad
Z^{{\rm st},6}_2=\frac{k_{3z}\big(k_1^2k_{2z}+k_2^2k_{1z}\big)}{k_3^2}\,,
\label{eq:stochker2}\\
Z^{{\rm st},7}_2&=k_{1z}^2+k_{2z}^2\,,\qquad
Z^{{\rm st},8}_2=k_{3z}^2\,,\qquad
Z^{{\rm st},9}_2=\frac{k_{3z}\big(k_1^2-k_2^2\big)
\big(k_{1z}-k_{2z}\big)}{k_3^2}\,,\notag\\
Z^{{\rm st},10}_2&=\mu_3^2\big(k_{1z}^2+k_{2z}^2\big)\,,\qquad
Z^{{\rm st},11}_2=\frac{k_{3z}^4}{k_3^2}\,,
\label{eq:stochker3}\\
Z^{{\rm st},12}_2&=\frac{1}{k_3^2}\bigg[
\frac{k_{1z}^2\,(\vk_3\!\cdot\!\vk_1)^2}{k_1^2}
+\frac{k_{2z}^2\,(\vk_3\!\cdot\!\vk_2)^2}{k_2^2}\bigg]\,.
\label{eq:stochker4}
\end{align}
\end{subequations}
Here \eqref{eq:stochker1} captures the two structures at $\mathcal{O}(k^0)$,
\eqref{eq:stochker2} the four kernels of the density noise and the
rank-zero noise operators, \eqref{eq:stochker3} the five kernels that
involve the velocity and dispersion noise or the rank-one and rank-two
noise operators, and \eqref{eq:stochker4} the non-local velocity
kernel. 
The corresponding amplitudes expressed through
the fundamental noise correlators are
\begin{align}\label{eq:stochamps}
\tilde n_1&=2a^\epsilon_0-N_0\,, &
\tilde n_2&=f\,N_0\,,\notag\\
\tilde n_3&=a^\epsilon_2-\tfrac12N_2\,, &
\tilde n_4&=\tfrac12N_2-3g^\epsilon_0-6j^\epsilon_0\,,\notag\\
\tilde n_5&=a^\epsilon_1-N_2\,, &
\tilde n_6&=-f\,N_2\,,\notag\\
\tilde n_7&=f\big(M_0+d^\epsilon_0+c_{\epsilon B}-\tilde g^\epsilon_0\big)
-\tfrac{f^2}{2}\big(A_0-C_0+e^\epsilon_0+\tilde e^\epsilon_0
-2\tilde h^\epsilon_0\big)\,, &
\tilde n_9&=f\big(\tilde g^\epsilon_1-d^\epsilon_1
-\tfrac12M_0\big)\,,\notag\\
\tilde n_8&=f\big(d^\epsilon_1-\tfrac12M_0+\tilde g^\epsilon_0
+\tilde g^\epsilon_1+3h^\epsilon_0+3\tilde j^\epsilon_0\big)
+\tfrac{f^2}{2}\big(A_0-2\tilde h^\epsilon_0\big)\,, &
\tilde n_{11}&=-\tfrac{f^3}{2}A_0-2f^2\tilde h^\epsilon_1\,,\notag\\
\tilde n_{10}&=-f^2\big(e^\epsilon_1+\tilde e^\epsilon_1
-2\tilde h^\epsilon_1\big)+\tfrac{f^3}{2}\big(A_0-C_0\big)\,, &
\tilde n_{12}&=f\,n^\epsilon_0\,.
\end{align}
The stress and the local responses of its mixed operators add to these amplitudes
\begin{equation}\label{eq:stochampstau}
\begin{aligned}
\Delta\tilde n_3&=-\tfrac27b_1c^{(1)}_{\tau A}
+\big(\tfrac4{63}b_1-\tfrac27b_2+\tfrac47\tilde\gamma_2\big)c_{\tau\epsilon}\,, &
\Delta\tilde n_6&=\tfrac47fb_1c_{\tau\epsilon}\,,\\
\Delta\tilde n_5&=-\tfrac27b_1c^{(2)}_{\tau A}
+\big(\tfrac29b_1-\tfrac47\tilde\gamma_2\big)c_{\tau\epsilon}{}+\tfrac73b_1n^\epsilon_0\,, &
\Delta\tilde n_9&=\tfrac f5\,c^{(2)}_{\tau A}{}-3f\,n^\epsilon_0\,,\\
\Delta\tilde n_7&=f\Big[\big(\tfrac{16}{21}-\tfrac47b_1\big)c_{\tau\epsilon}
-\tfrac47c^{(1)}_{\tau A}\Big]\,, &
\Delta\tilde n_{12}&=f\big(\tfrac2{21}c_{\tau\epsilon}-\tfrac6{35}c^{(2)}_{\tau A}\big)\,,\\
\Delta\tilde n_8&=f\Big[\big(\tfrac47b_1-\tfrac27\big)c_{\tau\epsilon}
-\tfrac15c^{(2)}_{\tau A}{}+3\,n^\epsilon_0\Big]\,, &&
\end{aligned}
\end{equation}
and $\Delta\tilde n_{1,2,4,10,11}=0$.
Let us now see what the
twelve amplitudes contain. Only $\tilde n_2$ and $\tilde n_6$ are fixed
by the power spectrum. The amplitude $\tilde n_2$ is built from
$\langle\epsilon\epsilon\rangle$ alone. The amplitude $\tilde n_6$
contains $N_2$ and the $b_1$ channel of $c_{\tau\epsilon}$, in the
combination of $a_0$. By the dictionary \eqref{eq:Pstochdict}, we
therefore have
\begin{equation}\label{eq:stochpred}
\tilde n_2=f\,\frac{1+P_{\rm shot}}{\bar n}\,,\qquad
\tilde n_6=-f\,\frac{a_0}{\bar n\knl^2}\,.
\end{equation}
The stress does not change this prediction. 
It enters $\tilde n_6$ and
$a_0$ through the same density response $b_1\delta_\epsilon$. Every
other amplitude carries at least one free noise-correlator constant. 
The reason is that $\langle\epsilon\epsilon\rangle$ reaches $B_s$ only
through the flow terms of $\epsilon$ and the dressing $[\epsilon\,u_z]$.
They produce the $N_0$ and $N_2$ generators, which lie outside the
ten-dimensional span of the other twenty-two generators.
The real space stochasticity is re-mapped 
in redshift space by the deterministic velocity.
In contrast, the anisotropic noise amplitude $a_2$ does not appear in the bispectrum.
Recall from \eqref{eq:Pstochdict} that
\begin{equation*}
\frac{a_2}{\bar n\knl^2}=-2fM_0+f^2\big(A_0-C_0\big)-\tfrac87fc_{\tau\epsilon}\,.
\end{equation*}
Its constants $M_0$, $A_0$, $C_0$ and $c_{\tau\epsilon}$ also reach $B_s$
through other channels. However, their bispectrum generators coincide with the generators
of free noise-operator constants so that no
mixed 
bispectrum generator
has an amplitude fixed by $a_2$. 
Structurally, $\epsilon$ is the only noise field whose deterministic partners in mixed
operators carry no free tensor coefficient. 
By contrast, $\epsilon_i$ and
$\epsilon_{ij}$ can enter a scalar only contracted with $k^i$ or
$\delta_{ij}$. These are the structures that other bilinear noise operators
produce with their own free constants.

In the notation of~\cite{Bakx:2025pop}, the vertex reads
\begin{equation}\label{eq:Z2st}
Z^{\rm st}_2(\vk_1,\vk_2)=\frac1{\bar n}\Big[\,b_1B_{\rm shot}
+(1+P_{\rm shot})f\mu_3^2
\;+\;\sum_{n=1}^{10}s_n\,Z^{(n)}_{k^2\bar n^{-1}\PL}(\vk_1,\vk_2)\Big]\,,
\end{equation}
where the first two terms are its $\mathcal{O}(k^0)$ part $\tilde n_1+\tilde
n_2\mu_3^2$. An alternative definition
\begin{equation*}
b_1B_{\rm shot}\equiv2d_1(1+P_{\rm shot})\,,
\end{equation*}
that is, $\tilde n_1=2d_1N_0$ in our notation, fixes the mixed bias
\begin{equation*}
d_1=a^\epsilon_0/N_0-\tfrac12\,.
\end{equation*}
The $-\tfrac12$ above comes from the flow term. The ten
$s_n=\{a_0,a_3,a_4,a_5,a_7\ldots a_{12}\}$ are the $\mathcal{O}(k^2)$ amplitudes
of~\cite{Bakx:2025pop}, 
and their kernels $Z^{(n)}$ span exactly
$Z^{{\rm st},3}_2,\ldots,Z^{{\rm st},12}_2$.

\subsection{Nested Mixed Counterterms}
\label{sec:nestedmix}

\noindent In this subsection we add the deterministic counterterms to the mixed
bispectrum. The mixed term \eqref{eq:Bbar0} contains the deterministic
fields in two places, the deterministic leg $Z_1\dL(\vk_3)$ and the composite
$\delta_{\epsilon,(2)}$. In the EFT the underlying deterministic fields are renormalized. We
therefore promote
\begin{equation}\label{eq:nestedpromote}
\delta\to\delta+\delta_{\rm ct}\,,\qquad
\bm u\to\bm u+\bm u_{\rm ct}\,,\qquad
\vPsi\to\vPsi+\vPsi_{\rm ct}\,,
\end{equation}
wherever they enter, and keep the terms linear in the counterterm
fields. These are the matter counterterms of \eqref{eq:ctresponse},
\eqref{eq:vctdef} and \eqref{eq:Psict}. The term $\delta^{(n)}_{\rm ct}$
with $n$ linear fields cancels the UV limit of the loop of $\delta^{(n+2)}$
in which two linear fields are contracted. It therefore has as many linear
fields as $\delta^{(n)}$, but it is suppressed by $k^2/\knl^2$. The same
holds for $\bm u^{(n)}_{\rm ct}$ and $\vPsi^{(n)}_{\rm ct}$. We call
the resulting terms the nested mixed counterterms.

We start with the deterministic density leg. There the promotion~\eqref{eq:nestedpromote}, which we call counterterm nesting, turns the linear
Kaiser expression $b_1\delta-ifk_zu_z$ into
$b_1(\delta+\delta_{\rm ct})-ifk_z(u_z+u_{{\rm ct},z})$. The new contributions
are the locked terms $b_1\delta_{\rm ct}$ and $u^i_{\rm ct}(1+\dg)$ of
\eqref{eq:locked}, which together with the free operators of $P_s$ form
$Z^{\rm ctr}_1$. The deterministic leg thus becomes $Z_1+Z^{\rm ctr}_1$ in
\eqref{eq:Bbar0}. At this order only the $\mathcal{O}(k^0)$ part of $G$
multiplies $Z^{\rm ctr}_1$, which gives
\begin{equation}\label{eq:Bmixctr}
\begin{aligned}
B^{\rm ctr}_{\rm mixed}(\vk_1,\vk_2,\vk_3)
&=\frac{1}{\bar n}\Big[b_1B_{\rm shot}+(1+P_{\rm shot})f\mu_3^2\Big]
Z^{\rm ctr}_1(\vk_3)\PL(k_3)+\text{2 cyc.}\\
&=\frac{1+P_{\rm shot}}{\bar n}\big(2d_1+f\mu_3^2\big)
Z^{\rm ctr}_1(\vk_3)\PL(k_3)+\text{2 cyc.}
\end{aligned}
\end{equation}
This term has a form different from \eqref{eq:Bmix}, so we keep it separately. It carries no new
parameters, since $Z^{\rm ctr}_1$ is fixed by $P_s$.

Next, we turn to the composites. In \eqref{eq:deps2} the deterministic
fields enter through the noise operators \eqref{eq:noiseops} and through
the dressing of the map. The promoted composite is
$\delta_{\epsilon,(2)}+\delta^{\rm ctr}_{\epsilon,(2)}$, with
\begin{equation}\label{eq:deps2ctr}
\delta^{\rm ctr}_{\epsilon,(2)}(\vk)=\big[Q^{\rm ctr}_0\big]^{(2)}
-ifk_z\Big(\big[Q_1^{z,{\rm ctr}}\big]^{(2)}+\big[\epsilon\,u_{{\rm ct},z}\big]\Big)
-\tfrac12(fk_z)^2\Big(\big[Q_2^{zz,{\rm ctr}}\big]^{(2)}
+2\big[\epsilon_z\,u_{{\rm ct},z}\big]\Big)
+\tfrac i2(fk_z)^3\big[\epsilon_{zz}u_{{\rm ct},z}\big]\,,
\end{equation}
where $Q^{\rm ctr}_p\equiv Q_p|_{\delta\to\delta+\delta_{\rm ct}}-Q_p$.
For $Q_0$ of \eqref{eq:noiseops},
\begin{equation}\label{eq:Q0ctr}
Q^{\rm ctr}_0=\d_k\epsilon\,\frac{\d_k\delta_{\rm ct}}{\nabla^2}
+\mathcal{A}_{ij}t_{{\rm ct},ij}
+\mathcal{A}'_{ijk}\,\d_kt_{{\rm ct},ij}
+\mathcal{A}''_{ijkl}\,\d_i\d_jt_{{\rm ct},kl}\,,\qquad
t_{{\rm ct},ij}=\frac{\d_i\d_j}{\nabla^2}\,\delta_{\rm ct}\,,
\end{equation}
and $Q^{\rm ctr}_1$ and $Q^{\rm ctr}_2$ follow in the same way from $Q_1^i$ and $Q_2^{ij}$.
At linear order the counterterms
are the linear fields times $k^2$,
$\delta^{(1)}_{\rm ct}=c_{\rm ct}k^2\delta^{(1)}$,
$\bm u^{(1)}_{\rm ct}=3c_{\rm ct}k^2\bm u^{(1)}$ and
$\vPsi^{(1)}_{\rm ct}=c_{\rm ct}k^2\vPsi^{(1)}$, with
$c_{\rm ct}=-\tfrac29(c_{\delta,1}+c_{r,1})$ from the two linear stress operators
of \eqref{eq:tau}. Each term of \eqref{eq:deps2ctr} is therefore its  
``parent'' in \eqref{eq:deps2} times $c_{\rm ct}p^2$, or $3c_{\rm ct}p^2$
for the velocity, where $\vp$ is the momentum of the deterministic leg. At
$\mathcal{O}(k^2)$ only the parents of $\mathcal{O}(k^0)$ remain, namely the tidal term and
the flow of $Q_0$ and the dressing $[\epsilon\,u_z]$,
\begin{equation}\label{eq:compfield}
\begin{aligned}
\delta^{\rm ctr}_{\epsilon,(2)}(\vk)
={}&\Big[\d_k\epsilon\,\frac{\d_k\delta^{(1)}_{\rm ct}}{\nabla^2}
+\mathcal{A}_{ij}\,t^{(1)}_{{\rm ct},ij}\Big]_{\vk}
-ifk_z\big[\epsilon\,u^{(1)}_{{\rm ct},z}\big]_{\vk}+O(k^4)\\
={}&c_{\rm ct}\int_{\vp,\vq}(2\pi)^3\delta_D(\vk-\vp-\vq)\Big[
(\vp\!\cdot\!\vq)\,\epsilon(\vq)+p_ip_j\,\mathcal{A}_{ij}(\vq)
+3fk_zp_z\,\epsilon(\vq)\Big]\dL(\vp)+O(k^4)\,.
\end{aligned}
\end{equation}
Contracted as in \eqref{eq:Bbar0}, this field shifts two amplitudes of
\eqref{eq:Z2stfit},
\begin{equation}\label{eq:Dntilde}
\Delta^{\rm nest}\tilde n_4=c_{\rm ct}\,\tilde n_1
=2d_1\,c_{\rm ct}\,\frac{1+P_{\rm shot}}{\bar n}\,,\qquad
\Delta^{\rm nest}\tilde n_8=3c_{\rm ct}\,\tilde n_2
=3f\,c_{\rm ct}\,\frac{1+P_{\rm shot}}{\bar n}\,,
\end{equation}
and leaves the others unchanged. Since $\tilde n_4$ and $\tilde n_8$ are already
free, 
the renormalization of the density, the velocity and the displacement
adds no parameter to the mixed bispectrum at this order.

The counterterms of the matter have stochastic parts which have to be nested as well. The stress displaces the matter by
$\vPsi_\epsilon$ and the RSD mapping shifts it with $\bm u_\epsilon$ of \eqref{eq:Psieps}. The stress also induces the matter density
$\delta^{(1)}_\epsilon=-\nabla\!\cdot\!\vPsi^{(1)}_\epsilon$. 
We
therefore promote $\vPsi\to\vPsi+\vPsi_\epsilon$, $\bm u\to\bm u+\bm u_\epsilon$, $\delta\to\delta+\delta_\epsilon$ and $\theta\to\theta+\theta_\epsilon$
in the composites and keep the terms linear in the stress noise. We call this the noise nesting. In \eqref{eq:deps2} it acts
on the same ``parent'' fields of $\mathcal{O}(k^0)$ as \eqref{eq:compfield}. This gives
\begin{equation}\label{eq:noisenest}
\delta^{\rm st}_{\epsilon,(2)}(\vk)=\Big[-\vPsi^{(1)}_\epsilon\!\cdot\!\nabla\epsilon
+\mathcal{A}_{ij}\,\frac{\d_i\d_j}{\nabla^2}\,\delta^{(1)}_\epsilon\Big]_{\vk}
-ifk_z\big[\epsilon\,u^{(1)}_{\epsilon,z}\big]_{\vk}+\mathcal{O}(k^3)\,,
\end{equation}
a product of two noise fields of order $k^2$. It contains no deterministic fields, so it enters only the pure-noise bispectrum through
$\langle\delta_\epsilon\,\delta_\epsilon\,\delta^{\rm st}_{\epsilon,(2)}\rangle'$. 
Let $\langle\cdots\rangle_\epsilon$ be the
average over the noise of the tracer at fixed stress. Summed over the two placements of the composite, \eqref{eq:noisenest} gives
\begin{equation}\label{eq:pairstress}
\begin{aligned}
\big\langle\delta_\epsilon(\vk_c)\,\delta^{\rm st}_{\epsilon,(2)}(\vk_d)\big\rangle_\epsilon+(c\leftrightarrow d)
&=\frac{N_0}{\bar n}\Big[2d_1\,\delta^{(1)}_\epsilon(\vK)-ifK_z\,u^{(1)}_{\epsilon,z}(\vK)\Big]\,,
\end{aligned}
\end{equation}
with $\vK=\vk_c+\vk_d$ and $2d_1N_0=2a^\epsilon_0-N_0$ by \eqref{eq:stochamps} and \eqref{eq:Dntilde}. The product of two noise
fields therefore responds to the stress as a tracer with the effective linear bias
$2d_1$. With the kernel of the stress in \eqref{eq:Beeefull}, the noise nesting
thus gives the kernel of $c_{\tau\epsilon\epsilon}$ with $b_1\to2d_1$ and the coefficient $N_0c_{\tau\epsilon}$. It is
therefore exactly degenerate with the free amplitudes \eqref{eq:Beeedict}, which it shifts by
\begin{equation}\label{eq:Beeetr}
\Delta a_1=-\tfrac47\,d_1N_0c_{\tau\epsilon}\,,\qquad \Delta a_6=-\tfrac47\,f\,N_0c_{\tau\epsilon}\,.
\end{equation}
The noise nesting thus does not add new parameters to the bispectrum. 

The above picture suggests 
that the noise correlators are
the natural objects to describe the mixed noise.
We formalize this picture in Section~\ref{sec:stochcount}.
In this approach 
the noise nesting can be 
interpreted as the response of the two-point function of the tracer noise to the stress, and
\eqref{eq:Beeetr} is the image of this response in $B_{\epsilon\epsilon\epsilon}$. 

\subsection{Mixed Loops}
\label{sec:stochcount}

\noindent Finally, we discuss the mixed loops. They are of the same order as the deterministic
loops in the EFT power counting~\cite{Bakx:2025pop}. Their origin is clearest at the level of the
noise correlator. 
Let $\epsilon_g(\vx)$ be the part of the real-space
tracer density that is linear in the noise.
This part includes
all mixed non-linear operators linear in the noise, with the Lagrangian 
transport included. Let 
$\langle\cdots\rangle_\epsilon$ be the expectation value over the noise at fixed
long modes. 
For white noise the two-point correlator of $\epsilon_g$ is
local, and its amplitude responds to the long modes as a tracer does,
\begin{equation}\label{eq:ddef}
\big\langle\epsilon_g(\vx)\,\epsilon_g(\vy)\big\rangle_\epsilon
=\frac{N_0}{\bar n}\,\delta_D(\vx-\vy)\Big[1+\dg(\vx)\big|_{b\to2d}\Big]\,,
\end{equation}
where $\dg$ is the usual bias expansion \eqref{eq:cubic}--\eqref{eq:O4NLE}, built from the matter fields,
which is the most general 
function of the long modes. 
$b\to2d$ simply means that 
the bias expansion 
of the noise two-point function  
depends on its own set of bias parameters, and 
$2$ is a convention that matches 
the mixed operator 
expansion at the field level used by~\cite{Bakx:2025pop}.
This defines the mixed biases $d_i$, which carry the names of the biases
they nominally replace, $d_1$, $d_2$, $d_{\Gal}$ and $d_{\gamma_{21}}$ for $b_1$, $b_2$,
$\gamma_2$ and $\gamma_{21}$, and so on at higher order
(Section~\ref{sec:mixedhigh}). 
The constant $d_{\gamma_{21}}$ is
equivalent to $d_{\Gamma_3}$ of~\cite{Bakx:2025pop}. The basis used
there~\cite{Chudaykin:2020aoj} builds $\Gal_2$ from the potential of the
density, which at cubic order adds
$\Gamma_3=-\tfrac47\Gal_2(\varphi_2,\varphi_1)$ to our $\Gal_2$. Hence
$d_{\gamma_{21}}=-\tfrac47(d_{\Gal}+d_{\Gamma_3})$, as
$\gamma_{21}=-\tfrac47(\gamma_2+b_{\Gamma_3})$, while $d_{\Gal}$ is the
same in both. 
At the perturbative level, \textit{i.e.}\ in the operator expansion,
the $d_i$ coefficients include the Lagrangian transport and  
the constants of the
composites and the operator--operator correlators. We will give an explicit example of this later.

Equation \eqref{eq:ddef} fixes only the noise average of the product of two noise operators. The product itself can be written as an
operator product expansion,
\begin{equation}\label{eq:N2def}
\epsilon_g(\vx)\,\epsilon_g(\vy)=\delta_D(\vx-\vy)\,\mathcal{N}_2(\vx)
+{:}\epsilon_g(\vx)\,\epsilon_g(\vy){:}+O(\nabla^2\delta_D)\,,\qquad
\mathcal{N}_2=\frac{N_0}{\bar n}\Big[1+\dg\big|_{b\to2d}+\epsilon_2\Big]\,,
\end{equation}
where ${:}\epsilon_g(\vx)\,\epsilon_g(\vy){:}$ is the part of the product
in which each noise field correlates only with other fields. 
This split follows from the cumulant expansion
and holds for any distribution of the noise. For white noise every connected
correlator that contains both fields is proportional to $\delta_D(\vx-\vy)$, which is exactly reproduced by 
the first term of \eqref{eq:N2def}. The gradient terms are
noise operators of $\mathcal{O}(k^2)$, whose noise average produces the scale-dependent
$\mathcal{O}(k^2)$ terms in the noise power spectrum. 
The field $\epsilon_2$ is the
noise of $\mathcal{N}_2$, with $\langle\epsilon_2\rangle_\epsilon=0$, so
that the noise average of \eqref{eq:N2def} reproduces the bias
expansion \eqref{eq:ddef}.
It describes the fluctuations of $\mathcal{N}_2$ about its mean.
Two noise fields at one point thus form a tracer, with the mixed biases and the noise $\epsilon_2$. This noise is the stochastic counterterm of
$\mathcal{N}_2$, which absorbs the constant UV limits of the loops of
$\dg|_{b\to2d}$, in much the same way
as the shot noise of a tracer absorbs the constant UV limits
of its loops. The presence
of $\epsilon_2$ does not double-count the noise of the pair, because
${:}\epsilon_g(\vx)\,\epsilon_g(\vy){:}$ contains only the terms in which each
of the two fields correlates only with other fields.\footnote{For
example, for a noise with zero mean and $\epsilon_x\equiv\epsilon_g(\vx)$, the
four-point function is
$\langle\epsilon_x\epsilon_y\epsilon_z\epsilon_w\rangle
=\langle\epsilon_x\epsilon_y\rangle\langle\epsilon_z\epsilon_w\rangle
+\langle\epsilon_x\epsilon_z\rangle\langle\epsilon_y\epsilon_w\rangle
+\langle\epsilon_x\epsilon_w\rangle\langle\epsilon_y\epsilon_z\rangle
+\langle\epsilon_x\epsilon_y\epsilon_z\epsilon_w\rangle_c$. The first term and
the connected correlator are proportional to $\delta_D(\vx-\vy)$. They come from
the contact term of \eqref{eq:N2def}, through the noise two-point function \eqref{eq:ddef} and
through $\epsilon_2$, respectively. The second and third terms come from
${:}\epsilon_x\epsilon_y{:}$.} 
In particular, the noise average of the product of
three noise fields involves only $\epsilon_2$,
\begin{equation}\label{eq:N3reduce}
\big\langle\epsilon_g(\vx)\,\epsilon_g(\vy)\,\epsilon_g(\bm z)\big\rangle_\epsilon
=\delta_D(\vx-\vy)\,\frac{N_0}{\bar n}\,
\big\langle\epsilon_2(\vx)\,\epsilon_g(\bm z)\big\rangle_\epsilon\,.
\end{equation}
The correlator on the right-hand side should be treated as a new tracer with its own set of bias parameters. 
We therefore describe the three noise fields at one point as a tracer $\mathcal{N}_3$ with the biases $d'_i$ of \eqref{eq:dprimedef},
\eqref{eq:N3def} below.
In turn, $\mathcal{N}_3$ has its own noise $\epsilon_3$.
When the four-point function of the noise is computed, the one-point correlator of four noise fields receives
contributions from both $\langle\epsilon_2\,\epsilon_2\rangle$ and
$\langle\epsilon_g\,\epsilon_3\rangle$. They enter the trispectrum only through their sum, the amplitude
$T_{\rm shot}$ of Section~\ref{sec:mixedhigh}.

Because of the delta function in \eqref{eq:N2def}, the
map displaces the two noise fields by the same velocity. 
In redshift
space $\mathcal{N}_2$ therefore is a tracer, with the
kernels $Z_n|_{b\to2d}$, and in Fourier space it carries the total
momentum of the two noise fields.

The long modes in \eqref{eq:ddef} include the stochastic parts of the matter fields. By the rule
\eqref{eq:Psitot}, the noise is attached to the fluid element, which moves with $\vPsi+\vPsi_\epsilon$, and the RSD map
shifts it with $\bm u+\bm u_\epsilon$. The expansion $\dg|_{b\to2d}$ is therefore a function of
$\delta+\delta_\epsilon$, and $\mathcal{N}_2$ is displaced by the total velocity. This is how the noise nesting of Section~\ref{sec:nestedmix}
affects the noise correlators. 
The nesting transports and shifts each
of the two tracer noise fields by the stress. Summed over the placements of the stress on the two fields, these terms become
the transport and the shift of $\mathcal{N}_2$, as for the deterministic long modes (Section~11.6 of the Supplemental
Material). Hence $\mathcal{N}_2$ responds to $\delta_\epsilon$ with the same $2d_1$ as to $\delta$, and
$\mathcal{N}_3$ responds with $3d'_1$. In $B_{\epsilon\epsilon\epsilon}$ the noise of one leg correlates with the
stress in $\mathcal{N}_2$ of the other two legs through $c_{\tau\epsilon}$, which gives \eqref{eq:Beeetr}. In the
trispectrum the same response enters through the correlators of $\mathcal{N}_2$ and $\mathcal{N}_3$ of
Section~\ref{sec:nestedT}.

In the bispectrum, the noise correlator 
produces a density field, which  is then 
contracted with a deterministic leg. 
The part of $B_s$ of order $1/\bar n$ is therefore the
cross spectrum of the tracer with a tracer of biases $2d_i$,
$(N_0/\bar n)\sum_iP(\vk_i)|_{b\to2d\ {\rm at}\ -\vk_i}$, where $P$ is the usual cross-
spectrum of two biased tracers. Note that so far our discussion has not assumed a particular 
order in loop expansion. Once we do so, 
the loops of $P$ are simply built from $Z_n|_{b\to2d}$ on the noise side.

At the lowest $\mathcal{O}(k^0\delta_L)$ order,
the mixed contribution appears 
as a counterterm in 
the mixed kernel \eqref{eq:stochker}: this is the $\mathcal{O}(k^0)$
part of \eqref{eq:Bmix},
$\bar nZ^{\rm st}_2|_{O(k^0)}=N_0Z_1|_{b_1\to2d_1}$, so that $d_1$ is
the constant of \eqref{eq:Z2st}, with
$b_1B_{\rm shot}=2d_1(1+P_{\rm shot})$. 
The extension to $\mathcal{O}(k^0\delta^{n=2,3}_L)$
gives the mixed
loops
\begin{equation}\label{eq:Bmixloop}
\begin{aligned}
B^{\rm 1-loop}_{\rm mixed}&=\frac{1+P_{\rm shot}}{\bar n}
\sum_i\Big[\mathcal{P}_{22}+\mathcal{P}^{\rm I}_{13}
+\mathcal{P}^{\rm II}_{13}\Big](\vk_i)\,,\\[2pt]
\mathcal{P}_{22}(\vk)&=2\!\int_{\vq}\!
Z_2(\vq,\vk{-}\vq)\,Z_2(\vq,\vk{-}\vq)\big|_{b\to2d}\,
\PL(q)\PL(|\vk{-}\vq|)\,,\\[2pt]
\mathcal{P}^{\rm I}_{13}(\vk)&=3Z_1(\vk)\PL(k)\!\int_{\vq}\!
Z_3(\vk,\vq,-\vq)\big|_{b\to2d}\,\PL(q)\,,\\[2pt]
\mathcal{P}^{\rm II}_{13}(\vk)&=3Z_1(\vk)\big|_{b\to2d}\,\PL(k)
\!\int_{\vq}\!Z_3(\vk,\vq,-\vq)\,\PL(q)\,.
\end{aligned}
\end{equation}
The loop terms have the complexity 
of the one-loop power spectrum
and, just like the SPT galaxy power spectrum,
depend on four parameters $d_1$, $d_2$, $d_{\Gal}$ and $d_{\gamma_{21}}$. 
The
constants $d_2,d_{\Gal},d_{\gamma_{21}}$ thus appear in $B_s$ only through a
loop integral. 
In full analogy with the one-loop
bias renormalization, other cubic 
constants renormalize $d_1$ in 
$\mathcal{P}^{\rm I}_{13}$ just like 
$b_3$, $\gamma_2^\times$ and $\gamma_3$ shift $b_1$ in $P_{13}$. 

The UV limits of the mixed
loops are absorbed by counterterms we already have. In
$\mathcal{P}^{\rm II}_{13}$ the divergence matches the divergence of $P_{13}$ times
$Z_1|_{b\to2d}$, which \eqref{eq:Bmixctr} cancels with the same
$Z^{\rm ctr}_1$ as in $P_s$. This is the nested counterterm of the
deterministic leg (Section~\ref{sec:nestedmix}). 
In $\mathcal{P}^{\rm I}_{13}$ the
$\sigma^2\PL$ divergences are renormalized by $d_1$, while the $\mathcal{O}(k^2\PL)$ divergences spanning 
$k^2\PL$, $\mu^2 k^2\PL$ and
$\mu^4k^2\PL$ 
precisely match $Z^{{\rm st},4}_2$,
$Z^{{\rm st},8}_2$ and $Z^{{\rm st},11}_2$ of \eqref{eq:stochker}. The UV limits of $\mathcal{P}_{22}$ are renormalized by $A_{\rm shot}$, $a_1$ and
$a_6$ of \eqref{eq:Bstoch}.

The same loops can be built diagram by diagram, as
in~\cite{Bakx:2025pop}. Each noise field then carries the
kernels $\mathcal{Z}_n$ of the operators $\delta^n\epsilon$, which
capture the part of $\delta_s$ that is linear in the noise, with the momentum of the noise field as their last argument:
\begin{equation*}
\delta_s(\vk)\supset\int_{\vq_1\cdots\vq_{n+1}}(2\pi)^3
\delta_D(\vk-\vq_{1\cdots n+1})\,
\mathcal{Z}_n(\vq_1,\ldots,\vq_n,\vq_{n+1})\,
\dL(\vq_1)\cdots\dL(\vq_n)\,\epsilon(\vq_{n+1})\,.
\end{equation*}
Each kernel $Z_n|_{b\to2d}$ in \eqref{eq:Bmixloop} is the sum over two
placements of its deterministic legs. With one deterministic leg the two
placements of $\mathcal{Z}_1$ produce 
$Z_1|_{b_1\to2d_1}=2d_1+f\mu^2$, the tree-level vertex found above. We
discuss $\mathcal{Z}_n$ in more detail in Section~\ref{sec:mixedhigh}. In the next section
we will 
derive $\mathcal{Z}_1$ from the operator 
expansion, and show 
that the trispectrum renormalization
generates the vertex of the $22$-type loop.

Finally, we turn to the mixed contributions of order $1/\bar n^2$. They
come from the correlator 
$\langle\delta_{\epsilon,(2)}(\vk_1)\,\delta_{\epsilon,(2)}(\vk_2)\,
\delta_\epsilon(\vk_3)\rangle'$ and its permutations, in which the
deterministic legs of the two composites are contracted with each other. They
are best understood from the three-point function of the noise. For
white noise the three noise fields are correlated only at a single point, where their
correlator again has a tracer-like response to the long modes,
\begin{equation}\label{eq:dprimedef}
\big\langle\epsilon_g(\vx)\,\epsilon_g(\vy)\,\epsilon_g(\bm z)\big\rangle_\epsilon
=\frac{A_{\rm shot}}{\bar n^2}\,\delta_D(\vx-\vy)\,\delta_D(\vx-\bm z)
\Big[1+\dg(\vx)\big|_{b\to3d'}\Big]\,,
\end{equation}
which defines the three-point mixed biases $d'_i$, the three-point analogs of $d_i$.
In terms of \eqref{eq:N2def}, it is the noise average of the
operator product expansion of a third noise operator with the noise of
$\mathcal{N}_2$,
\begin{equation}\label{eq:N3def}
\epsilon_g(\vx)\,\epsilon_2(\vy)=\delta_D(\vx-\vy)\,\frac{\bar n}{N_0}\,
\mathcal{N}_3(\vx)+{:}\epsilon_g(\vx)\,\epsilon_2(\vy){:}+O(\nabla^2\delta_D)\,,\qquad
\mathcal{N}_3=\frac{A_{\rm shot}}{\bar n^2}\Big[1+\dg\big|_{b\to3d'}+\epsilon_3\Big]\,,
\end{equation}
which defines the tracer $\mathcal{N}_3$ of three noise fields.
As for the noise two-point function, the map displaces the three noise
fields by the same velocity, so that the three noise fields form a tracer in redshift
space, with the kernels $Z_n|_{b\to3d'}$. In the mixed bispectrum the three
noise fields carry all three external momenta, so that the bracket
enters at zero total momentum. Only its mean over the long modes
survives, a constant at every loop order that is absorbed by
$A_{\rm shot}$. The mixed contributions of order $1/\bar n^2$ thus only
renormalize $A_{\rm shot}$ and have no non-trivial contribution at the
bispectrum level, just as the noise two-point function does not contain any
non-trivial contribution to the power spectrum
(Section~\ref{sec:modelP}), apart from the stochastic stress (Section~\ref{sec:mixedP}). The situation, however, changes for the
trispectrum, in which the bracket can carry an external deterministic leg. We discuss
this in the next section.

\section{Stochastic Counterterms: Trispectrum and Mixed Power Spectrum}
\label{sec:mixed}

\noindent In this section we extend the stochastic counterterms of
Section~\ref{sec:stoch} to the connected four-point function. The same noise fields with two deterministic fields
also generate the mixed sector of the two-loop power spectrum, which we compute here. Conceptually, at this order
the noise
construction of the previous section carries over, with the
noise operators \eqref{eq:noiseops} extended to one more order in $\delta$. Three technical features are new at four points. First, the $\mathcal{O}(\delta^2\epsilon)$
operators held over in
Section~\ref{sec:noiseops} 
appear at tree level. 
Second, two bilinear
composites can correlate with each other at an internal momentum of the one-particle-reducible four-point diagrams.
Third, the stochastic stress of Section~\ref{sec:stress} acquires non-local kernels
with a denominator at the internal momentum. This new non-local structure is required for the trispectrum renormalization.

We proceed in seven steps. First, we define the operators, the map and
the classes of contributions, with the general kernel of a noise
constant and the table of noise correlators. Second, we review the
kernels of the three classes. Third, we discuss the kernels that
survive as $k\to0$ and relate them to the mixed biases. Fourth, we
reduce the kernel set to a non-degenerate basis, list every amplitude
that the lower-order statistics or the dark-matter stress fix and count the remaining free parameters. 
Fifth, we compute the mixed loops of the two-loop power spectrum. Sixth, we discuss the mixed loops of the trispectrum and their nested counterterms. Finally, we
discuss the renormalization conditions. The construction of the kernels, their dictionaries, identities
and degeneracies are given in Section~8 of the Supplemental Material.

\subsection{Operators \& Classes}
\label{sec:triclasses}

\noindent At one loop the trispectrum contains diagrams with two, three and four
hard lines. Their UV limits are renormalized by stochastic counterterms
with two, one and zero deterministic legs, respectively. In this subsection we
construct the noise operators that these counterterms need, expand the
map to the required order and classify the 
trispectrum stochastic contributions.

A counterterm with two deterministic legs needs every noise operator of
\eqref{eq:noiseops} through second order in $\delta$. At this order two
new kinds of noise operators appear. 
The first is the $\theta$-twin of
each bilinear noise operator, built from $s_{ij}=t_{ij}-t^u_{ij}$ of
\eqref{eq:sijdef} in place of $t_{ij}$. 
It is required because the
velocity gradient $\d_iu_j=-t^u_{ij}$ is a legitimate building block
just like $t_{ij}$, but the two differ only from second order on. 
The second type  
spans trilinear noise operators, \textit{i.e.}\ 
noise tensors contracted with two tidal
tensors. 
It entered the bispectrum only inside the loop
\eqref{eq:Bmixloop}, while in the trispectrum it appears at tree level.
As in Section~\ref{sec:noiseops}, each noise tensor $X$ is displaced
from its Lagrangian position to the Eulerian coordinate, $X(\vx)\to X(\vq(\vx))$. 
For the linear noise fields we include
this shift through second order in $\delta$. Expanding $X(\vq(\vx))$ about
$\vx$ in powers of the displacement gives $X+\Delta_EX$, with
\begin{equation}\label{eq:shiftX}
\Delta_EX=-\big(\Psi^{(1)}_k+\Psi^{(2)}_k\big)\d_kX
+\tfrac12\Psi^{(1)}_k\Psi^{(1)}_l\,\d_k\d_lX
+\big(\Psi^{(1)}_l\d_l\Psi^{(1)}_k\big)\d_kX\,,
\end{equation}
where $\vPsi^{(1)}=-\nabla\nabla^{-2}\delta$ and $\vPsi^{(2)}$ is the
second-order displacement of \eqref{eq:Lndef}. The tensors that multiply
one tidal tensor need only the first-order shift $-\Psi^{(1)}_m\d_mX$. The twins and the trilinear noise operators appear for the first time and do not need 
shifts at the order we work in. We find
\begin{align}\label{eq:noiseops3shift}
Q_n={}&Q^{\rm free}_n+Q^{\rm lock}_n\,,\notag\\[3pt]
Q^{\rm free}_0={}&\epsilon+\Delta_E\epsilon
+\big(\mathcal{A}_{ij}-\Psi^{(1)}_m\d_m\mathcal{A}_{ij}\big)\,t_{ij}
+\big(\mathcal{A}'_{ijk}-\Psi^{(1)}_m\d_m\mathcal{A}'_{ijk}\big)\,\d_kt_{ij}
\notag\\
&+\big(\mathcal{A}''_{ijkl}-\Psi^{(1)}_m\d_m\mathcal{A}''_{ijkl}\big)\,
\d_i\d_jt_{kl}
+\mathcal{S}_{ij}\,s_{ij}+\mathcal{S}'_{ijk}\,\d_ks_{ij}
+\mathcal{S}''_{ijkl}\,\d_i\d_js_{kl}\notag\\
&+\mathcal{T}_{ijkl}\,t_{ij}t_{kl}+\mathcal{T}'_{ijklm}\,t_{ij}\,\d_mt_{kl}
+\mathcal{T}''_{ijklmn}\,t_{ij}\,\d_m\d_nt_{kl}
+\mathcal{T}'''_{ijklmn}\,\d_kt_{ij}\,\d_nt_{lm}
+O(\delta^3\epsilon)\,,\notag\\[3pt]
Q^{{\rm free},i}_1={}&\epsilon_i+\Delta_E\epsilon_i
+\big(\mathcal{C}_{ijk}-\Psi^{(1)}_m\d_m\mathcal{C}_{ijk}\big)\,t_{jk}
+\big(\mathcal{C}'_{ijkl}-\Psi^{(1)}_m\d_m\mathcal{C}'_{ijkl}\big)\,\d_jt_{kl}
+\mathcal{S}^{(1)}_{ijk}\,s_{jk}+\mathcal{S}'^{(1)}_{ijkl}\,\d_js_{kl}
\notag\\
&+\mathcal{T}^{(1)}_{ijklm}\,t_{jk}t_{lm}
+\mathcal{T}'^{(1)}_{ijklmn}\,t_{jk}\,\d_nt_{lm}
+O(\delta^3\epsilon)\,,\\[3pt]
Q^{{\rm free},ij}_2={}&\epsilon_{ij}+\Delta_E\epsilon_{ij}
+\big(\mathcal{D}_{ijkl}-\Psi^{(1)}_m\d_m\mathcal{D}_{ijkl}\big)\,t_{kl}
+\mathcal{S}^{(2)}_{ijkl}\,s_{kl}+\mathcal{T}^{(2)}_{ijklmn}\,t_{kl}t_{mn}
+O(\delta^3\epsilon)\,.\notag
\end{align}
Here $t_{ij}$ is the full non-linear tidal field, and $s_{ij}$ starts
at second order. Their kernels, per unit $\dL$ and per unit $\dL\dL$,
are
\begin{equation*}
t^{(1)}_{ij}=\hat p_i\hat p_j\,,\qquad
t^{(2)}_{ij}=\frac{K_iK_j}{K^2}\,F_2\,,\qquad
s^{(2)}_{ij}=\frac{K_iK_j}{K^2}\,\big(F_2-G_2\big)\,.
\end{equation*}
At first order in $\delta$, $Q^{\rm free}_n$ and the non-local part of $Q^{\rm lock}_1$ reduce to
\eqref{eq:noiseops}. The terms of $\mathcal{O}(\delta^3\epsilon)$ enter the trispectrum only through the mixed loops of
Section~\ref{sec:mixedhigh}, as they enter the bispectrum through \eqref{eq:Bmixloop}. Every noise tensor is again general, so that its traces,
which turn $t_{ij}$ into $\delta$, also cover the operators built from
$\delta$ and its derivatives.

The locked part $Q^{\rm lock}_n$ consists of the terms \eqref{eq:noiseopstaun}, now with 
the full
non-linear field $\delta$ (Section~8.7 of the Supplemental Material). In these terms, $\delta_\epsilon$ and $\bm u_\epsilon$ are
the responses to the complete stress, that is $\tau_\epsilon$ together with the mixed operators \eqref{eq:mixedstress}.
The rank-two operator has no locked term, so that $Q^{\rm lock}_2=0$. To first order in the long modes, the non-local
part of $Q^{\rm lock}_1$ is the term $\d_i\d_j\d_k\nabla^{-2}\big(\mathcal{B}_{jk,lm}\,t_{lm}\big)$ of
\eqref{eq:noiseops}, with the relabelling \eqref{eq:mixedties}. Its local part has the form of operators of
$Q^{\rm free}_n$ (Section~\ref{sec:mixedstress}). At second order in the long modes, the map turns $Q^{\rm lock}_n$ into
the kernel $\mathcal{Z}^\tau_2$ of \eqref{eq:Ztau2schem} for $\tau_\epsilon$, and into the kernel
$\mathcal{Z}^{\mathcal{B},{\rm full}}_2$ of \eqref{eq:ZB} and its analogues for the other two mixed stress operators. The non-local terms of
\eqref{eq:Qnonlocal} at this order are part of these kernels.

Next, we expand the RSD map. With the dressing of \eqref{eq:stochmap}
expanded one term further, the part of $\delta_s$ that is linear in the
noise and carries two deterministic legs is
\begin{align}\label{eq:deps3}
\delta_{\epsilon,(3)}(\vk)={}&\big[Q_0\big]^{(3)}
-ifk_z\Big(\big[Q_1^z\big]^{(3)}+\big[Q_0\,u_z\big]^{(3)}\Big)
-\tfrac12(fk_z)^2\Big(\big[Q_2^{zz}\big]^{(3)}
+2\big[Q_1^z\,u_z\big]^{(3)}+\big[Q_0\,u_zu_z\big]\Big)\notag\\
&+\tfrac i2(fk_z)^3\Big(\big[Q_2^{zz}u_z\big]^{(3)}
+\big[Q_1^z\,u_zu_z\big]\Big)
+\tfrac14(fk_z)^4\big[Q_2^{zz}u_zu_z\big]\,,
\end{align}
where $[\,\cdot\,]^{(3)}$ is the bracket of \eqref{eq:deps2} at third
order, which keeps the terms with two deterministic legs, and $u_z$ is
the full non-linear velocity. 
This is Eq.~\eqref{eq:deps2} pushed
one order further. 

We now sort the stochastic contributions. We write
$\delta_{\epsilon,(n)}$ for the part of $\delta_s$ that is linear in the
noise and carries $n-1$ deterministic legs, so that $\delta_{\epsilon,(1)}$ and
$\delta_{\epsilon,(2)}$ are \eqref{eq:depslin} and \eqref{eq:deps2}.
Ordered by powers of $1/\bar n$, the 
stochastic contributions with free parameters
fall into three classes,
\begin{align}\label{eq:triclasses}
S_3\ \Big(\tfrac{P_1P_2}{\bar n}\Big):&\ \
\big\langle Z_1\dL(\vk_1)\,Z_1\dL(\vk_2)\,\delta_\epsilon(\vk_3)\,
\delta_{\epsilon,(3)}(\vk_4)\big\rangle'
+\big\langle Z_1\dL(\vk_1)\,Z_1\dL(\vk_2)\,
\delta_{\epsilon,(2)}(\vk_3)\,\delta_{\epsilon,(2)}(\vk_4)\big\rangle'
+\text{perms}\,,\notag\\
S_2\ \Big(\tfrac{P_1}{\bar n^2}\Big):&\ \
\big\langle Z_1\dL(\vk_1)\,\delta_\epsilon(\vk_2)\,\delta_\epsilon(\vk_3)\,
\delta_{\epsilon,(2)}(\vk_4)\big\rangle'+\text{perms}\,,\\
S_1\ \Big(\tfrac{1}{\bar n^3}\Big):&\ \
\big\langle\delta_\epsilon\delta_\epsilon\delta_\epsilon
\delta_\epsilon\big\rangle'_c\,,\notag
\end{align}
each with an $\mathcal{O}(k^0)$ tree part and an $\mathcal{O}(k^2)$ counterterm part. They
renormalize the diagrams with two, three and four hard lines, that is
$T_{4211}$ and $T_{3311}$ for $S_3$, $T_{3221}$ for $S_2$ and $T_{2222}$
for $S_1$. 

Two further contributions carry no free parameter. The first is the
reducible tree-level diagram $\langle Z_2\dL^2\,Z_1\dL\,\delta_\epsilon\,
\delta_{\epsilon,(2)}\rangle'$. It is fixed by the mixed bispectrum \eqref{eq:Bmix} that now multiplies the deterministic kernel $Z_2$:
\begin{equation}\label{eq:S3red}
2Z_1(\vk_2)\PL(k_2)\;Z_2(-\vk_2,\vk_{12})\,\PL(k_{12})\;
Z^{\rm st}_2(\vk_3,\vk_4)+\text{perms}\,.
\end{equation}
The second, $S_2'$, has no deterministic external leg. 
It is sourced by the noise fields of
two bilinear composites $\delta_{\epsilon,(2)}$ that are contracted against
two separate linear noise fields, with one $\PL$ on a diagonal of the
quadrilateral. Altogether, the stochastic trispectrum is
\begin{align}\label{eq:Tstoch}
T^{\rm stoch}_s(\vk_1,\vk_2,\vk_3,\vk_4)={}&
\frac1{\bar n}\sum_{\{a,b\}}Z_1(\vk_a)Z_1(\vk_b)\PL(k_a)\PL(k_b)\,
\mathscr{G}_3(\vk_a,\vk_b;\vk_c,\vk_d)\notag\\
&+\frac2{\bar n}\sum_{\{c,d\}}\sum_{a\notin\{c,d\}}
Z_1(\vk_a)\PL(k_a)\,Z_2(-\vk_a,\vk_{ab})\PL(k_{ab})\,
\mathscr{G}_B(\vk_{ab};\vk_c,\vk_d)\notag\\
&+\frac1{\bar n^2}\sum_aZ_1(\vk_a)\PL(k_a)\,
\mathscr{G}_2(\vk_a;\vk_b,\vk_c,\vk_d)
+\frac1{\bar n^3}\,T_{\epsilon\epsilon\epsilon\epsilon}
(\vk_1,\ldots,\vk_4)\notag\\
&+\frac{(1+P_{\rm shot})^2}{\bar n^2}\Big[
\mathcal{Z}_1\big(\vk_{13},-\vk_1\big)\,
\mathcal{Z}_1\big(\vk_{24},-\vk_2\big)\,\PL(k_{13})
\;+\;11\ \text{perms}\Big]\,,
\end{align}
where $\vk_{ab}=\vk_a+\vk_b$, $\{a,b\}$ runs over the six unordered
pairs of external momenta and $\{c,d\}$ is the complementary pair. The second line
is \eqref{eq:S3red}, with $\mathscr{G}_B=\bar nZ^{\rm st}_2$ of
Section~\ref{sec:stochBmix}, and it depends only on the twelve amplitudes
\eqref{eq:stochamps}. The last line is $S_2'$, with the mixed kernel with
one deterministic leg
\begin{equation*}
\mathcal{Z}_1(\vk,\vq)=d_1+\frac{\vq\!\cdot\!\vk}{k^2}
+f\big(k_z+q_z\big)\frac{k_z}{k^2}\,,
\end{equation*}
where $\vk$ is the momentum of the deterministic leg and $\vq$ the noise momentum. 

$\mathscr{G}_3$, $\mathscr{G}_2$ and
$T_{\epsilon\epsilon\epsilon\epsilon}$ are new contributions. They are linear in the noise 
constants $c_n$ of the two-, three- and four-point noise correlators,
respectively. Each constant enters through its kernel $K^{(m)}[c_n]$,
with $m=3$, $2$ and $1$. The kernel is built from the kernels of the
noise fields of the correlator of $c_n$, with each deterministic leg
contracted with one external $\dL$ and the noise fields placed at the
external momenta in all possible ways. A stress constant $c_{\rm s}$ enters
through one kernel for each of its channels $c$.
Section~8.6 of the Supplemental Material gives the explicit kernels and their
normalization. The constants $c_n$ are
defined in Table~\ref{tab:noisecorr}, which collects every noise
correlator of this paper. Its first four groups repeat
Table~\ref{tab:PBcorr} with the amplitudes of the trispectrum, and the
remaining groups define the $43$ constants that are new at four points.

Let us comment on the relation to the 
non-local-in-time bias expansion.
At second order in $\delta$ the non-local-in-time expansion contains two parts of the tide. The linear tide grows
as $D$ and multiplies $\mathcal{A}_{ij}$. The second-order tide along the flow,
$t^{\rm fl}_{ij}=t^{(2)}_{ij}+\Psi^{(1)}_m\d_mt^{(1)}_{ij}$, grows as $D^2$ and multiplies its own effective noise
tensor $\mathcal{A}^{[2]}_{ij}$. At the Eulerian position the two parts give
$\big(\mathcal{A}_{ij}-\Psi^{(1)}_m\d_m\mathcal{A}_{ij}\big)\,t_{ij}
+\big(\mathcal{A}^{[2]}_{ij}-\mathcal{A}_{ij}\big)\,t^{\rm fl}_{ij}$. The first term is the tidal term of
\eqref{eq:noiseops3shift}. The twin $\mathcal{S}_{ij}s_{ij}$ with $\mathcal{S}_{ij}=\mathcal{A}_{ij}-\mathcal{A}^{[2]}_{ij}$
takes the place of the second term. The two differ by convective terms, since $s^{(2)}_{ij}+t^{\rm fl}_{ij}$ is not a
product of linear tides. The trace of this difference is local, $s^{(2)}_{ii}+t^{\rm fl}_{ii}=\delta^2$ by 
the continuity equation.
Its trace-free part enters through kernels with two deterministic fields. We have verified exactly that in $T_s$ these
kernels lie in the span of free amplitudes of $\mathscr{G}_3$, none of which is predicted by $B_s$ or by the stress
(Section~8.12 of the Supplemental Material). At
the order of this work the Eulerian operators \eqref{eq:noiseops3shift} are therefore equivalent to the
non-local-in-time expansion. Parts of the tide that grow faster than $D^2$ enter through the counterterms and the
stress. In $B_s$ and $T_s$ they change only free amplitudes, and in $P_s$ they produce the nested term of
Section~\ref{sec:mixedP}.

\begingroup
\footnotesize
\renewcommand{\arraystretch}{1.22}
\setlength{\LTpre}{8pt plus 2pt minus 6pt}
\begin{longtable}{@{}l@{\hspace{0.7em}}l@{\hspace{0.7em}}l@{\hspace{0.7em}}>{\raggedright\arraybackslash}p{5.6cm}@{}}
\caption{The noise correlators of this paper, read as in
Table~\ref{tab:PBcorr}. In an operator--operator correlator the first
field carries $\vq$ and the second $-\vq$. In the three-point
correlators with a noise operator and in the four-point correlators the
fields carry $\vq_0,\vq_1,\ldots$ in the order written, so that $\vq_0$
is the momentum of the first field. The fourth column gives, for each constant, the
indices $i$ of the amplitudes $c^{(m)}_i$ of the basis
\eqref{eq:Gfit} that it enters, with $m=3$, $2$, $1$ for a two-, three-
and four-point correlator. A dash marks a constant that does not enter
$T_s$ at the one-loop order.}
\label{tab:noisecorr}\\
\hline
correlator & terms & enters & amplitudes $c^{(m)}_i$\\
\hline
\endfirsthead
\multicolumn{4}{@{}l}{\emph{Table~\ref{tab:noisecorr}, continued.}}\\
\hline
correlator & terms & enters & amplitudes $c^{(m)}_i$\\
\hline
\endhead
\endfoot
\hline
\endlastfoot
\multicolumn{4}{@{}l}{\emph{Two-point, linear noise}}\\
$\langle\epsilon\,\epsilon\rangle'$ & $N_0+N_2k^2+N_4k^4$ & $P_s$, $B_{\rm mixed}$, $S_3$ & 39; 52; ---\\
$\langle\epsilon\,\epsilon_i\rangle'$ & $ik_i\big(M_0+M_2k^2\big)$ & $P_s$, $B_{\rm mixed}$, $S_3$ & 50; ---\\
$\langle\epsilon_i\,\epsilon_j\rangle'$ & $\delta_{ij}\big(A_0+A_2k^2\big)+k_ik_jA'_0$ & $P_s$, $B_{\rm mixed}$, $S_3$ & 48; ---; ---\\
$\langle\epsilon\,\epsilon_{ij}\rangle'$ & $\delta_{ij}\big(C_0+C_2k^2\big)+k_ik_jC'_0$ & $P_s$, $B_{\rm mixed}$, $S_3$ & 47; ---; ---\\
$\langle\epsilon_i\,\epsilon_{jk}\rangle'$ & $i\big[k_i\delta_{jk}D_0+k_{(j}\delta_{k)i}D'_0+k_ik_jk_kD''_0\big]$ & $P_s$ & ---\\
$\langle\epsilon_{ij}\,\epsilon_{kl}\rangle'$ & $\delta_{ij}\delta_{kl}E_0+\delta_{i(k}\delta_{l)j}E'_0$ & $P_s$ & ---\\[2pt]
\multicolumn{4}{@{}l}{\emph{Two-point, stochastic stress}}\\
$\langle\tau^{ab}_\epsilon\,\epsilon\rangle'$ & $\big(c_{\tau\epsilon}+c'_{\tau\epsilon}k^2\big)\delta^{ab}+c''_{\tau\epsilon}k^ak^b$ & $P_s$, $B_{\rm mixed}$, $S_3$ & 2, 3, 5, 8, 9, 11, 12, 15, 16, 19, 20, 22, 24, 27, 32, 34, 36, 41, 42, 45, 46, 49, 51, 52; ---; ---\\
$\langle\tau^{ab}_\epsilon\,\epsilon_i\rangle'$ & $i\big[c^{(1)}_{\tau\epsilon_u}k_i\delta^{ab}+c^{(2)}_{\tau\epsilon_u}k^{(a}\delta^{b)}_i\big]$ & $P_s$ & ---\\
$\langle\tau^{ab}_\epsilon\,\epsilon_{ij}\rangle'$ & $c^{(1)}_{\tau\epsilon_2}\delta^{ab}\delta_{ij}+c^{(2)}_{\tau\epsilon_2}\delta^{(a}_i\delta^{b)}_j$ & $P_s$ & ---\\
$\langle\tau^{ab}_\epsilon\,\tau^{cd}_\epsilon\rangle'$ & $c^{(1)}_{\tau\tau}\delta^{ab}\delta^{cd}+c^{(2)}_{\tau\tau}\delta^{a(c}\delta^{d)b}$ & $P_s$ & ---\\[2pt]
\multicolumn{4}{@{}l}{\emph{Three-point, linear noise and stress}}\\
$\langle\epsilon\,\epsilon\,\epsilon\rangle'$ & $A_{\rm shot}+N^{(3)}_2\sum_ik_i^2$ & $B_{\epsilon\epsilon\epsilon}$, $S_2$ & 14; 16\\
$\langle\epsilon\,\epsilon\,\epsilon_i\rangle'$ & $-ik_{3i}\,m_0$ & $B_{\epsilon\epsilon\epsilon}$, $S_2$ & 3, 7, 10, 11\\
$\langle\epsilon\,\epsilon\,\epsilon_{ij}\rangle'$ & $\delta_{ij}\,c^{(3)}_0$ & $B_{\epsilon\epsilon\epsilon}$, $S_2$ & 15\\
$\langle\epsilon\,\epsilon_i\,\epsilon_j\rangle'$ & $\delta_{ij}\,\alpha_0$ & $B_{\epsilon\epsilon\epsilon}$, $S_2$ & 1, 15\\
$\langle\tau^{ab}_\epsilon\,\epsilon\,\epsilon\rangle'$ & $c_{\tau\epsilon\epsilon}\,\delta^{ab}$ & $B_{\epsilon\epsilon\epsilon}$, $S_2$ & 2, 7, 8, 10--12, 16\\[2pt]
\multicolumn{4}{@{}l}{\emph{Linear noise and stress against a noise operator}}\\
$\langle\epsilon\,\mathcal{A}_{ij}\rangle'$ & $\delta_{ij}a^\epsilon_0+k_ik_ja^\epsilon_1+k^2\delta_{ij}a^\epsilon_2$ & $B_{\rm mixed}$, $S_3$ & 38; 49; 51\\
$\langle\epsilon_l\,\mathcal{A}_{ij}\rangle'$ & $i\big[k_l\delta_{ij}d^\epsilon_0+(k_i\delta_{lj}+k_j\delta_{li})d^\epsilon_1\big]$ & $B_{\rm mixed}$, $S_3$ & 1, 45; 16, 36, 41, 45, 50\\
$\langle\epsilon_{kl}\,\mathcal{A}_{ij}\rangle'$ & $\delta_{kl}\delta_{ij}e^\epsilon_0+(\delta_{ki}\delta_{lj}+\delta_{kj}\delta_{li})e^\epsilon_1$ & $B_{\rm mixed}$, $S_3$ & 40; 43\\
$\langle\epsilon\,\mathcal{A}'_{ijk}\rangle'$ & $i(\delta_{ij}k_k+\delta_{jk}k_i+\delta_{ik}k_j)g^\epsilon_0$ & $B_{\rm mixed}$, $S_3$ & 2, 42\\
$\langle\epsilon_l\,\mathcal{A}'_{ijk}\rangle'$ & $(\delta_{li}\delta_{jk}+\delta_{lj}\delta_{ik}+\delta_{lk}\delta_{ij})h^\epsilon_0$ & $B_{\rm mixed}$, $S_3$ & 41\\
$\langle\epsilon\,\mathcal{A}''_{ijkl}\rangle'$ & $(\delta_{ij}\delta_{kl}+\delta_{ik}\delta_{jl}+\delta_{il}\delta_{jk})j^\epsilon_0$ & $B_{\rm mixed}$, $S_3$ & 42\\
$\langle\epsilon\,\mathcal{C}_{ijk}\rangle'$ & $i\big[\delta_{jk}k_i\tilde g^\epsilon_0+(\delta_{ij}k_k+\delta_{ik}k_j)\tilde g^\epsilon_1\big]$ & $B_{\rm mixed}$, $S_3$ & 7, 41, 45; 8, 16, 36, 45, 50\\
$\langle\epsilon_l\,\mathcal{C}_{ijk}\rangle'$ & $\delta_{li}\delta_{jk}\tilde h^\epsilon_0+(\delta_{lj}\delta_{ik}+\delta_{lk}\delta_{ij})\tilde h^\epsilon_1$ & $B_{\rm mixed}$, $S_3$ & 44; 53\\
$\langle\epsilon\,\mathcal{C}'_{ijkl}\rangle'$ & $(\delta_{ij}\delta_{kl}+\delta_{ik}\delta_{jl}+\delta_{il}\delta_{jk})\tilde j^\epsilon_0$ & $B_{\rm mixed}$, $S_3$ & 41\\
$\langle\epsilon\,\mathcal{D}_{ijkl}\rangle'$ & $\delta_{ij}\delta_{kl}\tilde e^\epsilon_0+(\delta_{ik}\delta_{jl}+\delta_{il}\delta_{jk})\tilde e^\epsilon_1$ & $B_{\rm mixed}$, $S_3$ & 40; 43\\
$\langle\epsilon\,\mathcal{B}_{jk,lm}\rangle'$ & $\delta_{jk}\delta_{lm}c_{\epsilon B}+\delta_{j(l}\delta_{m)k}n^\epsilon_0$ & $B_{\rm mixed}$, $S_3$ & 45; 2--5, 7--9, 11, 12, 15, 16, 19, 20, 22, 24, 27, 29, 31, 32, 34, 36, 37, 41, 45, 46, 49, 50\\
$\langle\tau^{ab}_\epsilon\,\mathcal{A}^{cd}\rangle'$ & $c^{(1)}_{\tau A}\delta^{ab}\delta^{cd}+c^{(2)}_{\tau A}\delta^{a(c}\delta^{d)b}$ & $P_s$, $B_{\rm mixed}$, $S_3$ & 3--5, 15, 16, 19, 22, 45, 51; 2, 3, 6, 8--10, 16, 19, 20, 22, 24, 32, 36, 41, 45, 46, 49, 50\\
$\langle\tau^{ab}_\epsilon\,\mathcal{S}^{cd}\rangle'$ & $c^{(1)}_{\tau S}\delta^{ab}\delta^{cd}+c^{(2)}_{\tau S}\delta^{a(c}\delta^{d)b}$ & $S_3$ & 3, 5, 15, 16, 19, 20, 22, 24, 27; 34, 37\\
$\langle\tau^{ab}_\epsilon\,\mathcal{A}^{[3]cd}\rangle'$ & $c^{(1)}_{\tau A^{[3]}}\delta^{ab}\delta^{cd}+c^{(2)}_{\tau A^{[3]}}\delta^{a(c}\delta^{d)b}$ & $P_s$ & ---\\[2pt]
\multicolumn{4}{@{}l}{\emph{Noise operator against noise operator}}\\
$\langle\mathcal{A}_{ij}\,\mathcal{A}_{kl}\rangle'$ & $c^{(1)}_{AA}\delta_{ij}\delta_{kl}+c^{(2)}_{AA}\delta_{ij}q_kq_l+c^{(3)}_{AA}\delta_{ik}\delta_{jl}$ & $S_3$ & 13; 22; 14\\
 & $\;+\,c^{(4)}_{AA}\delta_{ik}\delta_{jl}q^2+c^{(5)}_{AA}\delta_{ik}q_jq_l$ & & 27; 32\\
  & $\;+\,c^{(6)}_{AA}\delta_{ij}\delta_{kl}q^2$ &  & 3, 5, 15, 16, 19, 22\\
$\langle\mathcal{A}_{ij}\,\mathcal{A}''_{klmn}\rangle'$ & $c^{(1)}_{AA''}\delta_{ij}\delta_{kl}\delta_{mn}+c^{(2)}_{AA''}\delta_{ik}\delta_{jl}\delta_{mn}$ & $S_3$ & 15; 2\\
$\langle\mathcal{A}_{ij}\,\mathcal{C}'_{klmn}\rangle'$ & $c_{AC'}\delta_{ij}\delta_{kl}\delta_{mn}$ & $S_3$ & 16\\
$\langle\mathcal{A}'_{ijk}\,\mathcal{A}'_{lmn}\rangle'$ & $c^{(1)}_{A'A'}\delta_{il}\delta_{jm}\delta_{kn}+c^{(2)}_{A'A'}\delta_{ij}\delta_{lm}\delta_{kn}$ & $S_3$ & 20; 3, 5, 19\\
$\langle\mathcal{A}_{ij}\,\mathcal{C}_{klm}\rangle'$ & $i\,c^{(1)}_{AC}\delta_{ik}\delta_{jl}q_m+i\,c^{(2)}_{AC}\delta_{ij}\delta_{kl}q_m$ & $S_3$ & 31; 1\\
  & $\;+\,i\,c^{(3)}_{AC}\delta_{ik}\delta_{lm}q_j+i\,c^{(4)}_{AC}\delta_{il}\delta_{jm}q_k$ &  & 7, 16; 8, 24\\
$\langle\mathcal{A}_{ij}\,\mathcal{D}_{klmn}\rangle'$ & $c^{(1)}_{AD}\delta_{ij}\delta_{kl}\delta_{mn}+c^{(2)}_{AD}\delta_{ij}\delta_{km}\delta_{ln}$ & $S_3$ & 17; 18\\
 & $\;+\,c^{(3)}_{AD}\delta_{im}\delta_{jn}\delta_{kl}+c^{(4)}_{AD}\delta_{ik}\delta_{jm}\delta_{ln}$ & & 23; 28\\
$\langle\mathcal{A}_{ij}\,\mathcal{B}_{kl,mn}\rangle'$ & $c^{(1)}_{AB}\delta_{ij}\delta_{kl}\delta_{mn}+c^{(2)}_{AB}\delta_{im}\delta_{jn}\delta_{kl}$ & $S_3$ & 19; 24\\
  & $\;+\,c^{(3)}_{AB}\delta_{ik}\delta_{jm}\delta_{ln}+c^{(4)}_{AB}\delta_{ij}\delta_{km}\delta_{ln}$ &  & 29; 4, 16, 19\\
$\langle\mathcal{C}_{ijk}\,\mathcal{C}_{lmn}\rangle'$ & $c^{(1)}_{CC}\delta_{il}\delta_{jk}\delta_{mn}+c^{(2)}_{CC}\delta_{im}\delta_{jk}\delta_{ln}$ & $S_3$ & 21; 25\\
 & $\;+\,c^{(3)}_{CC}\delta_{il}\delta_{jm}\delta_{kn}+c^{(4)}_{CC}\delta_{ij}\delta_{km}\delta_{ln}$ & & 26; 30\\[2pt]
\multicolumn{4}{@{}l}{\emph{$\theta$-twins against the linear noise}}\\
$\langle\mathcal{S}_{ij}\,\epsilon\rangle'$ & $c_{\epsilon S}\,q_iq_j$ & $S_3$ & 34\\
$\langle\mathcal{S}_{ij}\,\epsilon_k\rangle'$ & $i\,c_{\epsilon_uS}\,\delta_{ik}q_j$ & $S_3$ & 36\\
$\langle\mathcal{S}_{ij}\,\epsilon_{kl}\rangle'$ & $c_{\epsilon_2S}\,\delta_{ik}\delta_{jl}$ & $S_3$ & 33\\
$\langle\mathcal{S}^{(1)}_{ijk}\,\epsilon_l\rangle'$ & $c_{\epsilon_uS^{(1)}}\,\delta_{ij}\delta_{kl}$ & $S_3$ & 35\\[2pt]
\multicolumn{4}{@{}l}{\emph{Three-point with a noise operator}}\\
$\langle\mathcal{A}_{ij}\,\epsilon\,\epsilon\rangle'$ & $c^{(1)}_{\epsilon\epsilon A}\,\delta_{ij}+c^{(2)}_{\epsilon\epsilon A}\,q_{0i}q_{0j}+c^{(3)}_{\epsilon\epsilon A}\,\delta_{ij}q_0^2$ & $S_2$ & 4; 12; 2, 7, 8, 10, 12\\
$\langle\mathcal{A}_{ij}\,\epsilon\,\epsilon_k\rangle'$ & $i\,c_{\epsilon\epsilon_uA}\,\delta_{ik}q_{0j}$ & $S_2$ & 3, 7, 10, 11\\
$\langle\mathcal{A}''_{ijkl}\,\epsilon\,\epsilon\rangle'$ & $c_{\epsilon\epsilon A''}\,\delta_{ij}\delta_{kl}$ & $S_2$ & 8\\
$\langle\mathcal{A}_{ij}\,\epsilon_{kl}\,\epsilon\rangle'$ & $c^{(1)}_{\epsilon\epsilon_2A}\,\delta_{ij}\delta_{kl}+c^{(2)}_{\epsilon\epsilon_2A}\,\delta_{ik}\delta_{jl}$ & $S_2$ & 5; 9\\
$\langle\mathcal{A}_{ij}\,\epsilon_k\,\epsilon_l\rangle'$ & $c^{(1)}_{\epsilon_u\epsilon_uA}\,\delta_{ij}\delta_{kl}+c^{(2)}_{\epsilon_u\epsilon_uA}\,\delta_{ik}\delta_{jl}$ & $S_2$ & 6; 13\\
$\langle\mathcal{A}'_{ijk}\,\epsilon\,\epsilon_l\rangle'$ & $c_{\epsilon\epsilon_uA'}\,\delta_{ij}\delta_{kl}$ & $S_2$ & 7\\
$\langle\mathcal{B}_{ij,kl}\,\epsilon\,\epsilon\rangle'$ & $c^{(1)}_{\epsilon\epsilon B}\,\delta_{ij}\delta_{kl}+c^{(2)}_{\epsilon\epsilon B}\,\delta_{ik}\delta_{jl}$ & $S_2$ & 10; 11\\[2pt]
\multicolumn{4}{@{}l}{\emph{Four-point, linear noise and stress}}\\
$\langle\epsilon\,\epsilon\,\epsilon\,\epsilon\rangle'$ & $c^{(1)}_{\epsilon\epsilon\epsilon\epsilon}+c^{(2)}_{\epsilon\epsilon\epsilon\epsilon}\,q_0^2$ & $S_1$ & 1; 4\\
$\langle\epsilon_{ij}\,\epsilon\,\epsilon\,\epsilon\rangle'$ & $c_{\epsilon\epsilon\epsilon\epsilon_2}\,\delta_{ij}$ & $S_1$ & 2\\
$\langle\epsilon\,\epsilon\,\epsilon\,\epsilon_i\rangle'$ & $i\,c_{\epsilon\epsilon\epsilon\epsilon_u}\,q_{0i}$ & $S_1$ & 3\\
$\langle\epsilon\,\epsilon\,\epsilon_i\,\epsilon_j\rangle'$ & $c_{\epsilon\epsilon\epsilon_u\epsilon_u}\,\delta_{ij}$ & $S_1$ & 2\\
$\langle\tau^{ab}_\epsilon\,\epsilon\,\epsilon\,\epsilon\rangle'$ & $c_{\tau\epsilon\epsilon\epsilon}\,\delta^{ab}$ & $S_1$ & 3, 4\\[2pt]
\multicolumn{4}{@{}l}{\emph{Degenerate operators}}\\
\multicolumn{2}{@{}l@{\hspace{0.7em}}}{further terms of the above, other operator--operator pairs} & $T_s$ &\\
\multicolumn{2}{@{}l@{\hspace{0.7em}}}{other three-point correlators with a noise operator} & $S_2$ &\\
\multicolumn{2}{@{}l@{\hspace{0.7em}}}{$\mathcal{T}$, $\mathcal{B}'$, $\mathcal{S}'$, $\mathcal{S}''$, $\mathcal{S}'^{(1)}$, $\mathcal{S}^{\mathcal{B}}$, $\mathcal{S}^{(2)}$ against any field} & $T_s$ & \\
\multicolumn{2}{@{}l@{\hspace{0.7em}}}{$\langle\tau_\epsilon\,\mathcal{T}\rangle'$, $\langle\tau_\epsilon\,\epsilon\,\mathcal{A}\rangle'$} & $T_s$ & \\
\end{longtable}
\endgroup

\subsection{Stochastic Kernels}
\label{sec:trikernels}

\noindent Each class of \eqref{eq:triclasses} is linear in the noise constants of
Table~\ref{tab:noisecorr}, but the kernels of different constants are
not independent. In this subsection we reduce the kernels of each class
to a basis and identify the amplitudes that are new at four points and those that the
lower statistics already measure. The construction of the kernels and the
kernel identities are given in Section~8 of the Supplemental Material.

Like the generators of the mixed bispectrum (Section~\ref{sec:stochBmix}),
these kernels obey identities. 
To simplify the treatment, we keep a maximal independent
subset as a (degenerate) basis, on which each class reads
\begin{equation}\label{eq:Gfit}
\mathscr{G}_3=\sum_{i=1}^{53}c^{(3)}_iK^{(3)}_i\,,\qquad
\mathscr{G}_2=\sum_{i=1}^{16}c^{(2)}_iK^{(2)}_i\,,\qquad
T_{\epsilon\epsilon\epsilon\epsilon}=\sum_{i=1}^{4}c^{(1)}_iK^{(1)}_i\,.
\end{equation}
The amplitude of each basis kernel is a combination of noise constants. 
The amplitudes are redshift-dependent numbers, and the kernels are real polynomials in $f$.
We will refer to this degenerate set as the ``$f$-graded basis'' in what follows.

We order kernels in each set by constraints imposed by lower statistics. 
In particular, a kernel of $S_3$ has the same fields as a kernel of the mixed bispectrum
assembled with one deterministic leg instead of two, 
which we call its
\emph{bispectrum image}. In the same way, a kernel of $S_2$ has an image
in $B_{\epsilon\epsilon\epsilon}$, and the images without deterministic legs are
kernels of $P_s$. 
The first group of the basis consists of combinations
of constants whose images cancel, so that only the trispectrum probes
them. 
The second consists of the kernels of constants that are new at
four points, whose power spectrum and bispectrum images vanish by definition. The third consists of the kernels of
constants that $P_s$ or $B_s$ already measure, and their images fix
these amplitudes. All basis kernels are of order $k^2$, except
$K^{(1)}_1$, $K^{(2)}_4$, $K^{(2)}_{14}$, $K^{(3)}_{13}$, $K^{(3)}_{14}$,
$K^{(3)}_{38}$ and $K^{(3)}_{39}$, which are of order $k^0$
(Section~\ref{sec:trik0}).

\textbf{The class $S_1$.} The simplest class is the trispectrum of the
linear noise fields alone,
$T_{\epsilon\epsilon\epsilon\epsilon}=\langle\delta_\epsilon\,
\delta_\epsilon\,\delta_\epsilon\,\delta_\epsilon\rangle'_c$, the
four-point analogue of the pure-noise bispectrum of
Section~\ref{sec:stochBnoise}. Momentum conservation leaves one
isotropic and one anisotropic quadratic invariant of four vectors, so
that its general form is
\begin{equation}\label{eq:Teeee}
T_{\epsilon\epsilon\epsilon\epsilon}(\vk_1,\ldots,\vk_4)=T_{\rm shot}
+t_1\sum_ak_a^2+t_6\sum_ak_{az}^2\,,
\end{equation}
with $T_{\rm shot}=1$ and $t_1=t_6=0$ for Poisson noise in the units of
\eqref{eq:Tstoch}. Four constants give independent kernels,
\begin{equation}\label{eq:S1kern}
K^{(1)}_1=K^{(1)}\big[c^{(1)}_{\epsilon\epsilon\epsilon\epsilon}\big]=24\,,\qquad
K^{(1)}_2=K^{(1)}\big[c_{\epsilon\epsilon\epsilon\epsilon_2}\big]
=-3f^2\sum_ak_{az}^2\,,\qquad
K^{(1)}_4=K^{(1)}\big[c^{(2)}_{\epsilon\epsilon\epsilon\epsilon}\big]
=6\sum_ak_a^2\,,
\end{equation}
and $K^{(1)}_3=K^{(1)}[c_{\epsilon\epsilon\epsilon\epsilon_u}]$, while
the kernels of $c_{\epsilon\epsilon\epsilon_u\epsilon_u}$ and of the
stress lie in their span.

\textbf{The class $S_2$.} The class $S_2$ correlates one deterministic leg
$Z_1\dL(\vk_a)$ with three noise fields, one of which carries the other
deterministic leg.
Its sixteen basis kernels fall into the
three groups specified above. The first three are the combinations
\begin{equation}\label{eq:S2hidden}
K^{(2)}_1=K^{(2)}[c^{(3)}_0]+K^{(2)}[\alpha_0]\,,\qquad
K^{(2)}_2=\tfrac27K^{(2)}[N^{(3)}_2]
+K^{(2)}[c_{\tau\epsilon\epsilon};b_1]\,,\qquad
K^{(2)}_3=\tfrac87K^{(2)}[m_0]+K^{(2)}[c_{\tau\epsilon\epsilon}]\,,
\end{equation}
whose images in $B_{\epsilon\epsilon\epsilon}$ vanish. The next ten are
the kernels of the new constants of the three-point group with a noise
operator, and the last three are the kernels of the constants that appear in 
$B_{\epsilon\epsilon\epsilon}$,
\begin{equation}
\label{eq:S2kern}
\begin{aligned}
K^{(2)}_{4,\ldots,13}&=K^{(2)}\big[c^{(1)}_{\epsilon\epsilon A},\,
c^{(1)}_{\epsilon\epsilon_2A},\,c^{(1)}_{\epsilon_u\epsilon_uA},\,
c_{\epsilon\epsilon_uA'},\,c_{\epsilon\epsilon A''},\,
c^{(2)}_{\epsilon\epsilon_2A},\,c^{(1)}_{\epsilon\epsilon B},\,
c^{(2)}_{\epsilon\epsilon B},\,c^{(2)}_{\epsilon\epsilon A},\,
c^{(2)}_{\epsilon_u\epsilon_uA}\big]\,,\\
K^{(2)}_{14,15,16}&= 
K^{(2)}\big[A_{\rm shot},
\,c^{(3)}_0,\,N^{(3)}_2\big]\,.
\end{aligned}
\end{equation}
The last the kernels in the last line 
depend on the same combinations of parameters
that appear in the bispectrum, \textit{i.e.}\ the 
bispectrum images $N^{(3)}_2-\tfrac27b_1c_{\tau\epsilon\epsilon}$, $c^{(3)}_0-\alpha_0$. 
Explicitly, these bispectrum images 
are constructed by splitting the kernels 
into those that span the bispectrum null directions \eqref{eq:S2hidden} and those that match the bispectrum combinations,
i.e.
\be 
\begin{split}
&\tfrac12c^{(3)}_0K^{(2)}\big[c^{(3)}_0\big]+\tfrac12\alpha_0K^{(2)}\big[\alpha_0\big]=\\
&\tfrac12\big(c^{(3)}_0-\alpha_0\big)K^{(2)}\big[c^{(3)}_0\big]+\tfrac12\alpha_0K^{(2)}\big[c^{(3)}_0\big]
+\tfrac12\alpha_0K^{(2)}\big[\alpha_0\big]
\equiv\tfrac12\big(c^{(3)}_0-\alpha_0\big)K^{(2)}_{15}+\tfrac12\alpha_0K^{(2)}_1\,.
\end{split}
\ee 
The bispectrum amplitudes
$A_{\rm shot}$ and $a_1$ thus fix the coefficients of $K^{(2)}_{14}$
and $K^{(2)}_{16}$. The coefficient 
of $K^{(2)}_{15}$ contains the 
same combination as $a_6$ at order $f^2$, but it fails to reproduce
$a_6$ exactly because it does not contain the $\mathcal{O}(f)$ terms of $a_6$.

\textbf{The class $S_3$.} The class $S_3$ correlates two noise fields
with two deterministic legs $Z_1\dL(\vk_a)$ and $Z_1\dL(\vk_b)$, and it
carries
most of the new parameters. Its fifty-three kernels fall into the
same three groups: twelve null combinations, twenty-five kernels of
constants that are new at four points, and sixteen kernels of constants
of $P_s$ and $B_s$. 

The first twelve, $K^{(3)}_{1,\ldots,12}$, are
combinations whose images vanish (Section~8.11 of the Supplemental Material).
Each is an instance of the fifteen null
directions of the mixed bispectrum. 
Four of them, $K^{(3)}_1$,
$K^{(3)}_2$, $K^{(3)}_7$ and $K^{(3)}_8$, involve only the noise of the
tracer, through correlators of the linear noise with its noise
operators. The other eight contain the stress stochasticity. 

The
next group of twenty-five are the kernels of the constants that are new at four
points:
\begin{equation*}
\begin{aligned}
K^{(3)}_{13,\ldots,24}&=K^{(3)}\big[c^{(1)}_{AA},\,c^{(3)}_{AA},\,
c^{(1)}_{AA''},\,c_{AC'},\,c^{(1)}_{AD},\,c^{(2)}_{AD},\,c^{(1)}_{AB},\,
c^{(1)}_{A'A'},\,c^{(1)}_{CC},\,c^{(2)}_{AA},\,c^{(3)}_{AD},\,
c^{(2)}_{AB}\big]\,,\\
K^{(3)}_{25,\ldots,37}&=K^{(3)}\big[c^{(2)}_{CC},\,c^{(3)}_{CC},\,
c^{(4)}_{AA},\,c^{(4)}_{AD},\,c^{(3)}_{AB},\,c^{(4)}_{CC},\,
c^{(1)}_{AC},\,c^{(5)}_{AA},\,c_{\epsilon_2S},\,c_{\epsilon S},\,
c_{\epsilon_uS^{(1)}},\,c_{\epsilon_uS},\,c^{(2)}_{\tau S}\big]\,.
\end{aligned}
\end{equation*}
Their images vanish, \textit{i.e.}\ they do not have three-point contributions. The last sixteen
are the kernels of the constants of $P_s$ and $B_s$, which have non-trivial images:
\begin{equation*}
K^{(3)}_{38,\ldots,53}=K^{(3)}\big[a^\epsilon_0,\,N_0,\,e^\epsilon_0,\,
h^\epsilon_0,\,j^\epsilon_0,\,e^\epsilon_1,\,\tilde h^\epsilon_0,\,
c_{\epsilon B},\,n^\epsilon_0,\,C_0,\,A_0,\,a^\epsilon_1,\,M_0,\,
a^\epsilon_2,\,N_2,\,\tilde h^\epsilon_1\big]\,.
\end{equation*}
Here $K^{(3)}[n^\epsilon_0]$ denotes the kernel that the structure $\delta_{j(l}\delta_{m)k}$ of
$\langle\epsilon\,\mathcal{B}_{jk,lm}\rangle'$ produces through the non-local operator \eqref{eq:Qnonlocal}, per unit
amplitude. 
It serves as a basis kernel. 
At second order in the long modes, 
$n^\epsilon_0$
multiplies the full kernel $\mathcal{Z}^{\mathcal{B},{\rm full}}_2$ of \eqref{eq:ZB}, which also contains the locked
contributions and the evolution of the local responses. The sum of all its contributions is the
complete kernel, which we call $K^{(3)}_{\rm full}[n^\epsilon_0]$~(Section~\ref{sec:trilocked}). 
Let us show explicitly how the first and the third group are related. The amplitudes $c_{\epsilon B}$ and
$d^\epsilon_0$ have the same bispectrum
kernel (or image), $fZ^{{\rm st},7}_2=f(k_{1z}^2+k_{2z}^2)$. The bispectrum
therefore is only sensitive to $c_{\epsilon B}+d^\epsilon_0$ inside $\tilde n_7$
of \eqref{eq:stochamps}. However, their trispectrum kernels differ. Keeping
$K^{(3)}_{45}=K^{(3)}[c_{\epsilon B}]$ as the representative and writing
$K^{(3)}_1=K^{(3)}[d^\epsilon_0]-K^{(3)}[c_{\epsilon B}]$, we find
\begin{equation*}
c_{\epsilon B}\,K^{(3)}[c_{\epsilon B}]+d^\epsilon_0\,K^{(3)}[d^\epsilon_0]
=\big(c_{\epsilon B}+d^\epsilon_0\big)K^{(3)}_{45}+d^\epsilon_0\,K^{(3)}_1\,.
\end{equation*}
The first coefficient is the one the bispectrum measures, and the second
multiplies a kernel to which only the trispectrum is sensitive. Which constant of a
degenerate pair serves as the representative is a matter of convention.

The closed forms of the kernels are rational functions of $k_i^2$,
$\vk_i\!\cdot\!\vk_j$, $k_{iz}$ and $f$. They are given in \ancfile{stoch\_kernels.m} (typeset in
Section~9 of the Supplemental Material), together with every constant and its term. The five longest kernels,
$K^{(3)}_{9}$--$K^{(3)}_{12}$ and $K^{(3)}_{37}$, carry the stress with two
deterministic legs through $\mathcal{Z}^\tau_2$ of \eqref{eq:Ztau2schem}, or the
$\theta$-twin against the stress. Their numerators contain up to $4700$ terms over a
common denominator, and are written out in Appendix~A of the Supplemental Material.

\subsection{\texorpdfstring{$O(k^0)$}{O(k0)} Kernels \& Mixed Biases}
\label{sec:trik0}

\noindent In this subsection we focus on the part of the stochastic trispectrum
at order $k\to0$, and connect it to
the lower statistics, $P_{\rm shot}$, $B_{\rm shot}$ and the mixed
biases $d_1$, $d_2$ and $d_{\Gal}$ of \eqref{eq:ddef}. We also introduce
the three-point mixed bias $d'_1$. The $k^0$ kernels have the same 
power counting as the 
tree-level trispectrum, so their inclusion is necessary even before the loops.  
The $k^0$ kernels are
\begin{equation}\label{eq:K0kernels}
\begin{aligned}
K^{(3)}_{13}&=4\,,\qquad
K^{(3)}_{14}=4\,\frac{(\vk_a\!\cdot\!\vk_b)^2}{k_a^2k_b^2}\,,\\
K^{(3)}_{38}&=4\big[F_2(\vk_a,\vk_b)-1\big]
+2fk_{ab,z}\Big(\frac{k_{az}}{k_a^2}+\frac{k_{bz}}{k_b^2}\Big)\,,\\
K^{(3)}_{39}&=4\big[1-F_2(\vk_a,\vk_b)\big]
+4f\mu_{ab}^2\,G_2(\vk_a,\vk_b)
-2fk_{ab,z}\Big(\frac{k_{az}}{k_a^2}+\frac{k_{bz}}{k_b^2}\Big)
+2f^2k_{ab,z}^2\,\frac{k_{az}k_{bz}}{k_a^2k_b^2}\,,\\
K^{(2)}_4&=6\,,\qquad K^{(2)}_{14}=-12+6f\mu_a^2\,,\qquad
K^{(1)}_1=24\,,
\end{aligned}
\end{equation}
where $\vk_{ab}=\vk_a+\vk_b$, $\mu_{ab}=k_{ab,z}/k_{ab}$ and
$\mu_a=k_{az}/k_a$. Using the SPT kernel 
$Z_2$ of
\eqref{eq:Z2b} we can write 
$K^{(3)}_{38}=4(\d Z_2/\d b_1-1)$ and
$K^{(3)}_{39}=4(1+Z_2|_{b_1=-1,\,b_2=\gamma_2=0})$. The whole $\mathcal{O}(k^0)$ part of
the class $S_3$ kernel therefore has the form of a deterministic kernel,
\begin{equation}\label{eq:G3k0}
\mathscr{G}_3\big|_{O(k^0)}
=c^{(3)}_{13}K^{(3)}_{13}+c^{(3)}_{14}K^{(3)}_{14}
+a^\epsilon_0K^{(3)}_{38}+\tfrac12N_0K^{(3)}_{39}
=2N_0\,Z_2(\vk_a,\vk_b)\Big|_{b_1\to2d_1,\;b_2\to2d_2,\;
\gamma_2\to2d_{\Gal}}\,,
\end{equation}
where $N_0=1+P_{\rm shot}$ and we used the mixed biases of \eqref{eq:ddef}. Equation \eqref{eq:G3k0} is the four-point analogue
of the $\mathcal{O}(k^0)$ part of \eqref{eq:Z2st},
$\bar nZ^{\rm st}_2|_{O(k^0)}=N_0Z_1(\vk_3)|_{b_1\to2d_1}$. In both, the
response of the two-point noise to the long modes is a tracer kernel,
with the biases $2d_i$.

The same vertex $\mathscr{G}_3$ also enters the bispectrum as a mixed loop contribution. Its two deterministic legs can close on the second-order kernel of the
third field, which gives the $22$-type mixed loop
\be\label{eq:B22close}
\begin{split}
B^{22}_{\rm mixed}(\vk_1,\vk_2,\vk_3)&=\frac1{\bar n}\int_{\vq}
Z_2(\vq,\vk_1-\vq)\,\mathscr{G}_3(-\vq,\vq-\vk_1;\vk_2,\vk_3)\,
\PL(q)\PL(|\vk_1-\vq|)+\text{2 cyc.}\\
&=\frac{N_0}{\bar n}\,2\!\int_{\vq}\!
Z_2(\vq,\vk_1-\vq)\,Z_2(\vq,\vk_1-\vq)\big|_{b\to2d}\,
\PL(q)\PL(|\vk_1-\vq|)+\text{2 cyc.}\,,
\end{split}
\ee
which is the $\mathcal{P}_{22}$ part of \eqref{eq:Bmixloop}. At $P_{\rm shot}=0$, $B_{\rm shot}=1$ and
$2d_i=b_i$ it is the $P_{22}$ part of the Poisson term
$\bar n^{-1}P^{\rm 1-loop}_{gg}(k_1)$. The trispectrum thus depends at
tree level on the vertex that enters $B_s$ only through a loop integral. 

Our computation unveils a perturbative
origin of the mixed loop contributions
at the second order.
The mixed biases are combinations of
the constants of the noise operators. 
Writing $d^{\mathcal{T}}_2$ and $d^{\mathcal{T}}_{\Gal}$ for the
constants of the trilinear noise operator and $d_\theta$ for the constant of the
$\theta$-twin $\mathcal{S}_{ij}s_{ij}$ of \eqref{eq:noiseops3shift}, whose
correlators are listed in Table~\ref{tab:noisecorr} (Section~8.9 of the Supplemental Material), we find
\begin{equation*}
d_2=d^{\mathcal{T}}_2-2d_1+\frac{c^{(1)}_{AA}+c^{(3)}_{AA}}{N_0}\,,\qquad
d_{\Gal}=d^{\mathcal{T}}_{\Gal}-\tfrac27d_\theta
+\frac{c^{(3)}_{AA}}{2N_0}\,.
\end{equation*}
 The term $-2d_1$ above stems from the flow terms.
At the order we work in, these contributions are indistinguishable from the perturbative operator ansatz $\delta_g\supset (d_2 \delta^2 +d_{\mathcal G}{\mathcal G}_2)\epsilon$.

The class $S_2$ is the three-point counterpart
of the tree-level mixed stochasticity. With one deterministic leg the three
noise fields of \eqref{eq:dprimedef} give the $\mathcal{O}(k^0)$ part of
$\mathscr{G}_2$, to which only $K^{(2)}_4$ and
$K^{(2)}_{14}$ contribute,
\begin{equation}\label{eq:G2k0}
\mathscr{G}_2\big|_{O(k^0)}=c^{(2)}_4K^{(2)}_4+c^{(2)}_{14}K^{(2)}_{14}
=A_{\rm shot}\,Z_1(\vk_a)\big|_{b_1\to3d'_1}
=A_{\rm shot}\big(3d'_1+f\mu_a^2\big)\,,
\end{equation}
with $c^{(2)}_4=\tfrac12c^{(1)}_{\epsilon\epsilon A}$ and
$c^{(2)}_{14}=\tfrac16A_{\rm shot}$. The
three-point mixed bias 
from the perturbative
perspective
is therefore
\begin{equation}\label{eq:dprime1}
d'_1=\frac{c^{(1)}_{\epsilon\epsilon A}}{A_{\rm shot}}-\frac23\,.
\end{equation}
The coefficient $-\tfrac23$
stems from the flow terms of the noise fields.

\subsection{Degeneracies \& Locked Amplitudes}
\label{sec:trilocked}

\noindent So far our discussion was based on
a degenerate set of kernels, in which we formally treated kernels with different
powers of $f$ differently. 
This was a bookkeeping choice. In this subsection
we derive the basis that is non-degenerate with respect to the momentum structure. Only such bases are relevant in data analyses that treat
every kernel coefficient as a free function. 
This will allow us to reduce the number of kernels by absorbing the coefficients of the
degenerate contributions. 

In addition, the kernel coefficients
are constrained by their images, and by the locks of the dark-matter
stress, \textit{i.e.}\ the constraints imposed on the operators built from the
stress tensor. In this subsection we implement
all these physical constraints to reduce the 
number of kernels and free coefficients to a 
minimal consistent set.

If we treat $f$ as a constant, eight kernels of $S_3$, four of
$S_2$ and one of $S_1$ become combinations of the others
(Secs.~8.8, 8.10 and 8.11 of the Supplemental Material). We use this to eliminate the kernels $K^{(3)}_{19,21,24,26,44,45,47,53}$,
$K^{(2)}_{7,10,13,15}$ and $K^{(1)}_3$. 
Their coefficients are absorbed into 
effective
amplitudes of the kept kernels,
\begin{equation}\label{eq:ceff}
K_d=\sum_{i\in{\rm kept}}r_{d,i}(f)\,K_i\quad\Longrightarrow\quad
\bar c_i=c_i+\sum_{d\ {\rm dropped}}r_{d,i}(f)\,c_d\,,\qquad
i\in{\rm kept}\,.
\end{equation}
A fit to data determines only the $\bar c_i$. In $S_3$, eight kept amplitudes absorb the
eliminated ones,
\begin{equation}\label{eq:S3abs}
\begin{aligned}
\bar c^{(3)}_{8}&=c^{(3)}_{8}+2f\,c^{(3)}_{26}\,, &
\bar c^{(3)}_{16}&=c^{(3)}_{16}-2f\,c^{(3)}_{21}+f\,c^{(3)}_{44}+c^{(3)}_{53}\,, &
\bar c^{(3)}_{17}&=c^{(3)}_{17}-\tfrac{2}{f}\,c^{(3)}_{19}-2\,c^{(3)}_{21}\,,\\
\bar c^{(3)}_{18}&=c^{(3)}_{18}+2\,c^{(3)}_{45}+2f\,c^{(3)}_{44}+f\,c^{(3)}_{47}+2\,c^{(3)}_{53}\,, &
\bar c^{(3)}_{23}&=c^{(3)}_{23}-\tfrac{2}{f}\,c^{(3)}_{24}-2\,c^{(3)}_{26}\,, &
\bar c^{(3)}_{25}&=c^{(3)}_{25}+f\,c^{(3)}_{44}\,,\\
\bar c^{(3)}_{33}&=c^{(3)}_{33}-f\,c^{(3)}_{47}\,, &
\bar c^{(3)}_{35}&=c^{(3)}_{35}+c^{(3)}_{53}\,, &&
\end{aligned}
\end{equation}
while the eliminated amplitudes of the third group, $c^{(3)}_{44}$,
$c^{(3)}_{45}$, $c^{(3)}_{47}$ and $c^{(3)}_{53}$, are moved onto bispectrum predictions. In $S_2$, four kept amplitudes absorb the eliminated ones,
\begin{equation}\label{eq:S2abs}
\begin{aligned}
\bar c^{(2)}_{1}&=c^{(2)}_{1}+\tfrac{1}{f}c^{(2)}_{13}\,, &
\bar c^{(2)}_{5}&=c^{(2)}_{5}-\tfrac{2}{f}\big(c^{(2)}_{7}+c^{(2)}_{10}
-c^{(2)}_{13}\big)-2c^{(2)}_{15}\,,\\
\bar c^{(2)}_{6}&=c^{(2)}_{6}-\tfrac{2}{f}\big(c^{(2)}_{7}-c^{(2)}_{13}\big)\,, &
\bar c^{(2)}_{9}&=c^{(2)}_{9}-c^{(2)}_{13}+f\,c^{(2)}_{15}\,.
\end{aligned}
\end{equation}
As mentioned earlier, the amplitude $c^{(2)}_{15}$ contains the $f^2$ part of $a_6$ but not the full combination of constants of $a_6$, so that $a_6$ does not appear in the  
trispectrum. In $S_1$,
$\bar c^{(1)}_2=c^{(1)}_2-\tfrac2{3f}c^{(1)}_3$, and the amplitudes of
\eqref{eq:Teeee} are
\begin{equation}\label{eq:Teeeefit}
T_{\rm shot}=24\,\bar c^{(1)}_1\,,\qquad t_1=6\,\bar c^{(1)}_4\,,\qquad
t_6=-3f^2\,\bar c^{(1)}_2\,.
\end{equation}

Next, we turn to the physical constraint imposed
by the dark matter stress. 
A stress correlator has one
constant $c_{\rm s}$, so its channel $c$ 
depends on $\beta_cc_{\rm s}$,
\eqref{eq:Ztauchannels}. 
The mixed operators of the stress (Section~\ref{sec:mixedstress}) also contribute to $S_3$. Their fields are
part of $Q^{\rm lock}_n$ in \eqref{eq:noiseops3shift}. At second order in the long modes, they enter the trispectrum
through the full kernel $\mathcal{Z}^{\mathcal{B},{\rm full}}_2$ of \eqref{eq:ZB}, which multiplies $\mathcal{B}_{ab,cd}$ and therefore
carries the noise constants of the correlators of $\mathcal{B}_{ab,cd}$. Besides the terms of \eqref{eq:Qnonlocal}, this
kernel contains the locked contributions and the evolution of the local responses. For every constant except
$n^\epsilon_0$, these additional terms are degenerate with the kernels of free constants of the tracer. The kernels 
multiplying $n^\epsilon_0$ are 
degenerate with the kernels of two
constants of the stress: the complete kernel of $n^\epsilon_0$ obeys (Section~8.11 of the Supplemental Material)
\begin{equation}\label{eq:ne0kernel}
K^{(3)}_{\rm full}\big[n^\epsilon_0\big]\simeq\tfrac{21}2\,K^{(3)}\big[c_{\tau\epsilon}\big]
-\tfrac{140}{99}\,K^{(3)}\big[c^{(2)}_{\tau S}\big]\,,
\end{equation}
where $\simeq$ denotes equality up to kernels of free constants. This degeneracy implies
that, up to free constants of the tracer, $n^\epsilon_0$ enters $P_s$, $B_s$ and the trispectrum
only 
through the combinations
\begin{equation}\label{eq:ne0absorb}
\bar c_{\tau\epsilon}=c_{\tau\epsilon}+\tfrac{21}2\,n^\epsilon_0\,,\qquad
\bar c^{(2)}_{\tau S}=c^{(2)}_{\tau S}-\tfrac{140}{99}\,n^\epsilon_0\,.
\end{equation}
In total, seven amplitudes of $S_3$ are dictated by the stress
and its mixed operators alone and are not touched by the above $f$-dependent relations. They are
\begin{align}
\bar c^{(3)}_{11}&=\bar c_{\tau\epsilon}\,, &
\bar c^{(3)}_{12}&=b_1\bar c_{\tau\epsilon}\,, &
\bar c^{(3)}_{37}&=\bar c^{(2)}_{\tau S}\,,\notag\\
\bar c^{(3)}_{10}&=c^{(2)}_{\tau A}\,, &
\bar c^{(3)}_{6}&=b_1c^{(2)}_{\tau A}\,, &
\bar c^{(3)}_{46}&=\tfrac2{21}\bar c_{\tau\epsilon}-\tfrac6{35}c^{(2)}_{\tau A}\,,\notag\\
\bar c^{(3)}_{9}&=\mathrlap{\big(\tfrac37\gamma_2+\tfrac1{14}\gamma_{31}\big)\,\bar c_{\tau\epsilon}
+\big(-\tfrac{27}{35}\gamma_2+\tfrac9{10}\gamma_{21}\big)\,c^{(2)}_{\tau A}\,.}\label{eq:taucbar}
\end{align}
After the elimination of the stress noise constants, the stress-only amplitudes
obey
\begin{equation}\label{eq:S3ties}
\begin{gathered}
\bar c^{(3)}_{12}=b_1\,\bar c^{(3)}_{11}\,,\qquad \bar c^{(3)}_{6}=b_1\,\bar c^{(3)}_{10}\,,\qquad
\bar c^{(3)}_{9}=\big(\tfrac37\gamma_2+\tfrac1{14}\gamma_{31}\big)\bar c^{(3)}_{11}
+\big(-\tfrac{27}{35}\gamma_2+\tfrac9{10}\gamma_{21}\big)\bar c^{(3)}_{10}\,,\\
\bar c^{(3)}_{46}=\tfrac2{21}\bar c^{(3)}_{11}-\tfrac6{35}\bar c^{(3)}_{10}\,.
\end{gathered}
\end{equation}
The seven stress-only amplitudes therefore depend on three free
parameters, $\bar c_{\tau\epsilon}$, $c^{(2)}_{\tau A}$ and $\bar c^{(2)}_{\tau S}$. A model that ignored their common origin would treat
them as seven independent amplitudes. This holds if the noise coefficients of the stress grow as $D^2$, for
which the rule \eqref{eq:Psitot} coincides with the non-local-in-time bias expansion. For a general time dependence two of
the four relations are lost, and the trispectrum acquires two more free parameters per tracer, which enter the
mixed power spectrum (Appendix~\ref{app:timedep}).
In $S_2$ and $S_1$ there are no stress-imposed relations
because the stress amplitudes 
are fully degenerate with 
the free tracer's amplitudes. 
This degeneracy, however, may be broken
at higher orders.

Finally, the kernels of the third group carry constants that $P_s$ and
$B_s$ measure. Their bispectrum images fix their amplitudes through the
twelve amplitudes $\tilde n_j$ of \eqref{eq:stochamps} and
\eqref{eq:stochampstau} as
\begin{equation}\label{eq:S3pred}
\begin{aligned}
\bar c^{(3)}_{38}&=\tfrac12\tilde n_{1}+\tfrac{1}{2f}\tilde n_{2}\,, &
\bar c^{(3)}_{39}&=\tfrac{1}{2f}\tilde n_{2}\,, &
\bar c^{(3)}_{42}&=-\tfrac12\tilde n_{4}-\tfrac{1}{4f}\tilde n_{6}\,, &
\bar c^{(3)}_{46}&=\tfrac{1}{f}\tilde n_{12}\,,\\
\bar c^{(3)}_{49}&=\tilde n_{5}-\tfrac{1}{f}\tilde n_{6}\,, &
\bar c^{(3)}_{50}&=\tfrac{2}{f}\tilde n_{9}\,, &
\bar c^{(3)}_{51}&=\tilde n_{3}-\tfrac{1}{2f}\tilde n_{6}\,, &
\bar c^{(3)}_{52}&=-\tfrac{1}{2f}\tilde n_{6}\,,\\
\bar c^{(3)}_{40}&=-\tfrac{2}{f^{2}}\big(\tilde n_{7}+2\tilde n_{9}\big)
+\tfrac{2}{f^{3}}\tilde n_{11}\,, &
\bar c^{(3)}_{41}&=\tfrac{1}{f}\big(\tilde n_{8}-\tilde n_{9}\big)
+\tfrac{1}{f^{2}}\tilde n_{11}\,, &
\bar c^{(3)}_{43}&=-\tfrac{2}{f^{2}}\big(\tilde n_{10}+\tilde n_{11}\big)\,, &
\bar c^{(3)}_{48}&=-\tfrac{1}{f^{3}}\tilde n_{11}\,.
\end{aligned}
\end{equation}
The four residual constants $c^{(3)}_{40}$, $c^{(3)}_{44}$,
$c^{(3)}_{47}$ and $c^{(3)}_{48}$ drop out, because they multiply $f$-dependent null
directions. The shared block of $\mathscr{G}_3$ is therefore
entirely predicted by the $\tilde n_j$, the stress included. The amplitude $\bar c^{(3)}_{46}$ is predicted by the bispectrum through $\tilde n_{12}$. It is also related to the stress noise by
\eqref{eq:S3ties}. The mixed bispectrum therefore fixes the combination
$\tfrac2{21}\bar c_{\tau\epsilon}-\tfrac6{35}c^{(2)}_{\tau A}$. The mixed power spectrum fixes each amplitude of this combination separately, \textit{i.e.}\ the trispectrum
amplitudes $\bar c^{(3)}_{11}$ and $\bar c^{(3)}_{10}$ (Section~\ref{sec:mixedP}). The
trispectrum additionally measures another stress amplitude $\bar c^{(3)}_{37}$~\eqref{eq:taucbar}, which is not fixed by lower-order statistics.
$P_{\rm shot}$ and $a_0$ enter only through $\tilde n_2$ and
$\tilde n_6$ of \eqref{eq:stochpred}.
At $\mathcal{O}(k^0)$, the predictions 
depend only on $P_{\rm shot}$ and
$B_{\rm shot}$. Using $\tilde n_1=b_1B_{\rm shot}$ and
$\tilde n_2=f\big(1+P_{\rm shot}\big)$, \eqref{eq:S3pred} becomes
\begin{equation}\label{eq:K0PB}
\bar c^{(3)}_{39}=\tfrac12\big(1+P_{\rm shot}\big)\,,\qquad
\bar c^{(3)}_{38}=\tfrac12\big(1+P_{\rm shot}+b_1B_{\rm shot}\big)
=\big(1+P_{\rm shot}\big)\big(d_1+\tfrac12\big)\,,
\end{equation}
with the mixed bias $d_1$ of \eqref{eq:Z2st},
\begin{equation}\label{eq:d1Bshot}
b_1B_{\rm shot}=2d_1\big(1+P_{\rm shot}\big)\,.
\end{equation}
The two $\mathcal{O}(k^0)$ amplitudes of the second group are fixed by the mixed
biases $d_2$ and $d_{\Gal}$ of the one-loop $B_s$. By \eqref{eq:G3k0},
\begin{equation}\label{eq:K0map}
\bar c^{(3)}_{13}=\big(1+P_{\rm shot}\big)\big(d_1+\tfrac12d_2-d_{\Gal}\big)\,,
\qquad
\bar c^{(3)}_{14}=\big(1+P_{\rm shot}\big)\,d_{\Gal}
\end{equation}
These appear in the mixed loops of $B_s$. In $S_2$ the images in
$B_{\epsilon\epsilon\epsilon}$ fix two amplitudes,
\begin{equation}\label{eq:S2pred}
\bar c^{(2)}_{14}=\tfrac16A_{\rm shot}\,,\qquad
\bar c^{(2)}_{16}=\tfrac12a_1\,,
\end{equation}
while the anisotropic amplitude $a_6$ is not inherited. The amplitude $a_2$ of the power spectrum behaves in the same way,
since it does not impose any meaningful constraint on the bispectrum. The free $\mathcal{O}(k^0)$ amplitude $\bar c^{(2)}_4$ maps
onto the three-point mixed bias of \eqref{eq:dprime1},
\begin{equation}\label{eq:dprime1map}
6\,\bar c^{(2)}_4=A_{\rm shot}\big(3d'_1+2\big)\,.
\end{equation}
This is the three-point counterpart of \eqref{eq:d1Bshot}. The
difference is that $d_1$ is fixed by the tree-level $B_s$, while
$\bar c^{(2)}_4$ first appears in $T_s$ and fixes $d'_1$ through
\eqref{eq:dprime1map}. For Poisson noise
$A_{\rm shot}=1$ and $3d'_1=b_1$, so that $6\bar c^{(2)}_4=b_1+2$.

All in all, we find the following numbers of
stochastic amplitudes at the trispectrum level,
\begin{equation}\label{eq:tricount}
S_3:\ 41=26+15\,,\qquad S_2:\ 12=10+2\,,\qquad S_1:\ 3\,,
\end{equation}
where in each $A=B+C$, $B$ counts the free amplitudes and $C$ those
fixed by the lower statistics, whose parameters include the mixed biases $d_2$ and $d_{\Gal}$ of
the one-loop $B_s$ and the amplitude $\bar c^{(3)}_{10}=c^{(2)}_{\tau A}$ of the mixed sector of $P_s$. For $S_3$, the forty-five kept kernels
carry forty-one independent amplitudes, since the stress-imposed relations
\eqref{eq:S3ties} fix four of them in terms of the others. Relative to the counterterms of the lower
statistics alone, the class $S_3$ has $41=29+12$, because $d_2$ and $d_{\Gal}$ are not renormalized at the level of the bispectrum, and $c^{(2)}_{\tau A}$
enters $P_s$ only through the mixed loops of Section~\ref{sec:mixedP}.

\subsection{Mixed Trispectrum Loops}
\label{sec:mixedhigh}

\noindent Next, we compute the one-loop mixed contributions to the
trispectrum. Their nested counterterms follow in
Section~\ref{sec:nestedT}. By the power counting
of~\cite{Bakx:2025pop}, the mixed loops are of the same order as the
deterministic ones, so they should be kept along with the one-loop diagrams.
A mixed operator $\mathcal{Z}_m\sim\delta^m\epsilon$ first appears at
tree level in the $(m{+}2)$-point function. The bispectrum thus contains
$\mathcal{Z}_1$ at tree level, \eqref{eq:Bmix}, and $\mathcal{Z}_2$ and
$\mathcal{Z}_3$ only in the loops \eqref{eq:Bmixloop}. In the
trispectrum $\mathcal{Z}_2$ becomes the tree structure of the class
$S_3$, and $\mathcal{Z}_3$ and $\mathcal{Z}_4$ enter the loops.

As in Section~\ref{sec:stochcount}, we work at the level of the
noise correlators. For white noise the noise fields of one correlator
sit at the same point, where they form the tracers
$\mathcal{N}_2$ and $\mathcal{N}_3$ of \eqref{eq:N2def} and
\eqref{eq:N3def}. Their constants carry the names of the biases
they parallel: $d_1$, $d_2$,
$d_{\Gal}$ and $d_{\gamma_{21}}$ for $b_1$, $b_2$, $\gamma_2$ and $\gamma_{21}$;
$d_3$, $d_2^\times$ and $d_{\Gal_3}$ for $b_3$, $\gamma_2^\times$ and
$\gamma_3$; $d_4$, $d_2^{\times\times}$, $d_3^\times$, $d_2^{sq}$,
$d_{21}^\times$, $d_{211}$, $d_{22}$ and $d_{31}$ for the eight quartic
biases; and likewise $d'_i$. Four noise fields, which carry no
momentum, give a constant. Both
$\langle\epsilon_2\,\epsilon_2\rangle$ and
$\langle\epsilon_g\,\epsilon_3\rangle$ put the four noise fields at one
point, and their total is this constant $T_{\rm shot}$. The white-noise (leading order, LO) part of the stochastic
trispectrum is therefore
\begin{equation}\label{eq:Tmix}
\begin{aligned}
T^{\rm stoch}_s\big|_{\rm LO}={}&\frac{N_0}{\bar n}\sum_{\{c,d\}}
B\big(\vk_a,\vk_b,\vk_c+\vk_d\big)\Big|_{b\to2d\ \text{at}\ \vk_c+\vk_d}
+\frac{N_0^2}{\bar n^2}\sum_{\{a,b\},\{c,d\}}
P\big(\vk_a+\vk_b\big)\Big|_{b\to2d}\\
&+\frac{A_{\rm shot}}{\bar n^2}\sum_aP(\vk_a)\Big|_{b\to3d'\ \text{at}\ -\vk_a}
+\frac{T_{\rm shot}}{\bar n^3}\,,
\end{aligned}
\end{equation}
where $B$ and $P$ are the spectra of Section~\ref{sec:diagrams}. The
subscripts state where the biases are replaced, namely at the momenta
that carry the noise: the momentum $\vk_c+\vk_d$ of the two noise fields
in the bispectrum, both momenta of $P(\vk_a+\vk_b)|_{b\to2d}$ (as discussed in~\cite{Tucci:2026wzg}, though omitted in~\cite{Spezzati:2025zsb}), and the
momentum $-\vk_a$ of the three noise fields in $P(\vk_a)$. 
The first sum
runs over the six pairs $\{c,d\}$ of external momenta, the second over
the three pairings, and the third over the four external momenta. The four terms are
$\langle\dg\,\dg\,\mathcal{N}_2\rangle$,
$\langle\mathcal{N}_2\,\mathcal{N}_2\rangle$,
$\langle\dg\,\mathcal{N}_3\rangle$ and the contact of four noise
fields. Equation \eqref{eq:Tmix} holds at every loop order. At tree level
it is the $\mathcal{O}(k^0)$ part of \eqref{eq:Tstoch}, with the vertices
\eqref{eq:G3k0}, \eqref{eq:G2k0} and the $\mathcal{O}(k^0)$ part of
\eqref{eq:Z2st}. At one loop it is the mixed trispectrum, whose loops
are built from the kernels $Z_n|_{b\to2d}$ and $Z_n|_{b\to3d'}$ of the
two and three noise fields. 

The same loops can be built diagram by diagram from the mixed kernels
$\mathcal{Z}_n$ of Section~\ref{sec:stochcount}. The noise momentum
$\vq_\epsilon$ enters them only through the total line-of-sight momentum
$\bar K_z=k_{1\cdots n,z}+q_{\epsilon z}$ in the exponent of the map and
through the transport kernels $T_j$ of the noise to the fluid element
(Section~8.9 of the Supplemental Material), so that
\begin{equation}\label{eq:Zmixrule}
\mathcal{Z}_n(\vk_1,\ldots,\vk_n,\vq_\epsilon)=
Z_n(\vk_1,\ldots,\vk_n)\Big|_{\,K_m\to\sum_{j=0}^{m}[\mathcal{K}_{m-j}T_j]_m\,,\;\;
K_z\to\bar K_z}\,,
\end{equation}
where $\mathcal{K}_m$ is the bias kernel $K_m$ of \eqref{eq:opkernels}
with the constants of the noise composites, and
$\mathcal{K}_0=T_0=1$. As $\vq_\epsilon\to0$ the transport drops out
and $\bar K_z\to K_z$, so that
\begin{equation}\label{eq:softnoise}
\mathcal{Z}_n(\vk_1,\ldots,\vk_n,\vq_\epsilon=0)=
Z_n(\vk_1,\ldots,\vk_n)\Big|_{\,K_m\to\mathcal{K}_m}\,.
\end{equation}
This is the soft-noise condition of~\cite{Bakx:2025pop}: at zero noise
momentum a mixed kernel is the redshift-space kernel of a tracer whose
biases are the constants of the noise composites.
Summed over
the placements of its deterministic legs on the noise fields, the kernel
of two or three noise fields at one point is the kernel of a tracer with the mixed biases, which
gives \eqref{eq:Tmix}. 

The constants of the mixed loops follow from the bias content of the
one-loop spectra (Sections~\ref{sec:modelP} and~\ref{sec:modelB}),
applied to the kernels of the two and three noise fields. The power
spectrum of two noise fields against two noise fields depends on $d_1$, $d_2$, $d_{\Gal}$ and $d_{\gamma_{21}}$, which
$B_s$ already measures.
The power spectrum contribution with a deterministic leg and three noise insertions 
depends on $d'_1$,
$d'_2$, $d'_{\Gal}$ and $d'_{\gamma_{21}}$. In the bispectrum the kernel
of the two noise fields produces contributions similar to $B_{222}$, $B^{\rm I}_{321}$,
$B^{\rm II}_{321}$ and $B_{411}$. 
In $B^{\rm I}_{321}$ its $Z_3$ kernel contains 
$d_3$, $d_2^\times$ and $d_{\Gal_3}$ coefficients
that give non-trivial contributions for the first
time. 
In $B_{411}$ the new quartic noise biases appear. The four LE ones, $d_4$,
$d_2^{\times\times}$, $d_3^\times$ and $d_2^{sq}$, lead to un-observable renormalizations of $d_2$ and
$d_{\Gal}$, and hence are redundant. 
The four NLE ones
have non-trivial contributions, and they give four independent
templates (Section~11.5 of the Supplemental Material). 
All in all,
besides $N_0=1+P_{\rm shot}$, $A_{\rm shot}$, $T_{\rm shot}$ and the
biases of the tracer, the mixed sector depends on the mixed biases
\begin{equation}\label{eq:mixedparams}
\underbrace{d_1}_{B_{\rm shot}}\,,\quad
\underbrace{d_2,\,d_{\Gal},\,d_{\gamma_{21}}}_{B_s\ \text{one loop}}\,,\quad
\underbrace{d'_1}_{\bar c^{(2)}_4}\,,\quad
\underbrace{d_3,\,d_2^\times,\,d_{\Gal_3},\;d_{21}^\times,\,d_{211},\,
d_{22},\,d_{31},\;d'_2,\,d'_{\Gal},\,d'_{\gamma_{21}}}_{T_s\ \text{one loop}}\,,
\end{equation}
listed where each first appears. The one-loop mixed trispectrum thus
adds ten constants. For Poisson noise, $2d_i=3d'_i=b_i$,
$P_{\rm shot}=0$ and $A_{\rm shot}=T_{\rm shot}=1$, and \eqref{eq:Tmix}
becomes the Poisson trispectrum at every loop order.

\subsection{Nested Mixed Counterterms}
\label{sec:nestedT}

\noindent In this subsection we derive the nested mixed counterterms of the
trispectrum. As for the bispectrum in Section~\ref{sec:nestedmix}, we
apply the promotion \eqref{eq:nestedpromote} to the fields of
\eqref{eq:Tstoch} and keep the terms through $\mathcal{O}(k^2)$. By
\eqref{eq:N2def} and \eqref{eq:N3def}, two and three noise fields at
one point are the tracers $\mathcal{N}_2$ and $\mathcal{N}_3$, so that
the nested counterterms are the counterterms of $P_s$ and $B_s$ applied
to the tracers $\dg$, $\mathcal{N}_2$ and $\mathcal{N}_3$. We write them
as correlators of fields, as in \eqref{eq:Bbar0}. 
A deterministic
counterterm nesting produces the $Z^{\rm ctr}_n\dL^n$ kernel in the deterministic field, 
and $\delta^{\rm ctr}_{\epsilon,(2)}$ or $\delta^{\rm ctr}_{\epsilon,(3)}$ in a composite of the noise, with one of its deterministic fields
replaced by its counterterm.
The linear noise and $T_{\epsilon\epsilon\epsilon\epsilon}$ do not
contain any deterministic fields. Term by term in \eqref{eq:Tstoch}, the
nested correlators are
\begin{equation*}
\begin{aligned}
\mathscr{G}_3:\ &\Big\langle Z^{\rm ctr}_1\dL(\vk_a)\,Z_1\dL(\vk_b)\Big[\delta_\epsilon(\vk_c)\,
\delta_{\epsilon,(3)}(\vk_d)+\delta_{\epsilon,(2)}(\vk_c)\,\delta_{\epsilon,(2)}(\vk_d)\Big]\Big\rangle'\,,\\
&\Big\langle Z_1\dL(\vk_a)\,Z_1\dL(\vk_b)\Big[\delta_\epsilon(\vk_c)\,
\delta^{\rm ctr}_{\epsilon,(3)}(\vk_d)+\delta^{\rm ctr}_{\epsilon,(2)}(\vk_c)\,\delta_{\epsilon,(2)}(\vk_d)\Big]\Big\rangle'\,,\\
\mathscr{G}_B:\ &\big\langle Z^{\rm ctr}_1\dL(\vk_a)\,Z_2\dL^2(\vk_b)\,\delta_\epsilon(\vk_c)\,
\delta_{\epsilon,(2)}(\vk_d)\big\rangle'\,,\quad
\big\langle Z_1\dL(\vk_a)\,Z^{\rm ctr}_2\dL^2(\vk_b)\,\delta_\epsilon(\vk_c)\,
\delta_{\epsilon,(2)}(\vk_d)\big\rangle'\,,\\
&\big\langle Z_1\dL(\vk_a)\,Z_2\dL^2(\vk_b)\,\delta_\epsilon(\vk_c)\,
\delta^{\rm ctr}_{\epsilon,(2)}(\vk_d)\big\rangle'\,,\\
\mathscr{G}_2:\ &\big\langle Z^{\rm ctr}_1\dL(\vk_a)\,\delta_\epsilon(\vk_b)\,\delta_\epsilon(\vk_c)\,
\delta_{\epsilon,(2)}(\vk_d)\big\rangle'\,,\quad
\big\langle Z_1\dL(\vk_a)\,\delta_\epsilon(\vk_b)\,\delta_\epsilon(\vk_c)\,
\delta^{\rm ctr}_{\epsilon,(2)}(\vk_d)\big\rangle'\,,\\
S_2':\ &\big\langle\delta_\epsilon(\vk_a)\,\delta_\epsilon(\vk_b)\,
\delta^{\rm ctr}_{\epsilon,(2)}(\vk_c)\,\delta_{\epsilon,(2)}(\vk_d)\big\rangle'\,.
\end{aligned}
\end{equation*}
The correlators with $Z^{\rm ctr}_n$ give $T^{\rm ctr}_{\rm mixed}$, and
those with a nested composite give the nested $\mathscr{G}_3$,
$\mathscr{G}_B$, $\mathscr{G}_2$ and $S_2'$. Summed over
the placements, the nested composites are the counterterms of
$\mathcal{N}_2$ and $\mathcal{N}_3$ (Secs.~11.1 and~11.2 of the Supplemental Material).

Each $P_s$ and $B_s$ term of \eqref{eq:Tmix} is a one-loop spectrum of the tracers $\dg$, $\mathcal{N}_2$ and
$\mathcal{N}_3$. Each of them needs the stochastic counterterms of that spectrum to renormalize its loops.
These are the noise correlators, whose
$\mathcal{O}(k^0)$ parts are already contained in \eqref{eq:Tmix}, so that only their $\mathcal{O}(k^2)$ parts are new.
For $\dg$ these counterterms are the shot noise, which absorbs the divergences of $P_{22}$ and $B_{222}$, and the
vertex $Z^{\rm st}_2$ of \eqref{eq:Bmix}, $\langle Z_1\dL\,\delta_\epsilon\,\delta_{\epsilon,(2)}\rangle'$, which absorbs
the divergences of $B^{\rm I}_{321}$. In the trispectrum the slots of these correlators hold $\mathcal{N}_2$ and
$\mathcal{N}_3$, which also carry the noise nesting of Section~\ref{sec:nestedmix}. 
The deterministic nesting 
does not change the total
number of noise fields of a composite operator, while the noise nesting adds one. 
The noise nesting therefore does not appear in
the nested correlators above. 
We now account for it. 

Summed over the placements, the noise nesting is the
transport of $\mathcal{N}_2$ and $\mathcal{N}_3$ by $\vPsi_\epsilon$ and their shift by $\bm u_\epsilon$. These tracers
thus respond to the stress with the biases $2d_1$ and $3d'_1$ (Section~11.6 of the Supplemental Material). Ordered as
in \eqref{eq:Bbar0}, the stochastic counterterms are
\begin{equation*}
\begin{aligned}
&\big\langle\mathcal{N}_2(\vk_{ab})\,\mathcal{N}_2(\vk_{cd})\big\rangle'\,,\quad
\big\langle\delta_\epsilon(\vk_a)\,\mathcal{N}_3(\vk_{bcd})\big\rangle'\,,\quad
\big\langle\delta_\epsilon(\vk_a)\,\delta_\epsilon(\vk_b)\,\mathcal{N}_2(\vk_{cd})\big\rangle'\,,\\
&\big\langle\mathcal{N}_2(\vk_{cd})\,\delta_\epsilon(\vk_a)\,\delta_{\epsilon,(2)}(\vk_b)\big\rangle'\,,\\
&\big\langle Z_1\dL(\vk_a)\,\delta_\epsilon(\vk_b)\,\mathcal{N}_{2,(2)}(\vk_{cd})\big\rangle'
+\big\langle Z_1\dL(\vk_a)\,\mathcal{N}_2(\vk_{cd})\,\delta_{\epsilon,(2)}(\vk_b)\big\rangle'\,,
\end{aligned}
\end{equation*}
where the correlators are evaluated at $\mathcal{O}(k^2)$,
$\vk_{ab}=\vk_a+\vk_b$, $\vk_{bcd}=\vk_b+\vk_c+\vk_d$, and
$\mathcal{N}_{2,(2)}$ is the composite of $\mathcal{N}_2$ with one
deterministic field, as $\delta_{\epsilon,(2)}$ is for $\delta_\epsilon$.
The first three are the contacts of the noise fields at one point. Their
$\mathcal{O}(k^2)$ parts give $\sum_ak_a^2$ and $\sum_ak_{az}^2$, the amplitudes
$t_1$ and $t_6$. The fourth has $\mathcal{N}_2$ as the deterministic leg
of $Z^{\rm st}_2$. It is the $\mathcal{O}(k^2)$ part of $S_2'$. The last two have $\mathcal{N}_2$
in a noise slot of $Z^{\rm st}_2$. They have one deterministic leg and
three noise fields, the form of the $\mathscr{G}_2$ term of
\eqref{eq:Tstoch}, and we discuss them at the end of this subsection.
The tracers $\mathcal{N}_2$ and $\mathcal{N}_3$ include the noise nesting of Section~\ref{sec:nestedmix},
\begin{equation}\label{eq:N2N3nest}
\mathcal{N}_2\supset\frac{N_0}{\bar n}\big[2d_1\delta_\epsilon-ifk_zu_{\epsilon,z}\big]\,,\qquad
\mathcal{N}_3\supset\frac{A_{\rm shot}}{\bar n^2}\big[3d'_1\delta_\epsilon-ifk_zu_{\epsilon,z}\big]\,.
\end{equation}
In the trispectrum, the noise nesting enters the three contacts through the products $A_{\rm shot}c_{\tau\epsilon}$ and
$N_0c_{\tau\epsilon\epsilon}$, which only shift $t_1$ and $t_6$,
and the last two correlators through $N_0c_{\tau\epsilon}$, $N_0c^{(2)}_{\tau A}$ and $N_0n^\epsilon_0$. In the fourth
correlator, with $\mathcal{N}_2$ on the deterministic leg of $Z^{\rm st}_2$, the stress part of $\mathcal{N}_2$ adds the stress to the two noise fields of the other legs. These three noise
fields contribute only through $\langle\tau_\epsilon\,\epsilon\,\epsilon\rangle'$, at
order $\PL/\bar n^3$, beyond the order of this work.

We start with nesting the deterministic legs of the tracer. As for the bispectrum, the
promotion gives $Z_1\to Z_1+Z^{\rm ctr}_1$ and
$Z_2\to Z_2+Z^{\rm ctr}_2$, with the counterterms of $P_s$ and $B_s$.
They multiply the $\mathcal{O}(k^0)$ vertices of the noise, \eqref{eq:G3k0},
\eqref{eq:G2k0} and the $\mathcal{O}(k^0)$ part of \eqref{eq:Z2st}. With
$\vk_{ab}=\vk_a+\vk_b$, $\mu_{ab}=k_{ab,z}/k_{ab}$ and
$\mu_a=k_{az}/k_a$ this gives
\begin{equation}\label{eq:Tmixctr}
\begin{aligned}
T^{\rm ctr}_{\rm mixed}={}&\frac{2(1+P_{\rm shot})}{\bar n}
\sum_{\{a,b\}}\Big[Z^{\rm ctr}_1(\vk_a)Z_1(\vk_b)
+Z_1(\vk_a)Z^{\rm ctr}_1(\vk_b)\Big]\PL(k_a)\PL(k_b)\,
Z_2(\vk_a,\vk_b)\big|_{b\to2d}\\
&+\frac2{\bar n}\sum_{\{c,d\}}\sum_{a\notin\{c,d\}}
\Big[b_1B_{\rm shot}+(1+P_{\rm shot})f\mu_{ab}^2\Big]\PL(k_a)\PL(k_{ab})\\
&\qquad\times\Big[Z^{\rm ctr}_1(\vk_a)Z_2(-\vk_a,\vk_{ab})
+Z_1(\vk_a)Z^{\rm ctr}_2(-\vk_a,\vk_{ab})\Big]\\
&+\frac{A_{\rm shot}}{\bar n^2}\sum_a\big(3d'_1+f\mu_a^2\big)\,
Z^{\rm ctr}_1(\vk_a)\PL(k_a)\,,
\end{aligned}
\end{equation}
where $Z_2|_{b\to2d}$ has $b_1\to2d_1$, $b_2\to2d_2$ and
$\gamma_2\to2d_{\Gal}$. Like 
the nested bispectrum \eqref{eq:Bmixctr}, this carries no new
parameters.

Next, we turn to the composite with one deterministic leg. Its nested part is
\eqref{eq:compfield}. Contracted with one linear noise as in
\eqref{eq:Bbar0}, it gives the nested vertex of two noise fields,
\begin{equation}\label{eq:GBnest}
\mathscr{G}^{\rm nest}_B(\vk_3;\vk_1,\vk_2)
=(1+P_{\rm shot})\,c_{\rm ct}k_3^2\big(2d_1+3f\mu_3^2\big)\,,
\end{equation}
with the shifts \eqref{eq:Dntilde} of the bispectrum. Contracted with
two linear noise fields, it gives the nested vertex of three noise fields. We
define it by the correlator of the class $S_2$ in \eqref{eq:triclasses}
with $\delta_{\epsilon,(2)}$ replaced by $\delta^{\rm ctr}_{\epsilon,(2)}$,
\begin{equation}\label{eq:G2nestdef}
\big\langle Z_1\dL(\vk_a)\,\delta_\epsilon(\vk_b)\,\delta_\epsilon(\vk_c)\,
\delta^{\rm ctr}_{\epsilon,(2)}(\vk_d)\big\rangle'+\text{2 perms}
=\frac1{\bar n^2}\,Z_1(\vk_a)\PL(k_a)\,
\mathscr{G}^{\rm nest}_2(\vk_a;\vk_b,\vk_c,\vk_d)\,,
\end{equation}
where the permutations place the composite on each of the three noise
fields. At $\mathcal{O}(k^0)$ the tidal term of the composite gives
$6c^{(2)}_4$, and its flow and dressing give
$A_{\rm shot}(-2+f\mu_a^2)$, which is \eqref{eq:G2k0}. The promotion
multiplies the first two by $c_{\rm ct}k_a^2$ and the dressing by
$3c_{\rm ct}k_a^2$, so that
\begin{equation}\label{eq:G2nest}
\mathscr{G}^{\rm nest}_2(\vk_a;\vk_b,\vk_c,\vk_d)=c_{\rm ct}k_a^2\Big[6c^{(2)}_4
-2A_{\rm shot}+3A_{\rm shot}f\mu_a^2\Big]
=A_{\rm shot}\,c_{\rm ct}k_a^2\big(3d'_1+3f\mu_a^2\big)\,.
\end{equation}

Next, we turn to the composite with two deterministic legs, $\delta_{\epsilon,(3)}$ of
\eqref{eq:deps3}. Its part of $\mathcal{O}(k^2)$ defines the noise vertex of two
density fields and one noise field,
\begin{equation}\label{eq:Zctr2def}
\delta^{[k^2]}_{\epsilon,(3)}(\vk)=\int_{\vp_1,\vp_2,\vq}(2\pi)^3
\delta_D(\vk-\vp_1-\vp_2-\vq)\,
\mathcal{Z}^{\rm ctr}_2(\vp_1,\vp_2,\vq)\,\dL(\vp_1)\dL(\vp_2)\,
\epsilon(\vq)\,.
\end{equation}
At the level of kernels, $\mathcal{Z}^{\rm ctr}_2$ follows from
$Z^{\rm ctr}_2$ by the rule \eqref{eq:Zmixrule}. At the level of the
fields, the noise operators \eqref{eq:noiseops3shift} contain the
deterministic fields in the tidal fields $t_{ij}$ and $s_{ij}$ and in the
shift $\Delta_E$, and the map contains the velocity in the dressing.
Using the nesting promotion in all three we get
\begin{equation}\label{eq:Zctr2Qp}
\delta^{[k^2]}_{\epsilon,(3)}(\vk)=\bigg\{\sum_{p\geq0}\frac{(-ifk_z)^p}{p!}\,
\hz_{i_1}\!\cdots\hz_{i_p}
\Big[\,Q_p^{i_1\ldots i_p}\,e^{-ifk_zu_z}\,\Big]^{(3)}_{\vk}
\bigg\}_{O(k^2)}\,,
\end{equation}
where $[\,\cdot\,]^{(3)}$ is the bracket of \eqref{eq:deps3}, with two
deterministic legs, and $\{\cdot\}_{O(k^2)}$ keeps the terms of order
$k^2$. It has two kinds of
terms, $\delta^{[k^2]}_{\epsilon,(3)}=\delta^{\rm free}_{\epsilon,(3)}
+\delta^{\rm ctr}_{\epsilon,(3)}$. The first are the terms of
\eqref{eq:deps3} that are $\mathcal{O}(k^2)$ before the promotion, the noise
tensors that multiply derivatives of the tidal fields in $Q_0$ and all
the terms of $Q_1$ and $Q_2$. These are the noise operators with two
deterministic legs, and their constants are free. The second are the nested
terms. Each counterterm carries two more powers of the momentum than its
field, so that only the $\mathcal{O}(k^0)$ terms of \eqref{eq:deps3} contribute,
with one field replaced by its counterterm,
\begin{equation}\label{eq:Zctr2fixed}
\begin{aligned}
\delta^{\rm ctr}_{\epsilon,(3)}(\vk)={}&\Big[\mathcal{A}_{ij}\,t^{(2)}_{{\rm ct},ij}
+\mathcal{S}_{ij}\,s^{(2)}_{{\rm ct},ij}
+\mathcal{T}_{ijkl}\big(t^{(1)}_{ij}t^{(1)}_{{\rm ct},kl}
+t^{(1)}_{{\rm ct},ij}t^{(1)}_{kl}\big)
-\Psi^{(1)}_m\big(\d_m\mathcal{A}_{ij}\,t^{(1)}_{{\rm ct},ij}
+\d_m\mathcal{S}_{ij}\,s^{(1)}_{{\rm ct},ij}\big)\Big]_{\vk}\\
&+\Big[-\Psi^{(2)}_{{\rm ct},k}\,\d_k\epsilon
+\Psi^{(1)}_k\Psi^{(1)}_{{\rm ct},l}\,\d_k\d_l\epsilon
+\big(\Psi^{(1)}_{{\rm ct},l}\d_l\Psi^{(1)}_k
+\Psi^{(1)}_l\d_l\Psi^{(1)}_{{\rm ct},k}\big)\d_k\epsilon
-\Psi^{(1)}_{{\rm ct},m}\,\d_m\mathcal{A}_{ij}\,t^{(1)}_{ij}\Big]_{\vk}\\
&-ifk_z\Big[\epsilon\,u^{(2)}_{{\rm ct},z}
+Q^{(2)}_0\,u^{(1)}_{{\rm ct},z}
+Q^{(2)}_{0,{\rm ct}}\,u^{(1)}_z\Big]_{\vk}
-(fk_z)^2\big[\epsilon\,u^{(1)}_z\,u^{(1)}_{{\rm ct},z}\big]_{\vk}+O(k^4)\,.
\end{aligned}
\end{equation}
Here $t_{{\rm ct},ij}$ and $s_{{\rm ct},ij}$ are the parts of $t_{ij}$
and $s_{ij}$ that are linear in the counterterms,
$Q^{(2)}_0=-\Psi^{(1)}_k\d_k\epsilon+\mathcal{A}_{ij}t^{(1)}_{ij}$ is
the $\mathcal{O}(k^0)$ part of $Q_0$ with one deterministic leg, and $Q^{(2)}_{0,{\rm ct}}$ is
its counterterm, the composite \eqref{eq:compfield}. The first bracket is the noise times the counterterms of the
tidal fields, the second is the flow by $\vPsi_{\rm ct}$, and the
remaining terms are the dressing by $\bm u_{\rm ct}$.

In $\mathscr{G}_3$ the two deterministic legs sit either both
on one noise field, through \eqref{eq:Zctr2fixed}, or one on each,
through \eqref{eq:compfield}. We define the nested vertex of two noise
fields by the
correlators of the class $S_3$ in \eqref{eq:triclasses} with one
composite promoted,
\begin{equation}\label{eq:G3nestdef}
\begin{aligned}
&\Big\langle Z_1\dL(\vk_a)\,Z_1\dL(\vk_b)\Big[\delta_\epsilon(\vk_c)\,
\delta^{\rm ctr}_{\epsilon,(3)}(\vk_d)
+\delta^{\rm ctr}_{\epsilon,(2)}(\vk_c)\,\delta_{\epsilon,(2)}(\vk_d)\Big]
\Big\rangle'+(c\leftrightarrow d)\\
&\qquad=\frac1{\bar n}\,Z_1(\vk_a)Z_1(\vk_b)\PL(k_a)\PL(k_b)\,
\mathscr{G}^{\rm nest}_3(\vk_a,\vk_b;\vk_c,\vk_d)\,.
\end{aligned}
\end{equation}
For white noise the sum over the placements is the kernel of a tracer
with the biases $2d_i$ (Section~11.1 of the Supplemental Material). This identity is
kinematic, so it holds for the promoted fields, and
\begin{equation}\label{eq:G3nest}
\mathscr{G}^{\rm nest}_3(\vk_a,\vk_b;\vk_c,\vk_d)=2N_0\,Z^{\rm nest}_2(\vk_a,\vk_b)
\Big|_{b_1\to2d_1,\;b_2\to2d_2,\;\gamma_2\to2d_{\Gal}}\,.
\end{equation}
Here $Z^{\rm nest}_2$ is the kernel of the promoted second-order tracer
at first order in the counterterms,
$\delta^{\rm nest}_{s,(2)}(\vk)=\int_{\vp_1,\vp_2}(2\pi)^3
\delta_D(\vk-\vp_1-\vp_2)\,Z^{\rm nest}_2(\vp_1,\vp_2)\,\dL(\vp_1)\dL(\vp_2)$,
symmetrized in its arguments, with
\begin{equation}\label{eq:Znest2}
\begin{aligned}
\delta^{\rm nest}_{s,(2)}(\vk)={}&\Big[b_1\delta^{(2)}_{\rm ct}
+b_2\,\delta^{(1)}\delta^{(1)}_{\rm ct}
+2\gamma_2\,\Gal_2\big(\vec u^{(1)}_{\rm ct},\vec u^{(1)}\big)\Big]_{\vk}\\
&-ifk_z\Big[u^{(2)}_{{\rm ct},z}+b_1\big(\delta^{(1)}u^{(1)}_{{\rm ct},z}
+\delta^{(1)}_{\rm ct}u^{(1)}_z\big)\Big]_{\vk}
-(fk_z)^2\big[u^{(1)}_z\,u^{(1)}_{{\rm ct},z}\big]_{\vk}\,.
\end{aligned}
\end{equation}
It generalizes the deterministic leg of Section~\ref{sec:nestedmix} to
two deterministic legs. Its terms with $b_1$ and $\gamma_2$ are the
locked terms of \eqref{eq:locked} at two deterministic legs, and
$b_2\delta\delta_{\rm ct}$ is local. The terms without bias are the
counterterm of the velocity of the matter, $fZ_2[\hat R_1]$ of
\eqref{eq:Znrule} with $R_1=\hz\!\cdot\!\bm u_{\rm ct}$, which displaces
the two noise fields as it displaces the tracer. All of \eqref{eq:G3nest} lies in
the span of the kernels of $\mathscr{G}_3$, except the non-local
velocity, kernel~$9$ of Table~\ref{tab:fitbasis},
\begin{equation*}
Z^{{\rm ctr},9}_2(\vk_a,\vk_b)=\frac{K_z^2}{K^2}\,
\frac{(\vk_a\!\cdot\!\vk_b)(\vk_a\!\cdot\!\vK)(\vk_b\!\cdot\!\vK)}
{k_a^2k_b^2}\,,\qquad \vK=\vk_a+\vk_b\,.
\end{equation*}
It enters with the locked 
amplitude $\alpha_9=\tfrac4{99}f\theta_{\rm DM}$ of
\eqref{eq:alpha9DM}, which is fixed by the stress of the matter. The
part of the nested $\mathscr{G}_3$ outside the span of 
$\mathscr{G}_3$ is therefore
\begin{equation}\label{eq:Tflow}
T^{\rm flow}_{\rm pair}=\frac{2N_0}{\bar n}\,\alpha_9\sum_{\{a,b\}}
Z_1(\vk_a)Z_1(\vk_b)\PL(k_a)\PL(k_b)\,
Z^{{\rm ctr},9}_2(\vk_a,\vk_b)\,,\qquad
\alpha_9=\tfrac4{99}f\theta_{\rm DM}\,,
\end{equation}
where $\{a,b\}$ runs over the six pairs of deterministic legs. With one
deterministic leg the velocity counterterm of the matter gives no
non-local part, so \eqref{eq:GBnest} and
\eqref{eq:G2nest} lie in the spans of the usual $\mathscr{G}_B$ and
$\mathscr{G}_2$ kernels.

Finally, two noise vertices joined by a linear power spectrum form
$S_2'$, the last term of \eqref{eq:Tstoch}. In terms of the vertices,
\begin{equation}\label{eq:S2pfull}
S_2'=\frac1{\bar n^2}\sum_{\{a,b\},\{c,d\}}
\mathscr{G}_B(\vk_{ab};\vk_c,\vk_d)\,
\mathscr{G}_B(\vk_{cd};\vk_a,\vk_b)\,\PL(k_{ab})\,,
\end{equation}
with each vertex $\mathscr{G}_B=\bar nZ^{\rm st}_2$ of
\eqref{eq:Z2stfit}. Its $\mathcal{O}(k^0)$ part, with $\tilde n_1$ and
$\tilde n_2$ at both vertices, is the last term of \eqref{eq:Tstoch}.
Its $\mathcal{O}(k^2)$ part has $\tilde n_1$ or $\tilde n_2$ at one vertex and
$\tilde n_3,\ldots,\tilde n_{12}$ at the other, all fixed by $B_s$. Its
nested part has one nested composite,
\begin{equation}\label{eq:S2pnest}
\begin{aligned}
T^{\rm nest}_{S_2'}&\equiv\Big\langle\delta_\epsilon(\vk_1)\,\delta_\epsilon(\vk_2)
\Big[\delta^{\rm ctr}_{\epsilon,(2)}(\vk_3)\,\delta_{\epsilon,(2)}(\vk_4)
+\delta_{\epsilon,(2)}(\vk_3)\,\delta^{\rm ctr}_{\epsilon,(2)}(\vk_4)\Big]\Big\rangle'
+\text{perms}\\
&=\frac1{\bar n^2}\sum_{\{a,b\},\{c,d\}}
\Big[\mathscr{G}^{\rm nest}_B(\vk_{ab};\vk_c,\vk_d)\,\mathscr{G}_B(\vk_{cd};\vk_a,\vk_b)
+\mathscr{G}_B(\vk_{ab};\vk_c,\vk_d)\,\mathscr{G}^{\rm nest}_B(\vk_{cd};\vk_a,\vk_b)\Big]
\PL(k_{ab})\,,
\end{aligned}
\end{equation}
with $\mathscr{G}_B$ at $\mathcal{O}(k^0)$.

It remains to discuss the last two correlators of the stochastic
list, with $\mathcal{N}_2$ in a noise slot of $Z^{\rm st}_2$. They
add to $\mathscr{G}_2$ the kernel
\begin{equation}\label{eq:DG2st}
\Delta\mathscr{G}_2(\vk_a;\vk_b,\vk_c,\vk_d)=N_0\,
\mathscr{G}_B\big(\vk_a;\vk_b,\vk_c+\vk_d\big)\Big|_{O(k^2)}+\text{2 perms}\,,
\end{equation}
where the permutations take $\vk_c$ and $\vk_d$ 
in place of $\vk_b$, and
the slot of $\mathcal{N}_2$ carries its total momentum. 
In \eqref{eq:Tstoch} it multiplies $\PL(k_a)$ in place of $\PL(k_{ab})$,
so \eqref{eq:S2pfull} does not contain it. All of it lies in the span of $\mathscr{G}_2$, except the
term of $\tilde n_{12}Z^{{\rm st},12}_2$ that is non-local in the
momentum $\vk_c+\vk_d$ of $\mathcal{N}_2$. This term comes from the longitudinal velocity response to the stochastic stress, which displaces
$\mathcal{N}_2$ as it displaces a tracer in the noise nesting of Section~\ref{sec:nestedmix} at one
deterministic leg (Section~11.6 of the Supplemental Material), with $\nabla^{-2}$ acting on the momentum of
$\mathcal{N}_2$.
The stress is a property of the matter, so $B_s$ already measures its correlators with the noise at
$\vk_b$, and the amplitude of this term is the $\tilde n_{12}$ of $B_s$ (Section~11.4 of the Supplemental Material).

Collecting the deterministic legs and the three vertices, the nested
mixed counterterms are $T^{\rm ctr}_{\rm mixed}$ on the deterministic
legs of the tracer and,
on the noise vertices, $\mathscr{G}_B$ with \eqref{eq:GBnest},
$\mathscr{G}_3$ with \eqref{eq:G3nest}, $\mathscr{G}_2$ with
\eqref{eq:G2nest}, and $S_2'$ with \eqref{eq:S2pnest}. Most of the terms on the
noise vertices are degenerate with amplitudes that $T_s$ already
contains. The nested vertex \eqref{eq:GBnest} of two noise fields
in the $\mathscr{G}_B$ term of \eqref{eq:Tstoch} and in $S_2'$ shifts $\tilde n_4$ and $\tilde n_8$ by \eqref{eq:Dntilde}, a locked part of amplitudes that $B_s$ measures.
The nested vertex \eqref{eq:G2nest} of three noise fields lies in the span of
$\mathscr{G}_2$, and \eqref{eq:G3nest} lies in the span of
$\mathscr{G}_3$ except its part along the non-local velocity, kernel~$9$.
The amplitudes of the vertices absorb these terms. The part along
kernel~$9$ is the only non-degenerate
combination of the deterministic counterterms on the noise vertices, since $Z^{{\rm ctr},9}_2$ lies outside
the span of $\mathscr{G}_3$ and its amplitude $\alpha_9$ is fixed by the
stress of the matter. On the deterministic legs, $T^{\rm ctr}_{\rm mixed}$ is a new
shape, not degenerate with the other kernels.
Of the stochastic counterterms, only the part of the
$\tilde n_{12}$ term that is non-local in $\vk_c+\vk_d$ is not
degenerate. Up to
the absorbed terms, the nested mixed counterterms of the trispectrum are
therefore
\begin{equation}\label{eq:Tnest}
\begin{aligned}
T^{\rm nest}_{\rm mixed}={}&T^{\rm ctr}_{\rm mixed}
+\frac{2N_0}{\bar n}\,\alpha_9\sum_{\{a,b\}}
Z_1(\vk_a)Z_1(\vk_b)\PL(k_a)\PL(k_b)\,
Z^{{\rm ctr},9}_2(\vk_a,\vk_b)\\
&{}+\frac{N_0}{\bar n}\,\tilde n_{12}\sum_a\sum_{b\neq a}
Z_1(\vk_a)\PL(k_a)\,Z^{{\rm st},12}_2(\vk_b,-\vk_a-\vk_b)
\end{aligned}
\end{equation}
with $T^{\rm ctr}_{\rm mixed}$ of \eqref{eq:Tmixctr}. The second term is
\eqref{eq:Tflow}. 
The third, $T^{\rm flow,st}_{\rm pair}$, is the $\tilde n_{12}$
term of \eqref{eq:DG2st}, with the kernel of \eqref{eq:stochker4}. We keep its whole kernel. Its part
non-local in $\vk_b$ lies in the span of $\mathscr{G}_2$ and only shifts the divergent part of one amplitude of
$\mathscr{G}_2$ (Section~11.4 of the Supplemental Material). Its part that is non-local
in $\vk_c+\vk_d$ is the stochastic counterpart of
\eqref{eq:Tflow}, with the noise of the stress in place of the velocity
counterterm of the matter. 
Just like for the bispectrum, 
the nested contribution does not
add any new parameters.

\subsection{Mixed Sector of the Power Spectrum}
\label{sec:mixedP}

\noindent 
Having derived the cubic mixed stochastic kernels and the noise nesting, 
we are now in a position to compute the mixed
power spectrum at the two-loop order.
At two loops it contains terms 
that are linear in noise field
two-point constants and in the linear power spectrum. 
In the power counting \eqref{eq:countnum} each noise constant $O(\bar n^{-1})$
counts as one linear power spectrum, so that the mixed terms are of order $(k/\knl)^5$. 
This is the order of the
$k^2P_{\text{1-loop}}$ counterterms of \eqref{eq:Pparams}.

Let $\mathcal{Z}^{\rm tot}_n$ be 
the total kernels
of the part of $\delta_s$ that is linear in one noise field and
contains $n$ deterministic fields. 
As for $\mathcal{Z}_n$ in Section~\ref{sec:stochcount}, the momentum of the noise
field is the last argument. 
These total kernels contain the kernels of all noise fields and all the composites of
the noise sector, \eqref{eq:deps2} and \eqref{eq:deps3}, built from $Q^{\rm free}_n$,  and the kernels of $Q^{\rm lock}_n$. The total mixed contribution to the power spectrum is
\begin{equation}\label{eq:Pmixdef}
P^{\rm mixed}_s(k,\mu)=\int_{\vq}\PL(q)\Big[\big\langle\mathcal{Z}^{\rm tot}_1(\vq,\vk-\vq)\,
\mathcal{Z}^{\rm tot}_1(-\vq,\vq-\vk)\big\rangle'
+2\,\big\langle\mathcal{Z}^{\rm tot}_2(\vq,-\vq,\vk)\,\mathcal{Z}^{\rm tot}_0(-\vk)\big\rangle'\Big]\,,
\end{equation}
where the correlator $\langle\cdots\rangle'$, stripped of the momentum delta function, contracts the noise fields of the two kernels with their two-point correlators, and
$\mathcal{Z}^{\rm tot}_2$ is symmetric in its two deterministic fields. 
The first term is the analog of $P_{22}$, in which the
deterministic fields of two kernels are contracted with each other. The second is the analog of $P_{13}$, in which the
two deterministic fields of one kernel are contracted.

For the local noise operators of the tracer the noise correlators are polynomials in the momenta. 
Their loops reduce to monomials of the form $k^{2n'} \mu^{2n''}$, with non-negative integers $n'$ and $n''$, which are absorbed by $\tilde N_0$, $\bar a_0$, $\bar a_2$, $\bar a_{40}$,
$\bar a_{42}$ and $\bar a_{44}$ of \eqref{eq:Pstochfit}. 
However, the terms that originate from the stochastic stress produce non-redundant contributions because their responses carry non-local structures $1/K^2$ at the noise momentum. Contracted with a deterministic field, 
they produce $1/|\q-\k|^2$ kernels in the loop integrands,
which  generate 
genuine loop functions of $k$ and $\mu$.
At the order we work in, only two amplitudes produce non-redundant mixed loop corrections, $\bar c_{\tau\epsilon}$
of \eqref{eq:ne0absorb} and $c^{(2)}_{\tau A}$.  
The non-trivial integrands stem from the locked 
channels of \eqref{eq:Ztauchannels}. For
$c_{\tau\epsilon}$ they are the velocity, the density and the tidal piece $Y$. The contribution from the channel $P_1$ vanishes identically. For $c^{(2)}_{\tau A}$ they are
the velocity, the density and the channel $P_1$.

The mixed loop correction has the complexity 
of the one-dimensional integral of the $P_{13}$ type
and can be evaluated with FFTLog~\cite{Simonovic:2017mhp} or projected onto the known 
one-loop FFTLog templates~\cite{Chudaykin:2020aoj}. 
The sum of the mixed loop integrals lies in the span of the kernel of the 
real-space matter $P_{13}$ and of
the tidal kernel of $\FG$ (Section~8.12 of the Supplemental Material). In the basis \eqref{eq:Xlist} of the two-loop
counterterms the whole non-trivial contribution reads
\begin{equation}\label{eq:Pmix}
P^{\rm mixed}_s(k,\mu)=\frac{\mathcal{M}_1(\mu)\,\widetilde{\mathcal{X}}_1(k)+\mathcal{M}_2(\mu)\,\widetilde{\mathcal{X}}_2(k)}
{\PL(k)}\,,
\end{equation}
with
\begin{equation}\label{eq:PmixAB}
\begin{aligned}
\mathcal{M}_1(\mu)={}&\big(b_1+f\mu^2\big)\Big[\tfrac15\,c^{(2)}_{\tau A}\big(1+2f\mu^2\big)
-\tfrac2{27}\,\bar c_{\tau\epsilon}\big(1+3f\mu^2\big)\Big]\,,\\
\mathcal{M}_2(\mu)={}&\tfrac15\,c^{(2)}_{\tau A}\Big[\gamma_2-\tfrac76\gamma_{21}+\tfrac29f\mu^2\big(1-b_1\big)
+\tfrac14f^2\mu^2+\tfrac1{36}f^2\mu^4\Big]\\
&-\bar c_{\tau\epsilon}\Big[\tfrac1{54}\big(6\gamma_2+\gamma_{31}\big)-\tfrac4{2673}\,b_1
+f\mu^2\Big(\tfrac{50}{2673}-\tfrac2{81}\,b_1\Big)+\tfrac1{36}f^2\mu^2+\tfrac1{324}f^2\mu^4\Big]\,,
\end{aligned}
\end{equation}
where $\bar c_{\tau\epsilon}=c_{\tau\epsilon}+\tfrac{21}2n^\epsilon_0$ is the total coefficient \eqref{eq:ne0absorb} of
the kernels of $c_{\tau\epsilon}$. 
In \eqref{eq:Pmix}, $\widetilde{\mathcal{X}}_1=k^2\bar P_{13}$ contains the infrared-safe version $\bar P_{13}$
of the matter loop~\cite{Ivanov:2026zos}. The individual mixed loops are not infrared safe, and their bulk-flow
terms cancel only in the sum.
The ultraviolet limits of the non-redundant loops through $O(k^4)$ are renormalized by $\bar a_0$, $\bar a_2$, $\bar a_{40}$, $\bar a_{42}$ and
$\bar a_{44}$ of \eqref{eq:Pstochfit} (Section~8.12 of the Supplemental Material).
The mixed loops depend on two noise amplitudes only, $\bar c^{(3)}_{11}=\bar c_{\tau\epsilon}$ and
$\bar c^{(3)}_{10}=c^{(2)}_{\tau A}$ of \eqref{eq:taucbar}, in the trispectrum counterterm basis. This has a consequence for the bispectrum. By \eqref{eq:stochamps} and
\eqref{eq:stochampstau}, the two amplitudes of the mixed sector predict 
the amplitude $\tilde n_{12}$ of the non-local mixed bispectrum counterterm: 
\begin{equation}\label{eq:n12P}
\tilde n_{12}=f\Big(\tfrac2{21}\,\bar c_{\tau\epsilon}-\tfrac6{35}\,c^{(2)}_{\tau A}\Big)\,.
\end{equation}
A joint fit of $P_s$
and $B_s$ thus gains one parameter from the mixed sector. The same combination is the relation
\eqref{eq:S3ties}. Among the stress-only amplitudes of the trispectrum, only $\bar c^{(3)}_{37}$ is then left free.
Note that the mixed loops have non-trivial contributions
even in real space, and thus should be included 
in the two-loop models for the projected 
clustering statistics~\cite{Ivanov:2026zos}.

The noise nesting of Sections~\ref{sec:nestedmix} and~\ref{sec:nestedT} adds one more term through its kernel that is quadratic in the noise fields. Specifically, its operators linear 
in
deterministic fields
contain two noise fields, the stress and a noise field of the tracer
(Section~11.6 of the Supplemental Material). In $P_s$ these two noise fields are contracted with each other, while the
deterministic field is contracted with the linear field of the other galaxy density in a one-loop diagram of the
$P_{13}$ type. For the tidal noise tensor the nesting gives
$\mathcal{A}_{ij}t_{ij}\to\mathcal{A}^{[3]}_{ij}\,t^{(2)}_{ij}[\delta^{(1)}_\epsilon,\delta^{(1)}]$, the second-order
tide built from the density $\delta^{(1)}_\epsilon$ induced by the stress and the linear
density $\delta^{(1)}$. This mixed tidal field is non-local in the noise momentum $\vq$, through the potential and the velocity of the
stress, and in $\vk-\vq$, through its projector. It grows as $D^3$ for noise coefficients of the stress that grow
as $D^2$,
while $\mathcal{A}_{ij}$ multiplies the linear tidal field, which grows as $D$. In the non-local-in-time bias expansion the
noise field $\mathcal{A}^{[3]}_{ij}$ is therefore different from $\mathcal{A}_{ij}$. For this part of the tidal field the Eulerian
operators \eqref{eq:noiseops3shift} with the promoted fields and the non-local-in-time expansion differ, unlike for the
parts that grow as $D$ and $D^2$. We thus adopt the non-local-in-time picture here, in which the correlator of
$\mathcal{A}^{[3]}_{ij}$ with the stress sets a new coefficient. The loop therefore has the form
\begin{equation}\label{eq:Pnestloop}
P^{\rm nest}_s(k,\mu)=2Z_1(\vk)\,\PL(k)\int_{\vq}\frac{\mathcal{K}(\vk,\vq)}{q^2\,|\vk-\vq|^2}\,,
\end{equation}
where $Z_1=b_1+f\mu^2$. The numerator $\mathcal{K}$ is a polynomial in the loop momentum $\vq$, so that the two propagators are the only
denominators of the integrand. Unlike the
loops of the local noise operators, this integral is not scaleless. Its UV limit is a series in $k^2$ that starts at $k^0$. If the loop is 
regularized with a cutoff, it gives terms of order $k^0$,
$k^2$ and $k^4$ times $\PL(k)$, which renormalize $b_1$, $Z^{\rm ctr}_1$ and $Z^{{\rm ctr},(4)}_1$. Among them,
the term $f\mu^2k^0$ is the redshift-space transport of the mean
$\langle\delta^{\rm st}_{\epsilon,(2)}\rangle$ of the noise composite \eqref{eq:noisenest}, which drops
out once $\langle\delta_g\rangle=0$. In dimensional regularization the UV-divergent pieces vanish, but the finite part does not,
\begin{equation}\label{eq:Pnest}
P^{\rm nest}_s(k,\mu)=2Z_1(\vk)\,\PL(k)\,k^5\,a_{\rm nest}\,.
\end{equation}
This term is non-analytic in $k$, so that no tree-level counterterm 
can absorb it. The constants $c_{\tau\epsilon}$,
$c^{(1)}_{\tau A}$ and $c^{(1)}_{\tau S}$, as well as the
redshift-space terms, give scaleless integrals (Section~8.12 of the Supplemental Material).

The amplitude $a_{\rm nest}$ is this new coefficient, $a_{\rm nest}=c^{(2)}_{\tau A^{[3]}}/960$, where $c^{(2)}_{\tau A^{[3]}}$ is the trace-free constant of
$\langle\tau^{ab}_\epsilon\,\mathcal{A}^{[3]cd}\rangle'$ in Table~\ref{tab:PBcorr}
(Section~8.12 of
the Supplemental Material). This agrees with the rule
\eqref{eq:Psitot}, which assigns the part of the tide that grows as $D^3$, like $\vPsi^{(2)}_\epsilon$, to noise operators of third order.
In the Eulerian basis of operators \eqref{eq:noiseops3shift} the velocity shear $t^u_{ij}$ is an independent field, so the
$\theta$-twin also contributes through $s_{ij}=-t^{(1)}_{\epsilon,ij}$, which follows from
$\theta^{(1)}_\epsilon=2\delta^{(1)}_\epsilon$. 
The amplitude would then be
$a_{\rm nest}=\tfrac1{960}c^{(2)}_{\tau A}+\tfrac1{1680}c^{(2)}_{\tau S}$ (Section~8.12 of the Supplemental
Material). The Eulerian operators would therefore relate the nested term to the stress amplitudes
$\bar c^{(3)}_{10}=c^{(2)}_{\tau A}$ and $\bar c^{(3)}_{37}$ of the trispectrum, and through
$c^{(2)}_{\tau S}=\bar c^{(3)}_{37}+\tfrac{140}{99}n^\epsilon_0$ a joint fit would measure $n^\epsilon_0$. In the non-local-in-time expansion the twin field is
not independent, since the Euler equation fixes the
velocity shear along the flow by the tidal history. It is the difference
$\mathcal{S}_{ij}=\mathcal{A}_{ij}-\mathcal{A}^{[2]}_{ij}$ of the effective tensors (Section~\ref{sec:triclasses}), and
its response at $D^3$ is contained in $\mathcal{A}^{[3]}_{ij}$. The correlator of $\mathcal{A}^{[3]}_{ij}$ with the
stress does not enter $T_s$ at one loop, so that $a_{\rm nest}$ is a parameter of $P_s$ only. The Eulerian value corresponds to
$c^{(2)}_{\tau A^{[3]}}=c^{(2)}_{\tau A}+\tfrac47c^{(2)}_{\tau S}$. In the convective basis of~\cite{Mirbabayi:2014zca} the noise field
$\mathcal{A}^{[3]}_{ij}-2\mathcal{A}^{[2]}_{ij}+\mathcal{A}_{ij}$ multiplies the operator $\Pi^{[3]}_{ij}$, the noise
counterpart of $\Gamma_3$, which the Eulerian operators \eqref{eq:noiseops3shift} omit. The determination of
$n^\epsilon_0$ in this Eulerian formulation is a consequence of the truncation.

Upon nesting, the constants $n^\epsilon_0$ and $c_{\epsilon B}$ give scaleless integrals, so that they do not
contribute to the nested term. 
The degeneracy \eqref{eq:ne0kernel} therefore holds in all three statistics, and $\bar c^{(3)}_{37}$ remains
the free stress-only amplitude of the trispectrum.
Note that these results assume that the noise
coefficients of the stress grow as $D^2$. For a general history the mixed power spectrum sector introduces five amplitudes, including $a_{\rm nest}$
(Appendix~\ref{app:timedep}).

Finally, let us gain some intuition into the 
appearance of the non-trivial mixed loop  corrections
to the power spectrum, and contrast them with those coming from the bias expansion for the tracer noise.

We have found that the mixed noise operators of the tracer
through the second order in deterministic fields
do not have non-trivial contributions to the power spectrum. 
This result holds to all orders, which can be shown by generalizing the real-space argument of~\cite{Ivanov:2026zos}~to redshift space. One can understand it from 
the interpretation of the mixed operators
as responses of the noise two-point function
to the long modes, \eqref{eq:ddef} of Section~\ref{sec:stochcount}. Taking the expectation value of this noise correlator with respect to the deterministic 
modes gives unity, 
by $\langle (1+\delta_s)\rangle=1$,
which is a restatement 
of the definition of the stochastic 
power spectrum. 

The stochastic stress is the exception because the matter responds to it non-locally through the projector
$K_aK_b/K^2$ of the Green's functions \eqref{eq:greensunified}. An isotropic stress has a local response at linear
order, since $K_aK_b\delta^{ab}/K^2=1$. At one deterministic field, however, the gravitational and kinetic stress of this
response is anisotropic, so that the isotropic stress also acquires a non-local response. The galaxy density is a local
function of the matter fields and inherits these non-local responses. They produce the loop functions of
$c_{\tau\epsilon}$ and $c^{(2)}_{\tau A}$, which no noise operator of the tracer can produce. This is why the
non-trivial mixed loops are confined to the dark matter sector. Through the noise nesting the same responses also enter the noise operators of the tracer, which gives \eqref{eq:Pnest}.

\subsection{Renormalization Conditions}
\label{sec:stochrc}

\noindent Below, we state that the stochastic counterterms we derived
are sufficient to renormalize the one-loop trispectrum. 
We provide the exact renormalization conditions in the Supplemental Material.
The classes $S_3$, $S_2$ and $S_1$
renormalize the one-loop diagrams with two, three and four hard lines.
Their UV limits decompose exactly on the bases \eqref{eq:Gfit}, with $f$-independent
coefficients in the $f$-graded basis. 
The effective coefficients can then be computed by means of \eqref{eq:S3abs}
and \eqref{eq:S2abs}.
The divergent parts of every kernel, which cancel the UV limits as
in \eqref{eq:divdef}, are listed in Section~10 of the Supplemental Material
(machine-readable in \ancfile{stoch\_rc.m}).

The renormalization conditions that we find
pass several non-trivial checks. 
First, in the pure stochastic sector, the entries of $\mathscr{G}_3$ and
$\mathscr{G}_2$ 
that have $P_s$ and $B_s$ images
reproduce the corresponding 
UV limits of $P_{22}$ and $B_{222}$.

Between $B_s$ and $T_s$, the predicted amplitudes \eqref{eq:S3pred} of
$\mathscr{G}_3$ reproduce the divergent parts of the $\tilde n_j$ from
$B^{\rm I}_{321}$.
In addition, the UV limits of $T_{3311}$ contain non-local combinations
such as $(\vk_1+\vk_2)^2$ in their denominators. They are absorbed by the
non-local noise operator and by the stochastic stress. 
In particular,
the UV limits have nonzero components on the seven stress-only amplitudes
\eqref{eq:taucbar}, which do not
involve any tracer noise coefficients. 
This is
an important consistency test, because these divergences cannot be
absorbed without the stochastic stress. The divergent parts also obey
the stress-imposed relations \eqref{eq:S3ties}.

The one-loop mixed integrals of $B_s$ and $T_s$ are renormalized
by counterterms that the model already contains. In $B_s$, these are the
nested counterterm \eqref{eq:Bmixctr}, the biases $b_1$ and $d_1$, and
the amplitudes $N_0$, $\tilde n_4$, $\tilde n_8$, $\tilde n_{11}$,
$A_{\rm shot}$, $a_1$ and $a_6$. In $T_s$, these are the three terms of
\eqref{eq:Tnest}, the amplitudes of $\mathscr{G}_3$, $\mathscr{G}_B$,
$\mathscr{G}_2$ and $S_2'$, the amplitudes $T_{\rm shot}$, $t_1$ and
$t_6$ of the pure-noise trispectrum, and the mixed biases. The three
terms of \eqref{eq:Tnest} carry no free parameter, because $P_s$ and
$B_s$ determine $Z^{\rm ctr}_1$, $Z^{\rm ctr}_2$, $\alpha_9$ and
$\tilde n_{12}$. The trispectrum reproduces the conditions of $B_s$ on
$\tilde n_4$, $\tilde n_8$, $\tilde n_{11}$ and $A_{\rm shot}$, so it does not change the conditions on the amplitudes that $B_s$ fixes. 
Section~11.2 of
the Supplemental Material lists the counterterm of each integral, and
Secs.~11.3 and~11.4 list the resulting conditions (machine-readable in
\ancfile{stoch\_rc.m}).

\subsection{Dark Matter Stochastic Sector}
\label{sec:dmstoch}

\noindent Finally, we discuss the renormalization of the stochastic
sector of dark matter. The stochastic counterterms of the three statistics are
\begin{align}
P^{\rm stoch}_s(\vk)={}&\sum_{i=1}^{4}c^{(P)}_i\,K^{(P)}_i(\vk)\,,
\label{eq:dmPstoch}\\[4pt]
B^{\rm stoch}_s(\vk_1,\vk_2,\vk_3)={}&\sum_aZ^{\rm dm}_1(\vk_a)\PL(k_a)\,
\mathscr{G}^{\rm dm}_B(\vk_a;\vk_b,\vk_c)
+B^{\rm dm}_{\epsilon\epsilon\epsilon}(\vk_1,\vk_2,\vk_3)\,,\notag\\
&\mathscr{G}^{\rm dm}_B=\sum_{i=1}^{17}c^{(B)}_i\,K^{(B)}_i\,,\qquad
B^{\rm dm}_{\epsilon\epsilon\epsilon}=\sum_{i=1}^{10}c^{(B_\epsilon)}_i\,
K^{(B_\epsilon)}_i\,,\label{eq:dmBstoch}\\[4pt]
T^{\rm stoch}_s(\vk_1,\ldots,\vk_4)={}&\sum_{\{a,b\}}Z^{\rm dm}_1(\vk_a)Z^{\rm dm}_1(\vk_b)
\PL(k_a)\PL(k_b)\,\mathscr{G}^{\rm dm}_3(\vk_a,\vk_b;\vk_c,\vk_d)\notag\\
&+2\sum_{\{c,d\}}\sum_{a\notin\{c,d\}}Z^{\rm dm}_1(\vk_a)\PL(k_a)\,
Z^{\rm dm}_2(-\vk_a,\vk_{ab})\PL(k_{ab})\,\mathscr{G}^{\rm dm}_B(\vk_{ab};\vk_c,\vk_d)
\notag\\
&+\sum_aZ^{\rm dm}_1(\vk_a)\PL(k_a)\,\mathscr{G}^{\rm dm}_2(\vk_a;\vk_b,\vk_c,\vk_d)
+T^{\rm dm}_{\epsilon\epsilon\epsilon\epsilon}(\vk_1,\ldots,\vk_4)\,,\notag\\
&\mathscr{G}^{\rm dm}_3=\sum_{i=1}^{67}c^{(3)}_i\,K^{(3)}_i\,,\qquad
\mathscr{G}^{\rm dm}_2=\sum_{i=1}^{48}c^{(2)}_i\,K^{(2)}_i\,,\qquad
T^{\rm dm}_{\epsilon\epsilon\epsilon\epsilon}=\sum_{i=1}^{18}c^{(1)}_i\,
K^{(1)}_i\,,\label{eq:dmTstoch}
\end{align}
where $K_i$ are linearly independent kernels and $c_i$ their amplitudes.
These expressions have the structure of \eqref{eq:Bmix} and of the first
three lines of \eqref{eq:Tstoch}, without the factors $1/\bar n$.

For dark matter there is no shot noise, and mass and momentum
conservation forbid the free noise operators $Q_0$ and $Q_1$ of
\eqref{eq:stochmap}. The noise of the density and the velocity is their
response \eqref{eq:dmfirst} to the stochastic stress. The only other
noise operator is $Q_2$, the noise of the second moment
$[u_iu_j(1+\delta)]$ of the map. Since $(1+\delta)u_iu_j=\pi^i\pi^j/(1+\delta)$
is the non-linear term of the fluid equations \eqref{eq:stresssource},
$Q_2$ is an independent noise of the stress. At second and third order
both couple to the long modes through noise operators of the form
\eqref{eq:noiseops}, and they are transported by the displacement. The
kernels $K_i$ are the
contractions of the tensor structures of the noise correlators with the
kernels of the noise fields. Every noise term carries two derivatives, so
the sector starts at $k^4$ in $P_s$ and at the orders of
Table~\ref{tab:dmstoch} in $B_s$ and $T_s$. These contributions lie
beyond our power counting \eqref{eq:countnum}, and we do not include them
in the model of Section~\ref{sec:model}. We study them because they are
an important test of the EFT.

The above set of counterterms is sufficient
to renormalize the UV divergences in the dark matter power spectrum, bispectrum, and trispectrum
at one-loop order. 
The UV limits of the loops depend on only three
radial integrals, $\Omega_4$ of \eqref{eq:P22mu6} and
\begin{equation*}
\Theta_6=\int_{\vq}\frac{\PL^3}{q^6}\,,\qquad
\Xi_8=\int_{\vq}\frac{\PL^4}{q^8}\,.
\end{equation*}
All UV limits of the one-loop dark matter trispectrum that depend on the above integrals lie in the span of the kernels, 
and the amplitudes shared
with the lower statistics take the same values in the higher ones, as required by consistency. 
The stochastic sector of dark matter, in $P_s$, $B_s$ and $T_s$,
has $164$ renormalization
conditions, one for each kernel. 
The lower statistics imply $26$ of
them, and $138$ are new (Table~\ref{tab:dmstoch}). These counts agree with the dark matter stochastic counterterms of $P_{22}$ and of the mixed bispectrum in~\cite{DAmico:2022ukl}: for one sample their $19$ constants are fixed jointly by the power spectrum ($4$ combinations) and the mixed bispectrum ($17$, of which $2$ are shared), so that the bispectrum adds the same $15$ new parameters as in Table~\ref{tab:dmstoch}, and the UV limits of the two calculations coincide. The conditions are
given in Section~5 of \ancfile{dm\_stochastic.pdf}, together
with the noise operators, their correlators and all kernels. Together with the deterministic counterterms discussed above, this completes the renormalization of the dark matter
trispectrum in redshift space at one-loop order.

\begin{table}[htb]
\caption{The stochastic sector of dark matter: the order at
which each class starts, its radial integral, the number of its
independent kernels, the number of those that the lower statistics fix,
and the number of new ones.}
\label{tab:dmstoch}
\begin{ruledtabular}
\begin{tabular}{llccccc}
statistic & class & lowest order & radial integral & kernels & fixed by lower statistics & new\\
\hline
$P_s$ & & $k^4$ & $\Omega_4$ & $4$ & --- & $4$\\
$B_s$ & mixed & $(k^2)^2$ & $\Omega_4$ & $17$ & $2$ & $15$\\
 & $B_{\epsilon\epsilon\epsilon}$ & $(k^2)^3$ & $\Theta_6$ & $10$ & --- & $10$\\
$T_s$ & $S_3$ & $(k^2)^2$ & $\Omega_4$ & $67$ & $17$ & $50$\\
 & $S_2$ & $(k^2)^3$ & $\Theta_6$ & $48$ & $7$ & $41$\\
 & $S_1$ & $(k^2)^4$ & $\Xi_8$ & $18$ & --- & $18$\\
\hline
total & & & & $164$ & $26$ & $138$\\
\end{tabular}
\end{ruledtabular}
\end{table}

\section{The Complete Model}
\label{sec:model}

\noindent In this section we assemble the three statistics in ready-to-use form and count their parameters. We write the power spectrum, the bispectrum and the
trispectrum term by term, and spell out all
the Wilson coefficients the computation depends on. 

We work in the gauge
\eqref{eq:gauge} and use the minimal consistent set of kernels
\eqref{eq:minimalset}, where the deterministic counterterm is
\eqref{eq:model}. The SPT loop corrections are given in
Section~\ref{sec:diagrams}. Under each statistic we list the parameters
in the order in which they should be included 
by the power counting \eqref{eq:countnum}. 
The number on the right is the exponent of $\kmax/\knl$ at which the
term enters. A parameter is set in \textbf{bold} where it first appears
along the chain $P_s\to B_s\to T_s$. A bias operator counts as a
parameter of a statistic only if it produces a non-redundant shape there. 
It does not count if its loop contributions are absorbed by a renormalization of
lower-order biases. 

\subsection{Power Spectrum at Two Loops}
\label{sec:modelP}

\noindent The power spectrum at two loop order can be written:
\begin{equation}\label{eq:Pfull}
P_s(k,\mu)=P_{11}+\Big[P_{22}+2P_{13}\Big]
+\Big[2P_{15}+2P_{24}+P_{33,\rm I}+P_{33,\rm II}\Big]
+P^{\rm ctr}_s+P^{\rm stoch}_s+P^{\rm mixed}_s{}+P^{\rm nest}_s\,,
\end{equation}
where the SPT contributions are specified in \eqref{eq:P1loop} and \eqref{eq:P2loop}. 

At two loops $P_s$ depends on seventeen bias
parameters~\cite{Ivanov:2026zos}: $b_1$, $b_2$, $\gamma_2$ and
$\gamma_{21}$ of the one-loop $P_s$, the cubic LE biases $b_3$,
$\gamma_2^\times$ and $\gamma_3$, the four NLE quartic biases
$\gamma_{21}^\times$, $\gamma_{211}$, $\gamma_{22}$ and $\gamma_{31}$,
and the six NLE quintic biases $\gamma_{22}^\times$ and
$\gamma_{31}^\times$ of \eqref{eq:O5NLEprod} and $\gamma_{23}$,
$\gamma_{221}$, $\gamma_{311}$ and $\gamma_{41}$ of \eqref{eq:O5NLEnew}.
The other operators do not contribute, in redshift space as in real
space: the four LE quartic operators only renormalize $b_2$ and
$\gamma_2$, and the five LE quintic operators and three of the five NLE
quintic product operators are redundant.

The deterministic counterterms give:
\begin{equation}\label{eq:Pctrfull}
\begin{aligned}
P^{\rm ctr}_s={}&2Z_1(\vk)Z^{\rm ctr}_1(\vk)\PL(k)
+\Big[2Z_1(\vk)Z^{{\rm ctr},(4)}_1(\vk)+\big(Z^{\rm ctr}_1(\vk)\big)^2\Big]
\PL(k)+P^{\rm ctr}_{s,\text{2-loop}}(k,\mu)\,,\\
Z^{\rm ctr}_1&=k^2\big(\alpha_1+\alpha_2\mu^2+\alpha_3\mu^4\big)\,,\qquad
Z^{{\rm ctr},(4)}_1=k^4\big(\tilde g_0+\tilde g_2\mu^2+\tilde g_4\mu^4
+\tilde g_6\mu^6\big)\,,
\end{aligned}
\end{equation}
where the second term is \eqref{eq:Pk4} with \eqref{eq:Z1ctrk4final}.
The third term is given in \eqref{eq:fitmodel}: it is the sum
$P^{Z^{\rm ctr}_1}_{13}+P^{\rm ctr}_{15}+P^{\rm ctr}_{24}$.
Finally, the stochastic part is \eqref{eq:Pstochfit} through $\mathcal{O}(k^4)$, and the mixed loop
of the stress is \eqref{eq:Pmix}, together with the nested term \eqref{eq:Pnest}.
Term by term, the power spectrum reads
\begin{align}\label{eq:Pparams}
P_s={}&P_{\rm tree}\big[\bm{b_1}\big]
+P^{(0)}_{\rm stoch}\big[\bm{P_{\rm shot}}\big]
&&1.5\notag\\
&+P_{\text{1-loop}}\big[b_1,\bm{b_2},\bm{\gamma_2},\bm{\gamma_{21}}\big]
&&3\notag\\
&+P^{k^2}_{\rm ctr}\big[b_1,\bm{\alpha_1},\bm{\alpha_2},\bm{\alpha_3}\big]
+P^{(2)}_{\rm stoch}\big[\bm{a_0},\bm{a_2}\big]
&&3.5\notag\\
&+P_{\text{2-loop}}\big[b_1,b_2,\gamma_2,\gamma_{21},\,
\bm{b_3},\bm{\gamma_2^\times},\bm{\gamma_3},\,
\bm{\gamma_{21}^\times},\bm{\gamma_{211}},\bm{\gamma_{22}},\bm{\gamma_{31}},\,
\bm{\gamma_{23}},\bm{\gamma_{221}},\bm{\gamma_{311}},\bm{\gamma_{41}},
\bm{\gamma_{22}^\times},\bm{\gamma_{31}^\times}\big]
&&4.5\notag\\
&+P^{k^2P_{\text{1-loop}}}_{\rm ctr}\big[\{b\},\,\alpha_{1,2,3},\,
\bm{\alpha_{4},\ldots,\alpha_8},\bm{\alpha_{10},\ldots,\alpha_{14}},\,
\bm{A_0,A_1,A_2,B_0,B_1,B_2},\,
\bm{\theta_{\rm DM}}\big]
&&5\notag\\
&{}+P^{\rm mixed}_s\big[b_1,\gamma_2,\gamma_{21},\gamma_{31},\,
\bm{\bar c_{\tau\epsilon}},\bm{c^{(2)}_{\tau A}}\big]
&&5\notag\\
&{}+P^{\rm nest}_s\big[b_1,\,\bm{a_{\rm nest}}\big]
&&5\notag\\
&+P^{k^4}_{\rm ctr}\big[b_1,\alpha_{1,2,3},\,\bm{\tilde g_0,\tilde g_2,
\tilde g_4,\tilde g_6}\big]
+P^{(4)}_{\rm stoch}\big[\bm{\bar a_{40},\bar a_{42},\bar a_{44},
\bar a_{46}}\big]
&&5.5
\end{align}
where $\{b\}$ is the one-loop bias set.

\subsection{Bispectrum at One Loop}
\label{sec:modelB}
\noindent We now turn to the bispectrum at one loop,
\begin{equation}\label{eq:Bfull}
B_s=B_{211}+\Big[B_{222}+B^{\rm I}_{321}+B^{\rm II}_{321}+B_{411}\Big]
+B^{\rm ctr}_s+B^{\rm stoch}_s\,,
\end{equation}
where the SPT contributions are given in \eqref{eq:B1loop}.

The one-loop bispectrum depends on eleven bias parameters, all of them
already in $P_s$: the four of the one-loop $P_s$, the cubic LE biases
$b_3$, $\gamma_2^\times$ and $\gamma_3$, and the four NLE quartic biases
$\gamma_{21}^\times$, $\gamma_{211}$, $\gamma_{22}$ and $\gamma_{31}$.

Next, we turn to the deterministic $\mathcal{O}(k^2)$ counterterm. It is the tree bispectrum with one vertex
replaced:
\begin{equation}\label{eq:Bctrfull}
B^{\rm ctr}_s=2\Big[Z_1(\vk_1)Z_1(\vk_2)\,Z^{\rm ctr}_2(\vk_1,\vk_2)
+Z_2(\vk_1,\vk_2)\big(Z^{\rm ctr}_1(\vk_1)Z_1(\vk_2)
+Z_1(\vk_1)Z^{\rm ctr}_1(\vk_2)\big)\Big]\PL(k_1)\PL(k_2)
+\text{2 perms}\,,
\end{equation}
where $Z^{\rm ctr}_1$ and $Z^{\rm ctr}_2$ are given by
\eqref{eq:fitbasis}. They carry the amplitudes of \eqref{eq:theta} and
$\alpha_9=\tfrac4{99}f\theta_{\rm DM}$, \eqref{eq:alpha9DM}. The stress
sector reaches quadratic order only through the non-local velocity,
kernel~$9$, \eqref{eq:DMkernels}.
At $\mathcal{O}(k^2)$ the one-loop deterministic counterterm of 
$B_s$ carries no new parameter beyond
the parameters of the two-loop power spectrum. 
Next, the stochastic part is the pure-noise bispectrum, the mixed tree,
its counterterm, mixed loops, and non-trivial nested counterterms:
\begin{equation}\label{eq:Bstochfull}
B^{\rm stoch}_s=B_{\rm stoch}(\vk_1,\vk_2,\vk_3)
+\Big[Z^{\rm st}_2(\vk_1,\vk_2)\,Z_1(\vk_3)\PL(k_3)+\text{2 cyc.}\Big]
+B^{\rm ctr}_{\rm mixed}+B^{\text{1-loop}}_{\rm mixed}\,,\qquad
Z^{\rm st}_2=\sum_{j=1}^{12}\tilde n_j\,Z^{{\rm st},j}_2\,,
\end{equation}
where $B_{\rm stoch}$ is given in \eqref{eq:Bstoch} and the kernels in
\eqref{eq:stochker}. The amplitude $\tilde n_1=b_1B_{\rm shot}$ of \eqref{eq:Z2st} is free, while the amplitudes
$\tilde n_2=f\tilde N_0$, 
$\tilde n_6=-f\bar a_0$,
and $\tilde n_{12}$ \eqref{eq:n12P} are predicted by
the power spectrum. 
The counterterm $B^{\rm ctr}_{\rm mixed}$ of
the mixed tree is \eqref{eq:Bmixctr}. The mixed loops $B^{\text{1-loop}}_{\rm mixed}$
are given in \eqref{eq:Bmixloop}. Their constants are the biases $2d_i$
of two noise fields at one point, \eqref{eq:ddef}. The constant
$d_1$ is fixed by $B_{\rm shot}$, \eqref{eq:Z2st}, and the mixed loops
add $d_2$, $d_{\Gal}$ and $d_{\gamma_{21}}$. Term by term, the bispectrum reads
\begin{align}\label{eq:Bparams}
B_s={}&B_{\rm tree}\big[b_1,b_2,\gamma_2\big]
+B^{(0)}_{\rm stoch}\big[\bm{A_{\rm shot}}\big]
+B^{\rm tree}_{\rm mixed}\big[b_1,P_{\rm shot},\bm{B_{\rm shot}}\big]
&&3\notag\\
&+B_{\text{1-loop}}\big[b_1,b_2,\gamma_2,\gamma_{21},b_3,\gamma_2^\times,
\gamma_3,\gamma_{21}^\times,\gamma_{211},\gamma_{22},\gamma_{31}\big]
+B^{\text{1-loop}}_{\rm mixed}\big[\{b\},P_{\rm shot},B_{\rm shot},
\bm{d_2},\bm{d_{\Gal}},\bm{d_{\gamma_{21}}}\big]
&&4.5\notag\\
&+B^{k^2}_{\rm ctr}\big[b_1,b_2,\gamma_2,\alpha_{1},\ldots,\alpha_8,\alpha_{10},\ldots,
\alpha_{14},\theta_{\rm DM}\big]
+B^{\rm ctr}_{\rm mixed}\big[b_1,P_{\rm shot},B_{\rm shot},\alpha_{1,2,3}\big]
&&5\notag\\
&+B^{k^2}_{\rm mixed}\big[b_1,a_0,\bar c_{\tau\epsilon},c^{(2)}_{\tau A},\,\bm{\tilde n_3,\tilde n_4,\tilde n_5,
\tilde n_7,\ldots,\tilde n_{11}}\big]
+B^{(2)}_{\rm stoch}\big[\bm{a_1},\bm{a_6}\big]
&&5
\end{align}

\subsection{Trispectrum at One Loop}
\label{sec:modelT}

\noindent The one loop trispectrum reads
\begin{equation}\label{eq:Tfull}
T_s=\Big[T_{3111}+T_{2211}\Big]
+\Big[T_{5111}+T^{\rm I,II}_{4211}+T^{\rm I,II}_{3311}
+T^{\rm I,II,III}_{3221}+T_{2222}\Big]+T^{\rm ctr}_s+T^{\rm stoch}_s\,,
\end{equation}
where the SPT contributions are specified in \eqref{eq:Ttree} and \eqref{eq:T1loop}.

We start with the bias. Twenty-four of the twenty-nine bias operators of
\eqref{eq:cubic}--\eqref{eq:O5NLEnew} enter the one-loop $T_s$, and seven of
them appear in the calculation for the first time. 
The trispectrum is the first statistic that
depends on the four LE quartic operators 
$b_4$, $\gamma_2^{\times\times}$,
$\gamma_3^\times$ and $\gamma_2^{sq}$. 
They enter through
$T^{\rm I}_{4211}$. Three NLE
quintic operators of \eqref{eq:O5NLEprod}, with
$\gamma_{21}^{\times\times}$, $\gamma_{212}$ and $\gamma_{211}^\times$,
also appear. They are redundant in $P_{15}$, but not in $T_{5111}$ which produces new kinematic configurations on which the kernels 
do not degenerate. 
The five LE quintic operators of
\eqref{eq:O5LE} do not enter. In $T_{5111}$ their kernels average to
the kernels of the cubic LE operators, so that they are pure renormalizations
of $b_3$, $\gamma_2^\times$ and $\gamma_3$.

Next, we turn to the deterministic counterterm. It is given by
the tree-level diagrams \eqref{eq:Ttree} with one vertex replaced by its counterterm:
\begin{equation}\label{eq:Tctrfull}
\begin{aligned}
T^{\rm ctr}_s={}&6\Big[Z^{\rm ctr}_3\,Z_1(\vk_2)Z_1(\vk_3)Z_1(\vk_4)
+Z_3\big(Z^{\rm ctr}_1(\vk_2)Z_1(\vk_3)Z_1(\vk_4)+\text{2 perms}\big)\Big]
\PL(k_2)\PL(k_3)\PL(k_4)+\text{3 perms}\\
&+4\Big[\big(Z^{\rm ctr}_2Z_2'+Z_2Z^{{\rm ctr}\prime}_2\big)
Z_1(\vk_3)Z_1(\vk_4)\\
&\qquad+Z_2Z_2'\big(Z^{\rm ctr}_1(\vk_3)Z_1(\vk_4)
+Z_1(\vk_3)Z^{\rm ctr}_1(\vk_4)\big)\Big]\PL(k_3)\PL(k_4)\PL(k_{13})
+\text{11 perms}\,,
\end{aligned}
\end{equation}
where
\begin{equation*}
Z^{(\rm ctr)}_3\equiv Z^{(\rm ctr)}_3(\vk_2,\vk_3,\vk_4)\,,\qquad
Z^{(\rm ctr)}_2\equiv Z^{(\rm ctr)}_2(-\vk_3,\vk_{13})\,,\qquad
Z^{(\rm ctr)\prime}_2\equiv Z^{(\rm ctr)}_2(-\vk_4,\vk_{24})\,.
\end{equation*}
The cubic vertex follows from \eqref{eq:model}:
\begin{equation}\label{eq:Tctr}
Z^{\rm ctr}_3=\sum_{i=1}^{14}\alpha_i\,Z^{{\rm ctr},i}_3
+\sum_{i\in\mathcal{I}_3}\alpha_i\,Z^{{\rm ctr},i}_3
+\sum_{T=1}^{7}\vartheta_T\,\Theta_T\,,\qquad
\mathcal{I}_3=\{15,\ldots,23,\,27,28,29,\,31,\ldots,46\}\,.
\end{equation}
Kernels $1$--$14$ carry the amplitudes of $P_s$ and $B_s$ unchanged. The
seventh template, $\Theta_{3,13}$, carries $\vartheta_{3,13}$ of
\eqref{eq:vartheta313}. The
templates $\Theta_T$ are written out in closed form in Section~2 of the Supplemental Material
(machine-readable in \ancfile{theta\_templates.m}).

Next, we turn to the level-three amplitudes. Of the $28$ level-three
amplitudes, six combinations are fixed by the $P_s$ fit. They follow by
inverting \eqref{eq:ABdef}:
\begin{equation}\label{eq:Tinvert}
\begin{gathered}
\begin{aligned}
w_2&=-\frac{7}{4f}B_1-\frac{7}{12f}B_2
+\frac{941}{936}\,\vartheta_{\Theta^{(v)}_{r,1}}\,,&
\beta_{3,9}&=\frac67A_0+\frac8{99}\big(\gamma_2-3\gamma_{41}\big)\theta_{\rm DM}\,,\\
n_1&=\frac{12A_2}{f^2}+\frac{28B_2}{3f^2}-\frac56p_3\,,&
\beta_{3,10}&=B_0-\frac8{99}\big(\gamma_2-3\gamma_{41}\big)\theta_{\rm DM}\,,\\
n_2&=-\frac{12A_2}{f^2}-\frac{7B_2}{f^2}+\frac56p_3\,,
\end{aligned}\\
q_1=\frac{36}{5f}\Big[A_1-A_2+\frac7{12}\big(B_1-B_2\big)\Big]
+\frac f2p_3+\frac{6f}5n_3
-\frac{128}{77}\,\vartheta_{\Theta^{(v)}_{\delta,2}}
-\frac{129589}{30030}\,\vartheta_{\Theta^{(v)}_{r,1}}\,.
\end{gathered}
\end{equation}
Here $w_2,\ldots,\beta_{3,10}$ are the coefficients $\alpha_a/\kappa_p$
of \eqref{eq:alphagauge}. The
$A_a$ and $B_a$ are the amplitudes that the $P_s$ fit measures. The amplitudes
$A_0$, $A_1$, $B_0$ and $B_1$ include the template shifts \eqref{eq:ABshift}, which
\eqref{eq:Tinvert} subtracts. The shifts of $A_0$ and $B_0$ come
from $\Theta_{3,13}$. Its amplitude
$\vartheta_{3,13}=(8\gamma_2-24\gamma_{41})\theta_{\rm DM}$,
\eqref{eq:vartheta313}, gives the $\theta_{\rm DM}$ terms of
$\beta_{3,9}$ and $\beta_{3,10}$. The shifts of $A_1$ and $B_1$ enter
through the terms in $\vartheta_{\Theta^{(v)}_{\delta,2}}$ and
$\vartheta_{\Theta^{(v)}_{r,1}}$, that is, through $\Delta q_1$ and
$\Delta w_2$ of \eqref{eq:ABshift}. Their two template amplitudes are
determined once $T_s$ is added, which measures the
five independent template amplitudes of \eqref{eq:stressfit}. The
remaining twenty-two level-three amplitudes are new with $T_s$:
\begin{equation}\label{eq:Tnew}
\big\{v_1,\ldots,v_6;\ w_1;\ \ell_3,\ell_4,\ell_5;\ n_3;\ p_3;\
\beta_{3,1},\ldots,\beta_{3,8};\ \beta_{3,11},\beta_{3,12}\big\}\,.
\end{equation}

We now turn to the stochastic part. It is the right-hand side of
\eqref{eq:Tstoch}, the nested counterterms \eqref{eq:Tnest}, and the
one-loop part of \eqref{eq:Tmix}, with $S_2'$ at $\mathcal{O}(k^2)$,
\eqref{eq:S2pfull}. For one galaxy sample we have
\begin{equation}\label{eq:Tstochfull}
\mathscr{G}_3=\sum_{i\in\mathbb{K}_3}\bar c^{(3)}_iK^{(3)}_i\,,\qquad
\mathscr{G}_2=\sum_{i\in\mathbb{K}_2}\bar c^{(2)}_iK^{(2)}_i\,,
\end{equation}
where the sums run over the kept sets
\begin{equation*}
\begin{aligned}
\mathbb{K}_3:&\quad i=1,\ldots,18,\;\check{19},\;20,\;\check{21},\;22,\;23,\;
\check{24},\;25,\;\check{26},\;27,\ldots,43,\;\check{44},\;\check{45},\;46,\;
\check{47},\;48,\ldots,52,\;\check{53}\,,\\
\mathbb{K}_2:&\quad i=1,\ldots,6,\;\check{7},\;8,\;9,\;\check{10},\;11,\;12,\;
\check{13},\;14,\;\check{15},\;16\,.
\end{aligned}
\end{equation*}
A check marks a 
degenerate kernel. The sets contain
forty-five and twelve kernels, of which \eqref{eq:S3pred} and
\eqref{eq:S2pred} predict twelve and two, and the stress-imposed relations
\eqref{eq:S3ties} fix four further amplitudes of $S_3$. The mixed sector of $P_s$ fixes
$\bar c^{(3)}_{10}$, \eqref{eq:n12P}. The remaining pieces are
$T_{\epsilon\epsilon\epsilon\epsilon}$ of \eqref{eq:Teeee} and
$\mathscr{G}_B=\bar nZ^{\rm st}_2$. At $\mathcal{O}(k^0)$ the four amplitudes of
$S_3$ are fixed by $P_{\rm shot}$, $B_{\rm shot}$ and the mixed biases
$d_2$ and $d_{\Gal}$ of the one-loop $B_s$, \eqref{eq:K0PB} and
\eqref{eq:K0map}. The correlators of two bilinear noise operators that
$\bar c^{(3)}_{13}$ and $\bar c^{(3)}_{14}$ carry enter $d_2$ and
$d_{\Gal}$ in the same combinations (Section~\ref{sec:trik0}). The
amplitude $\bar c^{(2)}_4$ of $S_2$ is new, and it fixes $d'_1$,
\eqref{eq:dprime1map}. The mixed loops are the one-loop part of
\eqref{eq:Tmix}. Their constants are the biases $2d_i$ and $3d'_i$ of
the tracers $\mathcal{N}_2$ and $\mathcal{N}_3$, \eqref{eq:N2def}
and \eqref{eq:N3def}. At the momentum of $\mathcal{N}_2$ they add
the cubic LE
constants $d_3$, $d_2^\times$ and $d_{\Gal_3}$ through
$B^{\rm I}_{321}$, and the four NLE quartic constants $d_{21}^\times$,
$d_{211}$, $d_{22}$ and $d_{31}$ through $B_{411}$. The LE quartic
constants are absorbed into $d_2$ and $d_{\Gal}$. At the momentum of
$\mathcal{N}_3$ they add $d'_2$, $d'_{\Gal}$ and $d'_{\gamma_{21}}$
(Section~\ref{sec:mixedhigh}). Collecting all together, the full one-loop EFT trispectrum reads
\begin{align}\label{eq:Tparams}
T_s={}&T_{\rm tree}\big[b_1,b_2,\gamma_2,\gamma_{21},b_3,\gamma_2^\times,
\gamma_3\big]
+T^{(0)}_{S_3}\big[b_1,b_2,\gamma_2,P_{\rm shot},B_{\rm shot},d_2,d_{\Gal}\big]
+T^{(0)}_{S_2}\big[b_1,A_{\rm shot},\bm{d'_1}\big]
&&4.5\notag\\
&+T^{(0)}_{S_2'}\big[\tilde n_1,\tilde n_2\big]
+T^{(0)}_{S_1}\big[\bm{T_{\rm shot}}\big]
&&4.5\notag\\
&+T_{\text{1-loop}}\big[\{b\}_{17},\,\bm{b_4},\bm{\gamma_2^{\times\times}},
\bm{\gamma_3^\times},\bm{\gamma_2^{sq}},\,
\bm{\gamma_{21}^{\times\times}},\bm{\gamma_{212}},\bm{\gamma_{211}^\times}\big]
&&6\notag\\
&+T^{\text{1-loop}}_{\rm mixed}\big[\{b\}_{11},P_{\rm shot},B_{\rm shot},
A_{\rm shot},d_2,d_{\Gal},d_{\gamma_{21}},d'_1,\,
\bm{d_3},\bm{d_2^\times},\bm{d_{\Gal_3}},\,
\bm{d_{21}^\times},\bm{d_{211}},\bm{d_{22}},\bm{d_{31}},\,
\bm{d'_2},\bm{d'_{\Gal}},\bm{d'_{\gamma_{21}}}\big]
&&6\notag\\
&+T^{k^2}_{\rm ctr}\big[\{b\}_{11},\gamma_{41},\alpha_{1\ldots8},\alpha_{10\ldots14},
A_a,B_a,\theta_{\rm DM},\,
\bm{\alpha^{\rm new}_3}\ (22),\ \bm{\vartheta_T}\ (4)\big]
&&6.5\notag\\
&+T^{\rm ctr}_{\rm mixed}\big[b_1,b_2,\gamma_2,\alpha_{1\ldots8},
\alpha_{10\ldots14},\theta_{\rm DM},P_{\rm shot},B_{\rm shot},A_{\rm shot},
d_2,d_{\Gal},d'_1\big]
&&6.5\notag\\
&+T^{(2)}_{S_2'}\big[\tilde n_1,\tilde n_2,\tilde n_3,\ldots,\tilde n_{12}\big]
+T^{\rm flow}_{\rm pair}\big[b_1,P_{\rm shot},\theta_{\rm DM}\big]
+T^{\rm flow,st}_{\rm pair}\big[b_1,P_{\rm shot},\tilde n_{12}\big]
&&6.5\notag\\
&+T^{(2)}_{S_3}\big[b_1,b_2,\gamma_2,a_0,\tilde n_j,\,\bm{\bar c^{(3)}_{i}}\ (26)\big]
+T^{(2)}_{S_2}\big[b_1,a_1,\,\bm{\bar c^{(2)}_{i}}\ (9)\big]
+T^{(2)}_{S_1}\big[\bm{t_1},\bm{t_6}\big]
&&6.5
\end{align}
where $\{b\}_{11}$ is the bias set of $B_{\text{1-loop}}$ and
$\bm{\alpha^{\rm new}_3}$ are the twenty-two amplitudes of
\eqref{eq:Tnew}. Each bracket lists the parameters that the corresponding
term depends on.

Finally, we count the free parameters and compare a tracer with the dark matter. Collecting \eqref{eq:Pparams}, \eqref{eq:Bparams} and
\eqref{eq:Tparams}, the free parameters of a tracer at a fixed redshift are
\begin{equation}\label{eq:fullcount}
\begin{array}{lcccccc}
\hline
& \text{bias} & \text{det.\ ctr} & \text{stoch.\ ctr}
& \text{mixed loop} & \text{new} & \text{cumulative}\\
\hline
P_s\ \text{at two loops} & 17 & 24 & 7 & 3 & 51 & 51\\
{}+B_s\ \text{at one loop} & 0 & 0 & 12 & 3 & 15 & 66\\
{}+T_s\ \text{at one loop} & 7 & 26 & 39 & 10 & 82 & 148\\
\hline
\end{array}
\end{equation}
Five of these parameters belong to the dark
matter: $\theta_{\rm DM}$ in $P_s$ and the four further template
amplitudes $\vartheta_T$ in $T_s$.
We stress that beyond the assumed scaling 
of the dark matter
stress coefficients 
$c_{O,\alpha}\propto D^2$ 
the model involves more 
free dark matter parameters. 
Regardless of the time-scaling, they can be extracted from an N-body
simulation or from a cross-correlation analysis involving the matter
fields, e.g.\ galaxy--CMB lensing. If two galaxy samples are fit at the
same redshift, the same five dark-matter parameters can be used for both
tracers. The stochastic amplitude $\bar a_{46}$ of the $k^4\mu^6$ term of
\eqref{eq:Pstochfit} is not among them, although it also stems from the
stress of the matter. It comes 
from the correlator $c^{(2)}_{\tau\epsilon_2}$ of
the stochastic stress with the velocity-dispersion noise of the tracer,
\eqref{eq:a46}. Its divergent part, \eqref{eq:a46div}, is the same for
every tracer. For dark matter the dispersion noise is the kinetic stress,
and $c^{(2)}_{\tau\epsilon_2}$ is a property of the matter. However, for a tracer
its finite part depends on the dispersion noise of the tracer, so that
$\bar a_{46}$ is a free parameter of each sample.

\section{Validation with the PT Challenge Galaxy Power Spectrum}
\label{sec:ptc}

\noindent In this section we fit the two-loop model of Section~\ref{sec:modelP} to the
redshift-space multipoles of the PT Challenge simulation~\cite{Nishimichi:2020tvu}.
As in the real-space analysis of~\cite{Ivanov:2026zos}, we vary only the
amplitude of the matter fluctuations at fixed cosmology, and we compare the
result with the one-loop model. The details of the fits are given in
Appendix~\ref{app:ptcfit}. We evaluate the
two-loop integrals with the approach of~\cite{Cappellazzi:2026nqv}. We have validated it
in both real and redshift space against the direct numerical integration used
in~\cite{Ivanov:2026zos}. The two methods agree within numerical precision once
the subtraction schemes are aligned.

The PT Challenge simulation consists of ten boxes with a cumulative volume of
$566\,(h^{-1}{\rm Gpc})^3$. The galaxies at $z=0.61$ are generated with a halo
occupation distribution model for BOSS-like luminous red
galaxies~\cite{Nishimichi:2020tvu}. We use the monopole, quadrupole and
hexadecapole of the mean redshift-space galaxy power spectrum of the ten
boxes. The multipoles are binned linearly with $\Delta k=0.01~\hMpc$, and the
Poisson shot noise is subtracted. We use a Gaussian covariance for the full
simulation volume, and we evaluate the model on the exact Fourier modes of each bin to account for the
discreteness of the Fourier grid.\footnote{The Gaussian covariance has not been validated at
$k\gtrsim0.3~\hMpc$. 
For $k\lesssim0.25~\hMpc$ the analysis
of~\cite{Wadekar:2020hax} showed that non-Gaussian corrections to the
covariance have little effect on the inferred parameters, because the
marginalization over the nuisance parameters dominates the error
budget~\cite{Baldauf:2016sjb,Chudaykin:2020hbf}. In the two-loop fits this
contribution exceeds the Gaussian covariance even at $k\sim0.5~\hMpc$, so we
expect the Gaussian covariance to be adequate as a first approximation. We leave a more detailed covariance 
treatment to future work (see~\cite{Philcox:2026myi} for an explicit study including the off-diagonal contributions).
} Both models include the infrared (IR) resummation of the
baryon acoustic oscillations in redshift space~\cite{Ivanov:2018gjr}.

The fit parameters are the amplitude $A\equiv\sigma_8/\sigma_8^{\rm true}$ and
the EFT parameters of each model. The one-loop model depends on eleven EFT parameters. The two-loop model has the
fifty-one parameters of \eqref{eq:Pparams}, namely seventeen biases,
twenty-four deterministic counterterms, seven stochastic amplitudes and the three amplitudes of the mixed
sector, $\bar c_{\tau\epsilon}$ and $c^{(2)}_{\tau A}$ of the mixed loops and the free amplitude $a_{\rm nest}$
of the nested term. As
in~\cite{Ivanov:2026zos}, we approximate the posterior by a Gaussian around the
best fit and scan the scale cut $\kmax$.  Therefore $A$ is expected to be scattered by about $\sigma_A$ around unity. We select the last $\kmax$
before $|A-1|$ exceeds $\sigma_A$ at two consecutive values of $\kmax$ as a fiducial
choice.\footnote{This choice
is more robust to statistical
fluctuations than a $\kmax$
determined by a single $1\sigma$ excursion. 
For instance, in the one-loop fit a single excursion to $1.06\,\sigma_A$ occurs at $\kmax=0.09~\hMpc$, where the loop
corrections are small, so that it cannot come from a bias of the model.} This approach is rather conservative, and one may consider less restrictive
options for the analysis of survey data, e.g. $2\sigma$ excursions or biases detectable
at the level of the actual survey volumes.

\begin{figure}[htb!]
\centering
\includegraphics[width=\textwidth]{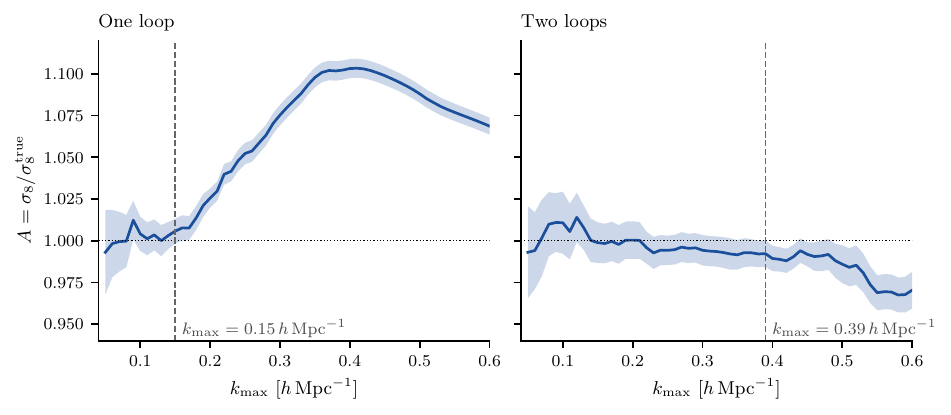}
\caption{Recovered amplitude $A=\sigma_8/\sigma_8^{\rm true}$ as a function
of the scale cut $\kmax$ for the one-loop (left) and two-loop (right) fits to
the PT Challenge power spectrum multipoles at $z=0.61$, with the Gaussian covariance of the
full volume $V=566\,(h^{-1}{\rm Gpc})^3$, with the model evaluated on the exact Fourier modes of each bin.
The bands show the $1\sigma$ errors,
and the dashed lines mark the selected scale cuts.}
\label{fig:ptcdrift}
\end{figure}

\begin{figure}[htb!]
\centering
\includegraphics[width=\textwidth]{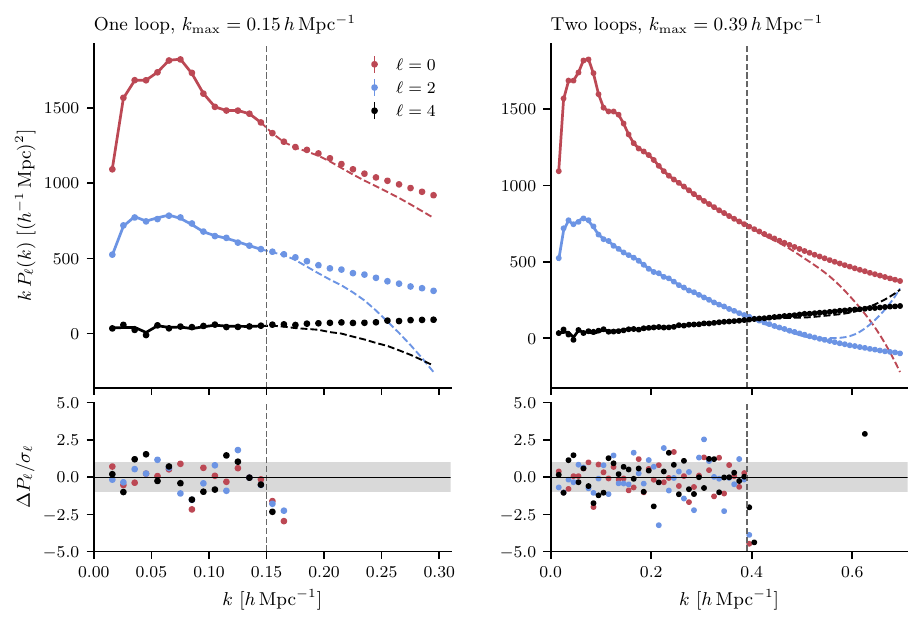}
\caption{ Monopole, quadrupole and hexadecapole moments of the PT Challenge galaxy power spectrum
(points) and the best-fit one-loop (left) and two-loop (right) models at the
selected scale cuts (solid lines, dashed beyond $\kmax$). The lower panels show
the residuals in units of the errors of the full simulation volume.}
\label{fig:ptcbestfit}
\end{figure}

Figure~\ref{fig:ptcdrift} shows the recovered amplitude as a function of
$\kmax$. The one-loop fit is unbiased up to $\kmax=0.15~\hMpc$, where
$A=1.0057\pm0.0074$. At larger $\kmax$ the amplitude becomes biased quickly and
deviates from unity by more than $2\sigma_A$ from $\kmax=0.19~\hMpc$ and reaches
$A\simeq1.10$ at $\kmax\simeq0.4~\hMpc$. The two-loop fit is unbiased up to
$\kmax=0.39~\hMpc$ (in broad agreement with \citep{Philcox:2026myi}), where we find $A=0.9922\pm0.0080$. Beyond this scale the amplitude
drifts slowly, and it stays within $2\sigma_A$ of unity up to $\kmax=0.53~\hMpc$. Figure~\ref{fig:ptcbestfit} shows the best-fit multipoles at
the selected scale cuts. The residuals of both fits are of the order of the
statistical errors.
The mixed sector of Section~\ref{sec:mixedP}, including the nested term \eqref{eq:Pnest}, changes $A$ by
up to about $0.01\,\sigma_A$ for $\kmax\leq0.40~\hMpc$, and its three amplitudes are consistent with zero, with posteriors close to their priors
(Appendix~\ref{app:ptcfit}).

The two-loop model thus extends the range of scales with an unbiased amplitude
by a factor of $2.6$, from $0.15$ to $0.39~\hMpc$. Its error on $\sigma_8$ at the selected scale cut is
comparable to the one-loop error, $0.0080$ against $0.0074$. At
fixed $\kmax$ the two-loop error is larger, because of the additional nuisance
parameters. The extended range of scales
in the two-loop model compensates most of this loss. In contrast, the real-space
analysis of~\cite{Ivanov:2026zos} found a gain in precision from the two-loop model. This can be attributed
to the lower level of non-linearity in real space, where the non-linear redshift-space distortions (fingers of God)
are absent.

Finally, we find that the mixed loop corrections are not negligible in our analysis, in agreement with our power counting. 
In particular, 
adding the mixed loop 
with $\bar c_{\tau\epsilon}=0$, $c^{(2)}_{\tau A}=1/(\bar n\knl^2)$ changes $P_s$ by
about $0.33/\bar n$ at $k=0.4~\hMpc$ and $\mu=1$, for
a linear bias close to that of the sample. The nested term \eqref{eq:Pnest} with
$a_{\rm nest}=10^{-3}/(\bar n\knl^2)$, close to the local-in-time value $c^{(2)}_{\tau A}/960$ for the same
$c^{(2)}_{\tau A}$, adds $0.07/\bar n$. The shapes of the mixed loop
corrections and of the nested term, however, are close to the shapes of the
stochastic and counterterm templates. For this reason, the fits cannot constrain these amplitudes even in the full
PT Challenge simulation volume: their posteriors stay close to their priors. 
For the nested term this holds
despite its non-analytic dependence on $k$. With all other parameters fixed, a change of $a_{\rm nest}$ by
the same $10^{-3}/(\bar n\knl^2)$ would shift the monopole at $k=0.4~\hMpc$ by about $160$ standard deviations. At $\kmax=0.40~\hMpc$, however, the other
templates of the model absorb this shift up to a residual of about $10^{-6}$ of its size, in units of the data
errors.

\section{Summary \& Discussion}
\label{sec:conclusions}

\noindent We have carried out a first consistent
joint  
derivation of the redshift-space two-loop power spectrum and the one-loop bispectrum and trispectrum. 
To that end we derived the galaxy kernels that produce the standard perturbation theory (SPT) loop corrections, the deterministic higher-derivative counterterms and the stochastic contributions.
We computed these statistics 
from scratch, paying particular attention
to the underlying 
dark matter contributions
and their renormalization. 
A joint derivation is necessary because 
the three statistics depend on the same set of operators, and also 
the two-loop power spectrum and one-loop
trispectrum break many degeneracies
present in the lower-order statistics, \textit{i.e.}\ the previously studied 
one-loop power spectrum and bispectrum.
Consequently, in order to 
keep the minimal consistent set
of operators in the calculation, 
it is crucial to track these degeneracies to higher orders and to determine which of them are broken, which we do in our work. 
In this work we build the operator 
basis so that the new operators that break lower-order degeneracies only show up at the order
when the breaking occurs, so that
one can consistently truncate 
the $P_s+B_s+T_s$ combination
at lower orders.

Some degeneracies are not lifted even at the level of all three statistics (at the order we work in). We identify the 
relevant kernel identities 
and Wilson coefficient degeneracies
and impose a consistent 
``gauge'' choice, which allows us to derive the minimal set of operators 
necessary for a consistent renormalization. Importantly, we 
find that all bias operators and RSD
counterterms should be built from
appropriately renormalized dark matter
density and velocity fields, 
and the Lagrangian operators should be built from the renormalized dark matter
displacement. This includes both the deterministic and stochastic counterterms. In that case all apparently non-local divergences of 
SPT diagrams are automatically renormalized once the dark matter
sector is renormalized. No 
separate non-local counterterms in the bias expansion are needed in our approach.
We derive the full set of renormalization conditions
for galaxies and dark matter,
including deterministic, stochastic,
and mixed stochastic-deterministic
contributions.

We study in detail the mixed stochastic-deterministic
operators, including their non-linear
generalizations. At the lowest order in derivatives, the $\mathcal{O}(\delta\epsilon)$ and $\mathcal{O}(\delta^2\epsilon)$ mixed operators renormalize the 
bispectrum and trispectrum UV divergences from the SPT diagrams.
In power counting, however, these contribute at the same order as the tree-level connected deterministic contributions. We thus argue that 
the one-loop bispectrum and one-loop
trispectrum terms must include the higher-order operators $\mathcal{O}(\delta^3\epsilon)$ and $\mathcal{O}(\delta^4\epsilon)$, which are formally needed for UV renormalization only at the level of the one-loop quadrispectrum and pentaspectrum (five- and six-point functions). 

We show that the mixed stochastic-deterministic contributions can be understood non-perturbatively 
as a deterministic response
of the noise $n$-point functions.
Perturbatively, this means that the 
stochastic noise correlators (averaged over the noise ensemble) should be treated as 
a biased tracer of large-scale structure, with the same bias expansion as the galaxy density, but with new sets of bias
coefficients.
This interpretation allows us to easily generate
the relevant operator expansion. 
It also gives a simple explanation of the 
properties of these 
contributions in the power spectrum,
bispectrum, and trispectrum of galaxies. 
We also show that the mixed stochastic-deterministic terms generated by the stochastic stress of dark matter
behave differently from the mixed bias operators. The responses of the matter to the stress are non-local, and they
produce non-redundant mixed loop corrections to the two-loop galaxy power spectrum, both in real and in redshift
space.

Finally, we derive the 
physically consistent model
for $P_s+B_s+T_s$ statistics 
that can be used to fit the galaxy clustering data. 
This model reflects all necessary physical constraints, which allow us to reduce the number of free fit 
coefficients. 
We assemble this model hierarchically so that it can be 
first applied to the $P_s$ only data, then $P_s+B_s$ data, 
and then the $P_s+B_s+T_s$ data.
These combinations require 51,
66 and 148 free parameters per galaxy sample, respectively, for
stress coefficients that grow as the UV limits of the loop integrals. 
Five of these parameters
(one in the power spectrum, four in the trispectrum) belong to the dark matter 
sector and can be fixed by
matter statistics or N-body 
simulations.
We also project the new
counterterms to the two-loop galaxy power spectrum onto the usual one-loop
galaxy power spectrum templates plus the known two-loop real space power
spectrum counterterm templates,
which may facilitate their
practical
implementation.

As an example, we have implemented the two-loop model of the redshift-space power spectrum using
the Mellin--Barnes
reduction approach~\cite{Cappellazzi:2026nqv}
(see~\cite{Philcox:2026myi} for an alternative implementation)
and tested it against the PT Challenge simulation. The model describes the monopole, quadrupole and hexadecapole of
the galaxy power spectrum up to $\kmax=0.39~\hMpc$ and recovers the amplitude of
the matter fluctuations without bias. This extends the reach of the one-loop
model by a factor of $2.6$. At fixed cosmology, however, the error on
$\sigma_8$ remains comparable to the one-loop error. 
A larger improvement may be expected for models beyond $\Lambda$CDM, such
as primordial oscillatory features~(e.g.~\cite{Beutler:2019ojk,Chen:2026gxp,Ballardini:2026onp})~
or an
ultralight axion component of the dark matter~\cite{Rogers:2023ezo,Verdiani:2026cpc}. The axion
case at two-loop order in projected clustering is discussed in~\cite{Ivanov:2026zos}.
A full cosmological analysis of
simulated and survey data is left for future work.

The natural next step is the numerical implementation of the power spectrum, bispectrum
and trispectrum parts of our calculations in data analysis pipelines. For
the bispectrum and trispectrum this requires an efficient evaluation of the
one-loop integrals of the joint model. 
One option is direct numerical
integration and the application of the 
COBRA technique~\cite{Bakx:2024zgu,Bakx:2025pop}. Another approach is to use dedicated tools 
such as FFTLog~\cite{Simonovic:2017mhp,Cappellazzi:2026nqv} or the BootLoops
toolkit~\cite{Schwartz:BootLoops}.
We leave this implementation to future work.

\acknowledgements
\begingroup
\hypersetup{hidelinks}
\noindent
We thank Divij Sharma  
and Jamie Sullivan for useful discussions. OHEP thanks the \href{https://www.flickr.com/photos/198816819@N07/55718674592}{localls of Negrill for intellectuall guidance.} The work of MI is supported by the Office of High Energy Physics of the U.S. Department of Energy under Contract No.~DE-SC0012567. OHEP is supported in part by the National Science Foundation under grant number PHY-2609396. 
The computational part of this work
was carried out on the SubMIT cluster at MIT. 
Most calculations in this paper were performed with Claude (Anthropic) across two independent implementations 
and verified 
by the authors.
The authors 
wrote
the text with drafting and editing assistance from Claude. The
Supplemental Material was generated by Claude. The authors take full
responsibility for the validity of all calculations in the paper.
\endgroup
\appendix
\renewcommand{\thesubsection}{\thesection.\arabic{subsection}}

\section{Relation to the Mirbabayi-Schmidt-Zaldarriaga Basis}
\label{app:basis}
\setlength{\tabcolsep}{3pt}\renewcommand{\arraystretch}{1.25}

\subsection{Operators}
\noindent Here, we give the explicit relation of the bias and counterterm operators used above to the convective basis introduced in \citep{Mirbabayi:2014zca}, and thus the fifth-order expansions presented in \citep{Bakx:2026rmd,Philcox:2026myi}. This uses the operators
\beq
    \Pi^{[n]}_{ij}(\vx,z)\equiv\frac{1}{(n-1)!}\big(D_\eta-(n-1)\big)\,\Pi^{[n-1]}_{ij}(\vx,z),\qquad \Pim{1}_{ij}(\vx,z) = \frac{\partial_{ij}}{\nabla^2}\delta(\vx,z),
\eeq
defining the convective derivative $D_\eta\equiv\partial_\eta+(v^k/afH)\partial_k$, with $\Tr[\Pim{1}]\equiv \delta$. First, we can relate the 29 leading-gradient operators introduced in Section~\ref{sec:bias5} (and \citep{Ivanov:2026zos}) to products of $\Pim{n}_{ij}$ with $n\geq 1$. The non-trivial relations are expressed in matrix form in Table~\ref{tab: lg-ops}.

\begin{sidewaystable*}\centering\footnotesize
\setlength{\tabcolsep}{0.9pt}
\begin{adjustbox}{max width=\linewidth}\begin{tabular}{l|cccccccccccccccccccccccccccc}
 & \rotatebox{90}{$\Tr[(\Pim{1})^2]$} & \rotatebox{90}{$\delta^2$} & \rotatebox{90}{$\Tr[\Pim{1}\Pim{2}]$} & \rotatebox{90}{$\delta^3$} & \rotatebox{90}{$\delta\,\Tr[(\Pim{1})^2]$} & \rotatebox{90}{$\Tr[(\Pim{1})^3]$} & \rotatebox{90}{$\Tr[\Pim{1}\Pim{1}\Pim{2}]$} & \rotatebox{90}{$\delta\,\Tr[\Pim{1}\Pim{2}]$} & \rotatebox{90}{$\Tr[\Pim{1}\Pim{3}]$} & \rotatebox{90}{$\Tr[\Pim{2}\Pim{2}]$} & \rotatebox{90}{$\Tr[\Pim{1}\Pim{2}\Pim{2}]$} & \rotatebox{90}{$\delta\,\Tr[\Pim{2}\Pim{2}]$} & \rotatebox{90}{$\Tr[\Pim{1}\Pim{1}\Pim{3}]$} & \rotatebox{90}{$\delta\,\Tr[\Pim{1}\Pim{3}]$} & \rotatebox{90}{$\Tr[\Pim{2}\Pim{3}]$} & \rotatebox{90}{$\Tr[\Pim{1}\Pim{4}]$} & \rotatebox{90}{$\delta^4$} & \rotatebox{90}{$\delta\,\Tr[(\Pim{1})^3]$} & \rotatebox{90}{$\delta^2\,\Tr[(\Pim{1})^2]$} & \rotatebox{90}{$(\Tr[(\Pim{1})^2])^2$} & \rotatebox{90}{$\delta^2\,\Tr[\Pim{1}\Pim{2}]$} & \rotatebox{90}{$\Tr[\Pim{1}\Pim{1}]\Tr[\Pim{1}\Pim{2}]$} & \rotatebox{90}{$\delta\,\Tr[\Pim{1}\Pim{1}\Pim{2}]$} & \rotatebox{90}{$\delta^5$} & \rotatebox{90}{$\delta^2\,\Tr[(\Pim{1})^3]$} & \rotatebox{90}{$\delta^3\,\Tr[(\Pim{1})^2]$} & \rotatebox{90}{$\Tr[(\Pim{1})^3]\Tr[(\Pim{1})^2]$} & \rotatebox{90}{$\delta\,(\Tr[(\Pim{1})^2])^2$}\\\hline
$\mathcal G_2$ & $1$ & $-1$ & $-\tfrac{4}{5}$ & $\tfrac{4}{7}$ & $-\tfrac{4}{7}$ & $\tfrac{4}{5}$ & $-\tfrac{216}{175}$ & $\tfrac{64}{105}$ & $\tfrac{16}{35}$ & $\tfrac{4}{25}$ & $\tfrac{16}{25}$ & $-\tfrac{976}{5775}$ & $\tfrac{416}{525}$ & $-\tfrac{64}{165}$ & $-\tfrac{32}{175}$ & $-\tfrac{64}{105}$ & $-\tfrac{3166}{11025}$ & $\tfrac{736}{1575}$ & $-\tfrac{1468}{3675}$ & $\tfrac{278}{1225}$ & $\tfrac{6192}{13475}$ & $-\tfrac{1936}{3675}$ & $-\tfrac{4384}{5775}$ & $\tfrac{138848}{848925}$ & $-\tfrac{14888}{121275}$ & $\tfrac{8552}{56595}$ & $\tfrac{536}{3675}$ & $\tfrac{5704}{56595}$\\
$\delta\,\mathcal G_2$ &  &  &  & $-1$ & $1$ &  &  & $-\tfrac{4}{5}$ &  &  &  & $\tfrac{4}{25}$ &  & $\tfrac{16}{35}$ &  &  & $\tfrac{4}{7}$ & $\tfrac{4}{5}$ & $-\tfrac{4}{7}$ &  & $\tfrac{64}{105}$ &  & $-\tfrac{216}{175}$ & $-\tfrac{3166}{11025}$ & $\tfrac{736}{1575}$ & $-\tfrac{1468}{3675}$ &  & $\tfrac{278}{1225}$\\
$\mathcal G_3$ &  &  &  & $1$ & $-3$ & $2$ & $-\tfrac{12}{5}$ & $\tfrac{12}{5}$ &  &  & $\tfrac{24}{25}$ & $-\tfrac{12}{25}$ & $\tfrac{48}{35}$ & $-\tfrac{48}{35}$ &  &  & $-\tfrac{16}{35}$ & $\tfrac{4}{5}$ & $-\tfrac{24}{35}$ & $\tfrac{12}{35}$ & $\tfrac{128}{175}$ & $-\tfrac{128}{175}$ & $-\tfrac{24}{25}$ & $\tfrac{122}{525}$ & $-\tfrac{1532}{3675}$ & $\tfrac{1168}{3675}$ & $\tfrac{1028}{3675}$ & $\tfrac{82}{1225}$\\
$\mathcal G_2(\varphi_2,\varphi_1)$ &  &  & $-\tfrac{7}{5}$ & $1$ & $-1$ & $\tfrac{7}{5}$ & $-\tfrac{21}{5}$ & $\tfrac{3}{5}$ & $\tfrac{14}{5}$ & $\tfrac{7}{5}$ & $\tfrac{21}{5}$ & $\tfrac{2}{5}$ & $\tfrac{21}{5}$ & $\tfrac{4}{5}$ & $-\tfrac{21}{5}$ & $-\tfrac{42}{5}$ & $-\tfrac{8}{7}$ & $\tfrac{7}{5}$ & $-\tfrac{8}{7}$ & $\tfrac{2}{7}$ & $\tfrac{66}{35}$ & $-\tfrac{106}{105}$ & $-\tfrac{21}{5}$ & $\tfrac{164}{147}$ & $-\tfrac{4}{15}$ & $\tfrac{46}{63}$ & $\tfrac{4}{45}$ & $\tfrac{67}{147}$\\
$\delta^2\mathcal G_2$ &  &  &  &  &  &  &  &  &  &  &  &  &  &  &  &  & $-1$ &  & $1$ &  & $-\tfrac{4}{5}$ &  &  & $\tfrac{4}{7}$ & $\tfrac{4}{5}$ & $-\tfrac{4}{7}$ &  & \\
$\delta\,\mathcal G_3$ &  &  &  &  &  &  &  &  &  &  &  &  &  &  &  &  & $1$ & $2$ & $-3$ &  & $\tfrac{12}{5}$ &  & $-\tfrac{12}{5}$ & $-\tfrac{16}{35}$ & $\tfrac{4}{5}$ & $-\tfrac{24}{35}$ &  & $\tfrac{12}{35}$\\
$\mathcal G_2^2$ &  &  &  &  &  &  &  &  &  &  &  &  &  &  &  &  & $1$ &  & $-2$ & $1$ & $\tfrac{8}{5}$ & $-\tfrac{8}{5}$ &  & $-\tfrac{8}{7}$ & $-\tfrac{8}{5}$ & $\tfrac{16}{7}$ & $\tfrac{8}{5}$ & $-\tfrac{8}{7}$\\
 $\delta_L\,\mathcal G_2(\varphi_2,\varphi_1)$ &  &  &  &  &  &  &  & $-\tfrac{7}{5}$ &  &  &  & $\tfrac{7}{5}$ &  & $\tfrac{14}{5}$ &  &  & $1$ & $\tfrac{7}{5}$ & $-1$ &  & $\tfrac{8}{5}$ & $\tfrac{2}{5}$ & $-\tfrac{21}{5}$ & $-\tfrac{13}{7}$ & $\tfrac{2}{5}$ & $-\tfrac{5}{7}$ & $-\tfrac{2}{5}$ & $\tfrac{4}{7}$ \\
$\mathcal G_3(\varphi_2,\varphi_1,\varphi_1)$ &  &  &  &  &  &  & $-\tfrac{14}{5}$ & $\tfrac{14}{5}$ &  &  & $\tfrac{28}{5}$ & $-\tfrac{14}{5}$ & $\tfrac{28}{5}$ & $-\tfrac{28}{5}$ &  &  & $-\tfrac{8}{15}$ & $\tfrac{14}{15}$ & $-\tfrac{4}{5}$ & $\tfrac{2}{5}$ & $\tfrac{12}{5}$ & $-\tfrac{12}{5}$ & $-\tfrac{28}{5}$ & $\tfrac{104}{105}$ & $\tfrac{4}{15}$ & $\tfrac{20}{21}$ & $-\tfrac{4}{15}$ & $\tfrac{6}{7}$\\
$\mathcal G_2(\varphi_2,\varphi_2)$ &  &  &  &  &  &  & $-\tfrac{98}{25}$ &  &  & $\tfrac{49}{25}$ & $\tfrac{196}{25}$ & $\tfrac{49}{25}$ & $\tfrac{196}{25}$ &  & $-\tfrac{196}{25}$ &  & $-\tfrac{101}{150}$ & $\tfrac{196}{75}$ & $\tfrac{1}{25}$ & $-\tfrac{1}{50}$ & $-\tfrac{2}{25}$ & $\tfrac{2}{25}$ & $-\tfrac{294}{25}$ & $\tfrac{1313}{1050}$ & $\tfrac{56}{75}$ & $\tfrac{79}{105}$ & $-\tfrac{56}{75}$ & $-\tfrac{3}{70}$\\
$\mathcal G_2(\Psi^{(3)},\Psi^{(1)})$ &  &  &  &  &  &  & $-\tfrac{13}{70}$ & $\tfrac{1}{6}$ & $\tfrac{1}{7}$ &  & $\tfrac{13}{35}$ & $-\tfrac{1}{6}$ & $\tfrac{13}{35}$ & $-\tfrac{4}{21}$ & $-\tfrac{1}{7}$ & $-\tfrac{6}{7}$ & $-\tfrac{71}{1260}$ & $\tfrac{1}{630}$ & $-\tfrac{19}{210}$ & $\tfrac{3}{140}$ & $\tfrac{8}{35}$ & $-\tfrac{2}{15}$ & $-\tfrac{4}{21}$ & $\tfrac{923}{8820}$ & $\tfrac{1}{2205}$ & $\tfrac{13}{126}$ & $-\tfrac{1}{2205}$ & $\tfrac{43}{588}$\\
$\delta^3\mathcal G_2$ &  &  &  &  &  &  &  &  &  &  &  &  &  &  &  &  &  &  &  &  &  &  &  & $-1$ &  & $1$ &  & \\
$\delta^2\mathcal G_3$ &  &  &  &  &  &  &  &  &  &  &  &  &  &  &  &  &  &  &  &  &  &  &  & $1$ & $2$ & $-3$ &  & \\
$\delta\,\mathcal G_2^2$ &  &  &  &  &  &  &  &  &  &  &  &  &  &  &  &  &  &  &  &  &  &  &  & $1$ &  & $-2$ &  & $1$\\
$\mathcal G_2\mathcal G_3$ &  &  &  &  &  &  &  &  &  &  &  &  &  &  &  &  &  &  &  &  &  &  &  & $-1$ & $-2$ & $4$ & $2$ & $-3$\\
$\delta_L^2\mathcal G_2(\varphi_2,\varphi_1)$ &  &  &  &  &  &  &  &  &  &  &  &  &  &  &  &  &  &  &  &  & $-\tfrac{7}{5}$ &  &  & $1$ & $\tfrac{7}{5}$ & $-1$ &  & \\
$\mathcal G_2(\Phi_v)\mathcal G_2(\varphi_2,\varphi_1)$ &  &  &  &  &  &  &  &  &  &  &  &  &  &  &  &  &  &  &  &  & $\tfrac{7}{5}$ & $-\tfrac{7}{5}$ &  & $-1$ & $-\tfrac{7}{5}$ & $2$ & $\tfrac{7}{5}$ & $-1$\\
$\delta_L\mathcal G_3(\varphi_2,\varphi_1,\varphi_1)$ &  &  &  &  &  &  &  &  &  &  &  &  &  &  &  &  &  &  &  &  & $\tfrac{14}{5}$ &  & $-\tfrac{14}{5}$ & $-\tfrac{8}{15}$ & $\tfrac{14}{15}$ & $-\tfrac{4}{5}$ &  & $\tfrac{2}{5}$\\
$\delta_L\mathcal G_2(\varphi_2,\varphi_2)$ &  &  &  &  &  &  &  &  &  &  &  & $\tfrac{49}{25}$ &  &  &  &  &  &  &  &  &  &  & $-\tfrac{98}{25}$ & $-\tfrac{101}{150}$ & $\tfrac{196}{75}$ & $\tfrac{1}{25}$ &  & $-\tfrac{1}{50}$\\
$\delta_L\mathcal G_2(\Psi^{(3)},\Psi^{(1)})$ &  &  &  &  &  &  &  &  &  &  &  &  &  & $\tfrac{1}{7}$ &  &  &  &  &  &  & $\tfrac{1}{6}$ &  & $-\tfrac{13}{70}$ & $-\tfrac{71}{1260}$ & $\tfrac{1}{630}$ & $-\tfrac{19}{210}$ &  & $\tfrac{3}{140}$\\
$\mathcal G_2(\Psi^{(3)},\Psi^{(2)})$ &  &  &  &  &  &  &  &  &  &  & $\tfrac{13}{50}$ &  & $\tfrac{1}{5}$ &  & $-\tfrac{1}{5}$ &  &  &  &  &  & $-\tfrac{1}{150}$ & $\tfrac{1}{150}$ & $-\tfrac{8}{25}$ & $\tfrac{223}{6300}$ & $\tfrac{37}{1260}$ & $\tfrac{209}{6300}$ & $-\tfrac{227}{6300}$ & $-\tfrac{1}{525}$\\
$\mathcal G_3(\varphi_2,\varphi_2,\varphi_1)$ &  &  &  &  &  &  &  &  &  &  & $\tfrac{98}{25}$ & $-\tfrac{49}{25}$ &  &  &  &  &  &  &  &  & $\tfrac{28}{25}$ & $-\tfrac{28}{25}$ & $-\tfrac{98}{25}$ & $\tfrac{59}{150}$ & $\tfrac{119}{75}$ & $-\tfrac{22}{25}$ & $-\tfrac{7}{25}$ & $\tfrac{57}{50}$\\
$\mathcal G_3(\Psi^{(3)},\Psi^{(1)},\Psi^{(1)})$ &  &  &  &  &  &  &  &  &  &  &  &  & $\tfrac{2}{7}$ & $-\tfrac{2}{7}$ &  &  &  &  &  &  & $\tfrac{2}{105}$ & $-\tfrac{2}{105}$ &  & $\tfrac{17}{882}$ & $-\tfrac{167}{2205}$ & $\tfrac{50}{441}$ & $-\tfrac{43}{2205}$ & $-\tfrac{11}{294}$\\
$\mathcal G_2(\Psi^{(4)},\Psi^{(1)})$ &  &  &  &  &  &  &  &  &  &  & $\tfrac{3}{5}$ & $-\tfrac{153}{275}$ & $\tfrac{16}{7}$ & $-\tfrac{24}{11}$ &  & $-4$ &  &  &  &  & $\tfrac{299}{385}$ & $-\tfrac{17}{35}$ & $\tfrac{272}{1925}$ & $\tfrac{16579}{40425}$ & $\tfrac{1579}{80850}$ & $\tfrac{63817}{80850}$ & $-\tfrac{31}{1470}$ & $\tfrac{5993}{26950}$\\
\end{tabular}\end{adjustbox}
\caption{Relation between the Lagrangian basis used in Section~\ref{sec:bias5} (and \citep{Ivanov:2026zos}) to the $\Pim{n}_{ij}$ basis of \citep{Mirbabayi:2014zca} up to fifth-order in fields. We omit the monomial operators $\delta^n$ common to both bases.}\label{tab: lg-ops}
\end{sidewaystable*}

\begin{table}\centering\tiny
\setlength{\tabcolsep}{1.6pt}
\begin{adjustbox}{max width=\linewidth}\begin{tabular}{l|ccccccccccccccccccc}
 & \rotatebox{90}{$\nabla^2\delta$} & \rotatebox{90}{$\nabla^2\Tr[(\Pim{1})^2]$} & \rotatebox{90}{$\nabla^2\delta^2$} & \rotatebox{90}{$\partial_{kl}[\delta\,\Pim{1}_{kl}]$} & \rotatebox{90}{$\delta\,\nabla^2\delta$} & \rotatebox{90}{$\nabla^2\Tr[\Pim{1}\Pim{2}]$} & \rotatebox{90}{$\partial_{kl}[\Pim{1}\Pim{2}]_{kl}$} & \rotatebox{90}{$\nabla^2\delta^3$} & \rotatebox{90}{$\partial_{kl}[\delta^2\Pim{1}_{kl}]$} & \rotatebox{90}{$\nabla^2[\delta\,\Tr[(\Pim{1})^2]]$} & \rotatebox{90}{$\partial_{kl}[\Tr[(\Pim{1})^2]\Pim{1}_{kl}]$} & \rotatebox{90}{$\nabla^2\Tr[(\Pim{1})^3]$} & \rotatebox{90}{$\partial_{kl}[\delta\,(\Pim{1}\Pim{1})_{kl}]$} & \rotatebox{90}{$\delta^2\,\nabla^2\delta$} & \rotatebox{90}{$\delta\,\Tr[\Pim{1}\nabla^2\Pim{1}]$} & \rotatebox{90}{$\partial_k\delta\,\Tr[\Pim{1}\partial^k\Pim{1}]$} & \rotatebox{90}{$\Tr[\Pim{2}\nabla^2\Pim{1}]$} & \rotatebox{90}{$\hat\Pi^{[3]}$} & \rotatebox{90}{$\Pi_{B1} -\Pi_{B2}$}\\\hline
$\delta_{\rm ct}[\delta,1]$ & $\tfrac{2}{9}$ & $-\tfrac{4}{63}$ & $-\tfrac{26}{693}$ & $-\tfrac{4}{33}$ &  & $\tfrac{3034}{135135}$ & $\tfrac{899}{6435}$ & $\tfrac{385337}{5675670}$ & $\tfrac{841}{30030}$ & $\tfrac{1811}{145530}$ & $\tfrac{1327}{90090}$ & $\tfrac{302}{57915}$ & $-\tfrac{439}{6435}$ &  &  &  &  & $\tfrac{2}{99}$ & $-\tfrac{2}{117}$\\
$(\nabla_i\delta)^2$ &  &  & $\tfrac{1}{2}$ &  & $-1$ &  &  &  &  &  &  &  &  &  &  &  &  &  & \\
$\nabla^2\mathcal G_2(\Phi_v)$ &  & $1$ & $-1$ &  &  & $-\tfrac{4}{5}$ &  & $\tfrac{4}{7}$ &  & $-\tfrac{4}{7}$ &  & $\tfrac{4}{5}$ &  &  &  &  &  &  & \\
$\mathcal G_2(\nabla_i\Phi_v,\nabla_i\Phi_v)$ &  & $\tfrac{1}{2}$ & $\tfrac{1}{2}$ & $-1$ &  & $-\tfrac{4}{5}$ & $\tfrac{4}{5}$ & $-\tfrac{2}{15}$ & $\tfrac{2}{5}$ & $\tfrac{2}{5}$ & $-\tfrac{2}{5}$ & $\tfrac{8}{15}$ & $-\tfrac{4}{5}$ &  &  &  &  &  & \\
$\delta(\nabla_i\delta)^2$ &  &  &  &  &  &  &  & $\tfrac{1}{6}$ &  &  &  &  &  & $-\tfrac{1}{2}$ &  &  &  &  & \\
$(\nabla^2\delta)\,\mathcal G_2$ &  &  &  &  &  & $-\tfrac{14}{3}$ & $\tfrac{28}{3}$ & $\tfrac{7}{9}$ & $-\tfrac{10}{3}$ & $\tfrac{7}{3}$ & $-\tfrac{4}{3}$ & $\tfrac{14}{9}$ & $-\tfrac{14}{3}$ &  & $\tfrac{14}{3}$ &  & $-\tfrac{14}{3}$ &  & \\
$\delta\,\nabla^2\mathcal G_2$ &  &  &  &  &  & $\tfrac{14}{3}$ & $-\tfrac{28}{3}$ & $-\tfrac{10}{9}$ & $\tfrac{10}{3}$ & $-\tfrac{4}{3}$ & $\tfrac{4}{3}$ & $-\tfrac{14}{9}$ & $\tfrac{14}{3}$ & $-2$ & $-\tfrac{14}{3}$ & $-4$ & $\tfrac{14}{3}$ &  & \\
$\delta\,\mathcal G_2(\nabla_i\Phi_v,\nabla_i\Phi_v)$ &  &  &  &  &  & $\tfrac{7}{3}$ & $-\tfrac{14}{3}$ & $-\tfrac{5}{9}$ & $\tfrac{5}{3}$ & $-\tfrac{2}{3}$ & $\tfrac{2}{3}$ & $-\tfrac{7}{9}$ & $\tfrac{7}{3}$ &  & $-\tfrac{10}{3}$ & $-2$ & $\tfrac{7}{3}$ &  & \\
$(\nabla_i\delta)(\nabla_i\mathcal G_2)$ &  &  &  &  &  &  &  & $-\tfrac{1}{3}$ &  &  &  &  &  & $1$ &  & $2$ &  &  & \\
$\nabla^2\mathcal G_3(\Phi_v)$ &  &  &  &  &  &  &  & $1$ &  & $-3$ &  & $2$ &  &  &  &  &  &  & \\
$\mathcal G_3(\nabla_i\Phi_v,\nabla_i\Phi_v,\Phi_v)$ &  &  &  &  &  &  &  & $-\tfrac{1}{3}$ & $1$ &  &  & $\tfrac{1}{3}$ & $-1$ &  &  &  &  &  & \\
$\nabla^2\mathcal G_2(\varphi_2,\varphi_1)$ &  &  &  &  &  & $-\tfrac{7}{5}$ &  & $1$ &  & $-1$ &  & $\tfrac{7}{5}$ &  &  &  &  &  &  & \\
$\mathcal G_2(\nabla_i\varphi_2,\nabla_i\varphi_1)$ &  &  &  &  &  & $-\tfrac{7}{5}$ & $\tfrac{7}{5}$ & $-\tfrac{7}{30}$ & $\tfrac{7}{10}$ & $\tfrac{7}{10}$ & $-\tfrac{7}{10}$ & $\tfrac{14}{15}$ & $-\tfrac{7}{5}$ &  &  &  &  &  & \\
$\mathcal G_2(\nabla^2\varphi_2,\varphi_1)$ &  &  &  &  &  &  &  & $1$ & $-1$ & $-1$ & $1$ &  &  &  &  &  &  &  & \\
$t_{ij}\nabla_i\delta\nabla_j\delta$ &  &  &  &  &  &  &  & $-\tfrac{1}{3}$ & $\tfrac{1}{2}$ &  &  &  &  & $\tfrac{1}{2}$ & $-1$ &  &  &  & \\
$\Theta^{(b_1)}_{\delta,1}\big|_\delta$ &  &  &  &  &  & $\tfrac{2722}{135135}$ & $\tfrac{5}{117}$ & $\tfrac{175909}{1135134}$ & $-\tfrac{41}{2002}$ & $-\tfrac{283}{2646}$ & $\tfrac{1139}{18018}$ & $\tfrac{16154}{405405}$ & $\tfrac{37}{1287}$ &  &  &  &  & $\tfrac{2}{99}$ & $-\tfrac{2}{117}$\\
$\Theta_{3,13}$ &  &  &  &  &  & $\tfrac{34951}{54108}$ & $-\tfrac{34951}{27054}$ & $-\tfrac{161117}{1136268}$ & $\tfrac{515173}{757512}$ & $-\tfrac{499315}{4166316}$ & $\tfrac{499315}{4166316}$ & $-\tfrac{34951}{162324}$ & $\tfrac{4993}{13527}$ & $-\tfrac{4993}{36072}$ & $-\tfrac{34951}{54108}$ & $-\tfrac{4993}{18036}$ & $\tfrac{34951}{54108}$ &  & $\tfrac{1}{99}$\\
\end{tabular}\end{adjustbox}
\caption{Relation of the rank-zero two-derivative operators presented in \eqref{eq:O0basis} to the $\Pim{n}_{ij}$ operators of \citep{Mirbabayi:2014zca} and the non-local operators introduced in \citep{Bakx:2026rmd}. The operators $\nabla^2\delta$, $\nabla^2\delta^2$ and $\delta^2\nabla^2\delta$ are present in both bases and are thus omitted.}\label{tab: nlg-ops-rank0}
\end{table}

To express the rank-zero two-derivative counterterms of \eqref{eq:O0basis} in terms of the convective basis, we require both derivatives of $\Pim{n}_{ij}$ and the non-local operators introduced in \citep{Bakx:2026rmd}:
\beq
    \hat\Pi^{[n]}&=&\frac{1}{(n-1)!}\,\nabla^2\Big[(D_\eta-(n{-}1))\,\frac{\partial_{kl}}{\nabla^2}\Pi^{[n-1]}_{kl}\Big]
-\partial^{kl}\Pi^{[n]}_{kl},\\\nonumber
    \Pi_{B1}&=&\nabla^2\left[\delta\frac{\partial^{kl}}{\nabla^2}\Pi^{[2]}_{kl}\right], \qquad \Pi_{B2}=\partial^{ij}\left[\Pim{1}_{ij}\frac{\partial^{kl}}{\nabla^2}\Pi^{[2]}_{kl}\right].
\eeq
The corresponding operator maps are given in Table~\ref{tab: nlg-ops-rank0}, where we additionally note that
\beq
    \delta_{\rm ct}[\delta,1]=\frac29\nabla^2\delta -\,\frac29\nabla^2\delta^2 -\frac{86}{693}\,\nabla^2\mathcal G_2(\Phi_v) +\frac{4}{33}\,\mathcal G_2(\nabla_i\Phi_v,\nabla_i\Phi_v) +\,\Theta^{(b_1)}_{\delta,1}\big|_\delta.
\eeq
Within the basis of Section~\ref{sec:power}, the non-local contributions are contained within the operators $\Theta^{(b_1)}_{\delta,1}$ and $\Theta_{3,13}$ (and thus $\delta_{\rm ct}[\delta,1]$). As discussed in \citep{Philcox:2026myi}, dark matter renormalization ensures that the $\Pi_{Bn}$ operators enter only in the combination $\Pi_{B1}-\Pi_{B2}$.
Appendix~\ref{app:timedep} compares the two bases for a general time dependence of the stress.

The relations between the rank-one and rank-two operators of Tabs.\,\ref{tab:Ou2}\,\&\,\ref{tab:Ou} to those used in \citep{Philcox:2026myi} are given in Tabs.\,\ref{tab: nlg-ops-rank1}\,\&\,\ref{tab: nlg-ops-rank2}, with the additional definitions
\beq\label{eq: O2-trivial}
    &&t_{ij}=\,\Pim{1}_{ij},\quad
    t_{ik}t_{kj}=\,\Pim{1}_{ia}\Pim{1}_{aj},\quad
    \delta\,t_{ij}=\,\delta\,\Pim{1}_{ij},\quad
    \delta_{ij}\,t{:}t=\,\Tr[(\Pim{1})^2]\,\dK_{ij},\quad
    \delta_{ij}\delta\,t{:}t=\,\delta\,\Tr[(\Pim{1})^2]\,\dK_{ij},\\\nonumber
    &&\delta^2t_{ij}=\,\delta^2\,\Pim{1}_{ij},\quad
    \delta\,t_{ik}t_{kj}=\,\delta\,\Pim{1}_{ia}\Pim{1}_{aj},\quad
    (t{:}t)\,t_{ij}=\,\Tr[(\Pim{1})^2]\,\Pim{1}_{ij}\,.
\eeq
A number of non-local velocity operators arise; these are described in detail in \citep{Philcox:2026myi}. Notably, the above model includes the $\frac{\partial^{ia}}{\nabla^2}\big[\Pim{1}_{ab}\partial_c(\delta_{\rm K}^{bd}-\frac{\partial^{bd}}{\nabla^2})\Pim{2}_{cd}\big]$ and $\frac{\partial^i}{\nabla^2}(\Pi_{B1}-\Pi_{B2})$ only in the fixed ratio $13:7$ due to the fixed time-dependence assumed for the stress tensor. Finally, we note the operators contributing to the four-derivative sector:
\beq
    \partial_i\partial_j\delta=\,\nabla^2\Pim{1}_{ij}\,,\,\quad
    \partial_{k}t_{ij}=\,\partial_k\Pim{1}_{ij}\,,\,\quad\delta_{ij}t_{kl}=\,\Pim{1}_{kl}\dK_{ij}
\eeq
(omitting symmetrization), as well as the common operators $\nabla^4\delta$, $\partial^i\nabla^2\delta$, $\delta^{ij}\nabla^2\delta$, $\delta_{ij}\partial_{k}\delta$, $\delta_{ij}\delta_{kl}$ and $\delta_{ij}\delta_{kl}\delta$.

\begin{table}\centering\tiny
\setlength{\tabcolsep}{1.6pt}
\begin{adjustbox}{max width=\linewidth}\begin{tabular}{l|ccccccccccccccccccccc}
 & \rotatebox{90}{$\partial_i\Tr[(\Pim{1})^2]$} & \rotatebox{90}{$\partial_i\delta^2$} & \rotatebox{90}{$\partial_a\Pim{2}_{ia}$} & \rotatebox{90}{$\partial_i\Tr[\Pim{1}\Pim{2}]$} & \rotatebox{90}{$\partial_a\Pim{3}_{ia}$} & \rotatebox{90}{$\partial_i\delta^3$} & \rotatebox{90}{$\partial_i(\Tr[(\Pim{1})^2]\delta)$} & \rotatebox{90}{$\partial_i\Tr[(\Pim{1})^3]$} & \rotatebox{90}{$\partial_i\Tr[(\Pim{1})^2]\delta$} & \rotatebox{90}{$\partial_a\Tr[(\Pim{1})^2]\Pim{1}_{ia}$} & \rotatebox{90}{$\delta\,\partial_b\Pim{2}_{ib}$} & \rotatebox{90}{$\Pim{2}_{ab}\partial_b\Pim{1}_{ia}$} & \rotatebox{90}{$\Pim{1}_{ia}\partial_b\Pim{2}_{ab}$} & \rotatebox{90}{$\frac{\partial^{iab}}{\nabla^2}\Pim{2}_{ab}$} & \rotatebox{90}{$\frac{\partial^{ia}}{\nabla^2}\big[\Pim{1}_{ab}\partial_c(\delta_{\rm K}^{bd}-\frac{\partial^{bd}}{\nabla^2})\Pim{2}_{cd}\big]$} & \rotatebox{90}{$\frac{\partial^{iab}}{\nabla^2}\Pim{3}_{ab}$} & \rotatebox{90}{$\frac{\partial^{iab}}{\nabla^2}[\delta\,\Pim{2}_{ab}]$} & \rotatebox{90}{$\frac{\partial^{iab}}{\nabla^2}[\Pim{1}_{ac}\Pim{2}_{cb}]$} & \rotatebox{90}{$\frac{\partial^{iab}}{\nabla^2}[\Pi^{[1]}_{ab}\Tr[(\Pim{1})^2]]$} & \rotatebox{90}{$\frac{\partial^i}{\nabla^2}(\Pi_{B1}-\Pi_{B2})$} & \rotatebox{90}{$\delta\frac{\partial^{iab}}{\nabla^2}\Pim{2}_{ab}$}\\\hline
$\partial_i(t{:}t)$ & $1$ &  &  &  &  &  &  &  &  &  &  &  &  &  &  &  &  &  &  &  & \\
$t_{ik}\partial_k\delta$ & $\tfrac{3}{14}$ & $-\tfrac{5}{7}$ & $1$ & $\tfrac{92}{63}$ & $\tfrac{4}{3}$ & $-\tfrac{610}{1323}$ & $-\tfrac{310}{441}$ & $-\tfrac{8}{27}$ &  &  &  & $-\tfrac{4}{3}$ & $-\tfrac{4}{3}$ &  &  &  &  &  &  &  & \\
$Z^{{\rm ctr},9}$ & $\tfrac{5}{7}$ & $-\tfrac{5}{7}$ &  & $\tfrac{92}{63}$ &  & $-\tfrac{610}{1323}$ & $-\tfrac{310}{441}$ & $-\tfrac{8}{27}$ &  &  &  &  &  & $1$ &  & $\tfrac{4}{3}$ &  & $-\tfrac{4}{3}$ &  &  & \\
$\partial_i(\delta\,t{:}t)$ &  &  &  &  &  &  & $1$ &  &  &  &  &  &  &  &  &  &  &  &  &  & \\
$\delta\,t_{ik}\partial_k\delta$ &  &  &  &  &  & $-\tfrac{10}{21}$ &  &  & $\tfrac{3}{14}$ &  & $1$ &  &  &  &  &  &  &  &  &  & \\
$t_{ik}t_{kl}\partial_l\delta$ &  &  &  &  &  & $\tfrac{100}{147}$ &  &  & $-\tfrac{15}{49}$ & $\tfrac{3}{14}$ & $-\tfrac{10}{7}$ &  & $1$ &  &  &  &  &  &  &  & \\
$(\partial_i\delta)\,t{:}t$ &  &  &  &  &  &  & $1$ &  & $-1$ &  &  &  &  &  &  &  &  &  &  &  & \\
$\partial_i{\rm tr}(t^3)$ &  &  &  &  &  &  &  & $1$ &  &  &  &  &  &  &  &  &  &  &  &  & \\
$t_{ik}\partial_k(\delta-\theta)$ &  &  &  &  &  & $-\tfrac{40}{147}$ &  &  & $\tfrac{6}{49}$ & $-\tfrac{2}{7}$ & $\tfrac{4}{7}$ &  &  &  &  &  &  &  &  &  & \\
$s_{ik}\partial_k\delta$ &  &  &  & $\tfrac{52}{45}$ & $\tfrac{4}{3}$ & $-\tfrac{16}{27}$ & $-\tfrac{4}{9}$ & $-\tfrac{34}{135}$ &  &  &  & $-\tfrac{14}{15}$ & $-\tfrac{4}{3}$ &  &  &  &  &  &  &  & \\
$\nabla^2\Psi^{(3)}_i$ &  &  &  & $\tfrac{5}{9}$ & $\tfrac{1}{3}$ & $-\tfrac{190}{1323}$ & $-\tfrac{10}{63}$ & $-\tfrac{41}{270}$ & $-\tfrac{3}{98}$ & $\tfrac{1}{14}$ & $-\tfrac{1}{7}$ & $-\tfrac{13}{30}$ & $-\tfrac{1}{3}$ &  &  &  &  &  &  &  & \\
$\partial_i\psi^{(3)}$ &  &  &  & $-\tfrac{1}{6}$ &  & $\tfrac{4}{63}$ & $\tfrac{1}{21}$ & $\tfrac{1}{18}$ &  &  &  &  &  &  &  &  &  &  &  &  & \\
$\Theta^{(v)}_{\delta,1}$ &  &  &  & $-\tfrac{15109}{45045}$ &  & $-\tfrac{129848}{189189}$ & $-\tfrac{2642}{63063}$ & $\tfrac{1306}{19305}$ & $-\tfrac{8}{77}$ &  &  &  &  &  & $-\tfrac{1}{99}$ & $-\tfrac{2}{33}$ & $\tfrac{1}{429}$ & $\tfrac{31}{1287}$ & $-\tfrac{5}{429}$ & $-\tfrac{7}{1287}$ & \\
$\Theta^{(v)}_{\delta,2}$ &  &  &  & $\tfrac{856}{2079}$ &  & $\tfrac{31700}{51597}$ & $\tfrac{24994}{189189}$ & $-\tfrac{340}{11583}$ & $\tfrac{8}{77}$ &  &  &  &  &  &  & $\tfrac{200}{1287}$ & $-\tfrac{20}{429}$ & $-\tfrac{140}{1287}$ & $\tfrac{2}{143}$ &  & \\
$\Theta^{(v)}_{\delta^2,1}$ &  &  &  & $\tfrac{56}{297}$ &  & $\tfrac{6340}{7371}$ & $\tfrac{5150}{27027}$ & $-\tfrac{476}{11583}$ &  &  &  &  &  &  &  & $\tfrac{280}{1287}$ & $-\tfrac{28}{429}$ & $-\tfrac{196}{1287}$ & $\tfrac{2}{143}$ &  & \\
$\Theta^{(v)}_{\delta r^2,1}$ &  &  &  & $-\tfrac{7}{117}$ &  & $-\tfrac{10610}{189189}$ & $\tfrac{40}{1287}$ & $\tfrac{41}{3861}$ & $-\tfrac{80}{539}$ & $-\tfrac{6}{77}$ & $\tfrac{12}{77}$ &  & $-\tfrac{4}{11}$ &  &  & $-\tfrac{40}{429}$ & $\tfrac{7}{143}$ & $\tfrac{10}{429}$ &  &  & \\
$\Theta^{(v)}_{r,1}$ &  &  &  & $-\tfrac{103217}{135135}$ & $-\tfrac{332}{297}$ & $-\tfrac{10984}{567567}$ & $\tfrac{57293}{189189}$ & $\tfrac{10118}{57915}$ &  & $-\tfrac{4}{99}$ & $-\tfrac{4}{11}$ & $\tfrac{200}{297}$ & $\tfrac{200}{297}$ &  & $-\tfrac{2}{99}$ & $-\tfrac{73}{3861}$ & $-\tfrac{32}{1287}$ & $-\tfrac{194}{3861}$ & $\tfrac{1}{429}$ & $-\tfrac{14}{1287}$ & \\
$\Theta^{(b_1)}_{\delta,1}\big|_u$ &  &  &  &  &  & $\tfrac{100}{231}$ &  &  & $\tfrac{46}{231}$ &  &  &  &  &  &  &  &  &  &  &  & $\tfrac{4}{99}$\\
\end{tabular}\end{adjustbox}
\caption{Relation between the rank-one operators of this work and those of the \citep{Mirbabayi:2014zca} basis. We omit the operators present in both bases: $\partial_i\delta$, $\partial_i\delta^2$, $\partial_i\delta^3$.}\label{tab: nlg-ops-rank1}
\end{table}

\begin{table}\centering\scriptsize
\begin{adjustbox}{max width=\linewidth}\begin{tabular}{l|cccccccccccc}
 & \rotatebox{90}{$\Pim{2}_{ij}$} & \rotatebox{90}{$\Pim{1}_{ia}\Pim{1}_{aj}$} & \rotatebox{90}{$\Pim{1}_{ia}\Pim{2}_{aj}$} & \rotatebox{90}{$\delta\,\Pim{2}_{ij}$} & \rotatebox{90}{$\Tr[\Pim{1}\Pim{2}]\,\dK_{ij}$} & \rotatebox{90}{$\Pim{3}_{ij}$} & \rotatebox{90}{$\delta\,\Pim{1}_{ia}\Pim{1}_{aj}$} & \rotatebox{90}{$\delta^3\,\dK_{ij}$} & \rotatebox{90}{$\delta\,\Tr[(\Pim{1})^2]\,\dK_{ij}$} & \rotatebox{90}{$\Tr[(\Pim{1})^3]\,\dK_{ij}$} & \rotatebox{90}{$\Tr[(\Pim{1})^2]\,\Pim{1}_{ij}$} & \rotatebox{90}{$\delta^2\,\Pim{1}_{ij}$}\\\hline
$s_{ij}$ & $\tfrac{2}{5}$ & $-\tfrac{2}{5}$ & $\tfrac{16}{35}$ &  &  & $-\tfrac{8}{35}$ & $-\tfrac{8}{35}$ & $-\tfrac{4}{105}$ & $\tfrac{4}{35}$ & $-\tfrac{8}{105}$ & $-\tfrac{4}{35}$ & $\tfrac{4}{35}$\\
$t_{ik}t_{kl}t_{lj}$ &  &  &  &  &  &  & $1$ & $\tfrac{1}{6}$ & $-\tfrac{1}{2}$ & $\tfrac{1}{3}$ & $\tfrac{1}{2}$ & $-\tfrac{1}{2}$\\
$\delta\,s_{ij}$ &  &  &  & $\tfrac{2}{5}$ &  &  & $-\tfrac{2}{5}$ &  &  &  &  & \\
$t_{ik}s_{kj}+s_{ik}t_{kj}$ &  &  & $\tfrac{4}{5}$ &  &  &  & $-\tfrac{4}{5}$ & $-\tfrac{2}{15}$ & $\tfrac{2}{5}$ & $-\tfrac{4}{15}$ & $-\tfrac{2}{5}$ & $\tfrac{2}{5}$\\
$\delta_{ij}\,t{:}s$ &  &  &  &  & $\tfrac{2}{5}$ &  &  &  &  & $-\tfrac{2}{5}$ &  & \\
$T^{\Psi^{(3)}}_{ij}=-\partial_i\Psi^{(3)}_j$ &  &  & $-\tfrac{13}{70}$ &  &  & $\tfrac{1}{7}$ & $\tfrac{3}{70}$ & $\tfrac{1}{140}$ & $-\tfrac{3}{140}$ & $\tfrac{1}{70}$ & $\tfrac{3}{140}$ & $-\tfrac{3}{140}$\\
\end{tabular}\end{adjustbox}
\caption{Relation between the rank-two operators of this work and those of the basis in \citep{Mirbabayi:2014zca}. We omit the common operators $\delta_{ij}\delta$, $\delta_{ij}\delta^2$ and $\delta_{ij}\delta^3$, as well as the trivial definitions shown in \eqref{eq: O2-trivial}.}\label{tab: nlg-ops-rank2}
\end{table}

\subsection{Free Coefficients}
\label{app:freecoef}
\noindent The two-loop power spectrum derived in this work depends on 51 free parameters, as outlined in \eqref{eq:Pparams}. These can be expressed in terms of the Wilson coefficients used in \citep{Philcox:2026myi} (except for the three non-local stochastic terms of the mixed sector, $\bar c_{\tau\epsilon}$, $c^{(2)}_{\tau A}$ and $a_{\rm nest}$, which were previously omitted), which comprise 17 biases, 25 counterterm combinations and 7 stochasticity parameters $a_{i,j}$. Adopting the gauge of \eqref{eq:gauge} and dropping the trivial shapes defined by \eqref{eq:trivialshapes}, the deterministic parameters are related by the maps shown in Table~\ref{ref:param-map} as well as
\beq\label{eq: bias-relation}
    && c_{1,0}=b_1\,,\quad c_{2,0}=\gamma_2\,,\quad c_{1,1}=-\alpha_1\,,\quad c_{4,1}=\alpha_7\,,\quad c_{5,1}=\alpha_6\,,\quad \tilde c_{1,1}=\frac{2}{99}b_1\,\theta_{\rm DM}\\\nonumber
    && c^{(1)}_{4,1}=\frac{1}{f}\,\alpha_8\,,\quad \tilde c^{(1)}_{1,1}=\frac{4}{99}\,\theta_{\rm DM}\,,\quad {\tilde c^{(1)}_{2,1}=-\frac{1}{99}\,\theta_{\rm DM}\,,}\quad c_{1,2}=\tilde g_0\,,\quad \hat c^{(1)}_{1,2}=-\frac{1}{f}\,\tilde g_2\,,\quad \hat c^{(2)}_{1,2}=\frac{2}{f^{2}}\,\tilde g_4\,,\quad \hat c^{(3)}_{1,2}=-\frac{6}{f^{3}}\,\tilde g_6,
\eeq
with the stochastic parameters satisfying
\beq\label{eq: stoch-relation}
    (a_{1,0},a_{1,1},a_{2,1},a_{1,2},a_{2,2},a_{3,2},a_{4,2}) = (\tilde N_0, \bar a_0, \bar a_2, \bar a_{40}, \bar a_{42}, \bar a_{44}, \bar a_{46})
\eeq
in the notation of Section~\ref{sec:stochP}. Notably, apart from these terms, \eqref{eq:Pparams} contains one fewer parameter than the basis of \citep{Philcox:2026myi}. As discussed in Section~\ref{sec:minbasis},
this is a result of our baseline assumption on the time dependence of the dark matter stress coefficients. Their $D^2$ growth fixes all three non-local coefficients in terms of $\theta_{\rm DM}$. In the notation of~\cite{Philcox:2026myi} this gives $\tilde c_{1,1}=\frac{1}{2}b_1\tilde c^{(1)}_{1,1}$ and $\tilde c^{(1)}_{2,1}=-\frac{1}{4}\tilde c^{(1)}_{1,1}$ (where only the ratio of $\tilde c_{1,1}$ to $\tilde c^{(1)}_{2,1}$ was fixed in \citep{Philcox:2026myi}). These also follow from the dark matter counterterms of~\cite{Philcox:2026myi} for time-independent stress coefficients. For a general time dependence the ratio $\tilde c^{(1)}_{2,1}/\tilde c^{(1)}_{1,1}$ is no longer fixed, while
the combination of the two relations, $\tilde c_{1,1}=-2b_1\tilde c^{(1)}_{2,1}$, holds for any time dependence, as we discuss below. 

\begin{table*}[!htb]\centering\scriptsize\setlength{\tabcolsep}{2pt}
\begin{adjustbox}{max width=\linewidth}\begin{tabular}{l|cccccccccccccccc}
 & $b_2$ & $\gamma_2$ & $\gamma_{21}$ & $b_3$ & $\gamma_2^\times$ & $\gamma_3$ & $\gamma_{21}^\times$ & $\gamma_{211}$ & $\gamma_{22}$ & $\gamma_{31}$ & $\gamma_{23}$ & $\gamma_{221}$ & $\gamma_{311}$ & $\gamma_{41}$ & $\gamma_{22}^\times$ & $\gamma_{31}^\times$\\\hline
$c_{3,0}$ & $\tfrac{1}{2}$ & $-1$ &  &  &  &  &  &  &  &  &  &  &  &  &  & \\
$c_{4,0}$ &  & $-\tfrac{4}{5}$ & $-\tfrac{7}{5}$ &  &  &  &  &  &  &  &  &  &  &  &  & \\
$c_{5,0}$ &  & $\tfrac{4}{7}$ & $1$ & $\tfrac{1}{6}$ & $-1$ & $1$ &  &  &  &  &  &  &  &  &  & \\
$c_{6,0}$ &  & $-\tfrac{4}{7}$ & $-1$ &  & $1$ & $-3$ &  &  &  &  &  &  &  &  &  & \\
$c_{7,0}$ &  & $\tfrac{4}{5}$ & $\tfrac{7}{5}$ &  &  & $2$ &  &  &  &  &  &  &  &  &  & \\
$c_{8,0}$ &  & $-\tfrac{216}{175}$ & $-\tfrac{21}{5}$ &  &  & $-\tfrac{12}{5}$ &  & $-\tfrac{14}{5}$ & $-\tfrac{98}{25}$ & $-\tfrac{13}{70}$ &  &  &  &  &  & \\
$c_{9,0}$ &  & $\tfrac{64}{105}$ & $\tfrac{3}{5}$ &  & $-\tfrac{4}{5}$ & $\tfrac{12}{5}$ & $-\tfrac{7}{5}$ & $\tfrac{14}{5}$ &  & $\tfrac{1}{6}$ &  &  &  &  &  & \\
$c_{10,0}$ &  & $\tfrac{16}{35}$ & $\tfrac{14}{5}$ &  &  &  &  &  &  & $\tfrac{1}{7}$ &  &  &  &  &  & \\
$c_{11,0}$ &  & $\tfrac{4}{25}$ & $\tfrac{7}{5}$ &  &  &  &  &  & $\tfrac{49}{25}$ &  &  &  &  &  &  & \\
$c_{12,0}$ &  & $\tfrac{16}{25}$ & $\tfrac{21}{5}$ &  &  & $\tfrac{24}{25}$ &  & $\tfrac{28}{5}$ & $\tfrac{196}{25}$ & $\tfrac{13}{35}$ & $\tfrac{13}{50}$ & $\tfrac{98}{25}$ &  & $\tfrac{3}{5}$ &  & \\
$c_{13,0}$ &  & $-\tfrac{976}{5775}$ & $\tfrac{2}{5}$ &  & $\tfrac{4}{25}$ & $-\tfrac{12}{25}$ & $\tfrac{7}{5}$ & $-\tfrac{14}{5}$ & $\tfrac{49}{25}$ & $-\tfrac{1}{6}$ &  & $-\tfrac{49}{25}$ &  & $-\tfrac{153}{275}$ & $\tfrac{49}{25}$ & \\
$c_{14,0}$ &  & $\tfrac{416}{525}$ & $\tfrac{21}{5}$ &  &  & $\tfrac{48}{35}$ &  & $\tfrac{28}{5}$ & $\tfrac{196}{25}$ & $\tfrac{13}{35}$ & $\tfrac{1}{5}$ &  & $\tfrac{2}{7}$ & $\tfrac{16}{7}$ &  & \\
$c_{15,0}$ &  & $-\tfrac{64}{165}$ & $\tfrac{4}{5}$ &  & $\tfrac{16}{35}$ & $-\tfrac{48}{35}$ & $\tfrac{14}{5}$ & $-\tfrac{28}{5}$ &  & $-\tfrac{4}{21}$ &  &  & $-\tfrac{2}{7}$ & $-\tfrac{24}{11}$ &  & $\tfrac{1}{7}$\\
$c_{16,0}$ &  & $-\tfrac{32}{175}$ & $-\tfrac{21}{5}$ &  &  &  &  &  & $-\tfrac{196}{25}$ & $-\tfrac{1}{7}$ & $-\tfrac{1}{5}$ &  &  &  &  & \\
$c_{17,0}$ &  & $-\tfrac{64}{105}$ & $-\tfrac{42}{5}$ &  &  &  &  &  &  & $-\tfrac{6}{7}$ &  &  &  & $-4$ &  & \\
\end{tabular}\end{adjustbox}
\par\medskip
\begin{adjustbox}{max width=\linewidth}\begin{tabular}{l|ccccccccccccccccccc}
 & $\alpha_2$ & $\alpha_3$ & $\alpha_4$ & $\alpha_5$ & $\alpha_6$ & $\alpha_7$ & $\alpha_8$ & $\alpha_{10}$ & $\alpha_{11}$ & $\alpha_{12}$ & $\alpha_{13}$ & $\alpha_{14}$ & $A_0$ & $A_1$ & $A_2$ & $B_0$ & $B_1$ & $B_2$ & $\theta_{\rm DM}$\\\hline
$c_{2,1}$ &  &  &  & $-1$ &  & $-\tfrac{1}{2}$ &  &  &  &  &  &  &  &  &  &  &  &  & \\
$c_{3,1}$ &  &  & $-1$ & $1$ & $-\tfrac{1}{2}$ & $-\tfrac{1}{2}$ &  &  &  &  &  &  &  &  &  &  &  &  & \\
$c_{6,1}$ &  &  &  & $\tfrac{4}{5}$ &  & $\tfrac{4}{5}$ &  &  &  &  &  &  & $-\tfrac{6}{5}$ &  &  & $-\tfrac{7}{5}$ &  &  & $\tfrac{2722b_1}{135135}$\\
$c_{7,1}$ &  &  &  &  &  & $-\tfrac{4}{5}$ &  &  &  &  &  &  &  &  &  & $\tfrac{7}{5}$ &  &  & $\tfrac{11b_1}{585}$\\
$\hat c^{(1)}_{1,1}$ & $\tfrac{1}{f}$ &  &  &  &  &  &  &  &  &  &  &  &  &  & $-\tfrac{18}{23f^{2}}$ &  &  & $-\tfrac{112}{69f^{2}}$ & \\
$\hat c^{(1)}_{2,1}$ &  &  &  &  &  &  & $\tfrac{3}{14f}$ &  &  &  & $\tfrac{1}{f}$ &  &  &  &  &  &  &  & $\tfrac{20}{693}$\\
$\hat c^{(1)}_{3,1}$ &  &  &  &  &  &  & $-\tfrac{5}{7f}$ &  & $\tfrac{1}{f}$ &  &  &  &  &  &  &  &  &  & $-\tfrac{20}{693}$\\
$\hat c^{(1)}_{5,1}$ &  &  &  &  &  &  & $\tfrac{24}{91f}$ &  &  &  &  &  &  & $\tfrac{6}{5f}$ & $-\tfrac{18}{115f}$ &  & $\tfrac{28}{195f}$ & $-\tfrac{3724}{13455f}$ & $-\tfrac{541306}{1756755}$\\
$\hat c^{(1)}_{6,1}$ &  &  &  &  &  &  & $\tfrac{4}{13f}$ &  &  &  &  &  &  &  &  &  & $-\tfrac{14}{13f}$ & $-\tfrac{14}{39f}$ & $-\tfrac{178}{5577}$\\
$\hat c^{(2)}_{1,1}$ &  &  &  &  &  &  &  &  &  &  &  & $\tfrac{2}{f^{3}}$ &  &  & $\tfrac{180}{23f^{3}}$ &  &  & $\tfrac{105}{23f^{3}}$ & \\
$\hat c^{(2)}_{2,1}$ &  &  &  &  &  &  &  &  &  &  &  &  &  &  & $-\tfrac{36}{23f^{3}}$ &  &  & $-\tfrac{224}{69f^{3}}$ & \\
$\hat c^{(2)}_{3,1}$ &  & $-\tfrac{2}{f^{2}}$ &  &  &  &  &  &  &  &  &  & $-\tfrac{2}{f^{2}}$ &  &  & $-\tfrac{180}{23f^{2}}$ &  &  & $-\tfrac{105}{23f^{2}}$ & \\
$\hat c^{(2)}_{4,1}$ &  &  &  &  &  &  &  &  &  &  &  &  &  &  & $\tfrac{72}{23f^{2}}$ &  &  & $\tfrac{42}{23f^{2}}$ & \\
$\hat c^{(2)}_{5,1}$ &  &  &  &  &  &  &  & $-\tfrac{2}{f^{2}}$ &  &  &  &  &  &  & $\tfrac{36}{23f^{2}}$ &  &  & $\tfrac{224}{69f^{2}}$ & \\
$\hat c^{(2)}_{6,1}$ &  &  &  &  &  &  &  &  &  & $-\tfrac{2}{f^{2}}$ &  &  &  &  & $-\tfrac{72}{23f^{2}}$ &  &  & $-\tfrac{42}{23f^{2}}$ & \\
\end{tabular}\end{adjustbox}
\caption{Relation between the power spectrum parameters entering the model of this work to those of \citep{Philcox:2026myi}. Additional relations are shown in \eqref{eq: bias-relation}\,\&\,\eqref{eq: stoch-relation}.}\label{ref:param-map}
\end{table*}

\subsection{General Time Dependence of the Stress}
\label{app:timedep}
\noindent 
In the main text we assume that the stress coefficients grow as $D^2$, including their finite parts.
The divergent parts must grow in this way, since $D^2$ is the time dependence of the UV limits that they
renormalize. The finite counterterms, however, can have components that have a different scaling with $D$.
These components are scheme-independent.
The rule \eqref{eq:Psitotct} does not apply to them because their bias coefficients should have independent weights that stem from the time integration of their time dependence with the evolution kernel. In the presence 
of such components 
we need to use the time non-local bias expansion of~\cite{Senatore:2014eva,Desjacques:2016bnm}, or equivalently
the convective basis of~\cite{Mirbabayi:2014zca}, in which a tracer responds to the history of the full fields with
kernels that are not known in advance. We consider 
here this general time dependence case.

Each dark matter stress coefficient carries a dependence on the structure formation history,
$c_{O,\alpha}(\eta)$ with $\eta=\ln D$, which is imprinted on the observed galaxy statistics through the appropriate
fluid Green's functions. Let $\sigma(\eta)$ be the amplitude of the two-leg source of the non-local velocity, \textit{i.e.}\ the total amplitude of the operator $t_{il}\d_l\delta$ in the source of the Euler equation. The coefficients of
the non-local displacement and velocity at the time of observation $\eta_0$ are
\begin{equation}\label{eq:Ipsi}
I_\psi=\int_{-\infty}^{\eta_0}\!d\eta\,G_\psi(\eta_0-\eta)\,\sigma(\eta)\,,\qquad
I_u=\frac{dI_\psi}{d\eta_0}\,,\qquad
G_\psi(x)=\tfrac25\big(e^{x}-e^{-3x/2}\big)-2\big(1-e^{-x/2}\big)\,,
\end{equation}
normalized such that $I_\psi=\theta_{\rm DM}$ for $c_{O,\alpha}\propto D^2$. The matter statistics fix these
coefficients, and the coefficient of the non-local velocity is $\alpha_9=fI_u/99$ for any time dependence.
For $c_{O,\alpha}\propto D^2$ one has $I_u=4I_\psi=4\theta_{\rm DM}$, which gives
$\alpha_9=\tfrac4{99}f\theta_{\rm DM}$. For a general history $I_\psi$ and $I_u$ are independent moments of
$\sigma(\eta)$, so that $\alpha_9$ is no longer fixed by $\theta_{\rm DM}$.

We now split each counterterm into the part generated by stress coefficients that grow as $D^2$, including
the finite part with this growth, and the remainder, e.g.\ $\vPsi^{\rm fin}_{\rm ct}$ for the displacement. A change of scheme only shifts the first part, so that the split does not depend on the scheme. 
The bias expansion weights the remainder with its evolution kernels, so in the time non-local expansion the coefficient of an operator
built from it is the moment of the kernel at the growth factor of the remainder. The bias basis therefore contains every
operator built from the remainder with an independent coefficient, such as $\delta^{\rm fin}_{\rm ct}$ and
$\Gal^L_2(\vPsi^{\rm fin}_{\rm ct},\vPsi^{(1)})$. The velocity and the momentum $(1+b_1\delta+\ldots)\bm u_{\rm ct}$
keep their coefficients by the equivalence principle. 
This is also true for the advection of the tracer by the counterterm
displacement, $\vPsi_{\rm ct}\cdot\bm\nabla(b_1\delta)$, which produces the non-local component of the density part of the $b_1$
template $\Theta^{(b_1)}_{\delta,1}$ of~\eqref{eq:DMkernels}. The advection does not depend on the time integrals
contained in the stress, so that the amplitude of this part is $b_1I_\psi$ for any time dependence, as required by
mass conservation. The amplitude of $\Theta_{3,13}$ is then a free parameter of each tracer, in the Lagrangian and in the Eulerian basis alike. In the convective basis
the convective derivatives of the nested counterterms generate the source amplitude $\sigma(\eta_0)$ and its time
derivatives, such as $\dot\sigma(\eta_0)$. The matter statistics do not constrain these quantities, so that
$\vartheta_{3,13}$ is free as well.

For a specific case of a power law $c_{O,\alpha}\propto D^m$ we find $I_\psi=\theta_{\rm DM}(m)$
and $I_u=(m+2)\,\theta_{\rm DM}(m)$, with
\begin{equation*}
\theta_{\rm DM}(m)=\frac{1188}{(m+1)(m+2)(2m+5)(2m+7)}\left[\frac2m\,c_{\delta,1}+\frac{m+2}{m}\,c_{r,1}
-c_{r,2}-c_{r\delta,1}-c_{r^2,1}\right]\,,
\end{equation*}
so that $\alpha_9=\tfrac{m+2}{99}f\theta_{\rm DM}(m)$.
Since  $I_\psi$ and $\alpha_9$ scale
differently with $m$, a time dependence that is not known in advance adds one parameter of the matter to the two-loop
power spectrum.  The dark matter counterterms of~\cite{Philcox:2026myi} for a general time dependence reproduce
this $m$ dependence. 

For $c_{O,\alpha}\propto D^2$ our fit-ready models have 51, 66 and 148 free parameters for $P_s$, for $P_s$
with $B_s$, and for $P_s+B_s+T_s$. A general time dependence adds the
following parameters.

For the two-loop power spectrum, modulo the shifts \eqref{eq:ABshift}, the stress contribution
\eqref{eq:SigmaDM} becomes
\begin{equation}\label{eq:Pgen}
\big[(1-4b_1)I_\psi+b_1I_u\big]\,\Sigma_v+b_1I_\psi\,\Sigma_{b_1}
+\frac{fI_u}{99}\,S\big[Z^{{\rm ctr},9}\big]\,.
\end{equation}
The terms in $b_1I_\psi$ come from the density part of the $b_1$ template, the advection of the tracer by the
counterterm displacement. The term $b_1I_u$ comes from its velocity part, which is tied to $\alpha_9$ by the
equivalence principle. For $c_{O,\alpha}\propto D^2$ one has $I_u=4I_\psi=4\theta_{\rm DM}$, and \eqref{eq:Pgen}
reduces to $\theta_{\rm DM}\Sigma_{\rm DM}+\alpha_9S[Z^{{\rm ctr},9}]$. For a general time dependence the power
spectrum depends on the two parameters of the matter $I_\psi$ and $I_u$, which adds one parameter. In the notation of
Appendix~\ref{app:freecoef} the three non-local coefficients are $\tilde c^{(1)}_{2,1}=-I_\psi/99$,
$\tilde c^{(1)}_{1,1}=I_u/99$ and $\tilde c_{1,1}=\tfrac{2}{99}b_1I_\psi=-2b_1\tilde c^{(1)}_{2,1}$. The last relation
also follows from the dark matter counterterms of~\cite{Philcox:2026myi} for any time dependence, since a tracer
inherits the non-local density coefficient of the matter with the weight $b_1$.
For a
power law the counterterms of~\cite{Philcox:2026myi} give $\tilde c^{(1)}_{2,1}/\tilde c^{(1)}_{1,1}=-I_\psi/I_u
=-1/(m+2)$.
The one-loop bispectrum adds no parameter, since its only stress amplitude, $\alpha_9=fI_u/99$, already enters
the power spectrum.

At the level of the one-loop 
trispectrum,
the deterministic stress sector generates eight independent amplitudes in general instead of five. Seven of them
are properties of the matter: they are $I_\psi$ and $I_u$, the four amplitudes $\vartheta^{(v)}_{r,1}$,
$\vartheta^{(v)}_{\delta,2}$, $\vartheta^{(v)}_{\delta^2,1}$ and $\vartheta^{(v)}_{\delta r^2,1}$ of
\eqref{eq:stressfit}, and the amplitude $\vartheta^{(v)}_{3,13}$ of a new velocity template.
We denote it $\Theta^{(v)}_{3,13}$, since its divergence is the non-local part $\Pi_{B1}-\Pi_{B2}$ of $\Theta_{3,13}$.
In the notation of \eqref{eq:templates} it reads
\begin{equation}\label{eq:Thetav313}
\Theta^{(v)}_{3,13}=f\,K_z\,\hz\!\cdot\!\bm u^{(3)}_{3,13}\,,\qquad
u^i_{3,13}=\frac{\d_i}{\nabla^2}\big(\Pi_{B1}-\Pi_{B2}\big)\,,
\end{equation}
with $\Pi_{B1}$ and $\Pi_{B2}$ defined in Appendix~\ref{app:basis}. Since $\Pi_{B1}-\Pi_{B2}$ starts at cubic order,
$\Theta^{(v)}_{3,13}$ is a pure three-leg kernel. For $c_{O,\alpha}\propto D^2$ its amplitude vanishes,
$\vartheta^{(v)}_{3,13}=0$. For a power law with $m\neq2$ it is non-zero~\cite{Philcox:2026myi}. 
The eighth amplitude is
$\vartheta_{3,13}$ of each tracer. The shapes of 
$\Theta_{3,13}$ and
$\Theta^{(v)}_{3,13}$ in $P_s$ lie in the span of the free shapes. The trispectrum therefore adds $\vartheta_{3,13}$ and
$\vartheta^{(v)}_{3,13}$, while the two stochastic parameters discussed below are measured by the mixed  power spectrum.

The same argument applies to the stochastic stress of Section~\ref{sec:stress}. If its noise coefficients grow as $D^2$,
the rule \eqref{eq:Psitot} coincides with the time non-local expansion, and the seven stress-only amplitudes
\eqref{eq:taucbar} depend on the three constants $c_{\tau\epsilon}$, $c^{(2)}_{\tau A}$ and
$c^{(2)}_{\tau S}$. For a general time dependence the operators built from the remainder of $\delta_\epsilon$ and
$\vPsi_\epsilon$ get their own coefficients, 
while the coefficients of the momentum $(1+b_1\delta)\bm u_\epsilon$ and the advection by
$\vPsi_\epsilon$, including the term $b_1\vPsi_\epsilon\cdot\bm\nabla\delta$ contained in $b_1\delta_\epsilon$, do not change. With the Green's functions \eqref{eq:greensunified} for a general history no new kernel
shape appears in $T_s$, 
and the tree-level stochastic power spectrum and bispectrum are unchanged. The response of the tracer to the
noise density adds no new direction, and two of the four relations \eqref{eq:S3ties} are lost. The amplitude
$\bar c^{(3)}_{9}$ becomes a free parameter of each tracer, and the two relations of $\bar c^{(3)}_{12}$ and
$\bar c^{(3)}_{6}$ are replaced by
\begin{equation}\label{eq:S3tiegen}
\bar c^{(3)}_{6}-b_1\bar c^{(3)}_{10}=\tfrac{10}{27}\big(\bar c^{(3)}_{12}-b_1\bar c^{(3)}_{11}\big)\,,
\end{equation}
which holds for any history. The relation of $\bar c^{(3)}_{46}$ survives in the form
\begin{equation}\label{eq:S3tiegen46}
\bar c^{(3)}_{46}=\tfrac2{21}\bar c^{(3)}_{11}-\tfrac6{35}\bar c^{(3)}_{10}
+\tfrac{2}{63\,b_1}\big(\bar c^{(3)}_{12}-b_1\bar c^{(3)}_{11}\big)\,,
\end{equation}
which reduces to \eqref{eq:S3ties} for $\bar c^{(3)}_{12}=b_1\bar c^{(3)}_{11}$ (Section~8.11 of the
Supplemental Material). As in Section~\ref{sec:trilocked}, the constant $n^\epsilon_0$ enters the trispectrum
only through the total coefficients of the kernels of the stress constants, for every power law of the history (Section~8.11 of the Supplemental
Material). On its own, the trispectrum would thus gain two parameters.

The mixed sector of the power spectrum, Section~\ref{sec:mixedP}, measures these two parameters, the amplitude $\bar c^{(3)}_9$ and the combination
$\bar c^{(3)}_{12}-b_1\bar c^{(3)}_{11}$. For a general formation history the loops still reduce to $\mathcal{X}_1$
and $\mathcal{X}_2$, and \eqref{eq:Pmix} holds with
\begin{equation}\label{eq:PmixABgen}
\mathcal{M}_1(\mu)=\big(b_1+f\mu^2\big)\big(s_0+s_2f\mu^2\big)\,,\qquad
\mathcal{M}_2(\mu)=s_3+s_1f\mu^2+s_2\Big(\tfrac18f^2\mu^2+\tfrac1{72}f^2\mu^4-\tfrac19b_1f\mu^2\Big)\,.
\end{equation}
For noise coefficients that grow as $D^2$ the four amplitudes depend only on $\bar c_{\tau\epsilon}$ and $c^{(2)}_{\tau A}$,
\begin{equation}\label{eq:PmixD2}
\begin{aligned}
s_0&=\tfrac15c^{(2)}_{\tau A}-\tfrac2{27}\bar c_{\tau\epsilon}\,,\qquad
s_1=\tfrac2{45}c^{(2)}_{\tau A}-\tfrac{50}{2673}\bar c_{\tau\epsilon}\,,\qquad
s_2=\tfrac25c^{(2)}_{\tau A}-\tfrac29\bar c_{\tau\epsilon}\,,\\
s_3&=\tfrac15c^{(2)}_{\tau A}\big(\gamma_2-\tfrac76\gamma_{21}\big)
-\bar c_{\tau\epsilon}\Big[\tfrac1{54}\big(6\gamma_2+\gamma_{31}\big)-\tfrac4{2673}\,b_1\Big]\,,
\end{aligned}
\end{equation}
which reproduces \eqref{eq:PmixAB}. A general history is a superposition of power laws $D^m$, and power laws with
different $m$ contribute to $s_0$, $s_1$ and $s_2$ in independent proportions. The response of the tracer to the noise
density and the tidal channels acquire free coefficients and enter only $s_3$. All four amplitudes are
therefore free (Section~8.12 of the Supplemental Material). A joint count of the three
statistics shows that the two new amplitudes carry the two parameters that the trispectrum would gain (Section~8.12
of the Supplemental Material). The power spectrum therefore gains two stochastic parameters, while the bispectrum and
the trispectrum do not gain new stochastic parameters.

The nested term \eqref{eq:Pnest} keeps its form for every power law $D^m$, with a single free amplitude, which remains one independent parameter of each count (Section~8.12 of the Supplemental Material). 
As for $D^2$, this amplitude does not involve the constants of $T_s$, so that a joint fit still does not measure $n^\epsilon_0$.
In total, for a general time dependence the free parameter counts become 54, 69 and 153. Without
the mixed sector, the two-loop power spectrum has $49$ parameters, which agrees with the most recent version of~\cite{Philcox:2026myi}.

\section{Stress Tensor: Responses \& Kernels}
\label{app:s}

\noindent In this appendix we present the kernels of the stress tensor, derive the responses
of the matter to each stress operator, 
and describe the three-leg templates of the stress sector. 
We proceed in
three steps. First, we list the kernels of the stress operators and the
density and momentum responses they source. Second, we give the one- and
two-leg velocity responses and derive from them the non-local velocity
counterterm. Third, we define the three-leg templates of the stress sector.

The stress tensor enters the fluid equations of the matter. In the EdS
approximation, with the time $\eta=\ln D$, the equations for the density
and the momentum $\pi^i=(1+\delta)u^i$ read
\begin{equation}\label{eq:fluidapp}
\d_\eta\delta+\d_i\pi^i=0\,,\qquad
\d_\eta\pi^i+\tfrac12\pi^i+\tfrac32\,\d_i\nabla^{-2}\delta=-\d_jS^{ij}\,,
\end{equation}
with the source
\begin{equation}\label{eq:sourceapp}
S^{ij}=\frac{\pi^i\pi^j}{1+\delta}
+\tfrac32\Big(\d_i\phi\,\d_j\phi-\tfrac12\delta_{ij}\,\d_k\phi\,\d_k\phi\Big)
+\tau^{ij}\,,\qquad \nabla^2\phi=\delta\,.
\end{equation}
The first two terms are the non-linearities of the perfect fluid, and
$\tau^{ij}$ is the stress tensor \eqref{eq:tau}, into which the factor
$1/(\bar\rho\mathcal{H}^2)$ is absorbed.

The stress tensor has $17$ stress operators through cubic
order~\cite{Anastasiou:2025jsy}. A kernel $C^{ij}_{O,\alpha}(\vq_1,\ldots,\vq_n)$ has the Euclidean indices $i,j$
of the stress tensor and the momenta $\vq_1,\ldots,\vq_n$ of the $n$ linear
fields as arguments. We write each kernel for a fixed ordering of the
momenta, so that a single term is in general symmetric neither under the
exchange of the momenta nor in $i$ and $j$. The physical kernel is the
average over the $n!$ orderings of the momenta, which also makes it
symmetric in $i$ and $j$. The same rule applies to every expression
below. We use the notation
$P^{ij}_{\vq}\equiv q^iq^j/q^2$ and $\vK_{12}=\vq_1+\vq_2$, $\vK_{23}=\vq_2+\vq_3$, and we drop the factors of $i$ of the gradients, $\d_i\to q_i$. The
normalization given below restores them.
The kernels then read
\begin{equation}\label{eq:Cn}
\begin{aligned}
n=1:&\quad C^{ij}_{r,1}=P^{ij}_{\vq}\,,\qquad C^{ij}_{\delta,1}=\delta^{ij}\,;\\
n=2\ (\vq_1,\vq_2):&\quad C^{ij}_{r,1}=\frac{\vq_1\!\cdot\!\vq_2}{q_1^2q_2^2}\,q_1^iq_1^j\,,\quad C^{ij}_{r,2}=F_2(\vq_1,\vq_2)\,P^{ij}_{\vK}-C^{ij}_{r,1}\,,\quad C^{ij}_{\delta,1}=\frac{\vq_1\!\cdot\!\vq_2}{q_2^2}\,\delta^{ij}\,,\\
&\quad C^{ij}_{\delta,2}=\Big[F_2(\vq_1,\vq_2)-\frac{\vq_1\!\cdot\!\vq_2}{q_2^2}\Big]\delta^{ij}\,,\quad C^{ij}_{r\delta,1}=P^{ij}_{\vq_1}\,,\quad C^{ij}_{r^2,1}=\frac{\vq_1\!\cdot\!\vq_2}{q_1^2q_2^2}\,q_1^iq_2^j\,,\quad C^{ij}_{\delta^2,1}=\delta^{ij}\,;\\
n=3\ (\vq_1,\vq_2,\vq_3):&\quad t_1=\frac{\vq_1\!\cdot\!\vK_{23}}{K_{23}^2}G_2(\vq_2,\vq_3)\,,\quad t_2=\frac{(\vq_1\!\cdot\!\vq_2)(\vq_1\!\cdot\!\vq_3)}{q_2^2q_3^2}\,,\quad t_3=\frac{(\vq_1\!\cdot\!\vq_2)(\vq_2\!\cdot\!\vq_3)}{q_2^2q_3^2}\,,\\
&\quad t_4=\frac{\vK_{12}\!\cdot\!\vq_3}{q_3^2}F_2(\vq_1,\vq_2)\,,\quad C^{ij}_{r,1}=\tfrac12(t_1+t_2+t_3)\,P^{ij}_{\vq_1}\,,\quad C^{ij}_{r,2}=t_4\,P^{ij}_{\vK_{12}}-(t_2+t_3)\,P^{ij}_{\vq_1}\,,\\
&\quad C^{ij}_{r,3}=F_3\,P^{ij}_{\vK}-t_4\,P^{ij}_{\vK_{12}}+\big[-\tfrac12t_1+\tfrac12(t_2+t_3)\big]P^{ij}_{\vq_1}\,,\\
&\quad C^{ij}_{\delta,1}=\tfrac12(t_1+t_2+t_3)\,\delta^{ij}\,,\quad C^{ij}_{\delta,2}=(t_4-t_2-t_3)\,\delta^{ij}\,,\quad C^{ij}_{\delta,3}=\big[F_3-t_4-\tfrac12t_1+\tfrac12(t_2+t_3)\big]\delta^{ij}\,,\\
&\quad C^{ij}_{r^2,1}=\omega\,\big(q_1^iq_2^j+q_2^iq_1^j\big)\,,\quad\omega=\frac{(\vq_1\!\cdot\!\vq_2)(\vq_2\!\cdot\!\vq_3)}{q_1^2q_2^2q_3^2}\,,\quad C^{ij}_{r\delta,1}=\frac{\vq_2\!\cdot\!\vq_3}{q_3^2}\big(P^{ij}_{\vq_2}+P^{ij}_{\vq_1}\big)\,,\\
&\quad C^{ij}_{r^2,2}=\frac{F_2(\vq_1,\vq_2)\,(\vK_{12}\!\cdot\!\vq_3)}{K_{12}^2q_3^2}\big(K^i_{12}q_3^j+q_3^iK^j_{12}\big)-C^{ij}_{r^2,1}\,,\\
&\quad C^{ij}_{r\delta,2}=F_2(\vq_1,\vq_2)\,P^{ij}_{\vK_{12}}+\Big[F_2(\vq_2,\vq_3)-\frac{\vq_1\!\cdot\!\vq_2}{q_2^2}-\frac{\vq_2\!\cdot\!\vq_3}{q_3^2}\Big]P^{ij}_{\vq_1}\,,\\
&\quad C^{ij}_{\delta^2,1}=\frac{2\,\vq_2\!\cdot\!\vq_3}{q_3^2}\,\delta^{ij}\,,\quad C^{ij}_{\delta^2,2}=2\Big[F_2(\vq_1,\vq_2)-\frac{\vq_2\!\cdot\!\vq_3}{q_3^2}\Big]\delta^{ij}\,,\quad C^{ij}_{r^3,1}=\omega\,q_1^iq_3^j\,,\\
&\quad C^{ij}_{\delta r^2,1}=\frac{\vq_2\!\cdot\!\vq_3}{q_2^2q_3^2}\,q_2^iq_3^j\,,\quad C^{ij}_{\delta^2r,1}=P^{ij}_{\vq_3}\,,\quad C^{ij}_{\delta^3,1}=\delta^{ij}\,,\quad C^{ij}_{(r^2)r,1}=\frac{(\vq_1\!\cdot\!\vq_2)^2}{q_1^2q_2^2}\,P^{ij}_{\vq_3}\,.
\end{aligned}
\end{equation}

We now turn to the responses. Each stress operator sources the density
and the momentum through \eqref{eq:fluidapp}. At linear order in the
counterterm fields, the source \eqref{eq:sourceapp} consists of
$\tau^{ij}$ and of the products of lower-order counterterm fields with
the SPT fields~\cite{DAmico:2022ukl,Anastasiou:2025jsy}. At order $n$ the
counterterm grows as $D^{n+2}$, and the Green's functions
\eqref{eq:greensunified} at $m=n+2$ give \eqref{eq:ctresponse}. The
growth factor enters only through these weights, so that the kernels
below do not depend on $D$. To simplify the notation, we suppress the coefficient $c_{O,\alpha}$ of
each kernel in the expressions below. Each expression is therefore the
response to a single stress operator with unit coefficient, and the full
response is the sum over the stress operators weighted by $c_{O,\alpha}$. We denote by $A^i_n\equiv K^iF_n/K^2$, with $F_1=1$, the kernel of
$\d^i\nabla^{-2}\delta$ at order $n$. In the same way, the SPT momentum
$\pi^i=(1+\delta)u^i$ enters through its kernels
\begin{equation*}
\Pi^i_1(\vq)=\frac{q^i}{q^2}\,,\qquad
\Pi^i_2(\vq_2,\vq_3)=\frac{K^i_{23}}{K_{23}^2}\,G_2(\vq_2,\vq_3)+\frac{q_3^i}{q_3^2}\,,
\end{equation*}
defined by
\begin{equation*}
\pi^{i,(2)}(\vk)=\int_{\vq_2\vq_3}(2\pi)^3\delta_D(\vk-\vK_{23})\,
\Pi^i_2(\vq_2,\vq_3)\,\dL(\vq_2)\,\dL(\vq_3)
\end{equation*}
and its analogue at first order. The first term of $\Pi^i_2$ is the
second-order velocity, and the second is the product
$\delta^{(1)}u^{(1)}$, with the density on $\vq_2$ and the velocity on
$\vq_3$. We also define
$w^l(\vq_2)=q_{2k}\,C^{lk}_{(1)}(\vq_2)$, the first-order tensor of the stress
operator contracted with $\vq_2$. A tilde marks a response in these
conventions, that is, without the factors of $i$ and before the
normalization given below, which relates it to the physical response,
for instance $\delta_{\rm ct}=-2\tilde\delta_{\rm ct}$. The responses then read
\begin{equation}\label{eq:responses}
\begin{aligned}
\tilde\delta^{(1)}_{\rm ct}(\vq)&=\tfrac19\,q_iq_j\,C^{ij}_{(1)}\,,\qquad
\tilde\pi^{i,(1)}_{\rm ct}(\vq)=\tfrac13\,q_kq_l\,C^{kl}_{(1)}\,\frac{q^i}{q^2}\,,\\
\tilde\delta^{(2)}_{\rm ct}(\vq_1,\vq_2)&=\tfrac2{33}\,K_iK_j\Big[C^{ij}_{(2)}+\frac{q_1^iw^j(\vq_2)}{q_1^2}-\tfrac16\,\frac{q_{1l}w^l(\vq_2)}{q_1^2}\,\delta^{ij}\Big]\,,\\
\tilde\pi^{i,(2)}_{\rm ct}(\vq_1,\vq_2)&=\tfrac29\Big[C^{ij}_{(2)}K_j+\tfrac1{11}\,\frac{K^i}{K^2}\Big(K_kK_l\,C^{kl}_{(2)}+\frac{(K_kq_1^k)(K_lw^l)}{q_1^2}\Big)\\
&\qquad\quad-\tfrac2{11}\,\frac{q_{1l}w^l}{q_1^2}\,K^i+\tfrac12\Big(\frac{K_lw^l}{q_1^2}\,q_1^i+\frac{K_lq_1^l}{q_1^2}\,w^i\Big)\Big]\,,\\
\tilde\delta^{(3)}_{\rm ct}(\vq_1,\vq_2,\vq_3)&=\tfrac1{26}\,K_iK_j\,S^{ij}_{(3)}\,,\\
\tilde\pi^{i,(3)}_{\rm ct}(\vq_1,\vq_2,\vq_3)&=\tfrac2{11}\,S^{ij}_{(3)}K_j+\tfrac3{286}\,\frac{K^i}{K^2}\,K_kK_l\,S^{kl}_{(3)}\,,\\
S^{ij}_{(3)}&=3\,\big(B_1+B_2\big)^{(ij)}-\tfrac32\,\big(B_1+B_2\big)^{kk}\,\delta^{ij}+2\,\big(P_1+P_2\big)^{(ij)}-2\,Q^{(ij)}-R^{(ij)}+C^{ij}_{(3)}\,,\\
B^{ij}_1&=\tilde A^{i,(2)}_{\rm ct}(\vq_1,\vq_2)\,A^j_1(\vq_3)\,,\qquad B^{ij}_2=\tilde A^{i,(1)}_{\rm ct}(\vq_1)\,A^j_2(\vq_2,\vq_3)\,,\\
P^{ij}_1&=\tilde\pi^{i,(2)}_{\rm ct}(\vq_1,\vq_2)\,\Pi^j_1(\vq_3)\,,\qquad P^{ij}_2=\tilde\pi^{i,(1)}_{\rm ct}(\vq_1)\,\Pi^j_2(\vq_2,\vq_3)\,,\\
Q^{ij}&=\tilde\pi^{i,(1)}_{\rm ct}(\vq_1)\,\Pi^j_1(\vq_2)\,,\qquad R^{ij}=\tilde\delta^{(1)}_{\rm ct}(\vq_3)\,\Pi^i_1(\vq_1)\,\Pi^j_1(\vq_2)\,,\qquad X^{(ij)}\equiv\tfrac12\big(X^{ij}+X^{ji}\big)\,,
\end{aligned}
\end{equation}
where $\tilde A^i_{\rm ct}=K^i\tilde\delta_{\rm ct}/K^2$ on its block,
$C^{ij}_{(n)}$ is the tensor \eqref{eq:Cn} of the stress operator on the
same ordered momenta, and $\vK$ is the total momentum of the arguments.
The velocity then follows from \eqref{eq:vctdef}.

Next, we fix the normalization. Per unit coefficient, each stress
operator responds with a matter density $\delta_{\rm ct}[O,\alpha]$ and a
velocity $u^i_{\rm ct}[O,\alpha]$. We normalize them as
\begin{equation*}
\delta_{\rm ct}[O,\alpha]=-2\,\tilde\delta_{\rm ct}\,,\qquad
u^i_{\rm ct}[O,\alpha]=-2\,\tilde u^i_{\rm ct}\,,
\end{equation*}
where $\tilde\delta_{\rm ct}$ and $\tilde u^i_{\rm ct}$ are the
responses \eqref{eq:responses} and \eqref{eq:vctdef} to
$S^{ij}=C^{ij}_{O,\alpha}$. The sign is the factor $i^2$ of the two
gradients, and the factor $2$ is a convention for $c_{O,\alpha}$. For
instance, per unit $c_{\delta,1}$ or $c_{r,1}$ we find
$\delta^{(1)}_{\rm ct}=-\tfrac29q^2$ and $\hz\!\cdot\!u^{(1)}_{\rm
ct}=-\tfrac23q_z$, that is,
$c_{\rm ct}=-\tfrac29(c_{\delta,1}+c_{r,1})$.

\subsection{One- and Two-Leg Velocity Responses}

\noindent In this subsection we give the velocity responses at one and two legs,
at the renormalization point $c^*$ of Section~\ref{sec:minimal}, \textit{i.e.}\ evaluated on the counterterm values following from the renormalization conditions of the one-loop trispectrum of dark matter in real space~\cite{Ivanov:2026zos}. At two
legs, the velocity of every stress operator decomposes on the
vector structures as
\begin{equation}\label{eq:vct2gen}
u^{i,(2)}_{\rm ct}(\vq_1,\vq_2)=K^i\Big[\varepsilon_\delta F_2
+\varepsilon_\theta G_2+\varepsilon_2\,(\hq_1\!\cdot\!\hq_2)^2\Big]
+\frac{\varepsilon_4}{2}\big[\hat q^i_1(\hq_1\!\cdot\!\vq_2)
+\hat q^i_2(\hq_2\!\cdot\!\vq_1)\big]
+\varepsilon_5\,\frac{K^i}{K^2}(\vK\!\cdot\!\hq_1)(\hq_1\!\cdot\!\hq_2)
(\hq_2\!\cdot\!\vK)\,.
\end{equation}
The five terms are the structures $\d_z\delta^{(2)}$,
$\d_z\theta^{(2)}$, $e_2$, $e_4$ and $e_5$. A sixth structure,
$\varepsilon_3K^i$ ($e_3$), is redundant, since
\begin{equation*}
G_2-F_2=\frac27\big[(\hq_1\!\cdot\!\hq_2)^2-1\big]\,.
\end{equation*}
We set it to zero. The values of $\varepsilon_\delta$, $\varepsilon_\theta$
and $\varepsilon_2$ quoted below depend on this choice, while
$\varepsilon_4$ and $\varepsilon_5$ do not.

At $c^*$, $c^{\rm div}_{\rm ct}=\tfrac{61}{630}$, and
$\hz\!\cdot\!u^{(1)}_{\rm ct}=\varepsilon_vq_z$ with
$\varepsilon_v=3c^{\rm div}_{\rm ct}$. The coefficients are
\begin{equation}\label{eq:epsUV}
\varepsilon_v=\tfrac{61}{210}\,,\qquad
\big(\varepsilon_\delta,\varepsilon_\theta,\varepsilon_2,\varepsilon_4,
\varepsilon_5\big)\big|_{c^*}=\Big(\tfrac{9593}{97020},\
\tfrac{18589}{97020},\ -\tfrac{127}{37730},\ \tfrac{6997}{15435},\
\tfrac{1336}{56595}\Big)\,,
\end{equation}
in units of $\sigma^2_{-2}(\Lambda)$. Here $\varepsilon_5|_{c^*}=e^{\rm div}_5$ is the divergent part of the
coefficient of the non-local velocity counterterm \eqref{eq:c5pi}.

We now derive the non-local velocity from the stress tensor and identify
the stress operators that source it. Its kernel is the only structure of
\eqref{eq:vct2gen} that is singular at $\vK=0$, so we look for the terms
of $u^{(2)}_{\rm ct}$ that carry $1/K^2$. The products
$\delta^{(1)}u^{(1)}_{\rm ct}$ and $\delta^{(1)}_{\rm ct}u^{(1)}$ of
\eqref{eq:vctdef} and the transverse part $\alpha_V K_jS^{ij}$ of
\eqref{eq:ctresponse} are regular there. Only the longitudinal part of
the momentum response is singular. Its expression from eq.~\eqref{eq:responses} is
\begin{equation*}
\tilde\pi^{i,(2)}_{\rm ct}\supset\frac2{99}\,\frac{K^i}{K^2}\,\Upsilon\,,\qquad
\Upsilon\equiv K_kK_l\,C^{kl}_{(2)}+\frac{(\vK\!\cdot\!\vq_1)\,(\vK\!\cdot\!\vw(\vq_2))}{q_1^2}\,,
\end{equation*}
where $\tfrac2{99}=\alpha^{(2)}_S-\alpha^{(2)}_V$. The first term of
$\Upsilon$ is the second-order tensor of the stress operator. The second
is the convective part of the source, the first-order response of the
stress operator carried by the linear velocity. A part of $\Upsilon$
proportional to $K^2$ gives a regular vector, which the free operators
$e_1,\ldots,e_4$ absorb. Modulo such parts, every stress operator reduces
to one structure, the tidal product,
\begin{equation*}
\Upsilon\simeq\nu_{O,\alpha}\,T\,,\qquad
T\equiv\frac{(\vK\!\cdot\!\vq_1)(\vq_1\!\cdot\!\vq_2)(\vq_2\!\cdot\!\vK)}{q_1^2q_2^2}
=(\vK\!\cdot\!\hq_1)(\hq_1\!\cdot\!\hq_2)(\hq_2\!\cdot\!\vK)\,,
\end{equation*}
which is the kernel of $\d_k\d_l(t_{km}t_{ml})$. Three facts reduce the
tensors of \eqref{eq:Cn} to $T$. First, a tensor proportional to
$\delta^{kl}$ gives $K^2$. Second, the product $\delta\,t_{kl}$ of a
density and a tidal field gives the same as the tidal product, because
of the identity
\begin{equation*}
\d_k\d_l\big(t_{km}t_{ml}-\delta\,t_{kl}\big)=\tfrac12\nabla^2\big(t{:}t-\delta^2\big)\,,
\end{equation*}
which in Fourier space reads
$\tfrac12\big[(\vK\!\cdot\!\hq_1)^2+(\vK\!\cdot\!\hq_2)^2\big]
=T+\tfrac12K^2\big[1-(\hq_1\!\cdot\!\hq_2)^2\big]$. Third, the
convective term with $\vw(\vq_2)=\vq_2$ and the second-order tensor of the
stress operator $(r,1)$ both reduce to $-T$,
\begin{equation*}
\begin{aligned}
\frac{(\vK\!\cdot\!\vq_1)(\vK\!\cdot\!\vq_2)}{2}\Big(\frac1{q_1^2}+\frac1{q_2^2}\Big)
&=-T+K^2\,\frac{(\vK\!\cdot\!\vq_1)(\vK\!\cdot\!\vq_2)}{2q_1^2q_2^2}\,,\\
\frac{\vq_1\!\cdot\!\vq_2}{2q_1^2q_2^2}\Big[(\vK\!\cdot\!\vq_1)^2+(\vK\!\cdot\!\vq_2)^2\Big]
&=-T+K^4\,\frac{\vq_1\!\cdot\!\vq_2}{2q_1^2q_2^2}\,.
\end{aligned}
\end{equation*}

We now go through the stress operators that act at second order. The
operators $(\delta,1)$ and $(r,1)$ have a first-order tensor, $\delta^{ij}$ and
$P^{ij}_{\vq}$, and in both cases $\vw(\vq_2)=\vq_2$, so that their
convective term gives $-T$. For $(r,1)$ the second-order tensor gives
another $-T$, while the second-order tensor of $(\delta,1)$ is proportional to
$\delta^{ij}$. The second-order tensor of $(r,2)$ is
$F_2P^{ij}_{\vK}$, which gives $K^2F_2$, minus the tensor of $(r,1)$, so that
it gives $+T$. The tensor of $(r\delta,1)$ is the product
$\delta\,t_{ij}$, and the tensor of $(r^2,1)$ is the tidal product itself.
The operators $(\delta,2)$ and $(\delta^2,1)$ are proportional to
$\delta^{ij}$ and do not contain the tidal product. Therefore
\begin{equation*}
\nu_{\delta,1}=-1\,,\qquad\nu_{r,1}=-2\,,\qquad
\nu_{r,2}=\nu_{r\delta,1}=\nu_{r^2,1}=1\,,\qquad
\nu_{\delta,2}=\nu_{\delta^2,1}=0\,,
\end{equation*}
and the other stress operators start at third order. With the normalization
$u_{\rm ct}=-2\tilde u_{\rm ct}$, the coefficient of the non-local
structure of \eqref{eq:vct2gen} is
$\varepsilon_5[O,\alpha]=-\tfrac4{99}\,\nu_{O,\alpha}$. Summed over
the stress operators, this gives
\begin{equation*}
e_5=\sum_{O,\alpha}\varepsilon_5[O,\alpha]\,c_{O,\alpha}
=\tfrac4{99}\big(c_{\delta,1}+2c_{r,1}-c_{r,2}-c_{r\delta,1}-c_{r^2,1}\big)
=\tfrac4{99}\,\theta_{\rm DM}\,,
\end{equation*}
which leads to eq.~\eqref{eq:c5pi}. The non-local velocity is therefore sourced
by the linear isotropic and tidal stresses, $(\delta,1)$ and $(r,1)$,
and by the three quadratic stresses built from the tidal field,
$(r,2)$, $(r\delta,1)$ and $(r^2,1)$. Projected on the line of sight, the non-local vector
$e_5K^iT/K^2$ gives the reduced kernel $e_5K_z^2T/K^2$, that is,
kernel $9$ of Table~\ref{tab:fitbasis} with the amplitude
$\alpha_9=fe_5$ of \eqref{eq:alpha9DM}.

\subsection{List of Templates}

\noindent In this subsection we define the templates of \eqref{eq:DMkernels}.
They are built from the dressed kernels \eqref{eq:locksplit} of the
velocity components of five stress operators and of the $b_1$ component of
$(\delta,1)$. Their three-leg parts, with all lower-leg content
subtracted, are
\begin{align}\label{eq:templates}
\Theta^{(v)}_{\delta,1}&=f\Big[K_z\,\hz\!\cdot\!u^{(3)}_{\rm ct}[\delta,1]
+\tfrac{2}{3}Z^{{\rm ctr},2}_3-\tfrac{118}{693}Z^{{\rm ctr},13}_3
-\tfrac{470}{693}Z^{{\rm ctr},11}_3-\tfrac{4}{99}Z^{{\rm ctr},9}_3\Big]\,,\notag\\
\Theta^{(v)}_{\delta,2}&=f\Big[K_z\,\hz\!\cdot\!u^{(3)}_{\rm ct}[\delta,2]
+\tfrac{32}{231}Z^{{\rm ctr},13}_3+\tfrac{80}{231}Z^{{\rm ctr},11}_3\Big]\,,\notag\\
\Theta^{(v)}_{\delta^2,1}&=f\Big[K_z\,\hz\!\cdot\!u^{(3)}_{\rm ct}[\delta^2,1]
+\tfrac{16}{33}Z^{{\rm ctr},11}_3\Big]\,,\qquad
\Theta^{(v)}_{\delta r^2,1}=f\,K_z\,\hz\!\cdot\!u^{(3)}_{\rm ct}[\delta r^2,1]\,,\notag\\
\Theta^{(v)}_{r,1}&=f\Big[K_z\,\hz\!\cdot\!u^{(3)}_{\rm ct}[r,1]
+\tfrac{2}{3}Z^{{\rm ctr},2}_3+\tfrac{64}{693}Z^{{\rm ctr},13}_3
-\tfrac{470}{693}Z^{{\rm ctr},11}_3-\tfrac{4}{9}Z^{{\rm ctr},8}_3
-\tfrac{8}{99}Z^{{\rm ctr},9}_3\Big]\,,\\
\Theta^{(b_1)}_{\delta,1}&=\delta^{(3)}_{\rm ct}[\delta,1]
+\tfrac{2}{9}Z^{{\rm ctr},1}_3-\tfrac{2}{9}Z^{{\rm ctr},4}_3
-\tfrac{86}{693}Z^{{\rm ctr},5}_3+\tfrac{4}{33}Z^{{\rm ctr},7}_3
+f\Big[K_z\,\hz\!\cdot\!\big[u_{\rm ct}[\delta,1]\,\delta\big]^{(3)}
+\tfrac{1}{3}Z^{{\rm ctr},11}_3\Big]\,,\notag
\end{align}
where $Z^{{\rm ctr},i}_3$ are the entries of Appendix~\ref{app:Z3kern} at
$f=0$, that is, their undressed three-leg parts. Here $u^{(3)}_{\rm
ct}$ is the third-order velocity \eqref{eq:vctdef}, and
\begin{equation*}
[u_{\rm ct}\delta]^{(3)}=\sum_wF(A)\,u_{\rm ct}(B)\,.
\end{equation*}
The velocity dressings of \eqref{eq:Znrule} act alike on the locked
kernel and on the free kernels subtracted from it. Their contributions
are therefore subtracted, and every $\Theta_T$ is a pure three-leg
kernel, $\Theta^{(1)}_T=\Theta^{(2)}_T=0$. The templates thus leave
$Z^{\rm ctr}_1$, $Z^{\rm ctr}_2$ and the amplitudes
$\alpha_1,\ldots,\alpha_{14}$ unchanged. The subtraction also removes
the non-local velocity, kernel $9$, from $\Theta^{(v)}_{\delta,1}$ and
$\Theta^{(v)}_{r,1}$, with the weights $\tfrac4{99}$ and $\tfrac8{99}$.
No free operator of the tracer produces this kernel, and the model keeps
it as a separate entry with the amplitude
$\alpha_9=\tfrac4{99}f\theta_{\rm DM}$ of \eqref{eq:alpha9DM}.

The seventh template, $\Theta_{3,13}$ of \eqref{eq:Theta313}, comes
from the $\gamma_2$ and $\gamma_{41}$ components of $(\delta,1)$,
\eqref{eq:Thetagamma}. It is the kernel of the displacement Galileon
$\mathcal{O}^{(3,13)}$ of \eqref{eq:O0basis},
\begin{equation}\label{eq:b313kernel}
[\mathcal O^{(3,13)}]=\frac13\sum_a\Big[\vK_a\!\cdot\!L_{\rm ct}^{(2)}(\vq_b,\vq_c)
-\frac{(\vq_a\!\cdot\!L_{\rm ct}^{(2)}(\vq_b,\vq_c))(\vK_a\!\cdot\!\vq_a)}{q_a^2}\Big]\,,
\end{equation}
built from the second-order counterterm displacement
\begin{equation}\label{eq:Lct2}
L^{(2)}_{\rm ct}(\vq_1,\vq_2)=\frac14\Big[u^{(2)}_{\rm ct}(\vq_1,\vq_2)
-\frac{\varepsilon_v}{6}(\vq_1\!\cdot\!\vq_2)
\Big(\frac{\vq_1}{q_1^2}+\frac{\vq_2}{q_2^2}\Big)
-\frac{\varepsilon_v}{2}(\vq_1\!\cdot\!\vq_2)
\Big(\frac{\vq_1}{q_2^2}+\frac{\vq_2}{q_1^2}\Big)\Big]\,.
\end{equation}
This is \eqref{eq:Psict} in Fourier space, with
$\vPsi^{(1)}_{\rm ct}=u^{(1)}_{\rm ct}/3$. The minus signs are the factors
$i^2$ of the transport terms. At the divergent values \eqref{eq:epsUV}
the displacement gives $[\mathcal{O}^{(3,13)}]_{c^*}$ of
\eqref{eq:Theta313}. The template is a scalar kernel that does not depend
on $f$. Since $\mathcal{O}^{(3,13)}$ is cubic, it is a pure three-leg
kernel.

The closed forms of the templates are given in Section~2 of the Supplemental Material, and in machine-readable form in
\ancfile{theta\_templates.m}. 

\section{Explicit Three-Leg Counterterm Kernels}
\label{app:Z3kern}

\noindent In this appendix we list the entries $Z^{{\rm ctr},i}_3$ of the counterterm \eqref{eq:model}. 
First, we write out the kernels, grouped by base and rank. Second, we
write the identities that hold at every number of legs as null
directions in coefficient space.

Each entry $Z^{{\rm ctr},i}_3$ is the three-leg kernel $Z_3[\hat R]$ of
\eqref{eq:Znrule}, evaluated on the reduced kernel $\hat R$ of a single
operator. It therefore consists of the cubic part of $\hat R$ and of its
lower-order parts, dressed with the velocity legs of the RSD map. The
operator is one of Tables~\ref{tab:Ou2} and~\ref{tab:Ou} or of
\eqref{eq:O0basis}. For the base-one and base-two kernels it is given in
brackets next to the kernel. For the other kernels it is identified by
the amplitudes \eqref{eq:alpha3} and \eqref{eq:alphagauge}.

We write $\vK=\vq_1+\vq_2+\vq_3$ and $\vK_a=\vq_b+\vq_c=\vK-\vq_a$,
where $a=1,2,3$ runs over the three legs and $\{b,c\}$ is the complement
of $a$. As in \eqref{eq:Z3notation}, we use
\begin{equation*}
F^a_2=F_2(\vq_b,\vq_c)\,,\quad
G^a_2=G_2(\vq_b,\vq_c)\,,\quad
\mu_a=\frac{q_{az}}{q_a}\,,\quad
\mu_{K_a}=\frac{K_{a,z}}{K_a}\,,\quad
\Gal_{bc}=(\hq_b\!\cdot\!\hq_c)^2-1\,,\quad
\Gal_a=(\hq_a\!\cdot\!\hK_a)^2-1\,,
\end{equation*}
where $\Gal_{bc}$ and $\Gal_a$ are the kernels of the Galileon $\Gal_2$ on
the pairs of momenta $(\vq_b,\vq_c)$ and $(\vq_a,\vK_a)$. The velocity legs
are
\begin{equation*}
u^a_1=q_{az}/q_a^2\,,\qquad u^a_2=K_{a,z}G_2(\vq_b,\vq_c)/K_a^2\,,
\end{equation*}
and $L_{3,z}$ is as in Table~\ref{tab:Ou2}. The kernels $24$, $25$,
$26$ and $30$ belong to the coefficients $q_2$, $\ell_1$, $\ell_2$ and
$\ell_6$, which the gauge \eqref{eq:gauge} sets to zero. We list them for
completeness.

\subsection{List of Kernels}

\noindent We list the kernels grouped by base and rank, starting with bases one
and two. The base-one entries are
\begin{align}\label{eq:Z3base1}
Z^{{\rm ctr},1}_3&=K^2F_3
+\frac{fK_z}{3}\sum_a\Big[K_a^2F^a_2\,u^a_1+q_a^2\,u^a_2\Big]
+\frac{(fK_z)^2}{6}\sum_a q_a^2\,u^b_1u^c_1\,,
&&\big[\nabla^2\delta\big]\notag\\
Z^{{\rm ctr},2}_3&=K_z^2F_3
+\frac{fK_z^2}{3}\sum_a\Big[K_{a,z}F^a_2\,u^a_1+q_{az}\,u^a_2\Big]
+\frac{f^2K_z^3}{6}\sum_a q_{az}\,u^b_1u^c_1\,,
&&\big[\d_i\delta\big]\notag\\
Z^{{\rm ctr},3}_3&=\frac{K_z^4}{K^2}F_3
+\frac{fK_z^3}{3}\sum_a\Big[\mu_{K_a}^2F^a_2\,u^a_1+\mu_a^2\,u^a_2\Big]
+\frac{f^2K_z^4}{6}\sum_a\mu_a^2\,u^b_1u^c_1\,,
&&\big[t_{ij}\big]
\end{align}
the base-two rank-zero entries are
\begin{align}\label{eq:Z3base2r0}
Z^{{\rm ctr},4}_3&=\frac23K^2\sum_aF^a_2
+\frac{fK_z}{3}\sum_aK_a^2\,u^a_1\,,
&&\big[\nabla^2\delta^2\big]\notag\\
Z^{{\rm ctr},5}_3&=\frac23K^2\sum_a\Gal_a\,G^a_2
+\frac{fK_z}{3}\sum_aK_a^2\,\Gal_{bc}\,u^a_1\,,
&&\big[\nabla^2\Gal_2(\Phi_v)\big]\notag\\
Z^{{\rm ctr},6}_3&=\frac23\sum_a(\vq_a\!\cdot\!\vK_a)F^a_2
+\frac{fK_z}{3}\sum_a(\vq_b\!\cdot\!\vq_c)\,u^a_1\,,
&&\big[\nabla_i\delta\nabla^i\delta\big]\notag\\
Z^{{\rm ctr},7}_3&=\frac23\sum_a(\vq_a\!\cdot\!\vK_a)\,\Gal_a\,G^a_2
+\frac{fK_z}{3}\sum_a(\vq_b\!\cdot\!\vq_c)\,\Gal_{bc}\,u^a_1\,,
&&\big[\Gal_2(\nabla_i\Phi_v,\nabla_i\Phi_v)\big]
\end{align}
the base-two velocity entries are
\begin{align}\label{eq:Z3base2r1}
Z^{{\rm ctr},8}_3&=\frac{K_z}{3}\sum_a(\vq_a\!\cdot\!\vK_a)F^a_2
\Big[u^a_1+\frac{K_{a,z}}{K_a^2}\Big]
+\frac{fK_z^2}{6}\sum_a(\vq_b\!\cdot\!\vq_c)\big(u^b_1+u^c_1\big)u^a_1\,,
&&\big[t_{ik}\d_k\delta\big]\notag\\
Z^{{\rm ctr},9}_3&=\frac{2K_z^2}{3K^2}\sum_a
\frac{(\vK\!\cdot\!\vq_a)(\vq_a\!\cdot\!\vK_a)(\vK_a\!\cdot\!\vK)}
{q_a^2K_a^2}F^a_2
+\frac{fK_z^2}{3}\sum_a\frac{K_{a,z}}{K_a^2}
\frac{(\vK_a\!\cdot\!\vq_b)(\vq_b\!\cdot\!\vq_c)(\vq_c\!\cdot\!\vK_a)}
{q_b^2q_c^2}\,u^a_1\,,
&&\big[\d_i\nabla^{-2}\d_j\d_k(t_{jl}t_{lk})\big]
\end{align}
and the remaining base-two entries are
\begin{align}\label{eq:Z3base2r2}
Z^{{\rm ctr},10}_3&=\frac{K_z^2}{3}\sum_aF^a_2\big(\mu_a^2+\mu_{K_a}^2\big)
+\frac{fK_z^3}{6}\sum_a\big(\mu_b^2+\mu_c^2\big)u^a_1\,,
&&\big[\delta\,t_{ij}\big]\notag\\
Z^{{\rm ctr},11}_3&=\frac23K_z^2\sum_aF^a_2
+\frac{fK_z^2}{3}\sum_aK_{a,z}\,u^a_1\,,
&&\big[\d_i\delta^2\big]\notag\\
Z^{{\rm ctr},12}_3&=\frac23K_z^2\sum_a(\vq_a\!\cdot\!\vK_a)
\frac{K_{a,z}}{K_a^2}\,u^a_1F^a_2
+\frac{fK_z^3}{3}\sum_a(\vq_b\!\cdot\!\vq_c)\,u^a_1u^b_1u^c_1\,,
&&\big[t_{ik}t_{kj}\big]\notag\\
Z^{{\rm ctr},13}_3&=\frac23K_z^2\sum_a(\hq_a\!\cdot\!\hK_a)^2F^a_2
+\frac{fK_z^2}{3}\sum_aK_{a,z}(\hq_b\!\cdot\!\hq_c)^2\,u^a_1\,,
&&\big[\d_i(t{:}t)\big]\notag\\
Z^{{\rm ctr},14}_3&=\frac{K_z^4}{K^2}\big(F_3-G_3\big)
-\frac{2fK_z^3}{21}\sum_a\mu_{K_a}^2\,\Gal_{bc}\,u^a_1\,.
&&\big[s_{ij}\big]
\end{align}
Note that the trace operators $\delta_{ij}\delta^2$ and
$\delta_{ij}t{:}t$ share the two-leg kernels $Z^{{\rm ctr},11}_2$ and
$Z^{{\rm ctr},13}_2$ with the gradients $\d_i\delta^2$ and
$\d_i(t{:}t)$. At three legs, however, they are dressed differently.
Their kernels contain $\tfrac{fK_z^3}{3}\sum_a(\ldots)u^a_1$ instead of
$\tfrac{fK_z^2}3\sum_aK_{a,z}(\ldots)u^a_1$. Nevertheless, the difference
is $f$ times the kernels $Z^{{\rm ctr},27}_3$ and $Z^{{\rm ctr},29}_3$ of
$\ell_3$ and $\ell_5$, and it is therefore degenerate with the existing
basis. The trace operators thus add no new shape at quadratic or cubic
order, which is the content of the reduction formula \eqref{eq:kerid3}.

We now turn to the base-three kernels, which consist of $\hat R^{(3)}$
alone. The
rank-one ones, with amplitudes $\alpha_{15\ldots24}$, are
\begin{align}\label{eq:Z3base3r1}
Z^{{\rm ctr},15}_3&=K_z^2\,, &
Z^{{\rm ctr},16}_3&=\frac{K_z^2}{3}\sum_a(\hq_b\!\cdot\!\hq_c)^2\,,\notag\\
Z^{{\rm ctr},17}_3&=\frac{K_z}{6}\Big[\sum_a
\frac{q_{az}(\vq_a\!\cdot\!\vK)}{q_a^2}-K_z\Big]\,, &
Z^{{\rm ctr},18}_3&=\frac{K_z}{6}\sum_{\sigma\in S_3}
\frac{q_{\sigma_1z}(\vq_{\sigma_1}\!\cdot\!\vq_{\sigma_2})
(\vq_{\sigma_2}\!\cdot\!\vq_{\sigma_3})}{q_{\sigma_1}^2q_{\sigma_2}^2}\,,\notag\\
Z^{{\rm ctr},19}_3&=\frac{K_z}{3}\sum_aq_{az}(\hq_b\!\cdot\!\hq_c)^2\,, &
Z^{{\rm ctr},20}_3&=K_z^2(\hq_1\!\cdot\!\hq_2)(\hq_2\!\cdot\!\hq_3)
(\hq_3\!\cdot\!\hq_1)\,,\notag\\
Z^{{\rm ctr},21}_3&=-\frac{2K_z}{21}\sum_a
\frac{q_{az}(\vq_a\!\cdot\!\vK_a)}{q_a^2}\,\Gal_{bc}\,, &
Z^{{\rm ctr},22}_3&=-\frac{2K_z}{21}\sum_a
\frac{K_{a,z}(\vq_a\!\cdot\!\vK_a)}{K_a^2}\,\Gal_{bc}\,,\notag\\
Z^{{\rm ctr},23}_3&=-K_zK^2L_{3,z}\,, &
Z^{{\rm ctr},24}_3&=K_z^2\,(\vK\!\cdot\!L^{(3)})\,,
\end{align}
and the rank-two ones, with amplitudes $\alpha_{25\ldots34}$, are
\begin{align}\label{eq:Z3base3r2}
Z^{{\rm ctr},25}_3&=K_z^2\,, &
Z^{{\rm ctr},26}_3&=\frac{K_z^2}{3}\sum_a(\hq_b\!\cdot\!\hq_c)^2\,,\notag\\
Z^{{\rm ctr},27}_3&=\frac{K_z^2}{3}\sum_a\mu_a^2\,, &
Z^{{\rm ctr},28}_3&=\frac{K_z^2}{3}\sum_a\mu_b\mu_c
(\hq_b\!\cdot\!\hq_c)\,,\notag\\
Z^{{\rm ctr},29}_3&=\frac{K_z^2}{3}\sum_a\mu_a^2
(\hq_b\!\cdot\!\hq_c)^2\,, &
Z^{{\rm ctr},30}_3&=\frac{K_z^2}{3}\sum_a\mu_b\mu_c
(\hq_a\!\cdot\!\hq_b)(\hq_a\!\cdot\!\hq_c)\,,\notag\\
Z^{{\rm ctr},31}_3&=-\frac{2K_z^2}{21}\sum_a\mu_{K_a}^2\,\Gal_{bc}\,, &
Z^{{\rm ctr},32}_3&=-\frac{4K_z^2}{21}\sum_a\mu_a\mu_{K_a}
(\hq_a\!\cdot\!\hK_a)\,\Gal_{bc}\,,\notag\\
Z^{{\rm ctr},33}_3&=-\frac{2K_z^2}{21}\sum_a
(\hq_a\!\cdot\!\hK_a)^2\,\Gal_{bc}\,, &
Z^{{\rm ctr},34}_3&=K_z^3\,L_{3,z}\,.
\end{align}
Before the gauge \eqref{eq:gauge} is imposed, their amplitudes are
\begin{equation}\label{eq:alpha3}
\alpha_{15\ldots24}=f\,\big\{v_1,\ldots,v_6,w_1,w_2,q_1,q_2\big\}\,,\quad
\alpha_{25\ldots34}=-\tfrac{f^2}{2}\,\big\{\ell_1,\ell_2,
\ell_3+fc_3,\ell_4,\ell_5+fc_6,\ell_6,
n_1-fc_1,n_2,n_3,p_3\big\}\,,
\end{equation}
which the gauge reduces to \eqref{eq:alphagauge}.

Next, we consider the twelve rank-zero kernels, $i=35,\ldots,46$, which
carry no power of $f$. 
These are cubic higher-derivative real-space
kernels:
\begin{equation*}
\sum_{i=35}^{46}\alpha_iZ^{{\rm ctr},i}_3=\sum_{j=1}^{12}\beta_{3,j}
[\mathcal{O}^{(3,j)}]\,.
\end{equation*}
With $\nabla\to i\vq$ and all legs linear, these kernels are
\begin{equation}\label{eq:Z3rank0}
\begin{aligned}
{}[\mathcal O^{(3,1)}]&=-\tfrac13\sum_aq_a^2\,,&
[\mathcal O^{(3,2)}]&=-\tfrac13\sum_a\vq_b\!\cdot\!\vq_c\,,&
[\mathcal O^{(3,3)}]&=-\tfrac13\sum_aq_a^2\,\Gal_{bc}\,,\\
[\mathcal O^{(3,4)}]&=-\tfrac13\sum_aK_a^2\,\Gal_{bc}\,,&
[\mathcal O^{(3,5)}]&=-\tfrac13\sum_a(\vq_b\!\cdot\!\vq_c)\,\Gal_{bc}\,,&
[\mathcal O^{(3,6)}]&=-\tfrac13\sum_a(\vq_a\!\cdot\!\vK_a)\,\Gal_{bc}\,,\\
[\mathcal O^{(3,7)}]&=-K^2\,\Gal_3(\vq_1,\vq_2,\vq_3)\,,&
[\mathcal O^{(3,8)}]&=-\tfrac13\Big(\sum_a\vq_b\!\cdot\!\vq_c\Big)\Gal_3\,,&
[\mathcal O^{(3,9)}]&=-\tfrac13K^2\sum_a\Gal_a\Gal_{bc}\,,\\
[\mathcal O^{(3,10)}]&=-\tfrac13\sum_a(\vq_a\!\cdot\!\vK_a)\,\Gal_a\Gal_{bc}\,,&
[\mathcal O^{(3,11)}]&=-\tfrac13\sum_aK_a^2\,\Gal_a\Gal_{bc}\,,&
[\mathcal O^{(3,12)}]&=-\tfrac13\sum_a\frac{(\vq_a\!\cdot\!\vq_b)(\vq_a\!\cdot\!\vq_c)}{q_a^2}\,,
\end{aligned}
\end{equation}
where
\begin{equation*}
\Gal_3=1-\sum_{a<b}(\hq_a\!\cdot\!\hq_b)^2+2(\hq_1\!\cdot\!\hq_2)
(\hq_2\!\cdot\!\hq_3)(\hq_3\!\cdot\!\hq_1)\,.
\end{equation*}
The SPT-evolved $\beta_{2,i}$ pieces are the first terms of
\eqref{eq:Z3base2r0}.
The kernel of $\mathcal{O}^{(3,13)}$ is not among the entries
$Z^{{\rm ctr},i}_3$. It is the template $\Theta_{3,13}$ of the stress
sector, \eqref{eq:Theta313} and \eqref{eq:b313kernel}.

\subsection{Null Directions in Coefficient Space}
\label{app:nulldirs}

\noindent Finally, we write the identities \eqref{eq:kerid3} as directions in
coefficient space. Each of them is a shift of the Wilson coefficients
that leaves $Z^{\rm ctr}_n$ unchanged for $n=1,2,3$. For
$S=1,\delta,\delta^2,t{:}t$ the shifts are
\begin{equation}\label{eq:nulldirs}
\begin{array}{llllll}
\mathbf{n}_0:&\ \delta c_0=1\,, &\ \delta c_2=-f\,, &\ \delta c_7=+f\,,\\
\mathbf{n}_1:&\ \delta c_1=1\,, &\ \delta e_1=+\tfrac f2\,, &
\ \delta c_5=-f\,, &\ \delta n_1=+f\,,\\
\mathbf{n}_2:&\ \delta c_3=1\,, &\ \delta e_3=+\tfrac f2\,, &
\ \delta \ell_3=-f\,,\\
\mathbf{n}_3:&\ \delta c_6=1\,, &\ \delta e_2=+\tfrac f2\,, &
\ \delta \ell_5=-f\,,
\end{array}
\end{equation}
and they annihilate the combinations
\begin{equation}\label{eq:invariants}
c_2+f\,c_0\,,\quad c_7-f\,c_0\,;\quad
e_1-\tfrac f2c_1\,,\quad c_5+f\,c_1\,,\quad n_1-f\,c_1\,;\quad
e_3-\tfrac f2c_3\,,\quad \ell_3+f\,c_3\,;\quad
e_2-\tfrac f2c_6\,,\quad \ell_5+f\,c_6\,.
\end{equation}
These combinations are the mixed amplitudes $\alpha_{1\ldots14}$ and,
at three legs, the amplitudes of \eqref{eq:alpha3}. In particular, $\mathbf{n}_0$
absorbs the tadpole into $c_2+f\,c_0$ and $c_7-f\,c_0$.

\section{Renormalization Conditions}
\label{app:rc}

\noindent In this appendix we collect the conditions that fix the divergent parts
of the deterministic counterterms of a tracer. The renormalization conditions for galaxy bias 
were previously derived in~\cite{Ivanov:2026zos} and are not
reported here. Here we state the matching conditions in general and then solve them
explicitly for the one-loop power spectrum, in both the redundant and the
gauge basis. While the redundant basis does not have a practical
meaning, its divergent coefficients have a clear physical origin in terms
of the small-scale dynamics. We then give the conditions for the
one-loop bispectrum and trispectrum, in the non-redundant gauge basis, which is the form that should be used
in a likelihood and whose divergent parts depend explicitly on $f$. Finally, we give the conditions on the four-derivative
counterterms at one and two loops. The UV limits of the loop diagrams and the divergent parts
of the amplitudes of a fit to $P_s$ alone are given in Secs.~1 and~5 of the Supplemental Material.

\subsection{Matching Conditions of the \texorpdfstring{$O(k^2)$}{O(k2)} Counterterms}
\label{sec:detmatch}
\label{sec:matching}

\noindent Every amplitude $X$ of the counterterm \eqref{eq:model} is the sum of a
divergent and a finite part,
\begin{equation}\label{eq:divdef}
X=X^{\rm fin}+X^{\rm div}\,\sigma^2_{-2}(\Lambda)\,,
\end{equation}
where $X^{\rm div}$ cancels the single-hard limits of $P_s$, $B_s$ and
$T_s$ at once, and $X^{\rm fin}$ is a fit parameter. The kernels
$Z^{\rm ctr}_n$ cancel these limits if
\begin{equation}\label{eq:matchcond}
\begin{aligned}
Z^{\rm ctr}_n(\vk_1,\ldots,\vk_n)&=-W_n\int_{\vq}
Z_{n+2}(\vk_1,\ldots,\vk_n,\vq,-\vq)\,\PL(q)\Big|_{k^2\sigma^2_{-2}}\\
&=-W_n\,V_n(\vk_1,\ldots,\vk_n)\,\sigma^2_{-2}(\Lambda)\,,
\qquad W_{1,2,3}=3,\,6,\,10\,,
\end{aligned}
\end{equation}
where $W_n$ is the Wick weight of the hard pair, and the restriction
keeps the term of the integral proportional to $k^2\sigma^2_{-2}$. Here
$V_n/q^2$ is the term of order $k^2/q^2$ of $Z_{n+2}$ at large $q$,
averaged over the direction $\hq$, while the term of order $q^0$
renormalizes the bias parameters. We quote all values per
$\sigma^2_{-2}(\Lambda)$, so that $Z^{\rm ctr}_n=-W_nV_n$. 
At each level the condition fixes the divergent part of one
counterterm vertex, $Z^{\rm ctr}_1$ by $P_{13}$, $Z^{\rm ctr}_2$ by
$B_{411}$ and $Z^{\rm ctr}_3$ by $T_{5111}$ (Section~1 of
the Supplemental Material).

For the power spectrum, we solve these conditions in two bases. In the redundant basis of
Section~\ref{sec:detops}, the locked counterterms of the matter enter
with fixed coefficients, and every free operator carries its own
coefficient. 
Also, the divergent part of each Wilson coefficient of
the redundant basis is unique
and independent of $f$. 
The gauge basis is the minimal basis
\eqref{eq:minimalset} in the gauge \eqref{eq:gauge}, which removes the
unobservable degeneracies.
Its coefficients absorb the components of the locked counterterms along
the free kernels and the coefficients set to zero by the gauge. As in
\eqref{eq:ceff}, we mark them by a bar. Through the null directions of Appendix~\ref{app:nulldirs}, their
divergent parts depend polynomially on~$f$.

\subsection{Renormalization Conditions for One-Loop Power Spectrum}
\label{app:rclevel1}

\noindent At level one (\textit{i.e.}\ $n=1$) the conditions \eqref{eq:matchcond} can be solved in closed
form. The solution shows how the locked and the free counterterms share
the divergence, and how the coefficients of the two bases are related.
The target is the single-hard limit of $P_{13}$. For a tracer, in units
of $\sigma^2_{-2}$, it reads
\begin{equation}\label{eq:Z1ctrassembled}
\begin{aligned}
-3\,V_1(\vk)=k^2\Big[&\tfrac{61}{630}b_1+\tfrac{32}{35}\gamma_2
-\tfrac{16}{15}\gamma_{21}
+\Big(\tfrac{3}{10}-\tfrac{b_1}{105}\Big)f\mu^2\\
&+\Big(\tfrac{8}{35}+\tfrac{b_1}{6}\Big)f^2\mu^2
+\tfrac{23}{105}f^2\mu^4+\tfrac16f^3\mu^4\Big]\,.
\end{aligned}
\end{equation}
At linear order the locked counterterms of
the matter are
\begin{equation*}
\delta^{(1)}_{\rm ct}=c_{\rm ct}k^2\delta^{(1)}\,,\qquad
u^{(1)}_{\rm ct}=3c_{\rm ct}k^2u^{(1)}\,,\qquad
c_{\rm ct}=-\tfrac29\big(c_{\delta,1}+c_{r,1}\big)\,,
\end{equation*}
as in Section~\ref{sec:nestedmix}. The factor $3$ is fixed by continuity,
$-\d_iu^{(1)i}_{\rm ct}=3\,\delta^{(1)}_{\rm ct}$, since the total 
counterterm operator and its Wilson 
coefficient 
grow as $D^3$ together. 
The free operators that contribute at one leg are
$\nabla^2\delta$ in $O_0$, $\d_i\delta$ in $O_u$, and $\delta_{ij}$,
$\delta_{ij}\delta$ and $t_{ij}$ in $O_{u^2}$. The rule \eqref{eq:Znrule}
then gives
\begin{equation}\label{eq:assembled1}
Z^{\rm ctr}_1(\vk)=k^2\Big[b_1c_{\rm ct}-\beta_1
+\big(3c_{\rm ct}+e_1\big)f\mu^2
-\tfrac{c_1}{2}f^2\mu^2-\tfrac{c_2}{2}f^2\mu^4
-\tfrac{c_0}{2}f^3\mu^4\Big]\,.
\end{equation}
The last term is the tadpole. The operator $c_0\,\delta_{ij}$ contains no
field, and it reaches $Z^{\rm ctr}_1$ through the velocity leg of the RSD
transport.

In the redundant basis, each monomial of \eqref{eq:Z1ctrassembled}
is produced by a single term of \eqref{eq:assembled1}, so that the
renormalization 
conditions decouple. 
The coefficient $c_{\rm ct}$ belongs to the matter,
and its divergent part $c^{\rm div}_{\rm ct}=\tfrac{61}{630}$ is fixed by
dark matter below. The free coefficients of the tracer are then
\begin{equation}\label{eq:match1}
\beta_1=-\tfrac{32}{35}\gamma_2+\tfrac{16}{15}\gamma_{21}\,,\qquad
e_1=\tfrac{1}{105}\,(1-b_1)\,,\qquad
c_0=-\tfrac13\,,\qquad
c_1=-\tfrac{16}{35}+b_1c_0\,,\qquad
c_2=-\tfrac{46}{105}\,.
\end{equation}
The value $c_0=-\tfrac13$ is $-\langle u_zu_z\rangle/\sigma^2_{-2}$, the
hard velocity dispersion, and it is the one-point term that enforces
$\langle\delta_s\rangle=0$. In the RSD map the dispersion multiplies the
density of the tracer, and its density leg $b_1c_0$ is therefore carried
by $c_1$.

For dark matter, $b_1=1$ and the non-linear
bias parameters vanish. The monomial $1$ then gives the real-space
condition $c^{\rm div}_{\rm ct}=\tfrac{61}{630}$. The monomial $f\mu^2$ is
satisfied identically, since $3\cdot\tfrac{61}{630}=\tfrac{61}{210}$, as
required by 
the 
continuity equation. The remaining coefficients are $\beta_1=e_1=0$,
$c_0=-\tfrac13$, $c_1=-\tfrac{83}{105}$ and $c_2=-\tfrac{46}{105}$.

We now turn to the gauge basis. At linear order the locked counterterms
are degenerate with free operators, $b_1\delta^{(1)}_{\rm ct}$ with
$\nabla^2\delta$ and $u^{(1)}_{\rm ct}$ with $\d_i\delta$. In addition,
the gauge \eqref{eq:gauge} sets $c_0=c_1=0$, and by the identities
\eqref{eq:kerid3} their coefficients
are absorbed by $c_2$ and $e_1$. The
coefficients of the gauge basis are therefore
\begin{equation}\label{eq:match1bar}
\bar\beta_1=\beta_1-b_1c_{\rm ct}\,,\qquad
\bar e_1=e_1+3c_{\rm ct}-\tfrac f2\,c_1\,,\qquad
\bar c_2=c_2+f\,c_0\,,
\end{equation}
where the right-hand sides are the coefficients of the redundant basis.
With \eqref{eq:match1} and $c^{\rm div}_{\rm ct}=\tfrac{61}{630}$, the
amplitudes $\alpha_1=-\bar\beta_1$, $\alpha_2=f\bar e_1$ and
$\alpha_3=-\tfrac{f^2}{2}\bar c_2$ of \eqref{eq:alphagauge} have the
divergent parts
\begin{equation}\label{eq:match1gauge}
\alpha^{\rm div}_1=\tfrac{61}{630}b_1+\tfrac{32}{35}\gamma_2
-\tfrac{16}{15}\gamma_{21}\,,\qquad
\alpha^{\rm div}_2=f\Big(\tfrac{3}{10}-\tfrac{b_1}{105}\Big)
+f^2\Big(\tfrac{8}{35}+\tfrac{b_1}{6}\Big)\,,\qquad
\alpha^{\rm div}_3=\tfrac{23}{105}f^2+\tfrac16f^3\,,
\end{equation}
which are the entries of Table~\ref{tab:rcP}. Unlike the coefficients of
the redundant basis, $\bar e_1$ and $\bar c_2$ depend on $f$, so that two
powers of $f$ contribute to each of the structures $\mu^2$ and $\mu^4$,
with relative weights fixed by the matching.

\subsection{Renormalization Conditions for the One-loop Bispectrum \& Trispectrum}
\label{sec:fixedf}

\noindent In this subsection we give the divergent parts of the coefficients that
the one-loop bispectrum and trispectrum fix, in the gauge basis. 
This is the form designed for use in a likelihood, with one condition per
measurable amplitude and an explicit dependence on $f$. 
The conditions
are stable under the addition of a statistic, that is, the Wilson coefficients that $P_s$
determines keep their divergent parts when $B_s$ and $T_s$ are included.

We list the conditions level by level. Table~\ref{tab:rcP} repeats the
three level-one amplitudes of \eqref{eq:match1gauge}, which the one-loop
$P_s$ fixes. Table~\ref{tab:rcB} lists the eleven level-two amplitudes,
which $B_{411}$ fixes first. Tables~\ref{tab:rcT} and~\ref{tab:rcTb} list
the twenty-eight level-three amplitudes, which $T_{5111}$ fixes first,
together with the seven template amplitudes. As in 
\eqref{eq:alphagauge}, the tables list the coefficients $X$ of
the gauge basis, with the bar omitted.

The seven template amplitudes are fixed by the stress coefficients of
the matter. Their divergent parts are the values at the renormalization
point $c^*$, listed at the end of Table~\ref{tab:rcTb}. They obey
\eqref{eq:varthetarel} and \eqref{eq:vartheta313} with
\begin{equation}\label{eq:thetaDMdiv}
\theta^{\rm div}_{\rm DM}=\tfrac{99}{4}\,\varepsilon_5\big|_{c^*}
=\tfrac{99}{4}\cdot\tfrac{1336}{56595}=\tfrac{1002}{1715}\,.
\end{equation}
The same value fixes the non-local velocity through \eqref{eq:alpha9DM},
$e^{\rm div}_5=\tfrac4{99}\,\theta^{\rm div}_{\rm DM}$, which gives the entry for $\alpha_9$ in
Table~\ref{tab:rcB}.

The two-loop power spectrum measures the amplitudes of levels one and
two, and the level-three amplitudes only through the combinations $A_a$
and $B_a$ of \eqref{eq:ABdef} and through $\theta_{\rm DM}$. The divergent
parts of the twenty amplitudes \eqref{eq:theta} of the fit-ready model
\eqref{eq:fitmodel} therefore follow from the tables above, with the
template shifts \eqref{eq:ABshift} included in $A_0$, $A_1$, $B_0$ and
$B_1$. They are listed in a separate table in Section~5 of
the Supplemental Material, so that a fit to $P_s$ alone needs no
reference to the bispectrum or the trispectrum.

\begin{table}[htb]
\caption{Renormalization conditions, power-spectrum sector.
The divergent parts of the three level-one amplitudes $\alpha_i=\kappa_pX$
in the gauge \eqref{eq:gauge}, per $\sigma^2_{-2}(\Lambda)$, where $i$ is
the index of Table~\ref{tab:fitbasis}. The coefficients $X$ belong to
the gauge basis, \eqref{eq:match1bar}, and absorb the locked
counterterms $b_1\delta^{(1)}_{\rm ct}$ and $u^{(1)}_{\rm ct}$.}
\label{tab:rcP}
\begin{ruledtabular}
\begin{tabular}{clcp{10cm}}
$i$ & $X$ & $\kappa_p$ & $\alpha^{\rm div}=\kappa_pX^{\rm div}(f;b)$\\
\hline
$1$ & $\beta_1$ & $-1$ & $\tfrac{61}{630}b_1+\tfrac{32}{35}\gamma_2-\tfrac{16}{15}\gamma_{21}$\\
$2$ & $e_1$ & $f$ & $f\big(\tfrac{3}{10}-\tfrac{1}{105}b_1\big)+f^{2}\big(\tfrac{8}{35}+\tfrac{1}{6}b_1\big)$\\
$3$ & $c_2$ & $-\tfrac{f^2}2$ & $\tfrac{23}{105}f^{2}+\tfrac{1}{6}f^{3}$\\
\end{tabular}
\end{ruledtabular}
\end{table}

\begin{table}[htb]
\caption{The same for the eleven level-two amplitudes, which the one-loop
$B_s$ fixes first and the two-loop $P_s$ also measures. The amplitude
$\alpha_9$ is the non-local velocity counterterm \eqref{eq:alpha9DM} and
has no free part.}
\label{tab:rcB}
\begin{ruledtabular}
\begin{tabular}{clcp{14cm}}
$i$ & $X$ & $\kappa_p$ & $\alpha^{\rm div}=\kappa_pX^{\rm div}(f;b)$\\
\hline
$4$ & $\beta_{2,1}$ & $-1$ & $\tfrac{2096}{33957}b_1+\tfrac{47}{1764}b_2+\tfrac{16}{1715}\gamma_2+\tfrac{152}{105}\gamma_{21}+\tfrac{64}{245}\gamma_2^{\times}-\tfrac{32}{105}\gamma_{21}^{\times}+\tfrac{64}{35}\gamma_{22}+\tfrac{92}{735}\gamma_{31}$\\
$5$ & $\beta_{2,3}$ & $-1$ & $\tfrac{1671}{37730}b_1-\tfrac{8}{245}b_2-\tfrac{1921}{10290}\gamma_2+\tfrac{8}{7}\gamma_{21}-\tfrac{72}{245}\gamma_2^{\times}+\tfrac{24}{35}\gamma_3-\tfrac{8}{15}\gamma_{211}+\tfrac{12}{35}\gamma_{21}^{\times}+\tfrac{64}{105}\gamma_{22}-\tfrac{16}{735}\gamma_{31}$\\
$6$ & $\beta_{2,2}$ & $-1$ & $-\tfrac{128}{2205}b_2-\tfrac{128}{245}\gamma_2^{\times}+\tfrac{64}{105}\gamma_{21}^{\times}$\\
$7$ & $\beta_{2,4}$ & $-1$ & $-\tfrac{1336}{18865}b_1+\tfrac{16}{245}b_2+\tfrac{376}{5145}\gamma_2-\tfrac{48}{35}\gamma_{21}+\tfrac{144}{245}\gamma_2^{\times}-\tfrac{48}{35}\gamma_3+\tfrac{16}{15}\gamma_{211}-\tfrac{24}{35}\gamma_{21}^{\times}-\tfrac{64}{105}\gamma_{22}+\tfrac{104}{2205}\gamma_{31}$\\
$8$ & $e_4$ & $f$ & $f\big(\tfrac{6997}{15435}b_1+\tfrac{32}{35}\gamma_2-\tfrac{16}{21}\gamma_{21}\big)$\\
$9$ & $e_5$ & $f$ & $\tfrac{1336}{56595}f$\\
$10$ & $c_5$ & $-\tfrac{f^2}2$ & $f^{2}\big(\tfrac{1556}{5145}+\tfrac{23}{105}b_1\big)+f^{3}\big(\tfrac{8}{35}+\tfrac{1}{6}b_1\big)$\\
$11$ & $e_3$ & $f$ & $f\big(\tfrac{1303}{37730}+\tfrac{691}{12348}b_1-\tfrac{1}{210}b_2-\tfrac{23}{105}\gamma_2+\tfrac{8}{105}\gamma_{21}\big)+f^{2}\big(\tfrac{83}{1715}+\tfrac{8}{35}b_1+\tfrac{1}{12}b_2-\tfrac{1}{6}\gamma_2\big)$\\
$12$ & $c_4$ & $-\tfrac{f^2}2$ & $\tfrac{117}{3430}f^{2}$\\
$13$ & $e_2$ & $f$ & $f\big(-\tfrac{41}{1470}+\tfrac{2447}{30870}b_1+\tfrac{23}{105}\gamma_2+\tfrac{16}{105}\gamma_{21}\big)+f^{2}\big(-\tfrac{79}{1715}+\tfrac{1}{6}\gamma_2\big)$\\
$14$ & $c_7$ & $-\tfrac{f^2}2$ & $-\tfrac{51}{140}f^{2}-\tfrac{1}{6}f^{3}$\\
\end{tabular}
\end{ruledtabular}
\end{table}

\begin{table}[htb]
\caption{Renormalization conditions for the level-three amplitudes, which the one-loop $T_s$ fixes first, in the gauge \eqref{eq:gauge} and per $\sigma^2_{-2}(\Lambda)$. This table lists the twelve rank-zero amplitudes, and Table~\ref{tab:rcTb} the rank-one and rank-two amplitudes and the seven template amplitudes.}
\label{tab:rcT}
\begin{ruledtabular}
\begin{tabular}{clcp{14cm}}
$i$ & $X$ & $\kappa_p$ & $\alpha^{\rm div}=\kappa_pX^{\rm div}(f;b)$\\
\hline
$35$ & $\beta_{3,1}$ & $-1$ & $\tfrac{152408}{441441}b_1+\tfrac{5056}{33957}b_2+\tfrac{43}{8820}b_3-\tfrac{48128}{169785}\gamma_2-\tfrac{288}{49}\gamma_{21}+\tfrac{18208}{46305}\gamma_2^{\times}+\tfrac{32}{15}\gamma_{21}^{\times}-\tfrac{512}{35}\gamma_{22}-\tfrac{2024}{2205}\gamma_{31}-\tfrac{43712}{8085}\gamma_{41}+\tfrac{128}{35}\gamma_{22}^{\times}+\tfrac{824}{6615}\gamma_{31}^{\times}+\tfrac{16}{245}\gamma_2^{\times\times}+\tfrac{128}{147}\gamma_2^2-\tfrac{8}{105}\gamma_{21}^{\times\times}-\tfrac{64}{63}\gamma_{212}-\tfrac{1472}{2205}\gamma_{23}$\\
$36$ & $\beta_{3,2}$ & $-1$ & $\tfrac{182356}{315315}b_1+\tfrac{19912}{169785}b_2-\tfrac{1}{210}b_3+\tfrac{2812}{3773}\gamma_2-\tfrac{5776}{735}\gamma_{21}+\tfrac{2648}{46305}\gamma_2^{\times}-\tfrac{48}{1715}\gamma_3-\tfrac{32}{15}\gamma_{211}+\tfrac{352}{105}\gamma_{21}^{\times}-\tfrac{2176}{105}\gamma_{22}-\tfrac{1184}{735}\gamma_{31}-\tfrac{64}{35}\gamma_{221}-\tfrac{48}{245}\gamma_{311}-\tfrac{899884}{56595}\gamma_{41}+\tfrac{128}{35}\gamma_{22}^{\times}+\tfrac{1924}{6615}\gamma_{31}^{\times}-\tfrac{16}{735}\gamma_2^2+\tfrac{8}{315}\gamma_{212}-\tfrac{2384}{2205}\gamma_{23}$\\
$37$ & $\beta_{3,3}$ & $-1$ & $\tfrac{56302}{1716715}b_1+\tfrac{984}{18865}b_2-\tfrac{182570}{237699}\gamma_2-\tfrac{544}{735}\gamma_{21}+\tfrac{52231}{92610}\gamma_2^{\times}+\tfrac{8}{21}\gamma_{211}-\tfrac{124}{735}\gamma_{21}^{\times}-\tfrac{1664}{735}\gamma_{22}-\tfrac{964}{15435}\gamma_{31}+\tfrac{4}{147}\gamma_{311}+\tfrac{40322}{18865}\gamma_{41}+\tfrac{32}{35}\gamma_{22}^{\times}-\tfrac{38}{6615}\gamma_{31}^{\times}-\tfrac{72}{245}\gamma_3^{\times}+\tfrac{992}{735}\gamma_2^2-\tfrac{496}{315}\gamma_{212}+\tfrac{8}{35}\gamma_{211}^{\times}-\tfrac{32}{441}\gamma_{23}$\\
$38$ & $\beta_{3,4}$ & $-1$ & $\tfrac{1373276}{15450435}b_1+\tfrac{1847}{37730}b_2-\tfrac{8}{245}b_3-\tfrac{83974}{108045}\gamma_2-\tfrac{1928}{735}\gamma_{21}-\tfrac{4777}{92610}\gamma_2^{\times}+\tfrac{24}{1715}\gamma_3+\tfrac{16}{15}\gamma_{211}-\tfrac{32}{245}\gamma_{21}^{\times}-\tfrac{4352}{735}\gamma_{22}-\tfrac{3092}{15435}\gamma_{31}+\tfrac{32}{35}\gamma_{221}+\tfrac{24}{245}\gamma_{311}+\tfrac{358}{147}\gamma_{41}+\tfrac{64}{105}\gamma_{22}^{\times}-\tfrac{152}{1323}\gamma_{31}^{\times}-\tfrac{72}{245}\gamma_2^{\times\times}+\tfrac{24}{35}\gamma_3^{\times}+\tfrac{352}{735}\gamma_2^2+\tfrac{12}{35}\gamma_{21}^{\times\times}-\tfrac{176}{315}\gamma_{212}-\tfrac{8}{15}\gamma_{211}^{\times}-\tfrac{8}{45}\gamma_{23}$\\
$39$ & $\beta_{3,5}$ & $-1$ & $-\tfrac{22508}{200655}b_1-\tfrac{9568}{169785}b_2+\tfrac{16}{245}b_3+\tfrac{31828}{24255}\gamma_2+\tfrac{2864}{735}\gamma_{21}+\tfrac{116}{15435}\gamma_2^{\times}-\tfrac{48}{1715}\gamma_3-\tfrac{32}{15}\gamma_{211}+\tfrac{32}{35}\gamma_{21}^{\times}+\tfrac{128}{15}\gamma_{22}+\tfrac{496}{2205}\gamma_{31}-\tfrac{64}{35}\gamma_{221}-\tfrac{48}{245}\gamma_{311}-\tfrac{95972}{18865}\gamma_{41}-\tfrac{64}{105}\gamma_{22}^{\times}+\tfrac{506}{2205}\gamma_{31}^{\times}+\tfrac{144}{245}\gamma_2^{\times\times}-\tfrac{48}{35}\gamma_3^{\times}-\tfrac{232}{245}\gamma_2^2-\tfrac{24}{35}\gamma_{21}^{\times\times}+\tfrac{116}{105}\gamma_{212}+\tfrac{16}{15}\gamma_{211}^{\times}+\tfrac{16}{63}\gamma_{23}$\\
$40$ & $\beta_{3,6}$ & $-1$ & $\tfrac{112604}{1716715}b_1+\tfrac{22391}{339570}b_2-\tfrac{1056778}{1188495}\gamma_2-\tfrac{208}{147}\gamma_{21}+\tfrac{15067}{46305}\gamma_2^{\times}+\tfrac{8}{21}\gamma_{211}-\tfrac{4}{21}\gamma_{21}^{\times}-\tfrac{192}{49}\gamma_{22}-\tfrac{464}{3087}\gamma_{31}+\tfrac{4}{147}\gamma_{311}+\tfrac{114838}{56595}\gamma_{41}-\tfrac{4}{6615}\gamma_{31}^{\times}-\tfrac{8}{735}\gamma_2^2+\tfrac{4}{315}\gamma_{212}-\tfrac{272}{2205}\gamma_{23}$\\
$41$ & $\beta_{3,7}$ & $-1$ & $\tfrac{312779}{25282530}b_1+\tfrac{376}{18865}b_2-\tfrac{4610}{33957}\gamma_2-\tfrac{3872}{6615}\gamma_{21}+\tfrac{10384}{138915}\gamma_2^{\times}-\tfrac{3137}{10290}\gamma_3+\tfrac{8}{21}\gamma_{211}-\tfrac{12}{35}\gamma_{21}^{\times}-\tfrac{64}{105}\gamma_{22}+\tfrac{22}{1323}\gamma_{31}+\tfrac{32}{105}\gamma_{221}-\tfrac{164}{6615}\gamma_{311}+\tfrac{120542}{169785}\gamma_{41}-\tfrac{2}{3969}\gamma_{31}^{\times}-\tfrac{72}{245}\gamma_3^{\times}+\tfrac{32}{441}\gamma_2^2-\tfrac{16}{189}\gamma_{212}+\tfrac{8}{35}\gamma_{211}^{\times}-\tfrac{8}{441}\gamma_{23}$\\
$42$ & $\beta_{3,8}$ & $-1$ & $\tfrac{932}{40131}b_1-\tfrac{6856}{56595}b_2+\tfrac{77716}{56595}\gamma_2+\tfrac{1088}{735}\gamma_{21}-\tfrac{21892}{46305}\gamma_2^{\times}+\tfrac{3488}{1715}\gamma_3-\tfrac{176}{105}\gamma_{211}+\tfrac{72}{35}\gamma_{21}^{\times}+\tfrac{64}{35}\gamma_{22}-\tfrac{104}{735}\gamma_{31}-\tfrac{32}{21}\gamma_{221}+\tfrac{272}{2205}\gamma_{311}-\tfrac{74108}{18865}\gamma_{41}-\tfrac{2}{6615}\gamma_{31}^{\times}+\tfrac{432}{245}\gamma_3^{\times}-\tfrac{328}{735}\gamma_2^2+\tfrac{164}{315}\gamma_{212}-\tfrac{48}{35}\gamma_{211}^{\times}+\tfrac{8}{315}\gamma_{23}$\\
$43$ & $\beta_{3,9}$ & $-1$ & $\tfrac{7829383}{648918270}b_1-\tfrac{48}{3773}b_2-\tfrac{235504}{1188495}\gamma_2+\tfrac{583}{882}\gamma_{21}-\tfrac{16}{35}\gamma_{211}+\tfrac{72}{245}\gamma_{21}^{\times}-\tfrac{96}{245}\gamma_{22}-\tfrac{32}{1715}\gamma_{31}-\tfrac{16}{15}\gamma_{221}+\tfrac{4528}{56595}\gamma_{41}+\tfrac{48}{35}\gamma_{22}^{\times}-\tfrac{236}{2205}\gamma_{23}$\\
$44$ & $\beta_{3,10}$ & $-1$ & $-\tfrac{4171}{86436}b_1+\tfrac{96}{3773}b_2+\tfrac{296957}{1188495}\gamma_2-\tfrac{2}{5}\gamma_{21}+\tfrac{32}{35}\gamma_{211}-\tfrac{144}{245}\gamma_{21}^{\times}+\tfrac{1408}{735}\gamma_{22}+\tfrac{2207}{30870}\gamma_{31}+\tfrac{32}{15}\gamma_{221}-\tfrac{13516}{56595}\gamma_{41}-\tfrac{96}{35}\gamma_{22}^{\times}+\tfrac{184}{735}\gamma_{23}$\\
$45$ & $\beta_{3,11}$ & $-1$ & $-\tfrac{55337}{1872780}b_1+\tfrac{936}{18865}b_2-\tfrac{2087}{24255}\gamma_2-\tfrac{874}{735}\gamma_{21}+\tfrac{15164}{46305}\gamma_2^{\times}-\tfrac{1146}{1715}\gamma_3+\tfrac{16}{15}\gamma_{211}-\tfrac{24}{35}\gamma_{21}^{\times}-\tfrac{32}{105}\gamma_{22}+\tfrac{269}{4410}\gamma_{31}+\tfrac{8}{7}\gamma_{221}+\tfrac{2}{245}\gamma_{311}+\tfrac{48302}{56595}\gamma_{41}-\tfrac{48}{35}\gamma_{22}^{\times}-\tfrac{2}{945}\gamma_{31}^{\times}+\tfrac{8}{735}\gamma_2^2-\tfrac{4}{315}\gamma_{212}+\tfrac{226}{2205}\gamma_{23}$\\
$46$ & $\beta_{3,12}$ & $-1$ & $\tfrac{22508}{200655}b_1+\tfrac{10232}{33957}b_2-\tfrac{31828}{24255}\gamma_2-\tfrac{2864}{735}\gamma_{21}+\tfrac{11336}{9261}\gamma_2^{\times}+\tfrac{48}{1715}\gamma_3+\tfrac{32}{15}\gamma_{211}-\tfrac{32}{15}\gamma_{21}^{\times}-\tfrac{128}{15}\gamma_{22}-\tfrac{496}{2205}\gamma_{31}+\tfrac{64}{35}\gamma_{221}+\tfrac{48}{245}\gamma_{311}+\tfrac{95972}{18865}\gamma_{41}-\tfrac{164}{1323}\gamma_{31}^{\times}+\tfrac{16}{735}\gamma_2^2-\tfrac{8}{315}\gamma_{212}-\tfrac{16}{63}\gamma_{23}$\\
\end{tabular}
\end{ruledtabular}
\end{table}

\begin{table}[htb]
\caption{Continuation of Table~\ref{tab:rcT}. The sixteen rank-one and rank-two level-three amplitudes, in the same gauge and
units, followed by the seven template amplitudes $\vartheta_T$, per unit template.}
\label{tab:rcTb}
\begin{ruledtabular}
\begin{tabular}{clcp{14cm}}
$i$ & $X$ & $\kappa_p$ & $\alpha^{\rm div}=\kappa_pX^{\rm div}(f;b)$\\
\hline
$15$ & $v_1$ & $f$ & $f\big(-\tfrac{15897171221}{13627283670}-\tfrac{1014968}{3565485}b_1-\tfrac{2351}{185220}b_2-\tfrac{1}{630}b_3+\tfrac{577}{13230}\gamma_2+\tfrac{491}{2205}\gamma_{21}-\tfrac{1}{7}\gamma_2^{\times}+\tfrac{47}{105}\gamma_3-\tfrac{32}{315}\gamma_{211}+\tfrac{16}{315}\gamma_{21}^{\times}+\tfrac{32}{189}\gamma_{22}-\tfrac{541}{19845}\gamma_{31}\big)+f^{2}\big(-\tfrac{24092}{3565485}+\tfrac{83}{1715}b_1+\tfrac{4}{35}b_2+\tfrac{1}{36}b_3-\tfrac{2}{15}\gamma_2+\tfrac{1}{6}\gamma_{21}-\tfrac{1}{6}\gamma_2^{\times}+\tfrac{1}{6}\gamma_3\big)$\\
$16$ & $v_2$ & $f$ & $f\big(-\tfrac{1358007709}{4542427890}+\tfrac{176377}{2376990}b_1+\tfrac{2447}{30870}b_2+\tfrac{1028}{15435}\gamma_2-\tfrac{89}{735}\gamma_{21}+\tfrac{23}{105}\gamma_2^{\times}-\tfrac{23}{35}\gamma_3-\tfrac{32}{105}\gamma_{211}+\tfrac{16}{105}\gamma_{21}^{\times}+\tfrac{64}{315}\gamma_{22}-\tfrac{166}{6615}\gamma_{31}\big)+f^{2}\big(-\tfrac{2284}{36015}-\tfrac{79}{1715}b_1+\tfrac{2}{15}\gamma_2-\tfrac{1}{6}\gamma_{21}+\tfrac{1}{6}\gamma_2^{\times}-\tfrac{1}{2}\gamma_3\big)$\\
$17$ & $v_3$ & $f$ & $f\big(\tfrac{1584346}{3565485}+\tfrac{62416}{169785}b_1+\tfrac{6997}{15435}b_2-\tfrac{6128}{5145}\gamma_2-\tfrac{304}{735}\gamma_{21}+\tfrac{32}{35}\gamma_2^{\times}-\tfrac{96}{35}\gamma_3+\tfrac{32}{21}\gamma_{211}-\tfrac{16}{21}\gamma_{21}^{\times}+\tfrac{80}{441}\gamma_{31}\big)$\\
$18$ & $v_4$ & $f$ & $f\big(\tfrac{3728}{33957}-\tfrac{3728}{33957}b_1+\tfrac{6224}{5145}\gamma_2+\tfrac{848}{735}\gamma_{21}+\tfrac{96}{35}\gamma_3-\tfrac{32}{21}\gamma_{211}\big)$\\
$19$ & $v_5$ & $f$ & $f\big(-\tfrac{1743208}{24958395}-\tfrac{92753}{792330}b_1-\tfrac{2447}{30870}b_2-\tfrac{1079}{2058}\gamma_2-\tfrac{4}{15}\gamma_{21}-\tfrac{8}{35}\gamma_2^{\times}-\tfrac{24}{35}\gamma_3+\tfrac{64}{105}\gamma_{211}-\tfrac{16}{105}\gamma_{21}^{\times}+\tfrac{32}{105}\gamma_{22}+\tfrac{11}{630}\gamma_{31}\big)$\\
$20$ & $v_6$ & $f$ & $f\big(\tfrac{256225447}{389350962}-\tfrac{4108}{56595}b_1+\tfrac{61}{945}\gamma_2-\tfrac{20}{63}\gamma_{21}+\tfrac{46}{105}\gamma_3+\tfrac{64}{315}\gamma_{211}-\tfrac{64}{135}\gamma_{22}+\tfrac{551}{39690}\gamma_{31}\big)+f^{2}\big(\tfrac{7904}{169785}+\tfrac{1}{3}\gamma_3\big)$\\
$21$ & $w_1$ & $f$ & $f\big(\tfrac{54223}{1296540}+\tfrac{195049}{679140}b_1+\tfrac{767}{2940}\gamma_2-\tfrac{41}{105}\gamma_{21}+\tfrac{16}{15}\gamma_{22}-\tfrac{17}{2520}\gamma_{31}\big)$\\
$22$ & $w_2$ & $f$ & $f\big(\tfrac{10465039}{14261940}-\tfrac{578983}{679140}b_1-\tfrac{323}{420}\gamma_2+\tfrac{149}{105}\gamma_{21}+\tfrac{64}{15}\gamma_{22}+\tfrac{137}{2520}\gamma_{31}\big)$\\
$23$ & $q_1$ & $f$ & $f\big(-\tfrac{54223}{132055}-\tfrac{13}{165}b_1-\tfrac{61}{105}\gamma_2+\tfrac{4}{35}\gamma_{21}+\tfrac{64}{15}\gamma_{22}-\tfrac{137}{630}\gamma_{31}\big)$\\
$27$ & $\ell_3$ & $-\tfrac{f^2}2$ & $f^{2}\big(\tfrac{80786}{1188495}+\tfrac{1556}{5145}b_1+\tfrac{23}{210}b_2-\tfrac{23}{105}\gamma_2\big)+f^{3}\big(\tfrac{83}{1715}+\tfrac{8}{35}b_1+\tfrac{1}{12}b_2-\tfrac{1}{6}\gamma_2\big)$\\
$28$ & $\ell_4$ & $-\tfrac{f^2}2$ & $f^{2}\big(\tfrac{6728}{169785}+\tfrac{117}{3430}b_1\big)$\\
$29$ & $\ell_5$ & $-\tfrac{f^2}2$ & $f^{2}\big(-\tfrac{23774}{396165}+\tfrac{23}{105}\gamma_2\big)+f^{3}\big(-\tfrac{79}{1715}+\tfrac{1}{6}\gamma_2\big)$\\
$31$ & $n_1$ & $-\tfrac{f^2}2$ & $f^{2}\big(-\tfrac{86132}{169785}-\tfrac{51}{140}b_1\big)+f^{3}\big(-\tfrac{8}{35}-\tfrac{1}{6}b_1\big)$\\
$32$ & $n_2$ & $-\tfrac{f^2}2$ & $-\tfrac{65017}{1358280}f^{2}$\\
$33$ & $n_3$ & $-\tfrac{f^2}2$ & $f\big(\tfrac{18165799}{11798514}-\tfrac{45113}{169785}b_1-\tfrac{43}{126}\gamma_2-\tfrac{421}{210}\gamma_{21}-\tfrac{128}{45}\gamma_{22}+\tfrac{137}{3780}\gamma_{31}\big)+f^{2}\big(\tfrac{27688}{169785}-\tfrac{1}{3}\gamma_2-\tfrac{7}{12}\gamma_{21}\big)$\\
$34$ & $p_3$ & $-\tfrac{f^2}2$ & $\tfrac{71}{385}f^{2}$\\
$--$ & $\Theta^{(v)}_{\delta,1}$ & $1$ & $-\tfrac{33181}{36015}$\\
$--$ & $\Theta^{(v)}_{\delta,2}$ & $1$ & $-\tfrac{116686}{36015}$\\
$--$ & $\Theta^{(v)}_{\delta^2,1}$ & $1$ & $\tfrac{1472167}{432180}$\\
$--$ & $\Theta^{(v)}_{\delta r^2,1}$ & $1$ & $-\tfrac{400733}{648270}$\\
$--$ & $\Theta^{(v)}_{r,1}$ & $1$ & $\tfrac{54223}{72030}$\\
$--$ & $\Theta^{(b_1)}_{\delta,1}$ & $1$ & $\tfrac{1002}{1715}b_1$\\
$--$ & $\Theta_{3,13}$ & $1$ & $\tfrac{1002}{1715}\big(8\gamma_2-24\gamma_{41}\big)$\\
\end{tabular}
\end{ruledtabular}
\end{table}

\subsection{Four-Derivative Counterterms at One Loop}
\label{sec:k4oneloop}

\noindent In this subsection we give the one-loop conditions on the four-derivative
counterterms of Section~\ref{sec:k4}, in the order of
Appendix~\ref{app:rclevel1}. 
The goal is to show
that our four-derivative counterterms 
absorb all the corresponding one-loop UV divergences, and that they reproduce all
powers of $\mu$ of these divergences at $\mathcal{O}(k^4)$. This implies  closure under
renormalization at one-loop order. The two-loop analysis is carried out in the next subsection.

The $k^4$ one-loop 
UV limits proportional to $\sigma^2_{-4}$
are fixed by the term of order $k^4/q^4$ in the single-hard limit of
$P_{13}$, which follows the term that fixes the $\mathcal{O}(k^2)$ conditions. The
condition reads $Z^{{\rm ctr},(4)}_1=-3V^{(4)}\sigma^2_{-4}$, where
$V^{(4)}$ is the average of this term over $\hq$. For a tracer, in units
of $\sigma^2_{-4}$, the target is
\begin{equation}\label{eq:k4target}
-3\,V^{(4)}(\vk)=k^4\Big[-\tfrac2{105}b_1-\tfrac{96}{245}\gamma_2
+\tfrac{16}{35}\gamma_{21}-\tfrac2{245}\big(13-6b_1\big)f\mu^2
-\tfrac{24}{245}f^2\mu^2-\tfrac{12}{245}f^2\mu^4\Big]\,.
\end{equation}
The locked counterterms of the matter with
four derivatives are
$\delta^{(4)}_{\rm ct}=c^{(4)}_{\rm ct}k^4\delta^{(1)}$ and
$u^{(4)}_{\rm ct}=3c^{(4)}_{\rm ct}k^4u^{(1)}$, where the factor $3$ is
again fixed by the continuity equation. They enter the coefficients $g_0$ and $g_1$ of
\eqref{eq:k4basis}, which also contain the free operators
$\beta^{(4)}_1\nabla^4\delta$ and $e^{(4)}_1\d^i\nabla^2\delta$, so that
$g_0=b_1c^{(4)}_{\rm ct}+\beta^{(4)}_1$ and
$g_1=e^{(4)}_1-3c^{(4)}_{\rm ct}$. The single insertions
\eqref{eq:Z1ctrk4} then read
\begin{equation}\label{eq:k4full}
\begin{aligned}
Z^{{\rm ctr},(4)}_1(\vk)=k^4\Big[&b_1c^{(4)}_{\rm ct}+\beta^{(4)}_1
+\big(3c^{(4)}_{\rm ct}-e^{(4)}_1\big)f\mu^2
+\tfrac12\big(g_2+g_2'\mu^2\big)f^2\mu^2\\
&-\tfrac16\big(g_3+g_3'\mu^2\big)f^3\mu^4
+\tfrac1{24}\big(g_4+g_4'\mu^2\big)f^4\mu^4
+\tfrac{\bar g_4}{24}f^5\mu^6\Big]\,.
\end{aligned}
\end{equation}
The double insertions \eqref{eq:doubleins} are of order
$(\sigma^2_{-2})^2$ and enter at two loops
(see Appendix~\ref{sec:dhtracer}).

In the redundant basis, each monomial of \eqref{eq:k4target} is
produced by a single term of \eqref{eq:k4full}. The divergent part
$c^{(4),{\rm div}}_{\rm ct}=-\tfrac2{105}$ of the matter coefficient is
fixed by dark matter below. The remaining coefficients are then
\begin{equation}\label{eq:k4tracer}
\begin{aligned}
&\beta^{(4)}_1=-\tfrac{96}{245}\gamma_2+\tfrac{16}{35}\gamma_{21}\,,\qquad
e^{(4)}_1=\tfrac{12}{245}\,(1-b_1)\,,\qquad
g_2=-\tfrac{48}{245}\,,\qquad g_2'=-\tfrac{24}{245}\,,\\
&g_3=g_3'=g_4=g_4'=\bar g_4=0\,.
\end{aligned}
\end{equation}
The rank-two coefficients are independent of the bias, and the ranks
three and four receive no contribution at one loop.

For dark matter, the monomial $1$ gives
$c^{(4),{\rm div}}_{\rm ct}=-\tfrac2{105}$, and the coefficient of the monomial $f\mu^2$ follows from $c^{(4),{\rm div}}_{\rm ct}$ through the continuity equation, $3c^{(4),{\rm div}}_{\rm ct}=-\tfrac2{35}$. In terms of the
coefficients of \eqref{eq:k4basis} this gives
\begin{equation}\label{eq:k4dm}
g_0=-\tfrac2{105}\,,\qquad
g_1=-3g_0=\tfrac2{35}\,,\qquad
g_2=-\tfrac{48}{245}\,,\qquad g_2'=-\tfrac{24}{245}\,,\qquad
g_3=g_3'=g_4=g_4'=\bar g_4=0\,.
\end{equation}

The nine coefficients enter only
through the four amplitudes $\tilde g_0,\ldots,\tilde g_6$ of
\eqref{eq:atilde}, which form the gauge basis of the four-derivative
sector. At one loop the double insertions do not contribute, and the
gauge conditions 
\eqref{eq:gauge} do not impose any constraints. 
From \eqref{eq:k4tracer}, the
divergent amplitudes are
\begin{equation}\label{eq:atildetracer}
\tilde g_0=-\tfrac2{105}b_1-\tfrac{96}{245}\gamma_2
+\tfrac{16}{35}\gamma_{21}\,,\qquad
\tilde g_2=-\tfrac2{245}\big(13-6b_1\big)f-\tfrac{24}{245}f^2\,,\qquad
\tilde g_4=-\tfrac{12}{245}f^2\,,\qquad
\tilde g_6=0\,,
\end{equation}
per $\sigma^2_{-4}$. They are the coefficients of the target
\eqref{eq:k4target}. The amplitude $\tilde g_6$ first runs at two loops.

\subsection{Four-Derivative Counterterms at Two Loops}
\label{sec:dhtracer}

\noindent In this subsection we give the two-loop conditions on the four-derivative
counterterms. They generalize the conditions of
Appendix~\ref{sec:k4oneloop} to two loops.

At two loops the new UV region is the region
of $P_{15}$ in which both loop momenta are hard. The double-hard regions
of $P_{24}$ and $P_{33,\mathrm{I}}$ belong to the stochastic sector, and
the double-hard region of $P_{33,\mathrm{II}}$ is the square of a one-loop condition, which
$(Z^{\rm ctr}_1)^2$ of \eqref{eq:Pk4} cancels.

Averaged over the hard directions, the
region of $P_{15}$ shifts $b_1$ at order $k^0$ and gives the two-loop
running of $\alpha_{1,2,3}$ at order $k^2$. At order $k^4$ it reads
\begin{equation}\label{eq:P15dh}
P_{15}(\vk)\big|^{(k^4)}_{\rm d.h.}=Z_1(\vk)\PL(k)\,k^4\sum_{(j,b)}
f^j\mu^{2b}\,I^{(4)}_{jb}\,,
\end{equation}
where $j$ is the number of velocity legs, and $I^{(4)}_{jb}$ is a two-loop
integral of a weight. The weights are given in Section~7 of
the Supplemental Material.
The sum runs over exactly the nine monomials of \eqref{eq:Z1ctrk4},
$(j,b)=(0,0)$, $(1,1)$, $(2,1)$, $(2,2)$, $(3,2)$, $(3,3)$, $(4,2)$,
$(4,3)$ and $(5,3)$, one for each coefficient of \eqref{eq:k4basis}.
Together with the iterated tail of $P^{\rm ctr}_{15}$, the region is
cancelled by $2Z_1\big(Z^{{\rm ctr},(4)}_1
+Z^{{\rm ctr},(4)}_{1,\rm dbl}\big)\PL$, with the single insertions
\eqref{eq:k4full} and the double insertions \eqref{eq:doubleins}. The
divergent part of each coefficient therefore has three pieces: the
$\sigma^2_{-4}$ part of Appendix~\ref{sec:k4oneloop}, a logarithmic part
from the sectors of the two loop momenta that do not factorize, and a factorized
$(\sigma^2_{-2})^2$ part. Only the last piece depends on the gauge choice through the tadpole. We write the divergent part of the
tadpole as
\begin{equation}\label{eq:kappadef}
c^{\rm div}_0=\kappa\,\sigma^2_{-2}(\Lambda)\,.
\end{equation}
At one loop $c_0$ enters only through the combinations $c_2+f\,c_0$ and
$c_7-f\,c_0$ of \eqref{eq:kerid3}, so that the value of
$\kappa$ is a choice of gauge. At two loops $\kappa$ enters through the
double insertions. The hard velocity dispersion,
$\langle u_zu_z\rangle=\tfrac13\sigma^2_{-2}$, enters the map as
$e^{-f^2k_z^2\sigma^2_{-2}/6}$ by virtue of the cumulant expansion theorem, while the tadpole counterterm
exponentiates to $e^{-\kappa f^2k_z^2\sigma^2_{-2}/2}$. Their product is
$e^{-(1+3\kappa)f^2k_z^2\sigma^2_{-2}/6}$. 

In the redundant basis the one-loop matching
gives $\kappa=-\tfrac13$, and the tadpole counterterm cancels the hard
velocity dispersion to all orders. The sectors with four or five velocity
legs, together with the $b_1$ sector at $f^3\mu^4$ and the $\gamma_2$ and
$\gamma_{21}$ sectors at $f^2\mu^2$, are the Wick dressing of a one-loop
coefficient by two velocity legs, and they factorize into
$(\sigma^2_{-2})^2$. Since
Gaussian velocities have no connected four-point contact term, these
sectors cancel against the iterated tail of $P^{\rm ctr}_{15}$ and the
double insertions alone. 
The double insertions
carry no free parameter: the counterterm is fixed by the $\mathcal{O}(k^2)$ conditions. With
$c_0=-\tfrac13$, and the one-leg counterterm without its tadpole terms,
which is given by eq.~\eqref{eq:assembled1} evaluated at $c_0=0$ and $c_1=-\tfrac{16}{35}$,
they are
\begin{equation}\label{eq:atildefixedtr}
\begin{aligned}
\delta\tilde g_2&=\tfrac{f^2}{6}\Big(\tfrac{61}{630}b_1+\tfrac{32}{35}\gamma_2
-\tfrac{16}{15}\gamma_{21}\Big)\,,\qquad
\delta\tilde g_6=\tfrac{23}{630}f^4+\tfrac1{72}f^5\,,\\
\delta\tilde g_4&=\tfrac{f^3}{6}\Big(\tfrac{3}{10}-\tfrac{b_1}{105}\Big)
+f^4\Big(\tfrac{4}{105}+\tfrac{b_1}{72}\Big)\,,
\end{aligned}
\end{equation}
per $(\sigma^2_{-2})^2$. The rank-four coefficients $g_4$, $g_4'$ and
$\bar g_4$ receive no contribution at $\sigma^2_{-4}$, and their sectors
carry no logarithm, so that they have no divergent part in this basis.
The sectors with three or fewer velocity legs carry logarithms. They give
the two-loop running of $g_0,\ldots,g_3'$, which is the same in every
gauge.

For dark matter, 
mass and momentum conservation
remove the divergences of order $k^0$. The factorized sectors close as in the tracer's case. 
Momentum conservation dictates that $\vk\cdot[(1+\delta)\bm u]^{(5)}=5\,\delta^{(5)}$,
which makes the two-loop divergent part of $g_1$ equal to $-5$ times the
two-loop divergent part of $g_0$, whereas the one-loop parts obey $g_1=-3g_0$, \eqref{eq:k4dm}.
The amplitude $\tilde g_0$ and the part of $\tilde g_2$ linear in $f$ are
therefore independent in a fit, although each loop order locks them.

In the gauge \eqref{eq:gauge}, $\kappa=0$. Then
$c_0=0$ and the double insertions vanish. Their content is absorbed by
the four-derivative coefficients. Through \eqref{eq:atilde}, the parts of
these coefficients proportional to $(\sigma^2_{-2})^2$ are
\begin{equation}\label{eq:k4gauge}
\begin{aligned}
g_2&=\tfrac13\Big(\tfrac{61}{630}b_1+\tfrac{32}{35}\gamma_2
-\tfrac{16}{15}\gamma_{21}\Big)\,,\qquad
g_3=\tfrac{b_1}{105}-\tfrac3{10}\,,\\
g_4&=\tfrac{32}{35}+\tfrac{b_1}{3}\,,\qquad
g_4'=\tfrac{92}{105}\,,\qquad
\bar g_4=\tfrac13\,,
\end{aligned}
\end{equation}
per $(\sigma^2_{-2})^2$. The $b_1$ term of $g_4$ is $b_1\bar g_4$, the
density leg of the rank-four tadpole. In a general gauge every factorized
term carries the factor $1+3\kappa$, which
vanishes in the redundant basis. The factorized parts and the double insertions add up to
\eqref{eq:atildefixedtr} in every gauge, so that $\tilde g_2$, $\tilde
g_4$ and $\tilde g_6$ do not depend on $\kappa$. The logarithmic sectors
are absorbed by $\tilde g_{0,\ldots,6}$, the $\mathcal{O}(k^2)$ amplitudes and
$b_1$. Our counterterms are thus
sufficient for the two-loop renormalization.
The weights, the closure for a tracer and the conditions in a
general gauge are given in Section~7 of the Supplemental Material.

\section{Real-Space Limit}
\label{app:I26}

\noindent In this appendix we compare the matter counterterm at $f=0$ with the
real-space one of~\cite{Ivanov:2026zos} (Section~\ref{sec:unified}). At
$f=0$ the matter counterterm of the two-loop $P_s$ reduces to that
real-space counterterm, which is written there as
\begin{equation}\label{eq:I26model}
P^{\rm ctr}_{mm}=-2c_s\,k^2\big[\PL+P^{\rm SPT}_{\text{1-loop}}\big]
+2e^{\rm I26}_1\,k^2\Ids+2e^{\rm I26}_2\,k^2\IG
+2e^{\rm I26}_3\Big[\mathcal{J}^{E_3}_{F_2}-\tfrac7{36}k^2\bar P_{13}\Big]
+e^{\rm I26}_4\,k^2\FG+e^{\rm I26}_5\,\mathcal{F}^{E_4}_{\Gal_2}
+O(k^4\PL)\,,
\end{equation}
where $k^2\bar P_{13}=k^2P^{\rm SPT}_{13}$ modulo the trivial shapes
\eqref{eq:trivialshapes}. We compare the $f^0$ slots of the fit-ready
model \eqref{eq:fitmodel} with \eqref{eq:I26model}. This fixes the six
amplitudes in terms of the stress coefficients, in the units of
Appendix~\ref{app:s} and in a general gauge:
\begin{align}
c_s&=\tfrac29\big(c_{\delta,1}+c_{r,1}\big)\,,\notag\\
e^{\rm I26}_1&=\tfrac{16}{99}c_{\delta,1}-\tfrac4{33}c_{\delta,2}
-\tfrac4{33}c_{\delta^2,1}-\tfrac2{33}c_{r\delta,1}+\tfrac{10}{99}c_{r,1}
-\tfrac2{33}c_{r,2}-\tfrac2{33}c_{r^2,1}\,,\notag\\
e^{\rm I26}_2&=\tfrac4{63}c_{\delta,1}-\tfrac8{231}c_{\delta,2}
+\tfrac2{693}c_{r,1}+\tfrac2{77}c_{r,2}-\tfrac2{33}c_{r^2,1}\,,\notag\\
e^{\rm I26}_3&=\tfrac4{33}\big(c_{\delta,1}+2c_{r,1}-c_{r,2}
-c_{r\delta,1}-c_{r^2,1}\big)=\tfrac4{33}\,\theta_{\rm DM}\,,
\label{eq:I26map}\\
e^{\rm I26}_4&=\tfrac{5914}{57915}c_{\delta,1}-\tfrac2{195}c_{\delta,3}
-\tfrac{931}{57915}c_{r\delta,1}-\tfrac1{13}c_{r\delta,2}
+\tfrac{1369}{11583}c_{r,1}-\tfrac{931}{57915}c_{r,2}
-\tfrac2{195}c_{r,3}-\tfrac{931}{57915}c_{r^2,1}
-\tfrac2{13}c_{r^2,2}\,,\notag\\
e^{\rm I26}_5&=-\tfrac{80}{819}c_{\delta,1}+\tfrac2{117}c_{r\delta,1}
+\tfrac{10}{91}c_{r\delta,2}-\tfrac{215}{1638}c_{r,1}
-\tfrac{31}{819}c_{r,2}+\tfrac1{14}c_{r,3}+\tfrac2{117}c_{r^2,1}
+\tfrac{10}{91}c_{r^2,2}\,.\notag
\end{align}
The comparison involves eighteen rational coefficients of the $f^0$
slots, nine in the $P^{\rm ctr}_{24}$ block, two in the $k^2\bar P_{13}$
amplitude, four in $\FG$ and three in $\mathcal{F}^{E_4}_{\Gal_2}$. All
of them agree with~\cite{Ivanov:2026zos}.
Here $\theta_{\rm DM}$ is the amplitude defined in \eqref{eq:thetaDMdef}.

\section{Details of the PT Challenge Fits}
\label{app:ptcfit}

\noindent In this appendix we give the details of the fits of Section~\ref{sec:ptc}: the
data and their covariance, the IR resummation, the models with their priors and
the fit procedure. We also describe how we account for the discreteness of the Fourier grid.

We start with the data and covariance. The multipoles are measured in a fiducial flat
$\Lambda$CDM cosmology with fiducial $\Omega_m=0.3$. We
therefore include the Alcock--Paczynski distortion,
\begin{equation}\label{eq:ptcAP}
P_{\rm obs}(k,\mu)=\frac{1}{\alpha_\parallel\alpha_\perp^2}\,
P\Big(kq,\frac{\mu}{\alpha_\parallel q}\Big)\,,\qquad
q=\Big[\frac{\mu^2}{\alpha_\parallel^2}+\frac{1-\mu^2}{\alpha_\perp^2}\Big]^{1/2}\,,
\end{equation}
where $\alpha_\parallel=H^{\rm fid}/H$ and $\alpha_\perp=D_A/D_A^{\rm fid}$ are
evaluated at $z=0.61$. The multipoles are measured on the Fourier modes of the box with sides
$L/\alpha_\perp$ and $L/\alpha_\parallel$, where $L=3840\Mpch$. We evaluate the model on the same modes. This amounts
to introducing a window matrix that maps the model multipoles, evaluated at four nodes in each bin, onto the binned multipoles. The
model is linear in its templates, so that each template needs only one matrix multiplication. We assume a diagonal Gaussian covariance~\cite{Chudaykin:2019ock}, which we evaluate on the same modes. We leave out the first bin,
$k_{\rm eff}=0.0075~\hMpc$, where the discreteness effects are large.

We discuss IR resummation now. Following~\cite{Ivanov:2018gjr}, we split the linear
spectrum into a smooth part and the BAO wiggles, $\PL=P_{\rm nw}+P_{\rm w}$. The
smooth part is obtained with the discrete sine transform method
of~\cite{Hamann:2010pw,Chudaykin:2020aoj}. The long-wavelength displacements
damp the wiggles anisotropically, with the exponent
\begin{equation}\label{eq:IRS}
S(k,\mu)=k^2\Big\{\Sigma^2\big[1+f\mu^2(2+f)\big]
+\delta\Sigma^2f^2\mu^2(\mu^2-1)\Big\}\,,
\end{equation}
where
\begin{equation*}
\Sigma^2=\frac{1}{6\pi^2}\int_0^{\Lambda_{\rm IR}}dq\,\PL(q)
\big[1-j_0(qr_{\rm BAO})+2j_2(qr_{\rm BAO})\big]\,,\qquad
\delta\Sigma^2=\frac{1}{2\pi^2}\int_0^{\Lambda_{\rm IR}}dq\,\PL(q)\,
j_2(qr_{\rm BAO})\,.
\end{equation*}
Here $r_{\rm BAO}$ is the comoving sound horizon at the drag epoch and
$\Lambda_{\rm IR}=0.2~\hMpc$. In a
model of loop order $N$, every contribution $X$ of loop order $L$ is evaluated
on $\PL$ and on $P_{\rm nw}$ and combined as
\begin{equation}\label{eq:IRrule}
X^{\rm IR}=X[P_{\rm nw}]+\big(X[\PL]-X[P_{\rm nw}]\big)\,
e^{-S}\sum_{n=0}^{N-L}\frac{S^n}{n!}\,.
\end{equation}
The truncated sum removes the terms of the expansion of $e^{-S}$ that the loops
up to order $N$ already contain. The tree level has $L=0$. The one-loop
diagrams and the counterterm $2Z_1Z^{\rm ctr}_1\PL$ have $L=1$. The two-loop
diagrams, the two-loop counterterm \eqref{eq:fitmodel}, the mixed sector \eqref{eq:Pmix}, the nested term
\eqref{eq:Pnest} and the $k^4$
counterterms have $L=2$. 
The BAO residual of the mixed sector is negligible, since
$\widetilde{\mathcal{X}}_{1,2}/\PL$ is smooth to leading order, but we resum it nevertheless. The pure stochastic terms are not resummed. The damping is
applied at the true-frame wavenumber and angle of \eqref{eq:ptcAP}, before the
projection on the multipoles. The parameters $\Sigma^2$ and $\delta\Sigma^2$ are
computed once, at $A=1$, 
and are not rescaled in the fit.\footnote{Ref.~\cite{Philcox:2026myi} varied $\Sigma^2$ and $\delta\Sigma^2$ with $\sigma_8$ and found a similar $k$-reach, which indicates that this approximation is accurate.}

 We compare our results with the one-loop model given by
\begin{equation}\label{eq:ptc1loop}
\begin{aligned}
P_s(k,\mu)={}&A^2Z_1^2\PL+A^4\big[P_{22}+2P_{13}\big]
+2A^2Z_1Z^{\rm ctr}_1\PL-A^2b_4f^4\mu^4k^4Z_1^2\PL\\
&+\frac1{\bar n}\Big[P_{\rm shot}+\big(a_0+a_2\mu^2\big)\frac{k^2}{\knl^2}\Big]\,,
\end{aligned}
\end{equation}
with $Z_1=b_1+f\mu^2$ and $Z^{\rm ctr}_1$ of \eqref{eq:Pctrfull}. Its loops
depend on $b_1$, $b_2$, $\gamma_2$ and $\gamma_{21}$, and the $b_4$ term
describes the higher-order fingers-of-God effect~\cite{Chudaykin:2020aoj}. The
two-loop model is \eqref{eq:Pfull}, with \eqref{eq:Pctrfull},
\eqref{eq:fitmodel}, \eqref{eq:Pstochfit} and the mixed sector \eqref{eq:Pmix}, together with the nested term
\eqref{eq:Pnest}. In both models each deterministic
contribution is multiplied by $A^{2m}$, where $m$ is its power of $\PL$, and the mixed loop and the nested term
by $A^2$. The
stochastic amplitudes are written in units of $1/\bar n$ and of powers of
$k/\knl$, with $\knl=0.45~\hMpc$. The two-loop diagrams are evaluated with the
FFTLog method~\cite{Simonovic:2017mhp,Cappellazzi:2026nqv}. Their $k^2\PL$ parts are subtracted,
since the counterterms $\alpha_{1,2,3}$ absorb them. The priors are listed in
Table~\ref{tab:ptcpriors}.

\begin{table}[htb]
\caption{Gaussian priors of the PT Challenge fits, written as $\mathcal{N}$(centre,
width). The amplitude $A$ has a flat prior, and $\bar b_1$ is a fiducial value close to
the linear bias of the sample. The counterterm widths are in units
of $(\Mpch)^2$ and $(\Mpch)^4$, and the stochastic amplitudes are in the units
of \eqref{eq:ptc1loop}, and the amplitudes of the mixed sector are in units of $1/(\bar n\knl^2)$.}
\label{tab:ptcpriors}
\begin{ruledtabular}
\begin{tabular}{lll}
Parameters & One loop & Two loops\\
\hline
$b_1$ & $\mathcal{N}(\bar b_1,3)$ & $\mathcal{N}(\bar b_1,3)$\\
$b_2$, $\gamma_2$, $\gamma_{21}$ & $\mathcal{N}(0.1,3)$ & $\mathcal{N}(0.1,3)$\\
the other thirteen biases of \eqref{eq:Pparams} & -- & $\mathcal{N}(0,3)$\\
$\alpha_1$, $\alpha_2$, $\alpha_3$ & $\mathcal{N}(0,30)$ & $\mathcal{N}(0,30)$\\
$\alpha_{4,\ldots,8}$, $\alpha_{10,\ldots,14}$, $A_{0,1,2}$, $B_{0,1,2}$, $\theta_{\rm DM}$ & -- & $\mathcal{N}(0,30)$\\
$b_4$ & $\mathcal{N}(0,500)$ & --\\
$\tilde g_0$, $\tilde g_2$, $\tilde g_4$, $\tilde g_6$ & -- & $\mathcal{N}(0,500)$\\
$P_{\rm shot}$ & $\mathcal{N}(0.1,3)$ & $\mathcal{N}(0.1,3)$\\
$a_0$, $a_2$ & $\mathcal{N}(0.01,3)$ & $\mathcal{N}(0.01,3)$\\
$\bar a_{40}$, $\bar a_{42}$, $\bar a_{44}$, $\bar a_{46}$ & -- & $\mathcal{N}(0.01,3)$\\
$\bar c_{\tau\epsilon}$, $c^{(2)}_{\tau A}$ & -- & $\mathcal{N}(0,3)$\\
$a_{\rm nest}$ & -- & $\mathcal{N}(0,3\cdot10^{-3})$\\
\end{tabular}
\end{ruledtabular}
\end{table}

At each $\kmax$ we minimize the $\chi^2$ of the data
plus the Gaussian priors. We use the Gaussian approximation of the posterior from~\cite{Ivanov:2026zos}. We scan $\kmax$ from $0.05$ to $0.99~\hMpc$ in steps of
$0.01~\hMpc$. 

Finally, we compare the treatments of the Fourier grid and quantify the mixed sector contributions. At the selected scale
cuts the one-loop fit has $\chi^2=30.3$ for $42$ data points, and the two-loop fit has $\chi^2=116.7$ for $114$ data
points. A model averaged over each bin as if $k$ and $\mu$ were continuous gives larger residuals of the hexadecapole
at low $k$, where a bin contains few Fourier modes with a small set of discrete directions. This model would  select $\kmax=0.14$
and $0.39~\hMpc$, with $A$ shifted by $0.1\,\sigma_A$ at one loop and by $0.2\,\sigma_A$ at two loops. The mixed
sector, including the nested term, changes $A$ by up to about $0.01\,\sigma_A$ for $\kmax\leq0.40~\hMpc$ and
$\sigma_A$ by at most $0.5\%$. Its three amplitudes are consistent with zero, and their errors stay close to the
prior width. The nested term alone changes $A$ by at most $0.008\,\sigma_A$ in this range.

\bibliographystyle{apsrev4-1}
\bibliography{extra,short}

\end{document}